\documentclass[11pt]{article}

    \title{Dynamic market design in large economies}
    \newcommand{\thesubtitle}{Foundations and Applications to the Design of
    Dynamic Incentives}
    \newcommand{\authorA}{C\'esar Barilla}
    \newcommand{\authorAaffiliation}{University of Oxford and Nuffield College}
    \newcommand{\authorB}{Charlotte Martres}
    \newcommand{\authorBaffiliation}{Paris School of Economics and EHESS}
    \newcommand{\authorC}{Olivier Tercieux}
    \newcommand{\authorCaffiliation}{Paris School of Economics and CNRS}
    \author{\authorA, \authorB, and \authorC}
    \date{December 2026}
        \makeatletter
        \let\thetitle\@title
        \let\thedate\@date
        \newcommand{\affmark}[1]{\textsuperscript{\@fnsymbol{#1}}}
        \makeatother

    \usepackage[utf8]{inputenc}
    \usepackage[T1]{fontenc}
    \usepackage[english]{babel}
    \usepackage{csquotes}

    \usepackage[margin=1in]{geometry}   
    \usepackage[
        skip=1pt plus 2pt minus 1pt,
        indent=8pt
        ]{parskip}                      
    \usepackage{setspace}
    \usepackage[bottom]{footmisc}       
    \usepackage[all]{nowidow}           
    \usepackage{placeins}               
    \usepackage{float}

        \usepackage[final]{microtype}       
        \usepackage{xcolor}
        \colorlet{CBcolor}{teal}
        \definecolor{revisionblue}{RGB}{0,74,173}
        \definecolor{cornellred}{RGB}{179,27,27}

    \usepackage{titlesec}
        \titleformat{\section}{\centering\scshape\large}{\thesection}{0.7em}{}
        \titlespacing*{\section}{0pt}{1.5ex plus .5ex}{1ex}
        \titleformat{\subsection}{\centering\normalfont\normalsize\scshape}{\thesubsection}{0.7em}{}
        \titlespacing*{\subsection}{0pt}{1ex plus .5ex}{0.5ex}
        \titleformat{\subsubsection}[runin]{\normalfont\normalsize\bfseries}{\thesubsubsection}{0.7em}{}
        \titlespacing*{\subsubsection}{0pt}{1ex plus .5ex}{1em}    
        \titleformat*{\paragraph}{\bfseries}
        \titlespacing*{\paragraph}{0pt}{.75ex plus 1ex minus .2ex}{.75em}  

        \usepackage{amsmath,amssymb,amsthm,mathtools}       
        \usepackage{dsfont}                                 
        \makeatletter
        \def\thm@space@setup{   
          \thm@preskip=6pt      
          \thm@postskip=6pt
        }
        \makeatother
        \theoremstyle{plain}
            \newtheorem{theorem}{Theorem}[section]
            \newtheorem{proposition}{Proposition}[section]
            \newtheorem{lemma}{Lemma}[section]
            \newtheorem{corollary}{Corollary}[section]
        \theoremstyle{definition}
            \newtheorem{assumption}{Assumption}
            \newtheorem{definition}{Definition}[section]
            \newtheorem{axiom}{Axiom}
        \theoremstyle{remark}
            \newtheorem{remark}{Remark}[section]
        \AtBeginDocument{%
          \setlength{\abovedisplayskip}{6pt plus 2pt minus 2pt}%
          \setlength{\belowdisplayskip}{6pt plus 2pt minus 2pt}%
          \setlength{\abovedisplayshortskip}{3pt plus 2pt minus 1pt}%
          \setlength{\belowdisplayshortskip}{6pt plus 2pt minus 2pt}%
        }
        
    \usepackage{enumitem}
    \usepackage{tikz}
    \usepackage{pgfplots}
    \pgfplotsset{compat=1.18}
    \usepackage{hyperref}
    \hypersetup{
            colorlinks=true,                   
            linkcolor={red!50!black},          
            citecolor={blue!50!black},         
            urlcolor={red!50!black},           
        }
    \usepackage[nameinlink,noabbrev]{cleveref}
        \crefname{appendix}{appendix}{appendices}
        \Crefname{appendix}{Appendix}{Appendices}
        \crefname{assumption}{assumption}{assumptions}
        \Crefname{assumption}{Assumption}{Assumptions}
        \crefname{axiom}{axiom}{axioms}
        \Crefname{axiom}{Axiom}{Axioms}
        \usepackage{tabulary}
        \usepackage{colortbl}
        \newcommand\blfootnote[1]{%
          \begingroup
          \renewcommand\thefootnote{}\footnote{#1}%
          \addtocounter{footnote}{-1}%
          \endgroup
        }

\usepackage[
      backend=biber,
      style=authoryear,
      natbib=true,      
      giveninits=true,  
      uniquename=init,
      doi=false,
      isbn=false,
      url=false,
      eprint=false,
      uniquelist=false,
      backref=false
    ]{biblatex}
\renewbibmacro{in:}{}
        \newcommand{\R}{\mathbb R}
        \newcommand{\E}{\mathbb E}
        
        \newcommand{\indic}[1]{\mathds{1}_{ \{ #1 \} }}

        \DeclareMathOperator*{\argmax}{arg\,max}
        \newcommand{\prob}{\mathbb{P}}

        \newcommand{\reals}{\mathbb{R}}
        \newcommand{\naturals}{\mathbb{N}}

        \DeclareMathOperator{\BL}{\mathrm{BL}}
        \newcommand{\TV}{\mathrm{TV}}
        \newcommand{\bfP}{\mathbf P}                 
        \newcommand{\bfsigma}{\boldsymbol\sigma}     
        \newcommand{\bfpi}{\boldsymbol\pi}           
        \newcommand{\bfeta}{\boldsymbol\eta}         
        \newcommand{\bfmu}{\boldsymbol\mu}           
        \newcommand{\bfPhi}{\boldsymbol\Phi}
        \newcommand{\ages}{\mathcal{A}}                         
        \newcommand{\rol}{\mathcal{L}}                          
        \newcommand{\economy}{\mathcal{E}}                      
        \newcommand{\schools}{\mathcal{S}}                      
        \newcommand{\scorespace}{\mathcal{R}}                   
        \newcommand{\utilspace}{\mathcal{U}}                    
        \newcommand{\typespace}{\Theta}                         

        \newcommand{\out}{\varnothing}
        \newcommand{\schoolsout}{\mathcal{S}_{0}}

    \usepackage{comment}
    \usepackage[colorinlistoftodos]{todonotes}

    \newcommand{\cbdown}[1]{\textcolor{CBcolor}{\textbf{$\downarrow$ CB :} #1}}

    \newcommand{\ott}[1]{\textcolor{black}{#1}}

\begin{document}

    
        \begin{center}
            {\noindent
            {\LARGE\bfseries\scshape
                \thetitle
                }
            \\[.5em]
            {\Large
                \thesubtitle
                }
            }
        
            \vspace*{1em}
            
            \makebox[\textwidth][c]{
            \begin{minipage}{1\linewidth}
            \centering
            \begin{minipage}{.3\linewidth}
                \centering
                {\large \scshape \authorA}\affmark{1}
            \end{minipage}
            \begin{minipage}{.3\linewidth}
                \centering
                {\large \scshape \authorB}\affmark{2}
            \end{minipage}
            \begin{minipage}{5cm}
                \centering
                {\large \scshape \authorC}\affmark{3}
            \end{minipage}
            \end{minipage}
            }
    
    \end{center}
    
    \vspace{1cm}
    
    \noindent\makebox[\textwidth][c]{
            \begin{minipage}{.9\textwidth}
                \noindent
                {\scshape \bfseries Abstract} \hspace{.5em} 
                We develop a framework for dynamic matching markets without transfers, motivated by centralized career-assignment systems for public servants (teachers, officers, judges), where current assignments shape both future preferences and priorities. We first characterize the equilibrium outcomes of repeated agent-proposing Deferred Acceptance (DA) via dynamic market-clearing cutoff paths, and show this characterization extends approximately to large finite markets. Stationary cutoffs always exist, but standard static structure can fail: stationary demand may violate monotonicity and gross substitutes, cutoffs may be robustly multiple, and under scarcity their set forms an anti-lattice. We then turn to design. Treating the initial score distribution and score-transition rules as instruments, we prove an implementation principle: any stationary equilibrium allocation from a broad mechanism class can be replicated by a truthful stationary equilibrium under repeated DA via suitable score design. Building on this, we give a constructive two-step method — a dynamic pseudo-market identifies a constrained-efficient allocation, which is then translated into an implementable dynamic priority system — and show computational tractability at the scale of real-world assignment systems.
                \\[.5em]
            \end{minipage}
        }
    
    \blfootnote{
        This version: \href{https://cesarbarilla.com/dynamic-market-design.pdf}{\thedate\ $\triangleright$ Check here for latest version}. 
        
        We are grateful to Yeon-Koo Che, Qingmin Liu, Alessandro Pavan, Jakub Steiner, Tayfun S\"onmez, Utku \"Unver and  Daniel Waldinger for helpful comments and discussions. We also thank seminar and conference participants at Brown University, Boston College, Columbia University, the plenary session of the 2026 Conference on Mechanism and Institution Design at York University, the Hausdorff Research Institute for Mathematics in Bonn, the Tinbergen Institute, the first Theory conference, the Southeast Theory Festival, Seoul National University, the University of Surrey, and Royal Holloway.
    
        \affmark{1}\authorAaffiliation; \affmark{2}\authorBaffiliation; \affmark{3}\authorCaffiliation
        }
    
\vspace{.5cm}


\section{Introduction}\label{sec:intro}
    
 Many centralized matching systems assign the same individuals
repeatedly over the course of their careers. Prominent examples
include teacher transfers, military officer assignments, police
deployments, and civil-service postings
\citep{Combe/Tercieux/Terrier:20,Sidibe:21,thakur:20,Elacqua/Rosa:25,Davis/Greenberg/Jones:26,MEB:26}.\footnote{Although our main application is the
assignment of public servants, the framework developed in this paper also covers other
repeated matching environments, including campus housing
\citep{guillen/kesten:12} and school transitions in which current
assignments affect future application sets or priorities
\citep{hahm_park_2024}.}
These systems often operate through large annual clearinghouses
in which individuals report their preferences over positions,
which are then allocated on the basis of these preferences
and administratively determined priorities.

    These applications share two features that distinguish them from the static environments at the center of the matching literature.
    First, assignments are linked across time. A current match can alter both the agent's future preferences and the priority with which the agent competes for later positions.
    For example, a teacher's current placement may induce relocation, housing investment, or schooling choices for their children, thereby changing the value of future locations.
    The assignment may also generate seniority or points that affect access to later positions.
    Earlier assignments also shape the composition of older age groups by determining which agents reach a given career stage and with what priorities.
    The market at date $t+1$ is therefore endogenous to the allocation at date $t$, so the dynamic problem cannot generally be analyzed as a sequence of independent static markets.
    
    Second, these markets frequently exhibit persistent distributional imbalances.
    Less experienced or less effective teachers tend to be concentrated in disadvantaged schools, and workers often seek to leave remote or otherwise difficult positions as their careers progress \citep{Hanushek/Kain/Rivkin2004,Jackson2009,Combe/Tercieux/Terrier:20,Bobba_2021}.
    Monetary compensation may be unavailable, rigid, or costly to adjust, particularly in public-sector systems governed by uniform pay scales and tight administrative budgets.
    Policymakers often rely instead on designing what we call \emph{dynamic incentives}: accepting an unattractive assignment today may generate additional points, or priority in a future assignment round.
    Such rewards are widespread in practice.%
    \footnote{In French teacher assignment, for example, service in designated disadvantaged schools can generate additional points that improve priority in subsequent transfer rounds; see \citet{Combe/Tercieux/Terrier:20}.
    Comparable assignment-dependent rewards appear in Spain, where service in a school classified as especially difficult adds points in later transfer contests; in New South Wales, where teachers accumulate school-specific transfer points and may qualify for priority transfers after service in rural or remote schools; and in Turkey, where school conditions determine service points used in later transfer rounds \citep{SpainTeacherTransfers:10,NSWTransferSystem:26,NSWRuralBenefits:26,MEBRegulation:26}.} Their equilibrium effects are subtle. A more generous priority bonus changes not only the incentives of its intended recipients, but also future congestion, accessibility thresholds, and the value of the bonus itself.
    
    This paper develops a framework for analyzing and designing these dynamic matching systems without transfers.
    We make three contributions.
    First, we introduce a tractable equilibrium framework for repeated many-to-one matching.
    Second, we establish an implementation principle showing when a rich dynamic design problem can be reduced to the design of priorities under repeated Deferred Acceptance.
    Third, we use this principle to characterize constrained-efficient dynamic priority systems and develop a systematic two-step method for computing them. We provide a quantitative proof of concept by applying this method to a dynamic matching market of realistic scale.
    
    \paragraph{Model and solution concepts.}
    We consider an overlapping-generations economy with a finite set of institutions, which we call schools, and a continuum of agents.
    At every date, a new cohort enters, remains in the market for a finite number of periods, and is assigned once per period.
    An agent's state contains a vector of school-specific flow payoffs and a vector of school-specific scores; both components may evolve with age, the current state, and the current assignment.
    Thus, the school an agent attends today can affect both her future preferences over schools and her priority at each of these schools.
    
    We introduce two solution concepts admitting a dynamic supply-and-demand representation.
    At each date, school selectivity is summarized by a vector of cutoffs.
    Given an anticipated cutoff path, an agent chooses among the schools whose cutoffs they meet, taking into account the effect of the current assignment on future types and future feasible sets.
    Current demand therefore depends on the entire anticipated path of cutoffs.
    Moreover, past assignments affect the current distribution of scores and payoffs, so aggregate demand is endogenous to the history of the market.
    
    We call a cutoff path \emph{market clearing} when demand never exceeds capacity and every school with a positive cutoff fills its capacity. A stationary market-clearing cutoff is a constant market-clearing cutoff path that induces a stationary distribution of types in the population.
    These concepts are dynamic counterparts of the supply-and-demand representation of static matching developed by \citet{azevedo/leshno:16}.
    The crucial difference is that, in our model, cutoffs affect aggregate demand through two channels. For a given distribution of types, cutoffs determine both which schools agents can attend today and the expected future payoffs associated with each choice. By shaping current assignments, cutoffs also affect the distribution of preferences and priorities at later ages.

    \paragraph{Positive analysis.} We begin by providing a strategic foundation for our solution concepts. Suppose that, at every date, agents submit rank-order lists and current assignments are determined by agent-proposing Deferred Acceptance (DA), as in several of the recurring centralized systems discussed above.\footnote{
        Examples include the French teacher-assignment system, S\~ao Paulo's annual teacher-transfer market, and the U.S.
        Army's recurring officer marketplace.
        Turkey's teacher-transfer system uses a common administrative point ranking across institutions and can therefore be represented as the common-priority special case of DA \citep{Combe/Tercieux/Terrier:20,Elacqua/Rosa:25,Davis/Greenberg/Jones:26,MEB:26}.
    }
    In the continuum economy, a single agent takes current and future cutoffs as given.
    We show that cutoff paths induced by equilibria of the induced game are exactly the market-clearing cutoff paths, and that stationary equilibrium cutoff vectors are exactly the stationary market-clearing cutoffs.
    At any equilibrium cutoff path, each agent is therefore assigned to a dynamically optimal feasible school, where dynamic optimality incorporates both the current flow payoff and the continuation value induced by the assignment.
    
    DA also retains a useful truthfulness property, although truthfulness is dynamic and endogenously determined rather than based on a current exogenous flow payoff. A truthful report ranks schools according to the sum of the immediate payoff from attending each school and the expected continuation payoff associated with that assignment in equilibrium.
    We show that every market-clearing cutoff path, and hence every equilibrium allocation outcome, can be supported by such reports.
    Even though, contrary to the static environment, multiple truthful equilibria may coexist in our setting, restricting attention to truthful equilibria is without loss in terms of outcomes.

    We then study the structural properties of stationary
market-clearing cutoffs. In the static continuum model,
market-clearing cutoffs form a nonempty complete lattice
and are generically unique \citep{azevedo/leshno:16}.
In our dynamic setting, stationary market-clearing cutoffs
always exist, but multiplicity can persist and is a robust phenomenon. Moreover, under aggregate
scarcity and a weak condition on
aggregate demand, stationary market-clearing cutoffs form
an \emph{anti-lattice}, meaning that no two distinct
stationary market-clearing cutoff vectors are coordinatewise
comparable. Thus, whenever multiple stationary cutoff vectors
exist under these conditions, moving from one to another
necessarily makes some schools more selective and others
less so.

To understand the economic forces behind these departures
from the static benchmark, we use a simple teacher assignment
example to show how intertemporal linkages can undermine both
gross substitutes and monotonicity, two properties of demand
that underpin the static equilibrium structure. Further, the same example illustrates how our theoretical
results shed light on the distributional imbalances observed
in our applications and the potential pitfalls of policies
designed to address them. First, the multiplicity of stationary
equilibria suggests that the uneven distribution of experienced
teachers across schools may partly reflect coordination
failures. Under identical market fundamentals, a disadvantaged
school can be staffed entirely by novices in one stationary
equilibrium and entirely by experienced teachers in another.
Second, the failure of gross substitutes helps explain why
reallocating teaching posts from desirable to disadvantaged
schools, a policy used in practice to reduce pupil--teacher
ratios, can backfire. By making subsequent transfers to
desirable schools less likely, such a policy can discourage
teachers from serving in disadvantaged schools, ultimately
raising pupil--teacher ratios in precisely the schools it
is intended to benefit.

    \ott{Finally, we show that \emph{every} equilibrium outcome of the
continuum economy can be obtained as the limit of approximate
equilibrium outcomes in finite economies. Recall that any
equilibrium outcome can be supported by a truthful equilibrium.
We show that any such truthful
equilibrium constitutes an approximate equilibrium in large
finite economies. As the market grows, the induced cutoffs
converge to their continuum counterparts, and the incentives
to deviate vanish for almost all agents, even when deviations
can exploit information about the types of all other
participants. This provides a foundation for using the
continuum model to study large finite markets.}


    \paragraph{Normative analysis.}
    The positive analysis treats the score process as a primitive.
    We next reverse the perspective and treat the distribution of initial scores and the evolution of scores as design instruments.
    This perspective is empirically important: public authorities in many places --- including France, Turkey, Spain, and New South Wales among others --- explicitly determine how current service is converted into future assignment priority \citep{Combe/Tercieux/Terrier:20,MEBRegulation:26,SpainTeacherTransfers:10,NSWTransferSystem:26}.
    Our benchmark in this part is a broad class of anonymous, aggregative, and time-invariant mechanisms satisfying a no-message-records restriction: holding the aggregate state fixed, an agent’s own past messages do not directly affect her current assignment.
    
    Our main result is an \emph{implementation principle}.
    Fix any stationary equilibrium allocation generated by a feasible mechanism in this class.
    We construct an entry distribution of school-specific scores and score-transition kernels such that repeated agent-proposing DA has a truthful stationary equilibrium inducing an equivalent allocation.
    Equivalence means that, at every age, the general mechanism and the DA implementation generate the same joint distribution of payoff types and assignments. The key insight is that, under the no-message-records
restriction, an agent's current report affects her future
opportunities only through her current assignment.
By appropriately designing scores, we can reproduce both
the menu of assignments available to each agent and the
evolution of this menu following each possible assignment.
Agents therefore face the same dynamic choice problem
under the two mechanisms. We also discuss how the no-message-records restriction can
be dispensed with when score transitions are allowed to
depend on the agent's previously submitted rank-order lists.

    Within this class and for stationary allocation outcomes, the implementation principle implies that operating DA is without loss once the planner can design how priorities are initially distributed and how they evolve.
    Given a designer's objective, one may therefore first solve a comparatively general dynamic allocation problem and then translate the desired allocation into a score / point system that can be operated through a familiar matching procedure.
    Motivated by applications in which policymakers seek to address distributional imbalances, we build on this insight below to develop a systematic two-step computational procedure for designing an ``optimal'' dynamic priority system relative to the policymaker's stated objectives and constraints.
    
    \paragraph{Application to dynamic priority design.}
    We apply the implementation principle to environments in which the planner's objectives are summarized by a finite collection of linear constraints on aggregate assignments.
    Besides school capacities, these constraints can impose caps on the number of novices assigned to particular positions, floors on experience, or more general bounds on the age and quality composition of institutions, as in the literature on matching with distributional constraints \citep{kamada/kojima:15,Suzuki2017,hafalir2024efficient}.
    
    Within the constrained feasible set, we seek an allocation that is Pareto efficient for agents.
    We identify such an allocation through a dynamic pseudo-market.
    Each entrant receives a random lifetime budget, and each aggregate constraint is assigned a shadow price.
    Because an age-$a$ assignment to school $s$ can contribute differently to different constraints, these shadow prices induce age- and school-specific prices.
    Agents choose their preferred affordable career path, while equilibrium prices make the constraints feasible.
    We establish existence and show that every such pseudo-market equilibrium is constrained efficient.

    The implementation principle then translates the pseudo-market allocation into an entry-score distribution and assignment-dependent score transitions under DA, thereby implementing the constrained-efficient allocation.
    The resulting priority rule is generally richer than the uniform service bonuses commonly observed in practice: the adjustment to an agent's priority at a future school may depend on the agent's current assignment, age, and prospective destination.
    This contrast suggests that the simpler priority systems used in practice need not be optimally designed.
    
    Hence, methodologically, we offer a constructive two-step method.
    First, compute a dynamic pseudo-market equilibrium which we show can be obtained by computing a fixed point of a Walrasian-t\^atonnement-type map.
    Second, apply the implementation principle to recover an initial score distribution and score-transition kernels that implement the allocation under DA.
    

    We illustrate the method in a stylized economy with 31
assignment destinations and 10 annual career periods.
The scale of the exercise is motivated by the French national
inter-academic teacher-mobility round, in which teachers
are assigned to one of 31 \emph{académies} and mobility
is concentrated in the first ten years of their careers
\citep{hilary2013}. The French market is a natural reference
for our analysis as it exhibits substantial imbalances in
the distribution of experienced teachers
\citep{Combe/Tercieux/Terrier:20}. We use our method to compute dynamic priority systems that
limit the concentration of novice teachers in hard-to-staff
schools. Beyond demonstrating the computational tractability
of our approach at an empirically relevant scale, the exercise
reveals a sharp trade-off between protecting incumbents and
reducing distributional imbalances. In particular, when
incumbents are guaranteed the right to remain in their current
positions, we find remarkably little scope for reducing the
concentration of novices in hard-to-staff schools. Yet even a modest relaxation of this guarantee can substantially reduce the concentration of novices by encouraging teachers to serve in these schools later in their careers.

    \paragraph{Related literature.} This paper contributes to several strands of the literature. Our positive analysis builds most directly on \citet{azevedo/leshno:16}, who represent stable matchings in a continuum
    economy with finitely many institutions through market-clearing cutoffs.
    We extend their supply-and-demand framework to an environment in which agents are repeatedly assigned, demand is forward looking, and past assignments endogenously shape the distribution of future types.
    The cutoff representation remains tractable, but its structural implications change substantially: stationary demand may violate monotonicity and gross substitutes, stationary market-clearing cutoffs need not form a lattice, and robust multiplicity may arise.
    

    \ott{Our normative analysis relates to two strands of the literature.
The first establishes results in the spirit of the second welfare
theorem, providing foundations for the decentralization of
efficient allocations through market-like mechanisms without
transfers.
In finite economies with indivisible goods,
\citet{miralles/pycia:21} show that every (strongly) efficient
random assignment can be decentralized through a pseudo-market
for a suitable choice of individual budgets.
In continuum economies, \citet{ashlagi_shi_2016} characterize
incentive-compatible and efficient allocation rules through
market-like mechanisms.
\citet{Combe/Nora/Tercieux:25} provide a dynamic version
of the latter result, characterizing such allocation rules
through a sequence of spot markets in which agents spend
virtual budgets over time. Our implementation principle is closer in spirit to the
revelation principle.
Its purpose is to establish that restricting attention to
a particular class of mechanisms entails no loss in terms
of attainable equilibrium allocations.
In this respect, our result is most closely related to
\citet{Shi22}, who characterizes the outcomes attainable
through priority-based mechanisms and develops a methodology
for optimizing priorities and quotas.
Our implementation principle provides a dynamic counterpart:
any stationary equilibrium allocation generated by a broad
class of mechanisms can be implemented in a truthful
stationary equilibrium under repeated DA by appropriately
designing initial scores and their assignment-dependent
evolution.
This also provides the foundation for a dynamic extension
of \citet{Shi22}'s methodology, in which the evolution of priorities, rather than only their
static distribution, becomes a design instrument.}
    
    Our application connects to the static literature on assignment under distributional constraints.
    \citet{Suzuki2017} construct a TTC-based mechanism satisfying efficiency, individual rationality, and strategy-proofness under discrete-convex constraints;
    \citet{hafalir2024efficient} study mechanisms that improve a distributional
    objective while retaining these properties; and
    \citet{Combe/etal:25} design and empirically evaluate a mechanism
    aimed at improving the distribution of teachers across schools. \citet{echeniqueConstrainedPseudoMarketEquilibrium2021}
establish the existence of constrained-efficient pseudo-market
equilibria by pricing assignment constraints, thereby internalizing
the externalities they generate.  
    We introduce a dynamic dimension absent from these papers: current assignments alter agents' future payoffs, priorities, and opportunities, and therefore the future composition of institutions.
    Our application turns the corresponding intertemporal shadow values into an implementable system of dynamic priorities.
    
    Our work also relates to three further strands of the literature.
    First, it connects to the theoretical literature on dynamic matching.\footnote{For a recent survey, see
    \citet{doval:25}.} While \citet{doval:22} develops a recursive notion of
    stability for two-sided markets with dynamic arrivals and irreversible matches, and \citet{nicolo/etal:24} introduce a dynamic core and an intertemporal TTC mechanism for one-sided markets, we study the noncooperative game generated by repeatedly operating DA in an overlapping-generations economy in which assignments affect agents' future payoffs and priorities.\footnote{Also related to our work is \citet{pereyra:13} who studies the assignment of overlapping generations of teachers who enjoy the right to retain their current positions and establishes conditions under which a modified version of DA is dynamically strategy-proof.}
    Second, our implementation principle contributes to the dynamic mechanism-design literature surveyed by
    \citet{bergemann/valimaki:19}. Unlike much
    of that literature, we exclude monetary transfers and ask when future priority and assignment opportunities can serve as design instruments and be implemented through DA.
    Finally, our project relates to recent empirical models of dynamic matching.
    \citet{ederer:26} studies repeated two-sided matching without transfers and applies his framework to teachers in Peru, whereas \citet{corblet/etal:25} develop a transferable-utility model and estimate job-specific human-capital accumulation among Swedish engineers.
    We instead study a many-to-one market without transfers in which priorities are administratively designed, with an emphasis on its structural and normative properties and, ultimately, on a practical methodology to optimally design priority systems.
    
    \paragraph{Organization.}
    \Cref{sec:continuum-model} presents the baseline continuum model and introduces market-clearing cutoff paths and their stationary counterparts.
    \Cref{sec:positive-analysis} provides a game-theoretic foundation for these solution concepts under repeated agent-proposing Deferred Acceptance, studies the structural properties of stationary market-clearing cutoffs, and connects the analysis to large finite markets.
    \Cref{sec: normative} develops the normative analysis and establishes the implementation principle, showing how stationary equilibrium allocations generated by a broad class of mechanisms can be implemented through appropriately designed dynamic priorities under repeated DA.
    \Cref{sec: applications} applies this principle to allocation problems with distributional constraints, develops a systematic method for designing constrained-efficient dynamic priority systems, and provides a quantitative proof of concept demonstrating that the method is computationally tractable at the scale of major real-world centralized assignment systems.
    The Appendices contain the proofs, extensions, additional examples, and computational details.

\section{The Continuum Model}\label{sec:continuum-model}
    
    This section develops a continuum model of dynamic matching without transfers, designed to capture the main features of the applications described in the Introduction: agents are repeatedly assigned to institutions over the course of their careers, and monetary transfers are unavailable.
    Time is discrete and indexed by $t\in \naturals_{0}$.
    At every date, a new cohort of mass $1/A$ enters the market and remains in the market for $A$ periods.
    Hence, the market contains one cohort of each age, and so the total mass of agents present at any date is one.
    Let
    \(
        \ages:=\{1,\ldots ,A\}
    \)
    denote the set of ages.
    
    On the other side of the market is a finite set of institutions, which we refer to as schools,
    \begin{equation*}
        \schools:=\{1,\ldots,S\}.
    \end{equation*}
    Each school $s\in\schools$ has capacity $q^{s}>0$.
    An agent may be assigned to a school or remain unmatched.
    We represent the latter outcome by the outside option $\out$ and write
    \(
        \schoolsout := \schools \cup \{\out\}.
    \)
    
    \subsection{Primitives and Matchings}
    
        We first describe agents' school-specific priorities and flow payoffs, and then specify how these characteristics evolve with age and past assignments.
        We next define pre-matchings, which allow us to trace the resulting population distribution of types, and matchings, which additionally satisfy the schools' capacity constraints.
    
        \paragraph{Types and entry.}
        At every age, an agent is described by a type $\theta=(r,u)$. The vector
        \begin{equation*}
            r=(r^s)_{s\in \schools} \in \scorespace:=[-1,1]^S
        \end{equation*}
        records the agent's scores at the schools.
        School $s$ ranks agents according to $r^s$, with a higher score corresponding to higher priority at that school.
        When we introduce the solution concept below, cutoffs (i.e., the minimum score required to enter into a given school) will remain restricted to $[0,1]$, so that a negative score is used to capture that the agent is ineligible for the school, even when its cutoff is zero.
        The vector
        \begin{equation*}
            u=(u^s)_{s\in\schools} \in \utilspace:=[0,1]^S
        \end{equation*}
        records the agent's one-period payoff from attending each school.
        We normalize the payoff from the outside option to $u^{\emptyset}=0$.
        Thus, the type space is
        \(
            \Theta:= \scorespace \times \utilspace = [-1,1]^S \times [0,1]^S,
        \)
        endowed with the product topology and its Borel $\sigma$-algebra. The type $\theta$ is the agent's payoff-relevant state: together with the current assignment, it determines both current utility and, as we will see, the distribution of the agent's future type.
    
        At every date, the types of entering agents have common law $p \in \Delta(\Theta)$.\footnote{
            Throughout, for a compact metric space $X$, let $\Delta(X)$ denote the set of Borel probability measures on $X$.
            } 
        Because an entering cohort is a continuum, we identify $p$ with its realized population distribution of types and therefore abstract from aggregate uncertainty.\footnote{
            This deterministic formulation can be given a stochastic microfoundation using an exact law of large numbers.
            Formally, one may place the continuum of agents and the underlying randomization on a rich Fubini extension and take individual types to be essentially pairwise independent with common law $p$.
            The realized population distribution then equals $p$ almost surely.
            See \cite{sun2006exact} for an exact law of large numbers based on Fubini extensions.
            }
    
        \paragraph{Individual type transitions.}
        The dynamic link in the model operates through the evolution of types.
        For every age $a<A$ and current assignment $s\in\schoolsout$, let
        \begin{equation*}
            Q_a(\,\cdot\mid\theta,s) \in \Delta(\typespace)
        \end{equation*}
        be the Markov kernel governing the agent's type at age $a+1$ when their current type is $\theta$ and their age-$a$ assignment is $s$.
        The kernels are time invariant, but they may depend on age.
        The Markov formulation means that the current type and assignment summarize the aspects of the agent's history that are relevant for future payoffs and priorities. \ott{We note that the Markov formulation is adopted here only for simplicity. Our analysis easily extends to history-dependent transitions.\footnote{Formally, take $h_a=(\theta_1,s_1,\ldots,\theta_a)$ as the individual state, allow for transition kernels $Q_a(\cdot\mid h_a,s)$, and impose the corresponding regularity conditions on the induced distributions of histories.}}
    
        This formulation allows assignments to affect both components of the agent's state.
        For example, in the teacher- and civil-service assignment systems discussed in the Introduction, service in a disadvantaged or remote post may generate bonus points, seniority, or eligibility in future assignment rounds, while the location and experience associated with that post may alter the agent's subsequent valuation of alternative assignments.
        The framework also allows these priority advantages to depreciate over time.
        The model also nests special cases in which scores, payoffs, or both remain fixed throughout an agent's lifetime.
        We assume that, for every $a<A$ and $s\in
        \mathcal{S}_{0}$, the map
        \begin{equation*}
            \theta \longmapsto Q_{a}(\, \cdot \, \mid \, \theta ,s \,)
        \end{equation*}
        is continuous when $\Delta (\typespace )$ is endowed with the topology of weak
        convergence.\footnote{%
            Equivalently, for every bounded continuous function $f:\Theta\rightarrow%
            \mathbb{R}$, the map
            \(
                \theta \longmapsto 
                \int_\typespace f(\theta^{\prime}) Q_a(d\theta^{\prime}\mid\theta,s)
            \)
            is continuous.} 
        This regularity condition ensures that small changes in the current type produce small changes in the distribution of the next-period type.
    
        Later, for the normative analysis, we will additionally impose that the evolution of priorities and that of payoffs are \emph{conditionally independent}.
        Specifically, we assume in \Cref{sec: normative} that
        \begin{align*}
            p(dr,du)&=\widehat p(dr)\,p^\star(du), \\
            Q_a(dr^{\prime },du^{\prime }\mid r,u,s) &=\widehat Q_a(dr^{\prime }\mid
            r,s)\,Q_a^\star(du^{\prime }\mid u,s), \qquad a<A,
        \end{align*}
        where $\widehat p\in\Delta(\scorespace)$, $\widehat Q_a(\,\cdot\mid r,s)\in\Delta(\scorespace)$, $p^\star\in\Delta(\mathcal{U})$, and $Q_a^\star(\,\cdot\mid u,s)\in\Delta(\utilspace)$.
        This product structure is not needed for the positive results in this section and is imposed only when explicitly stated.
        It becomes natural when the distribution of agents' priorities and its evolution are treated as design instruments.
    
        \paragraph{Economies and initial conditions.}
        Collecting the primitives, an economy is a tuple
        \begin{equation*}
            \economy = \bigl[\schools,q,p,(Q_{a})_{a=1}^{A-1}\bigr],\qquad
            q:=(q^{s})_{s\in \schools}.
        \end{equation*}%
        The lifespan $A$, the type space $\Theta $, and the normalization of the outside option are fixed throughout and are therefore suppressed from this notation.
        The economy is supplemented by an initial condition
        \begin{equation*}
            \eta_{0}:=(\eta _{0,a})_{a=2}^{A},
        \end{equation*}%
        which specifies the population distributions of types of the cohorts already present at date zero.
        Throughout the analysis, we fix an initial condition and suppress the dependence on it in the notation.
        We will make use of the following assumption.
        \begin{assumption}[Absolute continuity and full support]
            \label{ass:regularity-full-support} The entry distribution $p$ and, for
            every $a<A$, $\theta \in \Theta $, and $s\in \mathcal{S}_{0}$, the transition law $Q_{a}(\cdot \mid \theta ,s)$ are absolutely continuous with respect to Lebesgue measure and have full support on $\Theta $.
            The same conditions apply to the exogenously specified initial distributions $\eta_0$.
        \end{assumption}
    
        \Cref{ass:regularity-full-support} is deliberately stronger than necessary.
        It excludes distributions with restricted support and singular transition laws, such as fixed scores or deterministic assignment-specific priority bonuses.
        We impose it in the main text only to streamline the exposition by collecting the relevant regularity and richness requirements in a single transparent condition.
        \Cref{lem:regularity-implications} in the Appendix derives weaker reduced-form properties actually used in the proofs and clarifies that the results continue to hold whenever those properties are imposed directly, including in economically relevant cases
        with singular transition laws.\footnote{%
            In particular, the full support assumption is used mainly to simplify the statements and our appendix treats the general case where it is not imposed.
            It is mainly used to obtain uniqueness of static market-clearing cutoffs which we also note can be obtained under weaker conditions, for instance, when we allow for uni-dimensional applicant scores, as in Serial Dictatorship.
            }
    
        \paragraph{Pre-matchings and induced type distributions.}
        The transition kernels describe how an individual agent's state evolves once an assignment is specified.
        To obtain the corresponding aggregate dynamics, we need to specify an assignment rule for every date, age, and current type. A \emph{pre-matching} is a sequence
        \begin{equation*}
            \bfmu=(\mu_{t,a})_{t\in\mathbb{N}_0,\,a\in\mathcal{A}}
        \end{equation*}
        of measurable maps
        \(
            \mu_{t,a}: \typespace \longrightarrow \schoolsout.
        \)
        Thus, $\mu_{t,a}(\theta)$ is the assignment of an age-$a$ agent of type $%
        \theta$ at date $t$. The qualifier ``pre'' emphasizes that these assignment
        rules need not satisfy the schools' capacity constraints.
    
        Given a pre-matching and an initial condition, let $\eta_{t,a}^{\bfmu}\in \Delta(\typespace)$ denote the population distribution of types conditional on being age $a$ at
        date $t$.
        New entrants satisfy
        \(
            \eta_{t,1}^{\bfmu}=p
        \)
        for every $t$.
        For every measurable set $X\subseteq\typespace$, the distributions of older agents evolve according to
        \begin{equation}
            \eta_{t+1,a+1}^{\bfmu}(X) 
                =
                \int_\typespace Q_a\bigl(X\mid\theta,\mu_{t,a}(\theta)\bigr) \,\eta_{t,a}^{\bfmu}(d\theta), 
                \qquad a=1,\ldots,A-1.
            \label{eq:type-law-motion}
        \end{equation}
        \Cref{eq:type-law-motion} first assigns each current type according to $\mu_{t,a}$ and then averages the corresponding transition laws.
        It makes explicit the dynamic link at the center of the model: current assignments change the composition of future cohorts, which in turn shapes future demand and assignments.
    
        \paragraph{Matchings.}
        A pre-matching describes a complete assignment policy but may require more
        seats than the schools can supply. We call a pre-matching $\bfmu $ a \emph{%
        matching} if it is feasible at every date.
        That is, for every $t\in
        \mathbb{N}_{0}$ and school $s\in \mathcal{S}$,
        \begin{equation*}
            \sum_{a=1}^{A}\frac{1}{A}\,\eta _{t,a}^{\bfmu}\bigl(\{\theta :\mu_{t,a}(\theta )=s\}\bigr)\leq q^{s}.
        \end{equation*}%
        The factor $1/A$ converts the type distribution conditional on age into the corresponding population mass.
        The outside option has no capacity
        constraint.\footnote{%
        We do not impose the analogue of the ``open on the right'' convention of \cite{azevedo/leshno:16}.
        That convention is not economically substantive; it merely eliminates artificial multiplicity among matchings that differ only on measure-zero sets.}
    
        This definition separates aggregate feasibility from the question of which assignment policies agents will select.
        The next subsection introduces cutoffs and dynamic demand and uses them to formulate the relevant market-clearing solution concepts.
    
    \subsection{Solution concepts}
    
        We next formulate the solution concepts through a dynamic supply-and-demand representation that underpins our analysis.
        At each date, a school's selectivity is summarized by a cutoff.
        Agents choose among the schools for which they meet the current cutoff, taking into account that today's assignment affects both their future type and their future assignment opportunities.
        Consequently, current demand generally depends on the entire anticipated path of future cutoffs.

        This section introduces these solution concepts for the continuum economy.
\Cref{sec:positive-analysis} provides their game-theoretic foundation by showing how they arise from equilibrium behavior under the repeated use of a stable mechanism, such as agent-proposing DA,\footnote{Stability is understood here in the static sense, in a given period and fixing (reported) preferences.} first in the continuum economy and then, approximately, in large finite economies.

        \subsubsection{Cutoffs and Dynamic Demand} \label{sec: cut and demand}
    
            We now define the demand generated by an anticipated path of school cutoffs.
            We first characterize agents' feasible sets and forward-looking individual choices, and then aggregate these choices across ages while accounting for the endogenous evolution of the type distribution.
    
            \paragraph{Cutoff paths and feasible schools.}
            A cutoff path is a sequence $\mathbf{P}=(P_{t})_{t\in \mathbb{N}_{0}}$, where $P_{t}=(P_{t}^{s})_{s\in \mathcal{S}}\in \lbrack 0,1]^{S}$.
            The number $P_{t}^{s}$ is the minimum score required for admission to school $s$ at date $t$.
            Given a type $\theta =(r,u)$, define the set of feasible assignments at time $t$ by\footnote{Note that the dynamic program determining demand does not explicitly feature a discount factor.
            This is without loss of generality.
            An agent with payoff transition kernel $ Q^\star_a(\cdot \mid u,s)$ who discounts the future at rate $\delta$ behaves like an agent who does not discount the future but has payoff transition kernel $\delta Q^{\star}_a(\cdot \mid u,s) $.
            Since discounting can be absorbed in the transitions, we omit it throughout. }
            \begin{equation*}
                \mathcal{F}_{t}(r;\mathbf{P}):=\{\out \}\cup \bigl\{s\in \mathcal{S}%
            :r^{s}\geq P_{t}^{s}\bigr\}.
            \end{equation*}%
            The cutoff path is taken to be publicly observed and correctly anticipated.
            Because there is no aggregate uncertainty, it is deterministic.
    
            \paragraph{Individual demand.}
            For each date $t$, age $a\in\mathcal{A}$, and assignment $s \in \schoolsout$, define the choice-specific value of type $\theta=(r,u)$ by
            \begin{equation*}
                W_{t,a}^{s}(\theta\mid\mathbf{P}):=
                \begin{cases}
                    u^{s}+\displaystyle\int_{\Theta} V_{t+1,a+1}(\theta^{\prime }\mid\mathbf{P})
                    Q_a(d\theta^{\prime }\mid\theta,s), & a<A, \\[0.7em]
                    u^{s}, & a=A.%
                \end{cases}%
            \end{equation*}
            The value of type $\theta=(r,u)$ at date $t$ is
            \begin{equation}
                V_{t,a}(\theta\mid\mathbf{P}) =\max_{s\in\mathcal{F}_t(r;\mathbf{P})}
                W_{t,a}^{s}(\theta\mid\mathbf{P}).  \label{eq:dynamic-value}
            \end{equation}
    
            \paragraph{Dynamic acceptability.}
    
            To ensure that agents do not remain unmatched when a school is feasible, we maintain the following reduced-form restriction.
            For every
            cutoff path $\mathbf{P}$, date $t$, age $a<A$, type $\theta $, and school $%
            s\in \mathcal{S}$,
            \begin{equation*}
                \int_{\Theta } \, V_{t+1,a+1}(\theta ^{\prime }\mid \mathbf{P}) \, Q_{a}(d\theta^{\prime }\mid \theta ,s) 
                \; \geq \; 
                \int_{\Theta } \, V_{t+1,a+1}(\theta ^{\prime}\mid \mathbf{P}) \, Q_{a}(d\theta ^{\prime }\mid \theta ,\out ).
            \end{equation*}
            Thus, assignment to any school yields a continuation value weakly greater
            than that generated by the outside option. Since $u^{s}\geq u^{\out}=0$%
            , every feasible school is weakly preferred to remaining unmatched.
            The assumption below together with \Cref{ass:regularity-full-support} then implies that an agent with at least one feasible school chooses a school almost surely.
    
            \begin{assumption}[Generic no-indifference condition]\label{ass:generic-no-indifference} 
                For every cutoff path $\mathbf{P}$, date $t$, and age $a\in \mathcal{A}$, the set of types $\theta $ for which $\argmax_{s\in \mathcal{F}_{t}(r;\mathbf{P})}W_{t,a}^{s}(\theta \mid \mathbf{P})$ has strictly more than one element has zero Lebesgue-measure.
            \end{assumption}
    
            The condition rules out positive-Lebesgue-measure sets on which current payoff differences and continuation-value differences exactly offset one another.
            The terminology reflects the idea that such exact cancellations are
            knife-edge. Indeed, one simple environment in which \Cref%
            {ass:generic-no-indifference} is satisfied is one in which agents experience
            small, school-specific transitory (absolutely continuous) payoff shocks, superimposed on an otherwise unrestricted payoff process.
            If these shocks are drawn at entry and redrawn after every transition, and affect only current flow payoffs, then they eliminate dynamic ties even if they have arbitrarily small support.
    
            We fix a measurable selection from the corresponding argmax of $%
            V_{t,a}(\theta \mid \mathbf{P})$ and denote it by $d_{t,a}(\theta \mid
            \mathbf{P})$.\footnote{%
            A measurable selection can be obtained by fixing an arbitrary ordering of $\schoolsout$ and selecting the first maximizer under that ordering.}
            Thus, $d_{t,a}(\theta \mid \mathbf{P})$ is the assignment demanded by an age-%
            $a$ agent of type $\theta $ at date $t$, given the cutoff path $\mathbf{P}$.
            The collection
            \begin{equation*}
                \mathbf{d}(\mathbf{P}):=\bigl(d_{t,a}(\cdot \mid \mathbf{P})\bigr)_{t,a}
            \end{equation*}%
            is a pre-matching and therefore induces age-specific type distributions
            \begin{equation*}
                \eta _{t,a}^{\mathbf{P}}:=\eta _{t,a}^{\mathbf{d}(\mathbf{P})}
            \end{equation*}%
            through \Cref{eq:type-law-motion}.
            Under \Cref{ass:regularity-full-support,ass:generic-no-indifference}, individual demand is unique $\eta _{t,a}^{\mathbf{P}}$-almost everywhere (see \Cref{lem:regularity-implications} in the appendix).
            We maintain these assumptions throughout the positive analysis.
    
            \paragraph{Aggregate demand.}
            The demand at date $t$ from age-$a$ agents for school $s$ under cutoff path $\mathbf{P}$, denoted $D_{t,a}^{s}(\mathbf{P})$, is given by the mass of types who demand this school, where both the type distribution and individual demands are determined by $\mathbf{P}$. 
            Aggregate demand for school $s$ is obtained by aggregating across ages:
            \begin{equation}\label{eq:aggregate-demand-definition}
                \begin{aligned}
                    D_{t}^{s}(\mathbf{P})&:=\sum_{a=1}^{A}D_{t,a}^{s}(\mathbf{P}),
                    \\
                    \text{where: } & D_{t,a}^{s}(\mathbf{P}):=\frac{1}{A}\,\eta _{t,a}^{\mathbf{P}}\bigl(\{\theta \in \Theta :d_{t,a}(\theta \mid \mathbf{P})=s\}\bigr).
                \end{aligned}
            \end{equation}
            Aggregate demand is dynamic in two distinct senses.
            First, an agent's current choice depends on continuation values and hence on future cutoffs.
            Second, past assignments affect the current population distribution of types through the transition kernels.
    
        \subsubsection{Market-clearing cutoff path}
    
            Let us now introduce our first solution concept which is the dynamic analogue of market-clearing cutoffs introduced by \citet{azevedo/leshno:16} for the static economy.
    
            \begin{definition}[Market-clearing cutoff path]
            \label{def:market-clearing-path} A cutoff path $\mathbf{P}$ is market
            clearing if, for every date $t$ and school $s$,
            \begin{equation*}
                \begin{aligned}
                    D_t^{s}(\mathbf{P})&\leq q^{s}, \\
                    D_t^{s}(\mathbf{P})&=q^{s} \qquad\text{whenever }P_t^{s}>0.
                \end{aligned}
            \end{equation*}
            \end{definition}
    
            The market-clearing conditions have a simple and standard interpretation: Demand cannot exceed capacity. A school with a strictly positive cutoff must fill its capacity, while a school with excess capacity has a zero cutoff.
            Importantly, and as we already mentioned, the demand entering these equations is forward looking and depends on the endogenous distribution of types.
            This solution concept will be central to characterizing the equilibrium outcomes in a game induced by the use of a stable mechanism, such as DA, at each point in time.
            This will be developed in \Cref{sec:positive-analysis}.
            In the next section, we consider a stationary version of our solution concept.
            This gives rise to a tractable solution concept, and also enables comparison with the static
            version of this solution concept as introduced by \cite{azevedo/leshno:16}.%
    
        \subsubsection{Stationary market-clearing cutoffs}
    
            We now consider a stationary environment where cutoff paths are constant over time, taking value $P=(P^{s})_{s\in \mathcal{S}}$ which we call a stationary
            cutoff vector. In this context let the time-independent feasible set be%
            \begin{equation*}
                \mathcal{F}(r;P):=\{\emptyset \}\cup \{s\in \mathcal{S}:r^{s}\geq P^{s}\}.
            \end{equation*}%
            Because the environment is time homogeneous and agents have finite lives, the value functions induced by a constant cutoff vector depend on age but not on calendar time.
            They satisfy
            \begin{equation*}
                V_A(\theta\mid P)=\max_{s\in\mathcal{F}(r;P)}u^s,
            \end{equation*}
            and, for every $a<A$,
            \begin{equation}
                V_a(\theta\mid P) =\max_{s\in\mathcal{F}(r;P)} \left\{u^s+\int_\Theta
                V_{a+1}(\theta^{\prime }\mid P) Q_a(d\theta^{\prime }\mid\theta,s)\right\}.
                \label{eq:stationary-value}
            \end{equation}
            Let $d_{a}(\theta\mid P)$ denote the associated demand.
            The stationary age-specific distributions are generated recursively from the entry distribution:
            \begin{equation}\label{eq:stationary-distribution-update}
                \begin{aligned}
                    \eta _{1}^{P}& =p, \\
                    \eta _{a+1}^{P}(X)& =\int_{\Theta }Q_{a}\bigl(X\mid \theta ,d_{a}(\theta
                    \mid P)\bigr)\,\eta _{a}^{P}(d\theta ),\qquad a=1,\ldots ,A-1.
                \end{aligned}
            \end{equation}
            The resulting age-specific and \textbf{stationary aggregate demands} are
            \begin{equation}
            \label{eq:stationary-agregate-demand-definition}
                \begin{aligned}
                    D_{a}^{s}(P)& :=\frac{1}{A}\,\eta _{a}^{P}\bigl(\{\theta :d_{a}(\theta \mid P)=s\}\bigr),
                    \\
                    D^{s}(P)& :=\sum_{a=1}^{A}D_{a}^{s}(P).  
                \end{aligned}
            \end{equation}
    
            \begin{definition}[Stationary market-clearing cutoffs]
                \label{def:stationary-market-clearing} A vector $P\in \lbrack 0,1]^{S}$ is a
                stationary market-clearing cutoff vector if, for every school $s$,
                \begin{equation*}
                    D^{s}(P)\leq q^{s},\qquad D^{s}(P)=q^{s}\quad \text{if }P^{s}>0.
                \end{equation*}
            \end{definition}
    
            A stationary cutoff vector $P$ determines the demand policies up to sets of measure zero (\Cref{lem:regularity-implications} in the appendix) and, through \eqref{eq:stationary-distribution-update}, therefore uniquely determines the age-specific type distributions $(\eta _{a}^{P})_{a\in\mathcal{A}}$.
            The following result, whose proof is given in \Cref{app:proof-convergence-to-stationarity}, provides a useful consistency check: any convergent market-clearing cutoff path must converge to a stationary market-clearing cutoff vector.
    
            \begin{lemma}[Convergence to stationarity]
                \label{lemma:continuum-convergence-to-stationary} Suppose \Cref{ass:regularity-full-support,ass:generic-no-indifference} hold. Suppose that $\mathbf{P}%
                =(P_{t})_{t\in \mathbb{N}_{0}}$ is a market-clearing cutoff path and that $%
                P_{t}\rightarrow P$.
                Then $P$ is a stationary market-clearing cutoff vector.
            \end{lemma}

\section{Positive Analysis}\label{sec:positive-analysis}
    
    This section provides a game-theoretic foundation for the market-clearing cutoff paths introduced in \Cref{sec:continuum-model}.
    At every date, agents submit strict rank-order lists and the agent-proposing Deferred Acceptance mechanism selects the current matching.
    We show that the cutoff paths generated in equilibrium
    coincide with the market-clearing cutoff paths of \Cref%
    {def:market-clearing-path}; the stationary version of the result provides an
    analogous foundation for the stationary market-clearing cutoffs of \Cref{def:stationary-market-clearing}.
    
    The argument proceeds in three steps. \Cref
    {subsec:stable-mechanisms} first describes the static matching problem
    generated at a fixed date by the current distribution of types and the agents' reports.
    \Cref{subsec:dynamic-reporting-game} then links these one-period problems over time and defines equilibrium under repeated DA.
    Finally, \Cref{subsec:equilibrium-characterization} establishes the equivalence between equilibrium cutoff outcomes and market-clearing cutoff paths.
    For ease of exposition, the main text focuses on DA.
    \Cref{app:proofs-positive-analysis} develops the more general formulation with arbitrary stable cutoff selectors and explicitly allows the static market to have multiple market-clearing cutoff vectors.
    
    \subsection{Reported Demand and Deferred Acceptance}\label{subsec:stable-mechanisms}
        
        We begin with the matching problem at a fixed date, holding the current population distribution and the agents' reports fixed.
        By the cutoff characterization of \cite{azevedo/leshno:16}, the outcome of any stable mechanism in this static market can be represented by selecting one of the market-clearing cutoff vectors associated with ``reported demand''.
        As will become clear, we therefore view stable mechanisms as cutoff selectors, with agent-proposing DA corresponding to the selector choosing the (coordinatewise) smallest market-clearing cutoff vector.
    
        Let $\rol$ denote the finite set of strict rank-order lists over $\schoolsout$.
        For a cutoff vector $P\in \lbrack 0,1]^{S}$, a score vector $r\in \scorespace$, and a report $\ell \in \rol$, let
        \begin{equation*}
            \widehat{d}(P\mid r,\ell )
        \end{equation*}%
        be the $\succ _{\ell }$-maximal element of $\mathcal{F}(r;P)=\{\out\}\cup \{s\in \mathcal{S}:r^{s}\geq P^{s}\}$.
        Thus, $\widehat{d}(P\mid r,\ell )$ is the agent's most preferred assignment, according to the reported ranking, among those for which the agent meets the cutoff.
        A symmetric reporting strategy is a collection $\sigma=(\sigma_{t,a})_{t,a}$ of measurable probability kernels
        \begin{equation*}
            \sigma_{t,a}(\,\cdot\mid\theta)\in\Delta(\rol),
        \end{equation*}
        where $\sigma_{t,a}(\cdot\mid\theta)$ is the distribution of reports used by
        an age-$a$ agent of type $\theta$ at date $t$. Given a profile $%
        \sigma_t=(\sigma_{t,a})_{a\in\mathcal{A}}$ and age-specific type
        distributions $\eta_t=(\eta_{t,a})_{a\in\mathcal{A}}$, the associated reported aggregate demand for school $s$ at cutoff vector $P$ is
        \begin{equation}
            \widehat D^s(P\mid\sigma_t,\eta_t) :=\frac1A\sum_{a=1}^A\int_\Theta\int_\mathcal{L }\mathbf{1}\!\left\{\widehat d(P\mid r,\ell)=s\right\} \sigma_{t,a}(d\ell\mid\theta)\,\eta_{t,a}(d\theta).
            \label{eq:reported-aggregate-demand}
        \end{equation}
        For any reported-demand function $\widehat D=(\widehat D^s)_{s\in\mathcal{S}%
        } $, let
        \begin{equation*}
            \mathcal{C}(\widehat D) :=\left\{P\in[0,1]^S: \widehat D^s(P)\leq q^s\ \text{%
            for every }s, \ \text{and }\widehat D^s(P)=q^s\ \text{whenever }P^s>0
            \right\}
        \end{equation*}
        be the set of static market-clearing cutoff vectors.
    
        Once $\sigma_t$ and $\eta_t$ are fixed, this is a static continuum matching market.
        \Cref{lem:regularity-implications} implies that its score distribution places no mass on cutoff boundaries.
        The cutoff
        characterization of \cite{azevedo/leshno:16} therefore applies: $\mathcal{C}%
        (\widehat D)$ is nonempty and forms a complete lattice under the coordinatewise order.
        We denote its smallest element by
        \begin{equation*}
            \mathrm{DA}(\widehat D):=\min\mathcal{C}(\widehat D).
        \end{equation*}
        This is the cutoff representation of the agent-optimal stable matching selected by agent-proposing Deferred Acceptance.
        \Cref{app:proofs-positive-analysis} represents other stable mechanisms by alternative selections from $\mathcal{C}(\widehat D)$ and proves the characterization results at that level of generality.
    
    \subsection{The Dynamic Reporting Game}\label{subsec:dynamic-reporting-game}
    
        Fix the initial distributions $(\eta _{0,a})_{a=2}^{A}$ and suppose that DA is operated at every date. A strategy profile $\sigma $ induces an outcome recursively.
        New entrants satisfy $\eta _{t,1}^{\sigma }=p$ for every $t$, while the distributions of the cohorts already present at date zero are given by the initial condition.
        At each date $t$, define
        \begin{equation}
            \label{eq:induced-demands-and-cutoffs}
             \begin{aligned}
                \widehat{D}_{t}^{\sigma }(\cdot )& :=\widehat{D}(\cdot \mid \sigma _{t},\eta_{t}^{\sigma }),  
                \\
                P_{t}^{\sigma }& :=\mathrm{DA}\bigl(\widehat{D}_{t}^{\sigma }\bigr),
            \end{aligned}
        \end{equation}
        where the age-specific type distributions evolve recursively according to
        \begin{equation}
            \label{eq:reported-law-motion}
            \eta _{t+1,a+1}^{\sigma}(X)
                =
                \int_{\typespace} \int_{\rol}
                Q_{a}\!\left(X\mid \theta ,\widehat{d}(P_{t}^{\sigma }\mid r,\ell )\right) 
                \sigma_{t,a}(d\ell \mid \theta )
                \,
                \eta _{t,a}^{\sigma }(d\theta ),
                \qquad
                a=1,\ldots ,A-1.  
        \end{equation}
        Thus, current reports determine the current DA cutoff and assignments, while those assignments affect the distribution of types---and hence reported demand and cutoffs---at subsequent dates.
        Although individual agents may randomize over reports, exact aggregation in the continuum implies that the realized distribution of reports coincides with its expected distribution, hence, mixed reports create no aggregate uncertainty.
        The induced cutoff path $\mathbf{P}^{\sigma }=(P_{t}^{\sigma })_{t\in \mathbb{N}_{0}}$ and the associated population distributions are therefore deterministic.
    
        The equilibrium notion is particularly simple in the continuum. A single agent cannot affect aggregate reported demand and hence cannot alter either the current cutoff or the future cutoff path.
        At the same time, conditional on these cutoffs, an agent can obtain any currently feasible assignment by placing it at the top of their report.
        Sequential optimality can therefore
        be expressed directly through the dynamic choice problem of \Cref
        {sec:continuum-model}.
    
        \begin{definition}[Equilibrium under Deferred Acceptance]
            \label{def:stable-mechanism-equilibrium} 
            A reporting strategy profile $\sigma $ is an equilibrium of the game induced by DA if, for every date $t$,
            age $a$, and type $\theta=(r,u)$,
            \begin{equation*}
                \widehat d(P_t^\sigma\mid r,\ell) \in\argmax_{s\in\mathcal{F}_t(r;\mathbf{P}%
                ^\sigma)} W_{t,a}^s(\theta\mid\mathbf{P}^\sigma) \quad\text{for }%
                \sigma_{t,a}(\cdot\mid\theta)\text{-almost every }\ell.
            \end{equation*}
        \end{definition}
    
        The condition in \Cref{def:stable-mechanism-equilibrium} requires every report used by an agent to induce a dynamically optimal feasible assignment.
        It is equivalent to the absence of a profitable unilateral deviation: a deviation does not change the cutoff path, while the choice-specific values already incorporate the effect of the current assignment on future types and future assignment opportunities.
        Because agents have finite remaining lifetimes, backward induction---or, equivalently, the one-shot deviation principle---then rules out profitable multi-period deviations.
        Notice that the condition disciplines the assignment induced by a report, rather than the report itself.
        Several reports may therefore be optimal when they induce the same assignment.
    
        We call an equilibrium $\sigma$ with induced cutoff path $\mathbf P^\sigma$ \emph{truthful} if, for every date $t$, age $a\in\mathcal A$, and $\eta_{t,a}^\sigma$-almost every type $\theta$, the strategy $\sigma_{t,a}(\cdot\mid\theta)$ is concentrated on the strict rank-order list obtained by ordering all assignments $s\in\mathcal S_0$ according to their dynamic choice-specific values $W_{t,a}^s(\theta\mid\mathbf P^\sigma)$ (with ties resolved by a fixed ordering).
        Thus, truthfulness is dynamic: agents rank assignments according to their total values, which incorporate both current flow payoffs and continuation values, rather than according to current payoffs alone. 
        It is also relative to equilibrium values, hence there can be multiple truthful equilibria.
        
        We will find it convenient to focus on stationary environments, in which both behavior and the induced aggregate state are time invariant.
    
        \begin{definition}[Stationary equilibrium under Deferred Acceptance]
        \label{def:stationary-stable-mechanism-equilibrium} A time-invariant
        reporting strategy $\sigma=(\sigma_a)_{a\in\mathcal{A}}$ is a stationary equilibrium of the game induced by DA if there exist initial age-specific type distributions $(\eta_{0,a})_{a=2}^A$ such that:
    
        \begin{enumerate}
            \item when $\sigma_a$ is used at every date, the induced cutoff path and
            age-specific type distributions are time invariant; and
        
            \item the resulting strategy profile is an equilibrium in the sense of \Cref{def:stable-mechanism-equilibrium}.
        \end{enumerate}
        \end{definition}

    \subsection{Equilibrium characterization}\label{subsec:equilibrium-characterization}
    
        We can now connect the strategic formulation to the supply-and-demand solution concepts of \Cref{sec:continuum-model}.
        The first part of the next result concerns arbitrary initial conditions and nonstationary cutoff paths; the second specializes the equivalence to stationary outcomes.

        \begin{proposition}[DA and market-clearing cutoffs]
            \label{prop:equilibrium-market-clearing-equivalence}
            Suppose \Cref{ass:regularity-full-support,ass:generic-no-indifference} hold.
            \begin{enumerate}[label=(\roman*)]
                
                \item[(i)] For a fixed initial condition, the cutoff paths induced by equilibria under DA are precisely the market-clearing cutoff paths. Moreover, every market-clearing cutoff path can be induced by a truthful equilibrium.
    
    \item[(ii)] The cutoff vectors induced by stationary equilibria under DA are precisely the stationary market-clearing cutoff vectors. Moreover, every stationary market-clearing cutoff vector can be induced by a truthful stationary equilibrium.
            \end{enumerate}
        \end{proposition}
    
        The equivalence has a simple interpretation.
        In any equilibrium, the assignment generated by an agent's report coincides almost everywhere with the agent's true dynamic demand at the equilibrium cutoffs.
        Reported and dynamic aggregate demand therefore agree at the selected cutoff, so DA's one-period market-clearing conditions imply dynamic market clearing.
        Conversely, given a market-clearing cutoff path, agents can report the rankings induced by their dynamic choice-specific values (and so they report truthfully).
        At the target cutoff, the resulting reported demand coincides with dynamic demand; the full-support conclusion of \Cref{lem:regularity-implications} makes this cutoff the unique static market-clearing cutoff for the constructed reports, so it is selected by DA.
    
        The formal proof is given in \Cref{app:proofs-positive-analysis}, and separates the two ingredients of this argument.
        It first proves the equilibrium--market-clearing equivalence for arbitrary stable cutoff selectors, allowing the current static market to have several market-clearing cutoffs.
        It then shows that, under the maintained richness conditions, every stable selector implements every
        market-clearing path. \Cref%
        {prop:equilibrium-market-clearing-equivalence} follows as a corollary of
        those more general results.

\subsection{The structure of stationary equilibria}\label{subsec:stationary-structural-properties}

The equilibrium characterization of \Cref{prop:equilibrium-market-clearing-equivalence} identifies stationary market-clearing cutoffs with the stationary cutoff outcomes of equilibria under repeated DA.
        We now study this equilibrium set, first establishing existence and, more importantly, showing that its structure can differ sharply from that of its counterpart in the static model of \cite{azevedo/leshno:16}. To isolate the effects of intertemporal linkages from transitional dynamics, we focus throughout on stationary cutoffs.

        The analysis proceeds in three steps.
First, we establish existence, show that multiplicity can occur and is a robust phenomenon, and identify weak conditions under which no two distinct
stationary market-clearing cutoff vectors are comparable under
the coordinatewise order.
Second, we uncover the economic forces behind these departures
from the static benchmark by showing how intertemporal linkages
can undermine the properties of demand that sustain the lattice
structure of the static equilibrium set.
Finally, we highlight two economic implications of our results.
We first illustrate how coordination failures may help explain
the uneven distribution of agents across institutions in the
settings discussed in the introduction.
We then show how a common policy intervention --- reallocating
teaching posts to reduce pupil--teacher ratios in disadvantaged
schools --- can backfire, raising these ratios in the very
schools it is intended to benefit.

\subsubsection{Structural properties.}
We now ask which properties of the static equilibrium set in \citet{azevedo/leshno:16} survive when assignments affect future priorities and payoffs. To address this question, we first introduce some additional
definitions.

Let $M(P):=\sum_{s\in\mathcal S}D^s(P)$ denote the total mass assigned under stationary cutoffs $P$. Lowering cutoffs expands eligibility at given scores but can also change the stationary distribution of scores through past assignments. To establish some of the structural properties of stationary market clearing cutoffs, we require that these effects never exactly offset one another.

\begin{assumption}[No exact compensation]\label{ass:no-exact-compensation}
    For any two distinct cutoff vectors $P^-\leq P^+$ with $P^+\in(0,1]^S$, we have $M(P^-)\neq M(P^+)$.
\end{assumption}
For any given reduction in cutoffs, this condition rules out
the knife-edge case in which the resulting shift in the
stationary distribution of scores exactly offsets the expansion
in eligibility, leaving the total mass of assigned agents
unchanged.
This condition holds, for instance, if tomorrow's scores depend only on today's scores. The stationary score distribution is then independent of cutoffs, and full support of entry scores implies $M(P^-)>M(P^+)$.

We say that a set $X\subseteq[0,1]^S$ is an \textbf{anti-lattice} under the coordinatewise order if no two distinct elements of $X$ are comparable.\footnote{The standard term in order theory and combinatorics is \emph{antichain}. See, for instance, \citet{stanley:11}. We retain the term \emph{anti-lattice} to highlight the contrast
with the static case, where market-clearing cutoffs form a lattice.}

\begin{theorem}[Existence, order structure, and robust multiplicity]
    \label{thm:stationary-structural-properties}
    Suppose \Cref{ass:regularity-full-support,ass:generic-no-indifference} hold. Consider an economy $\mathcal E=[\mathcal S,q,p,(Q_a)_{a=1}^{A-1}]$.
    \begin{enumerate}[label=(\roman*)]
        \item There exists a stationary market-clearing cutoff vector.
        \item If $\mathcal R=[0,1]^S$, $\sum_{s\in\mathcal S}q^s<1$, and \Cref{ass:no-exact-compensation} holds, then the stationary market-clearing cutoffs form an anti-lattice under the coordinatewise order.
        \item There exists an economy with multiple stationary market-clearing cutoff vectors. Moreover, every sufficiently small perturbation of its primitives $(q,p,(Q_a)_{a=1}^{A-1})$ also admits multiple stationary market-clearing cutoff vectors.\footnote{As made precise in \Cref{app:teacher-regular}, we measure perturbations of capacities in the Euclidean norm, of the entry distribution in total variation, and of the transition kernels in total variation uniformly over ages, current types, and assignments.}
    \end{enumerate}
\end{theorem}

Part (i) is the dynamic counterpart of a standard competitive-equilibrium existence argument.
        Once continuity of stationary demand is established (which follows from the weak continuity of the transition kernels and the
        properties established in \Cref%
        {lem:regularity-implications}), a standard
        Walrasian-t\^atonnement-type map and Brouwer's fixed-point theorem deliver a stationary market-clearing cutoff. Parts~(ii) and~(iii) depart sharply from the static model of \citet{azevedo/leshno:16}.

        In the static model, market-clearing cutoffs form a complete lattice whose smallest element is agent-optimal. Under part~(ii), moving between distinct stationary equilibria must make some schools more selective and others less so. Thus, whenever there is multiplicity, there is neither a smallest nor a largest stationary cutoff vector.\footnote{A nonempty set that is both a lattice and an anti-lattice is necessarily a singleton. This observation provides one way to
interpret the uniqueness result of \cite{azevedo/leshno:16}: generically, the static set of market-clearing cutoffs has
both properties and hence contains a single element.} To see why, observe that with nonnegative scores a zero cutoff would give everyone access to at least one school. By dynamic acceptability, almost everyone would then be assigned, contradicting aggregate scarcity. Hence all cutoffs are positive and every school fills. Since total assignment is thus the same across equilibria, \Cref{ass:no-exact-compensation} rules out distinct cutoffs that are pointwise ordered.

Part~(iii) shows that multiplicity can persist under small
perturbations of all the primitives. This contrasts with
the generic uniqueness result of \citet{azevedo/leshno:16}.
The economy we construct in
\Cref{app:teacher-regular} to prove part~(iii) also
satisfies the hypotheses of part~(ii). Its stationary
market-clearing cutoffs are therefore pairwise incomparable.

To understand these departures from the static benchmark,
we now examine how intertemporal linkages can undermine the
familiar properties of demand that underpin the static results.

\subsubsection{Properties of stationary demand.}
Two properties of demand underpin the structure of the
static equilibrium set.
Raising one school's cutoff weakly reduces demand for that school
(\emph{monotonicity}) and weakly increases demand for every other
school (\emph{gross substitutes}).
We now show, through a single example, how both properties can
fail in our dynamic setting.\footnote{\citet{cox/etal:21} show
how the composition of earlier cohorts can affect preferences
and lead to cycles in school choice. Here, past assignments
affect future admission priorities even when all teachers have
the same preferences.}
We return to this example below to illustrate several economic
implications of our results. For ease of exposition, we use
common payoffs and a simple priority structure. In
\Cref{app:teacher-regular}, we show that both failures
persist in a version of this example satisfying
\Cref{ass:regularity-full-support,ass:generic-no-indifference,ass:no-exact-compensation}.

\paragraph{A teacher assignment problem.}
We consider a dynamic assignment of teachers to schools. Teachers live for three periods, as novices, middle-career teachers, and seniors. Each cohort has mass $1/3$. All teachers have the same flow payoffs $u^A>u^B>u^C>0$ at every age and a common discount factor $\delta\in(0,1)$. Hence, a career $(s_1,s_2,s_3)$ yields $u^{s_1}+\delta u^{s_2}+\delta^2u^{s_3}$. Relative to staying at $B$, a year at $C$ costs $d:=u^B-u^C$ and a transfer to $A$ the following year yields a discounted gain $g:=\delta(u^A-u^B)$. We assume $g>d$. Thus, a teacher in $B$ would be willing to spend a year in $C$ to secure a transfer to $A$ the following year.

We assume that priorities guarantee the \emph{right to stay}. An incumbent scores $1$ at her school and can always keep her position. The table below gives nonincumbents' scores, with $-1$ denoting ineligibility.
\[
\begin{array}{l@{\qquad}ccc}
    \hline
    \text{Nonincumbent} & \text{School }A & \text{School }B & \text{School }C \\
    \hline
    \text{Novice} & -1 & N & N \\
    \text{Middle-career teacher} & -1 & H & H \\
    \text{Senior with prior service at }C & H & H & H \\
    \text{Senior without prior service at }C & -1 & H & H \\
    \hline
\end{array}
\]
Here $N\sim U[0.2,0.3]$ and $H\sim U[0.7,0.8]$. Draws are independent across schools, ages, and teachers. As assumed so far, teachers observe current scores before choosing and learn future scores only as they are drawn. Note that a teacher who moves from $C$ to $B$ retains her eligibility for $A$ as a senior.

This priority system combines two features that are common in
teacher assignment schemes. First, it rewards seniority:
middle-career and senior teachers have priority over novices
at schools $B$ and $C$, but compete on an equal footing with
one another. Second, it rewards service in disadvantaged
schools. Access to the most desirable school, $A$, is reserved
for senior teachers who have previously served at $C$.
Thus, teachers can postpone service at $C$ until the middle
of their careers, but those who avoid it altogether are
penalized at the end of their careers by losing access to $A$.

We leave school capacities unspecified for now, as our immediate
objective is to study how stationary demand varies with cutoffs,
irrespective of whether they are market-clearing.

\paragraph{Failure of gross substitutes.} The intuition behind the failure of gross substitutes is
straightforward. The prospect of obtaining a position at $A$
is precisely what makes teachers willing to forgo the higher
flow payoff at $B$ and serve at $C$. By making this prospect
less likely, an increase in the cutoff at $A$ can therefore
reduce demand for $C$.

To see this formally, fix $P^B=0$ and $P^C=1/2$. All novices start at $B$
(recall that they are ineligible for $A$ and that their
scores at both $B$ and $C$ are uniformly distributed on
$[0.20,0.30]$). In middle career, all teachers can either
remain at $B$ or move to $C$, since their scores at $C$
are now uniformly distributed on $[0.70,0.80]$.

Suppose first that $P^A=0$. A middle-career teacher who
remains at $B$ is ineligible for $A$ as a senior and
therefore obtains a discounted payoff of
\[
    u^B+\delta u^B.
\]
By serving at $C$, however, she guarantees herself a
position at $A$ the following year, yielding a discounted
payoff of
\[
    u^C+\delta u^A.
\]
The payoff gain from choosing $C$ over $B$ is thus
\[
    u^C-u^B+\delta(u^A-u^B)=-d+g>0.
\]
Hence, all teachers follow the career path $(B,C,A)$,
and stationary demand for $C$ is $1/3$.

Now raise $P^A$ to $1$, holding the other cutoffs fixed.
Even seniors who have previously served at $C$ can no
longer obtain $A$ (their scores at $A$ are uniformly
distributed on $[0.70,0.80]$). A middle-career teacher
who chooses $C$ therefore returns to $B$ the following
year, yielding a discounted payoff of
\[
    u^C+\delta u^B.
\]
The payoff gain from choosing $C$ over $B$ is now simply
\[
    u^C-u^B=-d<0.
\]
Hence, all teachers remain at $B$ throughout their careers,
and stationary demand for $C$ falls to zero.
Raising the cutoff at $A$ thus reduces demand for $C$,
violating gross substitutes.

\paragraph{Failure of monotonicity.} The same economic force can lead to a perhaps more surprising
phenomenon: raising a school's cutoff can increase demand for
that very school.
To see the intuition, observe that when access to $A$ is
uncertain, the willingness of teachers to serve at $C$
also depends on their ability to fall back on $B$ should
they fail to obtain $A$. Raising the cutoff at $B$ makes
this fallback less likely and, given the right to stay,
may induce teachers to secure a position at $B$ earlier
in their careers. This response can more than offset the reduction
in eligibility, so that raising the cutoff at $B$ actually
increases stationary demand for that school.

To see this formally, let us fix $P^C=1/2$. A middle-career teacher who serves at $C$
obtains $A$ the following year with probability
$\pi:=\Pr(H\geq P^A)$. Choose $P^A$ so that $\pi$ is
slightly above $d/g$ (which we assumed to be strictly smaller than $1$), meaning that the expected gain from
access to $A$, $\pi g$, just exceeds the cost $d$ of
spending a year at $C$ rather than at $B$. Raise $P^B$ from $0.70$ to $0.75$. At either cutoff, novices are unmatched and all middle-career teachers can enter $C$.

At the lower cutoff, all middle-career teachers can choose
between $B$ and $C$. A teacher who chooses $B$ remains
ineligible for $A$ the following year and, by the right to
stay, retains her position at $B$. Her discounted payoff
over the two remaining periods is therefore
\[
    u^B+\delta u^B.
\]
A teacher who chooses $C$ obtains $A$ the following year
with probability $\pi$ and can always fall back on $B$
otherwise. Her expected discounted payoff is therefore
\[
    u^C+\delta\bigl[\pi u^A+(1-\pi)u^B\bigr].
\]
The expected payoff gain from choosing $C$ over $B$ is thus
\[
    u^C-u^B+\delta\pi(u^A-u^B)
    =-d+\pi g>0.
\]
Hence, all middle-career teachers choose $C$. Only seniors
who miss out on $A$ enter $B$, so stationary demand for $B$
is $(1-\pi)/3<1/3$.

At the higher cutoff, only half of the middle-career teachers
can choose between $B$ and $C$ (recall that their scores are
uniformly distributed on $[0.70,0.80]$, so all meet the cutoff
at $C$ but only half meet the cutoff of $0.75$ at $B$). For those who can, choosing
$B$ still guarantees a discounted payoff of
\[
    u^B+\delta u^B.
\]
Choosing $C$, however, has become riskier. A teacher who
serves at $C$ still obtains $A$ the following year with
probability $\pi$. Conditional on missing out on $A$, however,
she now has only a one-in-two chance of obtaining $B$ and
must otherwise spend a second year at $C$. Her expected
discounted payoff from choosing $C$ is therefore
\[
    u^C+\delta\left[\pi u^A+(1-\pi)
    \left(\frac12 u^B+\frac12 u^C\right)\right].
\]
The expected payoff gain from choosing $C$ over $B$ is thus
\[
    -d+\pi g-\frac{\delta}{2}(1-\pi)d<0,
\]
where the inequality follows from choosing $\pi$ sufficiently
close to $d/g$ from above. The risk of spending a second year
at $C$ therefore outweighs the small net gain $\pi g-d$ that
made serving at $C$ attractive at the lower cutoff.

Consequently, the half of the middle-career teachers who
are eligible for $B$ choose it and remain there as seniors.
The other half serve at $C$ and subsequently obtain $B$ with
probability $(1-\pi)/2$. Since each cohort has mass $1/3$,
stationary demand for $B$ is therefore
\[
    D^B(P)=
    \underbrace{\frac16}_{\text{Middle-career teachers}}
    +\underbrace{\frac16}_{\text{Incumbent seniors}}
    +\underbrace{\frac{1-\pi}{12}}_{\text{Seniors moving from $C$}}
    =\frac{5-\pi}{12}>\frac13.
\]
Thus, raising the cutoff at $B$ increases stationary demand
for that school, violating monotonicity.

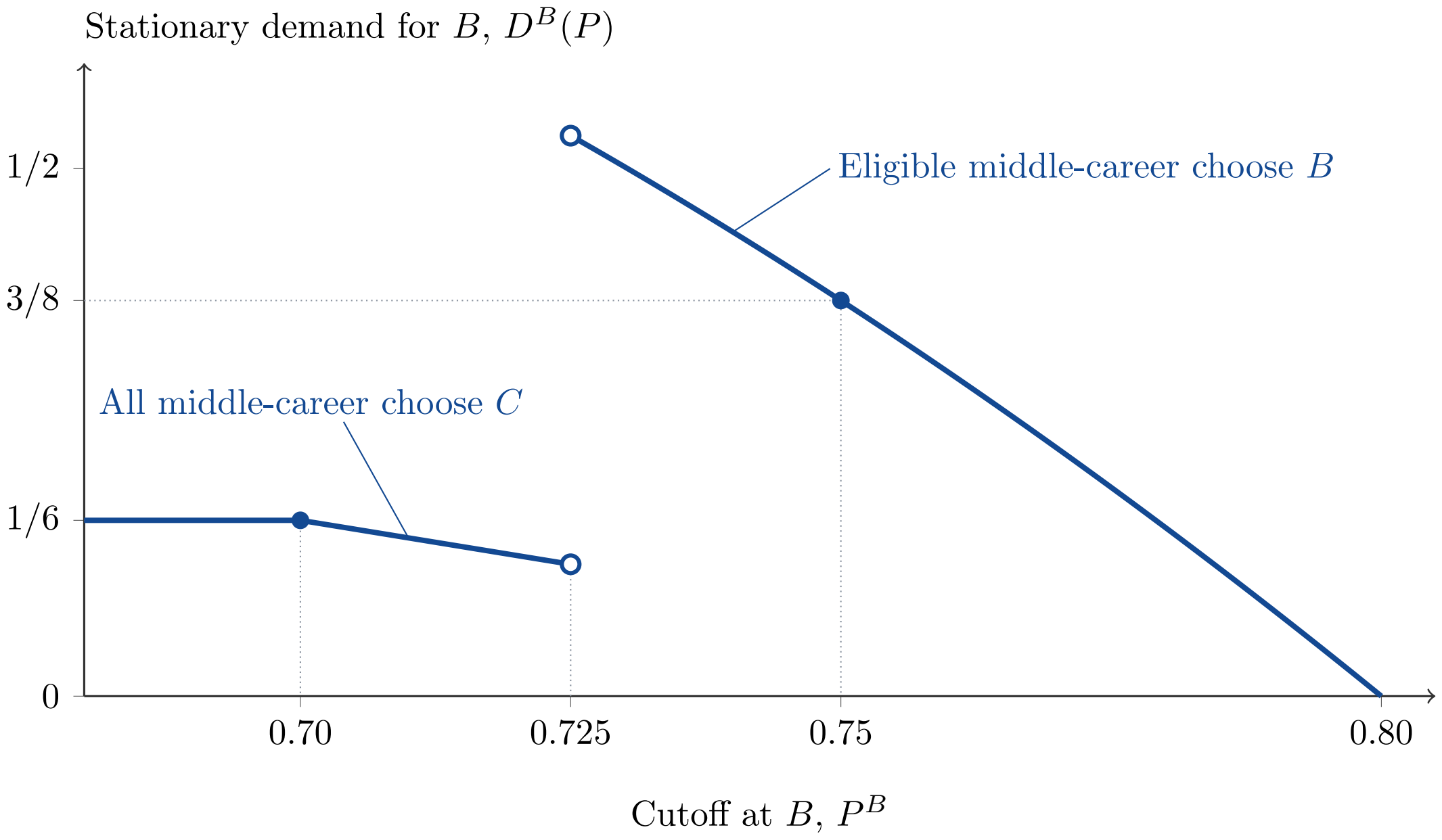
\begin{figure}[htbp]
    \centering
    \begin{tikzpicture}
      \definecolor{demandblue}{RGB}{19,73,146}
      \definecolor{guidegray}{RGB}{139,148,160}
      \begin{axis}[
          width=0.80\linewidth, height=0.375\linewidth, scale only axis,
          xmin=.68, xmax=.805, ymin=0, ymax=.60,
          axis lines=left, axis line style={black!80,semithick,->},
          tick align=outside, tick style={black!70}, major tick length=3pt,
          xtick={.70,.725,.75,.80},
          xticklabels={$0.70$,$0.725$,$0.75$,$0.80$},
          ytick={0,.166666667,.375,.5},
          yticklabels={$0$,$1/6$,$3/8$,$1/2$},
          tick label style={font=\small},
          xlabel={Cutoff at $B$, $P^B$},
          xlabel style={font=\small,at={(axis description cs:.5,-.135)},anchor=north},
          clip=false, samples=81, every axis plot/.append style={no marks}]
        \node[anchor=south west,inner sep=0pt,font=\small]
          at (axis description cs:0,1.025) {Stationary demand for $B$, $D^B(P)$};
        \draw[guidegray,thin,densely dotted]
          (axis cs:.68,1/6) -- (axis cs:.70,1/6) -- (axis cs:.70,0)
          (axis cs:.68,3/8) -- (axis cs:.75,3/8) -- (axis cs:.75,0)
          (axis cs:.725,0) -- (axis cs:.725,1/8);
        \addplot[demandblue,line width=1.5pt,samples=91,domain=.68:.725]
          {min(1,10*(.8-x))/6};
        \addplot[demandblue,line width=1.5pt,domain=.725:.8]
          {10*(.8-x)*(5-10*(.8-x))/6};
        \draw[demandblue,fill=white,line width=1.15pt]
          (axis cs:.725,1/8) circle[radius=2.45pt]
          (axis cs:.725,17/32) circle[radius=2.45pt];
        \fill[demandblue] (axis cs:.70,1/6) circle[radius=2.45pt]
                          (axis cs:.75,3/8) circle[radius=2.45pt];
        \draw[demandblue,thin] (axis cs:.704,.26) -- (axis cs:.71,.15);
        \node[demandblue,font=\small,anchor=south,inner sep=2pt]
          at (axis cs:.701,.26) {All middle-career
    choose $C$};
        \draw[demandblue,thin] (axis cs:.749,.50) -- (axis cs:.74,.44);
        \node[demandblue,font=\small,anchor=west,inner sep=2pt]
          at (axis cs:.749,.50) {Eligible middle-career
    choose $B$};
      \end{axis}
    \end{tikzpicture}
    \caption{Stationary demand for $B$ with $P^A=0.75$, $P^C=0.50$,
    $\delta=0.8$, and $g=2.2d$. At $P^B=0.725$, eligible middle-career
    teachers are indifferent between $B$ and $C$. Open circles denote
    one-sided limits.}
    \label{fig:stationary-demand-B}
\end{figure}

\Cref{fig:stationary-demand-B} illustrates this failure of
monotonicity. As the cutoff at $B$ rises from $0.70$ to
$0.75$, stationary demand for $B$ more than doubles,
increasing from $1/6$ to $3/8$.\footnote{The discontinuity in
\Cref{fig:stationary-demand-B} is inessential. In the variant
of this example presented in \Cref{app:teacher-regular},
stationary demand is continuous and still rises as the
cutoff at $B$ increases from $0.70$ to $0.75$.}

\subsubsection{Economic implications.}
We now exploit the same example to illustrate two economic
implications of our results. First, we show how equilibrium
multiplicity can help explain the persistent concentration
of novice teachers in disadvantaged schools. Second, we show
how the failure of gross substitutes can undermine standard
policy interventions aimed at improving staffing in these
schools.

\paragraph{Distributional imbalances as a coordination phenomenon.}
Suppose that each school has capacity $1/3$. The same
preferences, capacities, and priority rules can support two
strikingly different stationary equilibria under repeated DA. In both equilibria, every teacher spends exactly
one year at each school and ends her career at $A$. What
differs across equilibria is \emph{when} teachers serve at
$C$, with stark implications for the experience composition
of that school.
\[
\begin{array}{l@{\qquad}ccc@{\qquad}c}
   & \text{Novice} & \text{Middle career} & \text{Senior}
   & \text{Novice share at }C\\[2pt]
   \text{Early service} & C & B & A & 100\%\\
   \text{Delayed service} & B & C & A & 0\%
\end{array}
\]

\emph{Early service.}
Consider the cutoff vector $(P^A,P^B,P^C)=(0,0.30,0)$.
Since novice scores at $B$ are uniformly distributed on
$[0.20,0.30]$, almost no novice meets its cutoff.
All novices therefore start at $C$. Having already qualified
for a future assignment at $A$, they move to $B$ in middle
career, where they all meet the cutoff since their scores
are now uniformly distributed on $[0.70,0.80]$.
Finally, all seniors obtain $A$. Thus, every teacher follows
the career path $(C,B,A)$.

\emph{Delayed service.}
Consider instead the cutoff vector $(P^A,P^B,P^C)=(0,0,0)$.
All novices now have access to both $B$ and $C$.
A teacher who starts at $B$ voluntarily moves to $C$ in
middle career to qualify for $A$, since $g>d$. A teacher
who starts at $C$ would instead move to $B$ in middle career
before obtaining $A$ as a senior. The payoff advantage of
the former career path over the latter is
\[
    \bigl(u^B+\delta u^C+\delta^2u^A\bigr)
    -\bigl(u^C+\delta u^B+\delta^2u^A\bigr)
    =(1-\delta)d>0.
\]
All novices therefore prefer to start at $B$, since doing
so postpones the cost of serving at $C$ without delaying
promotion to $A$. Thus, every teacher follows the career
path $(B,C,A)$.

In both cases, each school attracts exactly one cohort of
teachers, so that
\[
    D^A(P)=D^B(P)=D^C(P)=\frac13.
\]
Both cutoff vectors are therefore market-clearing and
support stationary equilibria under repeated DA.\footnote{The two cutoff vectors are pointwise ordered.
This does not contradict part~(ii) of
\Cref{thm:stationary-structural-properties}, since total
capacity equals one and some scores are negative.
In \Cref{app:teacher-regular}, we construct a variant of
this example that satisfies the hypotheses of part~(ii)
and preserves multiplicity. The set of stationary
market-clearing cutoffs therefore forms a nontrivial
anti-lattice.}

The concentration of novices in the least attractive school
can thus be self-sustaining. When teachers serve at $C$ early
in their careers, they subsequently occupy all the positions
at $B$, forcing the next generation of novices to start at
$C$. Conversely, when teachers postpone service at $C$,
they vacate their positions at $B$ just as the next generation
enters the market, allowing it to do the same.\footnote{This coordination problem is a robust phenomenon. It persists under aggregate
scarcity and more importantly under small perturbations
of the primitives as we show in \Cref{app:teacher-regular}.}

\paragraph{Reallocating posts to reduce pupil--teacher ratios can backfire.}
Suppose a policymaker seeks to reduce the pupil--teacher ratio
at $C$ by transferring posts from $A$ to $C$.\footnote{In
2003, South Africa shifted roughly 3,000 teaching posts from
wealthier to poorer schools to reduce class sizes
(\href{https://www.polity.org.za/article/asmal-media-briefing-on-education-dept-budget-vote-20032004-20052003-2003-05-20}{Asmal,
2003, \enquote{A pro-poor teacher supply model}}).
France combined new and redeployed posts to reduce primary
class sizes, including in priority education
(\href{https://www.senat.fr/rap/r21-543/r21-5431.pdf}{French
Senate, 2022, Report No.~543, pp.~56--57}).}
The failure of gross substitutes explains why such a policy
can backfire. By making a transfer to $A$ less likely, the
reform weakens the very incentive that attracts teachers to
$C$. As we now show, the resulting decline in demand for $C$
can be sufficiently large that the school ends up employing
fewer teachers despite having more positions available.

Throughout, suppose that $2d<g<3d$, as in
\Cref{fig:stationary-demand-B}.

\emph{Before the reform.}
Suppose that capacities are
\[
    (q^A,q^B,q^C)=\left(\frac16,\frac23,\frac13\right),
\]
and consider the cutoff vector
\[
    P=\left(\frac34,0,0\right).
\]
All teachers have access to both $B$ and $C$, while a senior
who has previously served at $C$ obtains $A$ with probability
$1/2$ (recall that her score at $A$ is uniformly distributed
on $[0.70,0.80]$).

Consider a middle-career teacher who started at $B$.
As in our discussion of the failure of monotonicity, the
expected payoff gain from moving to $C$ rather than remaining
at $B$ is
\[
    u^C+\delta\left(\frac12u^A+\frac12u^B\right)
    -(u^B+\delta u^B)
    =-d+\frac{g}{2}>0.
\]
She therefore moves to $C$. A teacher who started at $C$,
on the other hand, moves to $B$ in middle career, having
already qualified for a potential transfer to $A$.

Anticipating these choices, all novices prefer to start at
$B$. Indeed, both career paths give them the same probability
of obtaining $A$ as seniors, but starting at $B$ allows them
to postpone the cost of serving at $C$. The payoff advantage
of starting at $B$ is therefore $(1-\delta)d>0$.

Hence, all novices enter $B$, all middle-career teachers
serve at $C$, and half of the seniors obtain $A$, while
the other half return to $B$. Stationary demand is therefore
\[
    \begin{aligned}
        D^A(P)&=\frac13\cdot\frac12
                 =\frac16=q^A,\\
        D^B(P)&=\frac13+\frac13\cdot\frac12
                 =\frac12<q^B,\\
        D^C(P)&=\frac13=q^C.
    \end{aligned}
\]
Thus, $P$ is market-clearing. 

\emph{After the reform.}
Suppose now that the policymaker transfers half of the posts
at $A$ to $C$, increasing the latter's capacity by $25\%$.
The new capacities are
\[
    (\widehat q^A,\widehat q^B,\widehat q^C)
    =\left(\frac1{12},\frac23,\frac5{12}\right).
\]
Consider the cutoff vector
\[
    \widehat P=\left(\frac{23}{30},\frac{11}{40},0\right).
\]
The higher cutoff at $A$ reduces the probability that a
senior who has previously served at $C$ obtains $A$ from
$1/2$ to $1/3$. Meanwhile, the higher cutoff at $B$ implies
that only a quarter of novices can enter $B$, although all
middle-career teachers and seniors still have access to it.

Consider again a middle-career teacher who started at $B$.
The expected payoff gain from moving to $C$ is now
\[
    u^C+\delta\left(\frac13u^A+\frac23u^B\right)
    -(u^B+\delta u^B)
    =-d+\frac{g}{3}<0.
\]
Consequently, teachers who start at $B$ now remain there
throughout their careers. Those who start at $C$ continue
to move to $B$ in middle career and subsequently obtain
$A$ with probability $1/3$.

What about novices? A novice who starts at $B$ obtains
a discounted payoff of
\[
    u^B+\delta u^B+\delta^2u^B,
\]
whereas starting at $C$ yields an expected discounted
payoff of
\[
    u^C+\delta u^B
    +\delta^2\left(\frac13u^A+\frac23u^B\right).
\]
The payoff advantage of starting at $B$ is therefore
\[
    d-\frac{\delta g}{3}>0.
\]
Hence, all novices would prefer to start at $B$.
However, only a quarter of them meet its cutoff, so the
remaining three quarters start at $C$.

It follows that all middle-career teachers work at $B$.
Among seniors, one third of the three quarters who previously
served at $C$ obtain $A$, while the remaining seniors work
at $B$. Stationary demand is therefore
\[
    \begin{aligned}
        D^A(\widehat P)
        &=\frac13\cdot\frac34\cdot\frac13
        =\frac1{12}=\widehat q^A,\\
        D^B(\widehat P)
        &=\underbrace{\frac1{12}}_{\text{Novices}}
        +\underbrace{\frac13}_{\text{Middle-career teachers}}
        +\underbrace{\frac14}_{\text{Seniors}}
        =\frac23=\widehat q^B,\\
        D^C(\widehat P)
        &=\frac13\cdot\frac34
        =\frac14<\widehat q^C.
    \end{aligned}
\]
Thus, $\widehat P$ is market-clearing. School $B$ now fills
all its positions, while $C$ has vacant posts despite being
staffed exclusively by novices.

\par\smallskip\begingroup\centering
\renewcommand{\arraystretch}{1.16}
\begin{tabular}{l@{\qquad\qquad}c@{\qquad}c}
    \hline
    & \textbf{Before} & \textbf{After} \\
    \hline
    Capacity at $A$ & $1/6$ & $1/12$ \\
    Capacity at $B$ & $2/3$ & $2/3$ \\
    Capacity at $C$ & $1/3$ & $5/12$ \\
    \hline
    Vacant posts at $C$ & $0$ & $1/6$ \\
    \textbf{Actual staffing at $C$}
        & $\mathbf{1/3}$ & $\mathbf{1/4}$ \\
    \textbf{Novice share at $C$}
        & $\mathbf{0\%}$ & $\mathbf{100\%}$ \\
    \hline
\end{tabular}
\par\endgroup\smallskip

Thus, a $25\%$ increase in the number of posts at $C$
leads to a $25\%$ decrease in its teaching staff.
Holding the number of pupils fixed, its pupil--teacher ratio
therefore \emph{increases by one third}. Moreover, the
reform exacerbates the very distributional imbalance that
often motivates such interventions: a school previously
staffed entirely by experienced teachers is now staffed
entirely by novices.\footnote{This comparison is robust to equilibrium
selection. As we show in \Cref{app:teacher-staffing}, for
each of the two capacity vectors, both the number of
teachers at $C$ and their experience composition are the
same in every stationary equilibrium.}
        
        \subsection{The finite economy}
        Assumptions and notation on time, schools, types, their distribution and transition probabilities are unchanged. For a continuum economy $\economy=[\schools,q,p,(Q_a)_{a=1}^{A-1}]$, denote by $\economy^n=[\schools,q^n,p,(Q_a)_{a=1}^{A-1}]$ the corresponding finite economy with $n$ agents per generation, i.e. $nA$ agents present at every date. Here $q^{n,s}=\lceil nAq^s\rceil/(nA)$ is the capacity of school $s$, expressed in normalized mass so that $q^{n,s}\to q^s$. Let $I(t)$ be the set of agents present at date $t$, and $I_a(t)$ the set of agents of age $a$ at date $t$.
        Throughout, and unless specified otherwise, $\bfP$ denotes an equilibrium continuum cutoff path, and $\bfsigma$ the truthful equilibrium inducing it.
        
        In the finite economy $\economy^n$, a new cohort of $n$ agents is born every period, each drawing a type $\theta=(r,u)$ independently from $p$. An agent of type $\theta$ assigned to $s\in\schools_0$ at age $a$ draws her next-period type from $Q_a(\cdot\mid\theta,s)$. All draws are conditionally independent given the realized history of types and assignments. 
        In each period, agents report a rank-order list from $\rol$. 
        An arbitrary \emph{finite cutoff selector} $\bfPhi^n$ specifies a measurable selection of a market-clearing cutoff-vector at each date and at any history, including reported lists, for the economy $\economy^n$.\footnote{
            Under \Cref{ass:regularity-full-support,ass:generic-no-indifference}, selectors can be safely ignored in the continuum market; this is not so in the finite market, where there are in fact always multiple market clearing cutoffs due to discreteness; however, this choice plays no role in the asymptotics.
        }
        This is the finite analogue of the reporting game of \Cref{subsec:stable-mechanisms} and \Cref{subsec:dynamic-reporting-game}, and it admits the same equivalence between cutoff representation and stable matchings. 
        The choice of the selector plays no role, and all statements below hold for every sequence $(\bfPhi^n)_n$ of finite cutoff selectors.
        Let $P^n_t$ denote the $\bfPhi^n$-induced date-$t$ cutoffs under $\bfsigma$, constructed to clear the market for the finite reported demand.
        The main differences from the continuum are that aggregate demand is now discrete, and that realized demands and cutoffs depend on the finite sample of random type draws.
        The analysis of the finite economy requires the following quantitative strengthening of \Cref{ass:regularity-full-support}.
        
        \begin{assumption}[Bounded densities]\label{ass:D}
        There is $m<\infty$ such that $p$ and every initial distribution $\eta_{0,a}$ have Lebesgue densities bounded by $m$, and every transition law has a density $Q_a(d\theta'\mid\theta,s)=q_a(\theta'\mid\theta,s)\,d\theta'$, with $q_a$ measurable in $(\theta,\theta')$ and $q_a\le m$ for any $a<A$, and $s\in\schools_0$.\footnote{Joint measurability is without loss of generality: if each $Q_a(\cdot\mid\theta,s)$ is absolutely continuous, a version of the densities that is measurable in $(\theta,\theta')$ always exists, and it can be chosen to respect the bound $m$.}
        \end{assumption}
        We separate the issue of convergence under a given strategy profile from the question of equilibrium.
        
        \paragraph{Cutoff convergence.}
        We need a formal notion capturing that the relevant market outcomes of the finite economy are well approximated by those of the continuum economy; we argue that convergence of all relevant variables can be summarized by convergence of the induced \emph{cutoffs}. 
        \begin{definition}[Cutoff convergence]\label{def:cutoff-convergence}
        We say that:
        \begin{enumerate}[label=(\roman*)]
        \item $\economy^n$ \emph{cutoff-converges} to $\economy$ under $\bfsigma$ if, for every $t$, $P^n_t\to P_t$ almost surely as $n\to\infty$, for any construction of the economies on a common probability space,
        \item $\economy^n$ \emph{cutoff-converges uniformly} to $\economy$ under $\bfsigma$ if $\sup_{t\ge0}\E\|P^n_t-P_t\|\to0$ as $n\to\infty$.
        \end{enumerate}
        Both requirements are imposed for every sequence of finite cutoff selectors.
        \end{definition}
        
        The first notion does not guarantee that, for a fixed market size, the quality of the approximation does not deteriorate as we look further into the future. 
        The uniform requirement remedies this. Notice, nonetheless, that the weaker notion by itself already implies convergence of the induced stationary market-clearing cutoffs, which is our main focus. 
        It may therefore constitute a reasonable benchmark, while requiring weaker regularity assumptions.
        The pointwise notion requires \emph{almost sure} convergence, while the uniform notion holds in expectation. 
        This is the strongest form of uniformity naturally available: under full support, deviations of any fixed size eventually occur for fixed $n$ and large enough $t$, so $\sup_t\|P^n_t-P^{\bfsigma}_t\|$ cannot converge to zero almost surely.
        
        The following lemma shows that cutoff convergence implies convergence of all relevant outcomes. 
        In the next statement, let $\mu_{t,a}$, $\eta_{t,a}$ and $\hat D_t$ denote respectively the assignment rules, type distributions and reported demands in the continuum economy under $\bfsigma$; let $\mu^n_{t,a}$, $\hat\eta^n_{t,a}$ and $\hat D^n_t$ be their finite-economy counterparts, with $\hat\eta^n_{t,a}$ the empirical distribution of age-$a$ types at date $t$.
        \begin{lemma}[Cutoffs suffice]\label{lem:outcomes-main}
            Suppose \Cref{ass:D} holds and $\economy^n$ cutoff-converges to $\economy$ under $\bfsigma$. Then, for all $t$ and $a$, almost surely:
            \begin{enumerate}[label=(\roman*)]
            \item the mass of misallocated agents vanishes: $\hat\eta^n_{t,a}\{\theta:\mu^n_{t,a}(\theta)\ne\mu_{t,a}(\theta)\}\to0$;
            \item $\hat\eta^n_{t,a}$ converges weakly to $\eta_{t,a}$;
            \item $\hat D^n_t$ converges uniformly to $\hat D_t$.
            \end{enumerate}
            If $\economy^n$ cutoff-converges uniformly, the three statements hold in expectation, uniformly in time, with weak convergence measured by the bounded-Lipschitz distance.\footnote{
                The lemma is conditional: it applies to any pure profile once convergence to its unique continuum cutoff path is established.
                It uses neither that $\boldsymbol\sigma$ is an equilibrium nor that it is truthful; it is proven as a byproduct of the arguments for the proof of \Cref{thm:finite-main} in \Cref{app:finite-to-continuum-convergence}.
                }
        \end{lemma}
        
        It is well known, even in static environments, that market power need not vanish as the number of agents grows large. Individual deviations may trigger arbitrarily long chains of reallocations \citep[see for instance][]{Artemov/Che/He:23}. 
        This may lead to failures of lower hemicontinuity of equilibria when passing from the large-but-finite market to the continuum: some continuum equilibria are not the limit of any sequence of finite equilibria. 
        In dynamic environments, both the incentives for such manipulations and their consequences compound: a single deviation in a finite, yet arbitrarily large, market may alter the entire sequence of future type distributions and allocations.
        Because of this endogeneity of the type distribution, we cannot apply existing results from the matching literature \citep[e.g.][]{Artemov/Che/He:23} or from the literature on large games \citep[e.g.][]{carmona2022approximation}.
        New issues also arise in choosing an equilibrium concept for the finite economy, since it must account for dynamic inference, which requires taking a stance on what players observe.
        We define a robust notion of approximate equilibrium in the finite economy, which allows a direct comparison of strategic behavior.
        
        \paragraph{Approximate equilibrium in the finite economy.}
        Our notion captures that there are no profitable deviations when the market is large enough, regardless of agents' private information and the realization of types. 
        Fix a date $t$ and an agent $i\in I_a(t)$. A deviation $\bfpi=(\pi_k)_{k=t}^{t+A-a}$ specifies $i$'s report at each remaining date as a measurable function of the full realized history up to that date, including all contemporaneous types. 
        All other agents report according to $\bfsigma$. 
        Let $G^n_{t,i}(\bfpi)$ be $i$'s expected remaining payoff from $\bfpi$, conditional on the date-$t$ history, and let $G^n_{t,i}(\bfsigma)$ be the corresponding value of following $\bfsigma$ (both under the same finite cutoff selector).
        
        \begin{definition}[Asymptotic equilibrium]\label{def:asy-eq-main}
        A pure strategy profile $\bfsigma$ is an \emph{asymptotic equilibrium} if for any sequence of finite cutoff selectors, every time $t$ and any $\varepsilon>0$:
        \[
        \E\Bigl[\frac1{nA}\Bigl|\bigl\{i\in I(t):\sup_{\bfpi}G^n_{t,i}(\bfpi)-G^n_{t,i}(\bfsigma)>
        \varepsilon\bigr\}\Bigr|\Bigr]\xrightarrow[n\to\infty]{}0 .
        \]
        If the convergence is uniform in $t$, then $\bfsigma$ is a \emph{uniform asymptotic equilibrium}.
        \end{definition}
        
        This notion is meant to capture a deliberately strong form of robustness against finite-market manipulations. 
        First, it allows for deviations that exploit any information about the history, including the case where the deviator knows every contemporaneous agent's type, so that the deviations of less informed agents are subsumed. 
        Second, it controls the mass of agents with a strictly profitable deviation of any size.\footnote{ Our definition controls the mass of agents with a profitable deviation at every threshold $\varepsilon$. It therefore implies the more common formulation in which the size of the deviation and the mass of agents are quantified by the same vanishing sequence. The proof establishes the stronger statement that the expected average gain across agents vanishes, from which the definition follows by Markov's inequality.
        }
        
        \paragraph{Main result: the continuum approximates large economies.}
        Our central objective is to show that (i) it is an asymptotic equilibrium for agents in a large economy to behave as if it were the continuum economy, and (ii) the outcomes in such a finite economy (cutoffs, assignments, types) converge to the corresponding continuum outcomes. 
        By \Cref{prop:equilibrium-market-clearing-equivalence}, every equilibrium cutoff path is induced by a truthful equilibrium, and truthful equilibria are without loss in terms of induced outcomes. We therefore state the result for truthful equilibria. For the uniform statement, define the \emph{assignment sensitivity} of transitions,
        \[
        \chi:=\max_{a<A}\ \sup_{\theta,s,s'}\bigl\|Q_a(\cdot\mid\theta,s)-Q_a(\cdot\mid\theta,s')\bigr\|_\TV
        \in[0,2],
        \]
        and introduce a lower density bound at entry.
        \begin{assumption}[Entry density floor]\label{ass:L}
        The entry distribution $p$ has a Lebesgue density bounded below by $\underline m>0$ on $\Theta$.
        \end{assumption}
        
        \begin{theorem}\label{thm:finite-main}
        Suppose \Cref{ass:regularity-full-support,ass:generic-no-indifference,ass:D} hold. Let $\bfP$ be an equilibrium cutoff path, and $\bfsigma$ the truthful equilibrium inducing it.
        \begin{enumerate}[label=(\roman*)]
        \item $\economy^n$ cutoff-converges to $\economy$ under $\bfsigma$, and $\bfsigma$ is an asymptotic equilibrium.
        \item If, in addition, \Cref{ass:L} holds and $\chi<\bar\chi$, where $\bar\chi=\bar\chi(S,A,m,\underline m)>0$ is given explicitly in the appendix, then both conclusions hold uniformly in time.
        \end{enumerate}
        \end{theorem}        
        There are two main reasons why this result is not a direct generalization of existing convergence results for \emph{static} economies, both of them economically substantive. 
        First, the market-manipulating deviations that must be ruled out have more breadth in the dynamic environment.
        In a static finite economy, a manipulation typically displaces a chain of other agents while leaving the deviator assigned to the same school; the equilibria such manipulations support are therefore payoff-equivalent to truthful ones. 
        This is no longer true in the dynamic world: displacing others alters their assignments, hence their scores tomorrow, hence the cutoffs that the deviator will face. 
        A manipulation that is payoff-neutral in the current period can therefore be strictly profitable through its effect on future competition. 
        Ruling such deviations out requires showing not only that a single agent moves current cutoffs by a vanishing amount, but also that this displacement remains negligible when compounded through the endogenous evolution of the type distribution over the deviator's lifetime.
        
        Second, existing convergence arguments for static markets treat the finite economy as an independent sample from a fixed distribution of types, and obtain convergence of empirical demands from a law of large numbers applied once. In the dynamic environment, the date-$t$ type distribution is itself generated by the date-$(t-1)$ allocation: it is random, endogenous, and correlated across agents. The proof must therefore transfer convergence across periods, using a law of large numbers for types that are only conditionally independent and not identically distributed. This law is applied at each date to a distribution that is itself part of the induction.
        
        The proof in \Cref{app:finite-to-continuum-convergence} tracks, at each date and age, the total-variation distance between the conditional expected type distribution of the finite economy and its continuum counterpart. This distance changes from one date to the next through three channels: (i) sampling noise, which is measured after the transition kernel, so that the density bound smooths it out; (ii) misallocation caused by cutoff errors, which is controlled by the mass of agents near the cutoffs; (iii) the static market-clearing problem, whose unique solution converts demand errors into cutoff errors.
        Pointwise convergence follows by induction over finitely many dates. For uniform convergence, a different mechanism does the work: each cohort enters with exactly the continuum distribution and lives $A$ periods. Errors are therefore renewed rather than accumulated, and the condition on $\chi$ ensures that the cutoff-mediated feedback across overlapping cohorts does not amplify them. 

\section{Normative Analysis}\label{sec: normative}
    
    The positive analysis treated the distribution of scores and its evolution as primitives and characterized the outcomes generated by repeated Deferred Acceptance.
    We now reverse the perspective.
    We fix only the payoff transitions as exogenous and consider the distribution of scores and their transitions as design instruments chosen by the planner: this defines \emph{score-based mechanisms}.
    We ask whether restricting attention to such mechanisms entails a loss in terms of implementable outcomes, relative to a large class of abstract mechanisms.
    This perspective is directly relevant in applications such as the assignment of teachers and other civil servants discussed in the Introduction, where the public authority explicitly determines both how priority points are initially
    assigned and how they evolve with agents' past assignments. Our \emph{%
    implementation principle} shows that every stationary equilibrium allocation generated by a broad class of mechanisms can be reproduced by repeated DA under an appropriately designed signed-score system.
    
    The result provides the bridge between an abstract design problem and the applications studied below.
    One may first identify a desirable allocation using a comparatively rich mechanism and then use the implementation principle to translate that allocation into initial priorities and dynamic-priority rules that can be operated through a familiar matching procedure such as DA.

    \subsection{General Mechanisms}
    
        \label{subsec:general-stationary-mechanisms}

\ott{Since our objective is to compare alternative mechanisms,
including mechanisms that need not rely on scores at all,
we distinguish agents' underlying preferences from the
priorities assigned to them by the mechanism. Accordingly,
we take an agent's primitive type to consist solely of her
vector of school-specific flow payoffs.}
        Payoffs upon entry have distribution $p^\star\in\Delta(\utilspace)$ and, for every $a<A$, evolve according to
        \begin{equation*}
            Q_a^\star(\,\cdot\mid u,s)\in\Delta(\utilspace), \qquad (u,s)\in\utilspace\times\mathcal{S}_0.
        \end{equation*} \ott{In designing scores, we allow the entry distribution and
transition laws to have restricted support and to be
singular. We require only measurability of the
score-transition kernels. We also dispense with the
dynamic acceptability condition of \Cref{sec: cut and demand}.
An agent may prefer to remain unmatched today if doing
so improves her future opportunities.}
    
        \ott{Even an anonymous mechanism may need to assign otherwise identical agents to different schools.} We introduce random draws to allow for this possibility. Let $\mathcal{Y}:=[0,1]$, endowed with the uniform distribution $\lambda_{\mathcal{Y}}$. 
        A draw $y\in\mathcal{Y}$ is observed by the agent and the mechanism designer before the agent sends a message.\footnote{
            The draw is a universal randomization device: any desired distribution on a standard Borel space can be generated from it through a measurable map.
            As before, the literal description of the model where each agent in the continuum independently draws a randomization device in each period can be made rigorous using Fubini extensions.
        }
        Let $\mathcal{X}$ be a compact standard Borel message space.
        We distinguish two parts of an agent's observable history.
        The \emph{physical history}
        \begin{equation*}
            \mathcal{H}_a:=\bigl(\schoolsout \times \mathcal{Y}\bigr)^{a-1}, \qquad \mathcal{H}_1:=\{\varnothing\},
        \end{equation*}
        records past assignments and realizations of the randomization device.
        The \emph{message record}
        \begin{equation*}
            \mathcal{R}_a^{m}:=\mathcal{X}^{a-1}, \qquad \mathcal{R}_1^{m}:=\{\varnothing\},
        \end{equation*}
        records the agent's past messages. We write $(h,\rho)\in\mathcal{H}_a\times%
        \mathcal{R}_a^{m}$ for the full observable history.
    
        The mechanism may also condition on aggregate information.
        Let
        \begin{equation*}
            \Xi:=\prod_{a\in\mathcal{A}} \Delta\bigl(\mathcal{X}\times\mathcal{H}%
            _a\times \mathcal{R}_a^m\times\mathcal{Y}\bigr)
        \end{equation*}
        where an element $\xi=(\xi_a)_{a\in\mathcal{A}}$ of $\Xi$ records, for each age, the population distribution of current messages, physical histories, message records, and current public draws. A mechanism is a collection of measurable allocation rules
        \begin{equation}
            \varphi_a:\mathcal{X}\times\mathcal{H}_a\times\mathcal{R}_a^m \times\mathcal{%
            Y}\times\Xi\longrightarrow\mathcal{S}_0, \qquad a\in\mathcal{A}.
            \label{eq:general-mechanism}
        \end{equation}
        Explicitly, $\varphi_a(x,h,\rho,y\mid\xi)$ is the school assigned to an age-$a$ agent who sends message $x$, has observable history $(h,\rho)$ and current draw $y$, when the aggregate state is $\xi$.\footnote{
            As will become clear, we do not allow for random draws realized after messages are submitted.
            Hence, conditional on the current message, history, public draw, and aggregate state, the assignment is deterministic.
            If an ex-post randomization device were introduced, the menus below would instead consist of lotteries over schools.
            The implementation principle could then be extended using an appropriate ex-post equilibrium notion, under which optimality is required conditional on every realization of the ex-post randomization device.
        }
        We restrict attention to feasible mechanisms, meaning that every allocation generated by the mechanism satisfies the capacity constraints.\footnote{%
            For every aggregate state $\xi=(\xi_a)_{a\in\mathcal{A}}$ and every $s\in\mathcal{S}$,
            \(
                \frac1A\sum_{a=1}^A\int \mathbf{1}\{\varphi_a(x,h,\rho,y\mid\xi)=s\}
                \,\xi_a(dx,dh,d\rho,dy)\le q^s.
            \)
        }
        We also maintain the outside-option convention of \Cref{sec:continuum-model}: at every observable state, an agent can choose a message that leads to $\out$.
    
        The formulation in \eqref{eq:general-mechanism} already incorporates three substantive restrictions on the allocation rule.
        It is anonymous because the allocation rule has no agent index; it is time invariant because it has no calendar-time index; and it is aggregative because the behavior of the rest of the market enters only through the population distribution $\xi$, rather than through the identities or full profile of other agents.
        Since these are natural, we do not state these three properties as separate axioms.
    
        Note that repeated agent-proposing DA is a particular case of the mechanisms considered here.
        Given an entry-score distribution and score-transition kernels, the score process can be represented by measurable mappings $R_a:\mathcal H_a\times\mathcal Y\to\mathcal R$, where $R_a(h,y)$ is the current score vector generated by the agent's physical history and public draw.
        Taking rank-order lists as messages, the aggregate state determines reported demand and the DA cutoff vector, and each agent is assigned to their highest-ranked school whose cutoff is met by $R_a(h,y)$.
        The resulting rule is feasible, anonymous, time invariant, and aggregative; the formal construction is provided in \Cref{sec:DA particular case}. \ott{Our framework also accommodates dynamic versions of other
familiar assignment mechanisms, including the Boston
mechanism and Top Trading Cycles. Both have been used
in school choice settings with dynamic features in which a student's current
assignment affects her future admission priorities.\footnote{In San Francisco,
for instance, attending a particular elementary school
confers priority at a designated middle school
\citep{sfusd:19}.}}

    \subsection{The Implementation Principle}
    
        This subsection develops the implementation principle in three steps.
        We first introduce the main axiom needed to represent equilibrium behavior under a general mechanism as dynamic choice from menus, and introduce the stationary-equilibrium and outcome-equivalence notions needed for the comparison.
        We then show that every such stationary equilibrium allocation can be reproduced by repeated agent-proposing DA under an appropriately designed score process, before discussing extensions and outlining the construction.
    
        \paragraph{Axiom and menus.} Our main implementation result requires a restriction on
how mechanisms can use an agent's past messages:
While past assignments may influence future assignments,
past messages may do so only through the assignments they
induced.
Violations of this restriction appear to be relatively
uncommon in practice, although there are exceptions.\footnote{
For instance, the magnet school admissions system in
Los Angeles awards additional priority points to students
who remained on a waiting list the previous year.
Consequently, two students with identical assignment
histories may face different admission priorities today
simply because one applied unsuccessfully for admission
last year and the other did not. See
\href{https://pearlhs.lausd.org/apps/pages/index.jsp?uREC_ID=4275401&type=d&pREC_ID=2522402}
{Daniel Pearl Magnet High School, \emph{Enrollment FAQs}},
under ``How are priority points assigned?''}

        \begin{axiom}[No message records]
            \label{ax:no-message-records} For every age $a$, message $x\in\mathcal{X}$,
            physical history $h\in\mathcal{H}_a$, current draw $y\in\mathcal{Y}$,
            aggregate state $\xi\in\Xi$, and message records $\rho,\rho^{\prime }\in%
            \mathcal{R}_a^m$,
            \begin{equation*}
                \varphi_a(x,h,\rho,y\mid\xi) = \varphi_a(x,h,\rho^{\prime },y\mid\xi).
            \end{equation*}
        \end{axiom}
    
        To see why this restriction matters, consider agents who
rank schools identically but differ in their willingness
to risk remaining unassigned for a chance of obtaining
their preferred school (and so differ in their preference intensities). Recording messages allows agents
to commit to this choice before uncertainty is resolved,
even when they all receive the same current assignment.
\Cref{ax:no-message-records} precludes such a commitment.
\Cref{ex:value-of-message-records} constructs an economy
in which exploiting this possibility implements the
utilitarian first best, whereas every stationary equilibrium
of every mechanism satisfying \Cref{ax:no-message-records}
yields strictly lower welfare.\footnote{The
        underlying screening logic is closely related to %
        \citet{abdulkadiroglu/che/yasuda11}: in their static setting, the Boston
        mechanism can outperform DA in ex-ante welfare because strategic reports convey cardinal preference intensities that truthful ordinal reports under DA do not.} We return to the role and substantive implications of this axiom after stating our implementation principle.

        We now show how the mechanisms satisfying
\Cref{ax:no-message-records} can be given a simple and
intuitive interpretation as \emph{menu mechanisms}.
Taking the aggregate state as given, each agent can be
viewed as choosing directly from a menu consisting of the
outside option and all the schools she can obtain by
varying her current message. The key observation is that
two messages leading to the same current assignment also
leave the agent with the same future opportunities. Beyond simplifying the definitions and statements that
follow, this representation plays a central role in the
proof of our implementation principle.

        By \Cref{ax:no-message-records}, conditional on the aggregate state $\xi$, the mechanism does not depend on the agent's own past messages.
        We
        henceforth suppress the message-record argument and write $%
        \varphi_a(x,h,y\mid\xi)$. For $h\in\mathcal{H}_a$, let $h\oplus(s,y)\in%
        \mathcal{H}_{a+1}$ denote the physical history obtained by appending the
        current assignment $s$ and draw $y$. Given an aggregate state $\xi$, the \emph{menu} offered to an age-$a$ agent with physical history $h$ and current draw $y$ is
        \begin{equation*}
            \mathcal{M}_a(h,y\mid\xi) 
                :=
                \{\out\}
                \cup 
                \{\varphi_a(x,h,y\mid\xi):x\in \mathcal{X}\}. 
        \end{equation*}
        This is the set of schools the agent can obtain by varying their current message, holding their observable state and the aggregate state fixed.
        We assume throughout that the menu correspondence is measurable: for every $a$, $s$, and $\xi$, the set
        \(
            \{(h,y)\in\mathcal{H}_a\times\mathcal{Y}: s\in\mathcal{M}_a(h,y\mid\xi)\}
        \)
        is Borel.
    
        \paragraph{Stationary equilibria for general mechanisms.}
    
        We now define the stationary outcomes to which the implementation principle will apply. A time-invariant strategy is a collection of measurable maps
        \begin{equation*}
            \sigma_a:\utilspace\times\mathcal{H}_a\times\mathcal{R}_a^m\times \mathcal{Y}\longrightarrow\mathcal{X}, \qquad a\in\mathcal{A}.
        \end{equation*}
        Suppose that the age-specific distribution of $(u,h,\rho,y)$ is $\eta_a$.
        The strategy induces the aggregate distribution
        \begin{equation}
            \xi_a^\sigma(B) :=\int \mathbf{1}\{(\sigma_a(u,h,\rho,y),h,\rho,y)\in B\} \,\eta_a(du,dh,d\rho,dy)  \label{eq:aggregate-state-general-mechanism}
        \end{equation}
        for every measurable $B\subseteq\mathcal{X}\times\mathcal{H}_a\times\mathcal{%
        R}_a^m\times \mathcal{Y}$.
        In words, $\xi_a^\sigma$ is the population distribution of the current message and observable state among age-$a$ agents.
        Let $\xi^\sigma=(\xi_a^\sigma)_{a\in\mathcal{A}}$.
        The corresponding assignment is
        \begin{equation}
            \pi_a^\sigma(u,h,\rho,y) :=\varphi_a(\sigma_a(u,h,\rho,y),h,y\mid\xi^\sigma).
            \label{eq:general-mechanism-allocation}
        \end{equation}
    
        For compactness, define the next state generated by current state $%
        (u,h,\rho,y)$, next payoff $u^{\prime }$, and next public draw $y^{\prime }$ as
        \begin{align*}
            T_a^\sigma(u,h,\rho,y;u^{\prime },y^{\prime }) :=\bigl(&u^{\prime
            },h\oplus(\pi_a^\sigma(u,h,\rho,y),y), \\
            &\rho\oplus\sigma_a(u,h,\rho,y),y^{\prime }\bigr).
        \end{align*}
        This mapping simply updates the agent's physical history
by appending her current assignment and public draw,
adds her current message to her message record, and
incorporates her next-period payoff vector and public draw.
        The age-specific distributions are stationary when entrants satisfy
        \begin{equation}
            \eta_1=p^\star\otimes\delta_\varnothing\otimes
            \delta_\varnothing\otimes\lambda_{\mathcal{Y}},
            \label{eq:general-stationary-entry}
        \end{equation}
        and, for every measurable $B\subseteq\utilspace\times\mathcal{H}%
        _{a+1}\times \mathcal{R}_{a+1}^m\times\mathcal{Y}$,
        \begin{align}
            \eta_{a+1}(B) ={}&\int\!\int \mathbf{1}\{T_a^\sigma(u,h,\rho,y;u^{\prime
            },y^{\prime })\in B\} \lambda_{\mathcal{Y}}(dy^{\prime })  \notag \\
            &\qquad\times Q_a^\star(du^{\prime }\mid u,\pi_a^\sigma(u,h,\rho,y))
            \eta_a(du,dh,d\rho,dy).  \label{eq:general-stationary-law}
        \end{align}
        In words, \eqref{eq:general-stationary-entry} requires
that entrants draw their payoffs from $p^\star$, start
with empty physical histories and message records, and
receive an independent public draw.
Equation~\eqref{eq:general-stationary-law} requires that,
if we follow age-$a$ agents for one period under strategy
$\sigma$, allowing their payoffs to evolve according to
$Q_a^\star$ and updating their histories and public draws,
we recover the distribution of states of agents currently
aged $a+1$.

Having established the conditions for stationarity, we now
turn to individual optimality. To determine whether an agent
finds it optimal to follow the proposed strategy, we need to
evaluate each school on her current menu, taking into account
how her assignment affects both her future payoffs and the
menus she will face. For a fixed stationary aggregate state $\xi$, we therefore
define value functions directly from the menus. At the terminal age,
        \begin{equation}
            U_A^\varphi(u,h,y\mid\xi) =\max_{s\in\mathcal{M}_A(h,y\mid\xi)}u^s.
            \label{eq:general-mechanism-terminal-value}
        \end{equation}
        For every $a<A$,
        \begin{align}
            U_a^\varphi(u,h,y\mid\xi) =\max_{s\in\mathcal{M}_a(h,y\mid\xi)} \Biggl\{u^s
            +\int_{\utilspace}\int_{\mathcal{Y}} U_{a+1}^\varphi(u^{\prime
            },h\oplus(s,y),y^{\prime }\mid\xi) \lambda_{\mathcal{Y}}(dy^{\prime
            })Q_a^\star(du^{\prime }\mid u,s) \Biggr\}.
            \label{eq:general-mechanism-value}
        \end{align}
    
        Let $\Lambda_a$ be the product of Lebesgue measure on payoff types and public draws and counting measure on past assignments.
        We next impose two assumptions that adapt \Cref{ass:regularity-full-support,ass:generic-no-indifference} to the broader mechanism-design environment considered in this section.
    
        \begin{assumption}[Regular payoff dynamics]
            \label{ass:regular-payoff-dynamics} The entry distribution $p^\star$ and,
            for every $a<A$, $u\in\utilspace$, and $s\in\mathcal{S}_0$, the transition law $Q_a^\star(\cdot\mid u,s)$ are absolutely continuous with respect to Lebesgue measure on $\utilspace$.
        \end{assumption}
    
        \begin{assumption}[Generic no-indifference condition]
            \label{ass:general-mechanism-no-indifference} For every aggregate state $%
            \xi\in\Xi$ and age $a\in\mathcal{A}$, the set
            \begin{equation*}
                \mathcal{I}_a^\varphi(\xi) :=\left\{(u,h,y):
                \begin{array}{l}
                \text{the maximization problem in \eqref{eq:general-mechanism-terminal-value}
                or \eqref{eq:general-mechanism-value}} \\[-0.1em]
                \text{has more than one solution}%
                \end{array}
                \right\}
            \end{equation*}
            has $\Lambda_a$-measure zero.
        \end{assumption}

        Informally, a stationary equilibrium consists of a
time-invariant strategy $\sigma$ and age-specific state
distributions $(\eta_a)_{a\in\mathcal{A}}$ that reproduce
the same aggregate state $\xi^\sigma$ at every date,
while assigning almost every agent a dynamically optimal
school from their current menu.\footnote{Under
\Cref{ass:general-mechanism-no-indifference,ass:regular-payoff-dynamics},
the dynamically optimal school is almost surely unique at
every age. Consequently, under \Cref{ax:no-message-records},
although an agent's strategy may depend on her past
messages, her equilibrium assignment is almost surely
independent of them, conditional on her payoff vector,
physical history, and current draw. See
\Cref{lem:general-mechanism-unique-choice} in
\Cref{app:implementation-principle}.}
The definition below parallels
\Cref{def:stationary-stable-mechanism-equilibrium},
which introduced the same notion for the specific game
induced by repeated DA.

        \begin{definition}[Stationary equilibrium under a general mechanism]
            \label{def:stationary-general-mechanism-equilibrium} A time-invariant
            strategy $\sigma=(\sigma_a)_{a\in\mathcal{A}}$ is a stationary equilibrium
            of the game induced by $\varphi$ if there exist age-specific distributions $%
            (\eta_a)_{a\in\mathcal{A}}$ such that:       
            \begin{enumerate}
                \item equations~\eqref{eq:aggregate-state-general-mechanism}--%
\eqref{eq:general-stationary-law} induce time-invariant
aggregate distributions $\xi^\sigma=(\xi_a^\sigma)_{a\in\mathcal{A}}$
and assignments $(\pi_a^\sigma)_{a\in\mathcal{A}}$; and
            
                \item for every age $a$, the assignment $\pi_a^\sigma(u,h,\rho,y)$ is
                dynamically optimal among the schools in $\mathcal{M}_a(h,y\mid\xi^\sigma)$ for $\eta_a$-almost every $(u,h,\rho,y)$.
            \end{enumerate}
        \end{definition}
    
        We are now in a position to ask the central question of
this section. Consider a designer who takes repeated DA
as given but is free to choose how agents' priorities are
determined at entry and how they subsequently evolve with
their assignments. Can she achieve every stationary
equilibrium allocation attainable under the broader class
of mechanisms satisfying \Cref{ax:no-message-records}?
    
        \subsubsection{Result}

The answer is yes. To understand the precise sense in
which this is true, we first need to clarify what it
means for two mechanisms to generate the same allocation.
Since the two mechanisms may involve very different
messages and individual histories, we focus on the
economically relevant outcome: who is assigned where
at each age. Specifically, we require that the two mechanisms induce
the same joint distribution of payoff types and assignments
at every age.

Consider a stationary allocation $\pi$ generated by a
general mechanism, with age-specific state distributions
$(\eta_a)_a$, and a stationary allocation $\widehat\pi$
generated under repeated DA with a given priority
system, with age-specific type distributions
$(\widehat\eta_a)_a$.
            We say that $\pi$ and $\widehat\pi$ are
            \emph{equivalent} if, for every age $a$, Borel set $B\subseteq\utilspace$,
            and assignment $s\in\mathcal{S}_0$,
            \begin{equation}
                \widehat\eta_a \bigl(\{(r,u):u\in B,\ \widehat\pi_a(r,u)=s\}\bigr) = \eta_a %
                \bigl(\{(u,h,\rho,y):u\in B,\ \pi_a(u,h,\rho,y)=s\}\bigr).
                \label{eq:equivalent-allocations}
            \end{equation}
            Thus, at every age, the two systems induce the same joint distribution of payoff types and assignments.
    
            \begin{definition}[Implementation by Deferred Acceptance]
                \label{def:da-implementation} We say that repeated agent-proposing DA \emph{implements} a
                stationary allocation $\pi$ if there exist an entry-score distribution $\widehat p$, score-transition kernels $(\widehat Q_a)_{a<A}$ and a stationary equilibrium of the dynamic game induced by repeated DA whose allocation $\widehat\pi$ is equivalent to $\pi$.
            \end{definition}
    
            Our result below states that, once the payoff process is fixed, any stationary equilibrium allocation generated by a feasible mechanism satisfying \Cref{ax:no-message-records} can be reproduced under repeated DA by appropriately designing agents' initial scores and their assignment-dependent evolution.
 At every age, repeated DA reproduces the joint distribution of payoff types and assignments induced by the original mechanism, even though agents’ messages and individual histories may differ.
    
            \begin{theorem}[Implementation principle]
                \label{thm:implementation-principle} Suppose that \Cref{ass:regular-payoff-dynamics,ass:general-mechanism-no-indifference} hold. 
                Let $\varphi$ be a feasible mechanism satisfying \Cref{ax:no-message-records}, and let $\sigma$ be a stationary equilibrium. Then $%
                \pi^\sigma$ is implementable by repeated agent-proposing DA.
            \end{theorem}
    
            The result admits two complementary interpretations.
            First, it provides a foundation for the score- and priority-based procedures used in many applications, including the assignment of teachers to schools in France discussed in the Introduction.
            It shows that these existing practices cover the whole set of mechanisms satisfying \Cref{ax:no-message-records}.
            Although these mechanisms form a broad class, the common restriction imposed by this axiom may be seen as substantive: allowing assignments to depend on agents' past messages may improve welfare, as illustrated by \Cref{ex:value-of-message-records}.
    
            Second, conditional on \Cref{ax:no-message-records}, the theorem shows that restricting attention to repeated DA entails no loss in terms of stationary-equilibrium allocations.
            Although the axiom is substantive, the implementation argument remains surprisingly robust.
            In particular, one can prove that the same implementation conclusion continues to hold without \Cref{ax:no-message-records} if repeated DA retains the rank-order lists submitted in previous rounds and the designed score-transition kernels are allowed to condition on the accumulated ROL record.
            The current matching is still computed by ordinary DA.
            If the original message space $\mathcal{X}$ contains at most $S!$ messages, then, at each state, its messages can be encoded by distinct rank-order lists that induce the corresponding current assignments.
            The ROL record can therefore reproduce the message-dependent continuation of the original mechanism.
            Likewise, stationarity is used only to obtain a time-invariant score system.
            Nonstationary equilibrium allocations can be accommodated by allowing the entry-score distribution and the score-transition kernels to depend on calendar time.
            Finally, there are settings in which one may wish to retain scores in $[0,1]^S$.
            In particular, legal or administrative rules sometimes prevent the designer from excluding an agent from a school that has available seats.
            In \Cref{app:nonnegative-scores}, we show that, under an
additional non-exclusion axiom, the implementation principle
extends to this case with nonnegative scores.
    
            \subsubsection{Proof Sketch}
    
            Fix the stationary equilibrium $\sigma$ and its aggregate state $\xi^\sigma$%
            .
            The proof proceeds in four steps.
    
            First, \Cref{ax:no-message-records} makes the agent's current message relevant only through the school it produces.
            Conditional on the physical state $(h,y)$, the agent can therefore be viewed as choosing their
            dynamically preferred school from the menu $\mathcal{M}_a(h,y\mid\xi^\sigma)$%
            .
    
            Second, construct a score vector that serves two purposes.
            It must reproduce the agent's current menu through the
            cutoffs and retain enough information about her physical
            state to reproduce the evolution of her future menus. In order to do this, choose a Borel injection $\kappa_a:\mathcal{H}_a\times\mathcal{Y}%
            \to(-1/4,1/4)$, with a Borel inverse on its image, and define
            \begin{equation}
                g_a^s(h,y) :=\kappa_a(h,y) +%
                \begin{cases}
                \frac12, & s\in\mathcal{M}_a(h,y\mid\xi^\sigma), \\[0.3em]
                -\frac12, & s\notin\mathcal{M}_a(h,y\mid\xi^\sigma).%
                \end{cases}
                \label{eq:score-encoding-signed}
            \end{equation}
            At the zero cutoff, a school is in the menu exactly when its score is positive, so the sign of each coordinate reproduces the current menu.
            At the same time, adding or subtracting $1/2$ from any coordinate recovers the common term $\kappa_a(h,y)$.
            Since $\kappa_a$ is injective, the score vector then recovers the precise state $(h,y)$, not merely the menu.
    
            Third, use this decoding to construct the score process.
            The entry-score
            distribution is the law of $g_1(\varnothing,y)$. After a current assignment $%
            s$, the score-transition kernel decodes $(h,y)$ from the current score, appends $(s,y)$ to the physical history, draws the next public randomization, and applies $g_{a+1}$.
            Hence, whichever school the agent chooses today, the
            constructed score process reproduces the conditional
            distribution of next period's physical state and menu
            under the original mechanism.
            Starting from the terminal age and working backward, each current school therefore has the same expected continuation value in the two systems.
            Together with the same current menu and flow payoff, this gives the same dynamic choice problem and, by the almost-everywhere uniqueness result proved in the Appendix, the same assignment almost everywhere.

            Finally, set the cutoff vector equal to $P=(0,\ldots,0)$.
            Because the constructed feasible sets reproduce the mechanism's menus, feasibility of $\varphi$ implies that demand at $P$ does not exceed capacity at any school.
            Since no component of $P$ is positive, these are sufficient for market clearing.
            Moreover, the zero vector is the smallest admissible cutoff vector and is therefore selected by agent-proposing DA.
            Applying arguments similar to those for \Cref{prop:equilibrium-market-clearing-equivalence}, we can then construct a truthful stationary equilibrium under repeated DA that induces this cutoff vector.
            The allocation induced by this equilibrium is therefore equivalent to the stationary equilibrium allocation induced by $\sigma$ under the original mechanism $\varphi$. As noted earlier, the above construction makes use of
negative scores to exclude agents from certain schools
even when their cutoffs are zero. However, allowing for
negative scores is not essential. In \Cref{app:nonnegative-scores}, we show that, under an
additional non-exclusion axiom, the implementation principle
extends to nonnegative scores.
    
            Thus, subject to \Cref{ax:no-message-records}, the planner may search for desirable stationary equilibrium allocations in a rich mechanism class and translate the selected allocation into a score system operated through repeated DA.
            The next section uses this principle to design dynamic priorities in the presence of distributional objectives.

\section{Applications}\label{sec: applications}
    
    \subsection{Implementation of a Constrained Efficient Allocation via Deferred Acceptance}
    \label{sec: applications - constrained efficient}
    \label{sec: applications - signed utilities}

        In this section, we return to the paper's general design question.
        Suppose that the designer's objectives can be expressed as distributional constraints on assignments, such as limiting the mass of newcomers in certain schools.
        How can one design priorities under repeated DA to select an allocation that satisfies these constraints and is efficient for the agents? In particular, how should dynamic incentives be designed to reconcile the designer's distributional objectives with efficiency?
        Drawing on our implementation principle, we provide a two-step computational procedure for identifying and implementing such an allocation under DA.

        We present our method in a simple environment in which each agent knows, at entry, her entire path of school-specific flow payoffs. The problem can then be viewed as a lifetime assignment problem. Our method, however, extends to richer environments in which agents gradually learn their future payoffs according to transition kernels. It can also accommodate requirements beyond distributional constraints, such as protecting incumbents' right to stay at their current school. Both extensions are briefly discussed at the end of this section and developed formally in the appendix.

        Hence, in the environment considered in this section, each agent observes at entry her
entire payoff path
$\bar u=(\bar u_1,\ldots,\bar u_A)\in\bar{\utilspace}:=([-1,1]^S)^A$,
drawn from a probability measure $p$.
        Future payoffs are discounted at a common factor $\delta\in(0,1)$, and
        $\bar u_a(\out)=0$ at every age. We allow for both positive and negative school flow payoffs. This captures situations in which agents accept positions they would be unwilling to hold permanently, solely because doing so improves their future opportunities—a central motivation for our exercise in designing dynamic incentives.

        In the spirit of the Generic no-indifference assumption of the previous sections (\Cref{ass:generic-no-indifference}), the following genericity condition rules
    out indifference between distinct lifetime assignment paths for almost
    every agent.
        
        \begin{assumption}\label{ass: complete info no indiff}
            For every pair of distinct lifetime paths
            $(s_1,\ldots,s_A),(s'_1,\ldots,s'_A)\in\schoolsout^A$,
            \begin{equation}
                p\Bigl(\Bigl\{\bar u:
                \sum_{a=1}^{A}\delta^{a-1}\bar u_a(s_a)
                =\sum_{a=1}^{A}\delta^{a-1}\bar u_a(s'_a)
                \Bigr\}\Bigr)=0.
            \end{equation}
        \end{assumption}

        As in \Cref{sec: normative}, we allow an auxiliary uniform randomization
        $z\in[0,1]$, independent of the payoff path.
        Write $\lambda$ for its law and $m=p\otimes\lambda$.
        A stationary allocation is a measurable mapping
        \[
            \pi:\bar{\utilspace}\times[0,1]\longrightarrow\schoolsout^A,
            \qquad
            \pi(\bar u,z)=\bigl(\pi_1(\bar u,z),\ldots,\pi_A(\bar u,z)\bigr),
        \]
        using the same rule for every entering cohort.
        Here $\pi_a(\bar u,z)$ is the assignment at age $a$.
        The share of agents assigned to school $s$ at age $a$ is
        \[
            M_{a,s}(\pi)
            :=\int\indic{\pi_a(\bar u,z)=s}\,dm(\bar u,z);
        \]
        and so its population mass is $M_{a,s}(\pi)/A$.

        Now, we describe the designer's objectives that take the form of distributional constraints. Formally, those correspond to a finite collection $\Omega$ of linear inequalities on aggregate assignments.
        Each $c\in\Omega$ is described by coefficients $(\alpha^c_{a,s})_{a,s}$,
        with $\alpha^c_{a,\out}=0$, and a bound $b^c$, and requires
        \begin{equation}\label{eq: constraint}
            \Phi_c(\pi):=\sum_{a=1}^{A}\sum_{s\in\schoolsout}
            \alpha^c_{a,s}M_{a,s}(\pi)\leq b^c.
        \end{equation}
        Coefficients and bounds may have either sign, so that \eqref{eq: constraint} accommodates floors as well as ceilings.
        We write
        \[
            \mathcal C
            :=\{\pi:\Phi_c(\pi)\leq b^c\text{ for every }c\in\Omega\}
        \]
        for the set of feasible allocations, which we assume nonempty.

        Such constraints capture a wide range of desiderata.
        First, capacity constraints are naturally expressed as linear inequalities: $\frac{1}{A}\sum_a M_{a,s}(\pi)\leq q^{s}$.
        Richer instruments are also available, such as caps on the mass of young agents assigned to given positions, experience floors for some positions, or bounds on the average seniority of an institution.
        Examples of such constraints are found in many applications.
        The Japanese medical residency match imposes regional caps on the number of doctors
        \citep{kamada/kojima:15}. In the Italian judiciary,
        magistrates at their first appointment cannot be assigned to certain positions before obtaining their first professional evaluation --- an experience floor attached to specific positions --- while tenure in the same investigative positions is capped at ten years.\footnote{Decreto legislativo 5 aprile 2006, n.~160, artt.~10--13 and 19, as amended by legge 30 luglio 2007, n.~111.}

        Within $\mathcal C$, we seek an allocation that is Pareto efficient for the agents.
        For an agent with payoff path $\bar u$ and randomization $z$, write
        \[
            U_a(\pi;\bar u,z)
            :=\sum_{t=a}^{A}\delta^{t-a}\bar u_t\bigl(\pi_t(\bar u,z)\bigr)
        \]
        for her payoff from age $a$ onward under $\pi$.

        \begin{definition}\label{def: constrained efficiency}
            An allocation $\pi^\star\in\mathcal C$ is dynamically
            $\mathcal C$-constrained efficient if there is no $\pi\in\mathcal C$
            such that, for every age $a=1,\ldots,A$,
            \[
                U_a(\pi;\bar u,z)\geq U_a(\pi^\star;\bar u,z)
            \]
            for $m$-almost every $(\bar u,z)$, with strict inequality at some age on a set of positive $m$-measure.
        \end{definition}

        The following result shows that by appropriately designing entry scores and their evolution, we can implement such an allocation under repeated DA and so through agents' voluntary choices. When all schools are acceptable, the result is proved under the assumptions imposed so far. When some school flow payoffs are
negative, however, feasibility alone does not ensure that agents can be
induced to accept the assignments required by the constraints. For
example, a positive lower bound on terminal-age assignments to a school
that everyone ranks below the outside option cannot be enforced: no
future opportunities remain to compensate for the current loss. The existence result for this case therefore relies on an additional
condition, stated and discussed below.

        \begin{proposition}
        \label{prop: constrained eff implementation}
            Fix a finite family $\Omega$ of linear constraints, and suppose
            \Cref{ass: complete info no indiff} holds.
            \begin{itemize}
                \item \textbf{All schools are acceptable.}
                If all school flow payoffs are nonnegative almost surely, then there exists a dynamically $\mathcal C$-constrained efficient allocation implementable in a truthful stationary equilibrium under repeated agent-proposing DA, in the sense of \Cref{def:da-implementation}.

                \item \textbf{Some schools may be unacceptable.}
                If school flow payoffs may be negative, the same conclusion holds provided that a boundary control assumption (\Cref{ass:signed-boundary-control} below) holds.
            \end{itemize}
        \end{proposition}

        It is striking that dynamic constrained efficiency can be achieved within the class of mechanisms satisfying \Cref{ax:no-message-records}, even though relaxing this axiom may be necessary to maximize social welfare, as illustrated by the example in \Cref{ex:value-of-message-records}. The key distinction is that constrained efficiency only rules out Pareto improvements, whereas maximizing social welfare may require exploiting differences in preference intensities that past messages can help reveal.

        The proof of \Cref{prop: constrained eff implementation} is constructive and follows a two-step procedure:
        (i) we first obtain a dynamically
            $\mathcal C$-constrained efficient allocation as the equilibrium outcome of a pseudo-market in which each entrant receives a random lifetime budget and constraints receive shadow prices;
        (ii) the implementation argument of \Cref{sec: normative} (i.e., \Cref{thm:implementation-principle}) then translates the pseudo-market allocation into an entry-score distribution and assignment-dependent score transitions implementing it under DA. We describe those two steps more precisely below.

        \paragraph{Stationary pseudo-market equilibrium.}
        The dynamic pseudo-market we build draws on the methodology of
        \citet{echeniqueConstrainedPseudoMarketEquilibrium2021}.
        Each agent is endowed with a budget and each constraint in $\Omega$ receives a shadow price, which accounts for the contribution of an age-$a$ agent assigned to school $s$ to the constraints involving that assignment.
        A first-welfare-theorem argument guarantees that equilibrium choices are efficient within the original constrained set $\mathcal C$.

        Formally, an entrant's initial budget $B$ is drawn uniformly on $[0,1]$, independently of her payoff path.
        We identify $B$ with the randomization $z$ introduced before, so that $(\bar u,B)$ has law $m=p\otimes\lambda$.
        We may then describe the constructed allocation by indicators
        $x_{a,B,\bar u,s}:=\indic{y_{x,a}(B,\bar u)=s}$, or equivalently, by its career path
        $y_x(B,\bar u)\in\schoolsout^A$.
        It induces the allocation $\pi_x(\bar u,z)=y_x(z,\bar u)$; in particular,
        \[
            M_{a,s}(x)
            =\int x_{a,B,\bar u,s}\,dm(\bar u,B).
        \]
        We accordingly use $\Phi_c(x)$ and $x\in\mathcal C$ as shorthand for
        $\Phi_c(\pi_x)$ and $\pi_x\in\mathcal C$.

        We now introduce multipliers associated with the constraints and explain how they are used to define school prices. So let us attach a nonnegative multiplier $P_c$ to each original constraint $c\in\Omega$.
        The price of an age-$a$ assignment to $s$ is
        \begin{equation}\label{eq:signed-school-prices}
            P_{a,s}(P)=\sum_{c\in\Omega}\alpha^c_{a,s}P_c,
            \qquad P\in\R_+^\Omega,\qquad P_{a,\out}(P)=0.
        \end{equation}
        In our environment, it is worth noting that school prices can be negative. So accepting an assignment with a negative price corresponds to earning credits that can finance later assignments.
        However, importantly, we rule out borrowing against future earnings, as repayment would be difficult to enforce in our motivating applications. For instance, a teacher could spend credits in advance to secure desirable positions early in her career and subsequently leave the profession before taking up the less desirable positions through which she was expected to repay her debt. In the absence of a credible way to enforce such future service obligations, we require agents to maintain a nonnegative credit balance at every age.
        Hence, the agent's affordable career set is
        \begin{equation}\label{eq:signed-prefix-budget}
            \mathcal Y(B,P)
            =\left\{y\in\schoolsout^A:
            \sum_{t=1}^{a}P_{t,y_t}(P)\leq B
            \quad\text{for every }a=1,\ldots,A\right\}.
        \end{equation} 
        Thus $R_1=B$ and $R_{a+1}=R_a-P_{a,y_a}(P)\geq0$.

        For each $P\geq0$, let $x^P$ be the allocation induced by individual maximization of
        $U_1(y;\bar u)=\sum_a\delta^{a-1}\bar u_a(y_a)$ over $\mathcal Y(B,P)$,
        and define $D_c(P)=\Phi_c(x^P)$.\footnote{Here again, ties occur only on a set of measure zero and are resolved using a fixed measurable tie-breaking rule.} Now, we introduce the assumption that is core to obtain that a dynamically $\mathcal{C}$-constrained efficient allocation rule can be induced by a truthful equilibrium under DA and that was referred to in \Cref{prop: constrained eff implementation}.

        \begin{assumption}[Boundary control]\label{ass:signed-boundary-control}
            There is a finite vector $L\gg0$ such that, with
            $\mathcal P_L=\prod_{c\in\Omega}[0,L_c]$,
            \begin{equation}\label{eq:signed-BC}
                P\in\mathcal P_L,\quad P_c=L_c
                \quad\Longrightarrow\quad D_c(P)\leq b^c
                \qquad(c\in\Omega).
            \end{equation}
        \end{assumption}

        The condition requires each constraint to be satisfied whenever its multiplier reaches its upper bound. For instance, for a ceiling constraint, the associated positive price components must make the relevant assignments sufficiently costly to keep their take-up within the prescribed bound. For an assignment floor, the associated negative price components must offer sufficiently attractive credit rewards to induce the required mass of agents to accept the assignments counted toward the floor. This assumption thus rules out situations, such as those discussed above, in which constraints cannot be enforced.

We now introduce the notion of a stationary pseudo-market equilibrium.
This concept is core to our argument since, as we show below, such equilibria exist under Assumption \ref{ass:signed-boundary-control}, and every
equilibrium allocation is dynamically $\mathcal C$-constrained efficient.

        \begin{definition}
\label{def:signed-pseudo-equilibrium}
\label{def: pseudo market equilibrium}
    A pair $(x^\star,P^\star)$ with $P^\star\in\R_+^\Omega$
    is a stationary pseudo-market equilibrium if:
    \begin{enumerate}
        \item (feasibility) $x^\star\in\mathcal C$;

        \item (optimality) for $m$-almost every type $(\bar u,B)$,
        the school path $(s_1^\star,\ldots,s_A^\star)$ that
        $x^\star$ assigns to type $(\bar u,B)$ solves
        \begin{equation}\label{eq:signed-optimality}
            \begin{aligned}
                \max_{(s_1,\ldots,s_A)\in\mathcal S_0^A}
                \quad & \sum_{a=1}^{A}\delta^{a-1}\bar u_a(s_a) \\
                \text{subject to}\quad
                & \sum_{t=1}^{a}P^\star_{t,s_t}(P^\star)\leq B,
                \qquad a=1,\ldots,A;
            \end{aligned}
        \end{equation}

        \item (positive prices only for binding constraints)
        for every $c\in\Omega$,
        \begin{equation}\label{eq:signed-complementarity}
            P_c^\star>0
            \quad\Longrightarrow\quad
            \Phi_c(x^\star)=b^c.
        \end{equation}
    \end{enumerate}
\end{definition}

        In words, an equilibrium requires that the allocation satisfy all constraints, that almost every agent receive her preferred career among those affordable at every age, and that any constraint left slack be free. In \Cref{app: constrained eff}, we use an argument in the spirit of the
first welfare theorem to show that every such equilibrium allocation is
dynamically $\mathcal C$-constrained efficient. When school flow payoffs are nonnegative, we use the approach of
        \citet{echeniqueConstrainedPseudoMarketEquilibrium2021} to price a representation of the lower contour set of feasible aggregate assignments which only involves nonnegative coefficients.
        Importantly, the boundary control assumption is automatically satisfied for those transformed constraints, and equilibrium demand satisfies the original constraints as well. \Cref{prop: constrained eff implementation} therefore requires
no boundary control assumption when flow payoffs are nonnegative.
        When school flow payoffs may be negative, we price the original constraints and use boundary control to establish existence.

        \paragraph{Implementation through dynamic priorities.}
        We now show that our implementation principle (\Cref{thm:implementation-principle}) translates the pseudo-market allocation into an entry-score distribution and score transitions under DA that implement the constrained-efficient allocation.

        First, note that in the dynamic pseudo-market defined above, agents choose a full path of assignments given their budget, which differs from the sequential mechanisms considered in \Cref{sec: normative}. Still, its allocation can be obtained through sequential choices.
        Indeed, fix equilibrium prices and write $P_{a,s}=P_{a,s}(P^\star)$.
        After any affordable history $(y_1,\ldots,y_{a-1})$, the agent has residual budget
        $R_a=B-\sum_{t<a}P_{t,y_t}$ and can choose from the menu
        \[
            \{\out\}\cup\{s\in\schools:P_{a,s}\leq R_a\}.
        \]
        She chooses her dynamically preferred affordable school, taking into account both its current payoff and how the resulting balance
        $R_{a+1}=R_a-P_{a,y_a}$ affects subsequent opportunities.
        Because the entire payoff path is known at entry, backward induction gives the same optimal career as the lifetime problem. Thus, the allocation rule defined by the lifetime problem admits a
sequential representation which belongs to the class of allocation rules
allowed in \Cref{sec: normative}. Second,
        the mechanism updates the agent's residual balance using only her actual
assignment in each period. For a given initial budget, two histories
with the same sequence of assignments therefore lead to the same future
menus, regardless of the reports submitted along the way.
This is precisely the restriction captured by \Cref{ax:no-message-records}. Our implementation principle (\Cref{thm:implementation-principle})
therefore ensures that the dynamically $\mathcal C$-constrained efficient
allocation rule obtained from a pseudo-market equilibrium can be
implemented in a truthful stationary equilibrium under repeated
agent-proposing DA.\footnote{%
        The complete-information environment does not satisfy \Cref{ass:regular-payoff-dynamics}: the entire payoff path is drawn at entry and realized deterministically thereafter, so the transition laws $Q^{\star}_a(\cdot\mid u,s)$ are not absolutely continuous with respect to Lebesgue measure on $\utilspace$.
            This is immaterial here.
            Absolute continuity is used in the proof of \Cref{thm:implementation-principle} only to establish that the dynamic
            optimization problem admits a unique solution at almost every state and every age.
            \Cref{ass: complete info no indiff} delivers this directly.
            Thus, the implementation argument of \Cref{thm:implementation-principle} applies.}

        The general implementation proof uses an abstract encoding of menus and histories into scores. In general, this encoding is non-constructive and can be quite complex. Importantly, however, in the environment considered in this section, this encoding takes a particularly simple form. Indeed, fix a stationary pseudo-market equilibrium with school prices
$(P_{a,s})_{a,s}$. Define the agent's raw score for school $s$ at age $a$
as her residual balance net of the assignment price:
$r_s^{(a),B}=R_a-P_{a,s}$.
        This score measures the credits she would retain after accepting that assignment.
        With a cutoff of zero, the school is therefore accessible under such scores exactly when it is affordable under the pseudo-market equilibrium.
        Entry scores and subsequent updates satisfy
        \begin{equation}\label{eq:unified-priority-updates}
            r_s^{(1),B}=B-P_{1,s},
            \qquad
            r_{s'}^{(a+1),B}
            =r_{s'}^{(a),B}+P_{a,s'}-P_{a+1,s'}-P_{a,y_a}.
        \end{equation}
        The update has a direct economic interpretation.
        The term $P_{a,s'}-P_{a+1,s'}$ adjusts for the change in the price of the prospective destination as the agent ages.
        The term $-P_{a,y_a}$ records the credits spent or earned through the current assignment: a positive price reduces the balance, while a negative price replenishes it.

        Because these scores reproduce affordability after every sequence of affordable choices, agents face the same continuation opportunities under the two systems.
        The appendix establishes that (after a normalization to the admissible score range) this construction implements the pseudo-market allocation in a truthful stationary equilibrium under repeated agent-proposing DA.
        This construction also clarifies the structure of a priority system
implementing a constrained-efficient allocation. Entry scores are affine
in the initial budget, and subsequent score updates take the form of
additive bonuses (or penalties) depending on age, the current assignment, and the
prospective destination. The resulting system is both computable and
simple to describe, providing a concrete basis for comparison with
existing practices. As the simulations below illustrate, distributional
objectives translate into priority rules that are simple but richer than the
uniform service bonuses commonly used in practice.

        \paragraph{Incomplete information and the right to stay.}
        \Cref{app: constrained eff - method - incomplete info} extends the construction to incomplete information about future payoffs.
        Under similar conditions as in the present section, pseudo-market equilibria exist and are (ex-post) dynamically $\mathcal C$-constrained efficient and admit truthful stationary DA implementations. Further, in many of our motivating applications, incumbents also have the right
to remain in their current position. In
\Cref{app:IR-grant-formulation}, we show how the designer can protect
this right through grants that
increase over time, keeping incumbents' current positions affordable
at every age. We provide conditions for the existence of stationary
equilibria that are dynamically constrained efficient and show how
to implement them through repeated agent-proposing DA while preserving
the right to stay. In the next section, we apply these results to compute dynamic priorities
that implement constrained-efficient allocations under constraints
reflecting practical policy objectives. This quantitative exercise helps identify the conditions under which
policymakers can reduce the concentration of novice teachers in
hard-to-staff schools, and the extent to which they can do so. It also
provides a proof of concept for applying our method to dynamic matching
problems of realistic scale.

\subsection{Quantitative exploration}
\label{sec: applications - simulations}
We now illustrate how the method can be used in practice. As a proof of concept that priority systems can be computed at an empirically relevant scale, we simulate a stationary economy with $31$ destinations, $S=\{1,\dots,31\}$, as many as in the French inter-academic teacher-mobility round \citep{Combe/Tercieux/Terrier:20}. Capacities are uniform, $q^s=1/31$, and agents have access to an absorbing outside option, which we interpret as forgoing or leaving a career in public education.\footnote{In France, for instance, an accepted resignation is irrevocable, and reentry into public service requires a new appointment \citep[p.~122]{feuillet/prouteau:20}.}$^{,}$\footnote{\Cref{prop:exit-efficiency} shows that equilibrium allocations remain constrained efficient when the outside option is absorbing.} Agents take part in up to $A=10$ assignment rounds, which we interpret as the first ten years of a career, when most mobility takes place.\footnote{In 2012, in France, nearly two thirds of the secondary teachers who changed académie had at most ten years of service \citep{hilary2013}.} 
We first describe a baseline economy in which the allocation is
implemented via DA under a priority system that guarantees incumbents
the option to remain in their current positions, a property we call
the \textit{right to stay}. This is common in practice. It is in particular the case in the French system, which is the main motivation for our exercise, but also in Spain where teachers with a permanent position take part in reassignment rounds only if they wish to, and in Italy where judges cannot be reassigned without their consent.\footnote{France: \citet[pp.~1--2]{hilary2013}. Spain: Real Decreto 1364/2010, de 29 de octubre, \textit{Bolet\'{\i}n Oficial del Estado} no.~263, 30 October 2010 \citep{spain2010}. Italy: Constitution of the Italian Republic, art.~107, first paragraph \citep{italyconst107}.} This baseline allocation is strongly assortative and mirrors allocations observed in practice, where new teachers are concentrated in the least attractive regions \citep{Combe/Tercieux/Terrier:20}. We then introduce a cap on the share of novice teachers in undesirable
positions and show that it yields only very limited reductions in staffing
imbalances when incumbents' right to stay is preserved. This highlights
an economic trade-off between protecting incumbents---a feature common
to many of our motivating applications---and distributing teacher
experience more evenly across schools. We explore this trade-off
further and find that even modest relaxations of the right to stay
allow substantially larger reductions in these imbalances. Technical details on how each equilibrium is computed can be found in \Cref{app: simu - computation}. 

\paragraph{Preferences} We use a deliberately simple specification that captures vertical differentiation across schools. While it is specific, we expect the tensions discussed below to arise under other specifications. Relying on the extension of our dynamic pseudo-market analysis to preferences that are not known ex ante (see the discussion at the end of \Cref{sec: applications - constrained efficient}), we adopt a logit specification: the flow payoff of school $s$ at age $a$ is an intrinsic value plus an i.i.d. (across individuals and schools) Gumbel$(0,1)$ shock,
\begin{equation*}
  u_a^s = \bar{u}^s + \varepsilon_{a,s},
\end{equation*}
where schools are indexed by increasing intrinsic value. As in \Cref{sec: applications - constrained efficient}, some schools are only valued through the continuation value they open. The first $N_h$ schools are such \emph{hard schools} and yield negative intrinsic values while the remaining schools have positive intrinsic values:
\begin{equation}
  \bar u^s_a = -\eta \quad \text{if } s\le N_h, \qquad
  \bar u^s_a = \lambda\,\frac{s}{|S|} \quad \text{if } s>N_h, \qquad a=1,\dots,A,
  \label{eq:simu utilities}
\end{equation}
The outside option yields zero, and agents discount the future at rate $\delta=0.95$.\footnote{This is standard for yearly decisions in dynamic discrete choice models \citep{keaneSolutionEstimationDiscrete1994}.}

\paragraph{Age and experience} In the applications we have in mind, experience matters: seniority accrues with years of service, and the composition constraints we study bound the share of inexperienced agents at some schools. In our setting, age directly measures accrued experience since the outside option is absorbing and an agent still in the market at age $a$ has worked and gained experience every year since entry. We call \emph{novices} the agents of age at most $a_0=3$, which matches empirical evidence showing that teachers’ value added grows fastest in the first few years of experience \citep{bates2025, papay2015, rockoff2004}.

\subsubsection{Distributional constraints and the right to stay}

\paragraph{The baseline economy} In the baseline economy we consider, incumbents have the right to stay at their current position, capacities must be respected, and (almost) every agent must be matched.\footnote{In our applications, every agent must be assigned and every position staffed: tenured teachers are civil servants who must be given a post, and schools must open fully staffed. The constraint also keeps the cap on novices (that we will impose at the hard schools) meaningful: without it, the cap could be met by leaving hard positions vacant, whereas in practice these are filled by substitutes, arguably less experienced than novices. With logit utilities, matching a mass one of agents is impossible, since age-$A$ agents whose draws make every school's flow payoff negative exit. We therefore require the matched mass to be at least $\rho=0.99$.}
Following the two-step procedure of
\Cref{sec: applications - constrained efficient}, we first
compute a stationary pseudo-market equilibrium $(x,P)$
in which the right to stay is protected by grants that
grow over time, as described in
\Cref{app:IR-grant-construction}.\footnote{As shown in \Cref{prop:mkA-existence}(ii)
and \Cref{cor:learning-IR}, existence is guaranteed
whenever the boundary-control condition of
\Cref{ass:IR-BC} holds for the induced sequential demand.
In our quantitative exercise, we directly verify that
the computed equilibria satisfy the equilibrium conditions
up to a small numerical tolerance
(see \Cref{app: simu - certif}).}
We then translate this equilibrium into scores that
implement the corresponding allocation under repeated
agent-proposing DA. Importantly, our score design simultaneously guarantees
incumbents the right to stay and implements a 
dynamically $\mathcal C$-constrained efficient allocation.

As in \Cref{sec: applications - constrained efficient}, cutoffs are fixed at zero and each agent holds one score per school, indexed by age $a$, under which the allocation rule of the stationary pseudo-market equilibrium is implemented. An entrant starts with scores $r^{(1)}_s=B-P_{1,s}$, $B\sim \mathcal{U}[0,1]$. After a matched year at age $a$ in school $y$, her score for each school $s$ receives an additive bonus that depends on her age, the school she attended and the school $s$ targeted:
\begin{equation}
  r^{(a+1)}_s = r^{(a)}_s + \underbrace{g_{a+1}}_{\text{seniority}} \; \underbrace{-\,P_{a,y}}_{\text{school attended}} \; + \underbrace{P_{a,s}-P_{a+1,s}}_{\text{price adjustment}}.
  \label{eq:score update}
\end{equation}
Compared with \Cref{sec: applications - constrained efficient}, the only new term is the seniority bonus $g_{a+1}$, earned after every matched year. It protects the right to stay and must be large enough that every incumbent can always keep her seat. In the baseline economy, it roughly doubles every year and soon dwarfs the other terms, so that scores rise steeply over the career (\Cref{fig:scores}(a)).\footnote{The seniority bonus is $g_{a+1}=2^{a-1}B+(2^{a-1}-1)d$, with $d=0.1$ (Appendix~\ref{app: simu - relax}).} 

\begin{figure}[htbp]\centering
\includegraphics[width=\textwidth]{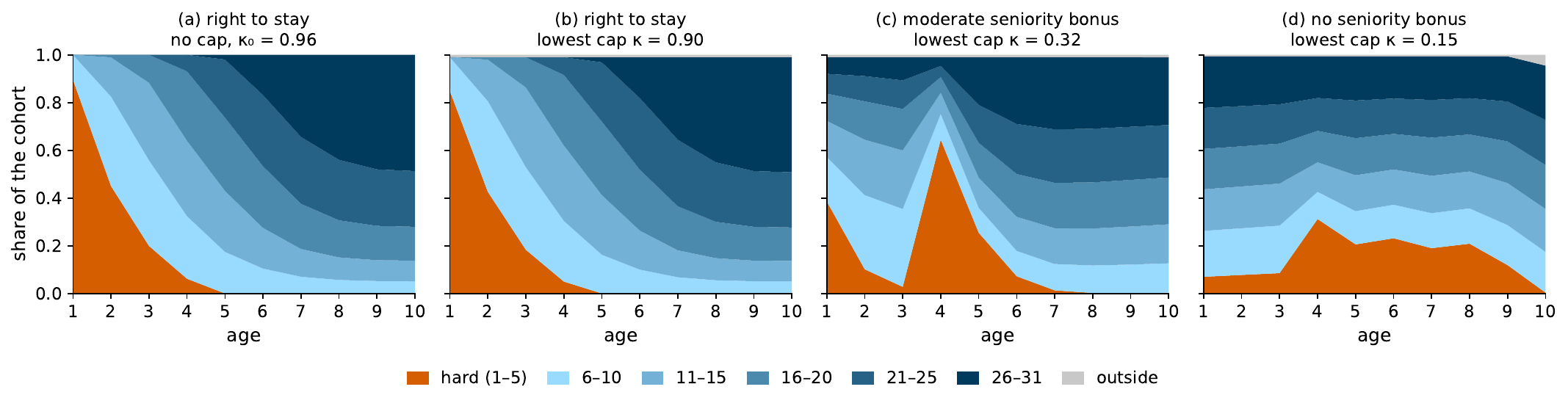}
\caption{Composition by age: share of the cohort in hard schools, in five blocks of non-hard schools of increasing quality, and outside. (a)--(b): right to stay, without a cap and at the lowest cap. (c)--(d): lowest cap with a flat seniority bonus of $0.3$ per year and without seniority bonus. $\lambda=3.09$, $\eta=4.12$, $N_h=5$.}
\label{fig:rts}
\end{figure}

As a result, repeated DA under our score design yields a strongly assortative baseline allocation: inexperienced agents are massively assigned to hard schools, while more experienced agents are assigned to schools of increasing quality. In particular, novices fill a share $\kappa_0\approx0.96$ of hard capacity (\Cref{fig:rts}(a)), against a population share of novices of about $a_0/A=0.3$.  
A year in a hard school costs no points, so hard schools are accessible to every teacher. Non-hard schools cost more points the more attractive they are, so a teacher reaches a nonnegative score for them only after some years of experience, all the later for better schools. The full matching constraint is slack as leaving is final and the prospect of giving up the rest of their career creates sufficient incentives for agents to remain in the market.

\paragraph{Reducing distributional imbalances through a cap on novices} Given the strong experience imbalance across schools in the baseline economy, a policymaker might want to compress the dispersion of agents' experience across schools, moving toward equal compositions.
An instrument often used in practice is a novice cap: no hard school may fill more than a fraction $\kappa$ of its capacity with novices,
\begin{equation*}
  \frac{1}{A q^s} \sum_{a \leq a_0} M_{a,s} \leq \kappa, \qquad \forall s\le N_h,
\end{equation*}
where $M_{a,s}$ is the share of a cohort assigned to school $s$ at age $a$. As in the baseline economy, we use our method to design
a score system under which repeated DA implements
a 
dynamically $\mathcal C$-constrained efficient allocation subject to the additional
novice cap while still preserving incumbents' right to stay (subject to the equilibrium existence considerations
discussed below).

The cap is implemented by lowering novices' scores at hard
schools relative to those of experienced teachers. This instrument formalizes policies that are used or discussed in practice: the French ministry recommends that trainee teachers not be assigned to the most difficult schools (``éducation prioritaire''), and the Cour des Comptes recommended in a 2018 report to restrict positions in these schools to teachers with at least two years of seniority \citep[p.~113, Recommendation~8]{courdescomptes2018}. Along with the Italian rule that bars judges from certain positions until their first professional evaluation described in \Cref{sec: applications - constrained efficient}, these are hard ceilings that set the mass of novices in the targeted positions to zero. The cap we study relaxes them by bounding the share of novices instead.

\paragraph{Equilibrium existence under the right to stay} The cap binds only below $\kappa_0$ (the share of capacity in hard-to-staff
schools occupied by novices in the baseline economy); starting from there, we progressively lower $\kappa$.

In our parametrization, under the right to stay, the cap can be pushed only slightly below its baseline level: from 0.96 in the baseline economy to $\kappa\approx0.90$. Below that, we find no equilibrium.
The cap acts through the bonuses: a year in a hard school earns a novice fewer points than an experienced agent.  Since almost every seat is filled, novices can leave hard schools only if experienced agents take their place. The cap therefore works only if it leads agents to postpone their time in hard schools. The bonuses push in that direction: an agent who expects to spend part of her career in a hard school would rather do so once experienced, when it earns her more points, and spend her novice years in a better school. Under the right to stay, however, these incentives are too weak for the trade to be worth making. Novices have low scores at every school, so each additional point opens schools to them and novices thus value points most. The points gained by postponing service in a hard school, however, would only accrue later, when they are worth little: since the seniority bonus doubles every year, after a few years experienced agents' scores are far above the cutoff almost everywhere, and additional points open nothing more to them. Overall, those who value points cannot respond, and those who could respond do not value points. This mechanism points to a failure of equilibrium existence.

Under the right to stay, the cap thus has little distributional effect (\Cref{fig:rts}(b)).\footnote{In addition, this small effect is largely illusory. Without a cap, every teacher is matched and the staffing floor is slack. At $\kappa\approx0.90$, the floor binds and about 6\% of hard-school seats are left vacant. The novices removed from hard schools thus leave the market, and experienced teachers do not take their place. The cap is thus met by emptying hard schools, whose vacant seats would in practice be filled by substitutes, who are arguably less experienced than novices.} This points to a tension between the right to stay and distributional objectives: as long as seniority points grow fast enough to guarantee that every incumbent can keep her seat, experienced teachers have no incentives to staff hard schools. Because the mechanism rests only on this growth of seniority points, we expect the tension to arise beyond our parametrization.

\paragraph{Relaxing the right to stay} To reduce imbalances further, the right to stay must be abandoned, at least in part. One option is to drop the seniority bonus entirely; a milder option is to keep a flat seniority bonus which still partly protects incumbents while leaving them responsive to the points earned by staffing hard schools.
We explore a range of such relaxations, from a large flat seniority bonus down to no seniority bonus, and illustrate the cost of further inequality reductions in terms of violations of the right to stay. As for the baseline, each economy's allocation is a constrained-efficient pseudo-market equilibrium translated into scores. Across economies, only the seniority bonus changes. We start from an economy with a large flat seniority bonus, at the tightest cap attainable under the right to stay, $\kappa\approx0.90$. We lower $\kappa$ gradually until we no longer find an equilibrium. We then turn to an economy with a smaller seniority bonus, in which agents are more responsive to the points earned in hard schools, and resume lowering $\kappa$ from the cap reached. The procedure ends with the economy without seniority bonus, whose scores are exactly as in \Cref{sec: applications - constrained efficient}. \Cref{app: simu - relax} gives details on the procedure.

\paragraph{Measuring violations of the right to stay} We first report the share of teachers who, in a given year, cannot remain at their current school because their score for it has fallen below the cutoff. Such a failure is costly only if the teacher would have liked to stay, which depends on how staying would have impacted her scores. We therefore also report the share who would have liked to stay in two counterfactuals: staying costs her all her points, or staying costs no points.

\paragraph{Results} When relaxing the right to stay, much tighter values of the novice cap $\kappa$ become attainable. Without any seniority bonus, the lowest cap for which we find an equilibrium (up to a small tolerance; see \Cref{app: simu - relax}) is $\kappa=0.15$, half the population share of novices. Interestingly, in this economy, 10\% of teachers cannot renew their seat in a given year, but only 4.3\% would keep it if staying were free, and 2.6\% if it cost them all their points. Across all the economies we consider, the share of teachers who cannot renew reaches 7.4\% as soon as the right to stay is relaxed, and stays between 7.4\% and 11.9\% as the cap on novices falls from $0.76$ to $0.15$. Panels (c) and (d) of \Cref{fig:rts} show the resulting allocations with a flat seniority bonus (of $0.3$ points every year) and without one. \Cref{tab:regimes} reports the results for every economy. Few teachers leave the market. At the lowest cap, the share who have left by the last year ranges from 1\% in most economies to 4.5\% without any seniority bonus. 
Lower caps are met by changing career patterns through dynamic incentives.

\begin{figure}[htbp]\centering
\includegraphics[width=\textwidth]{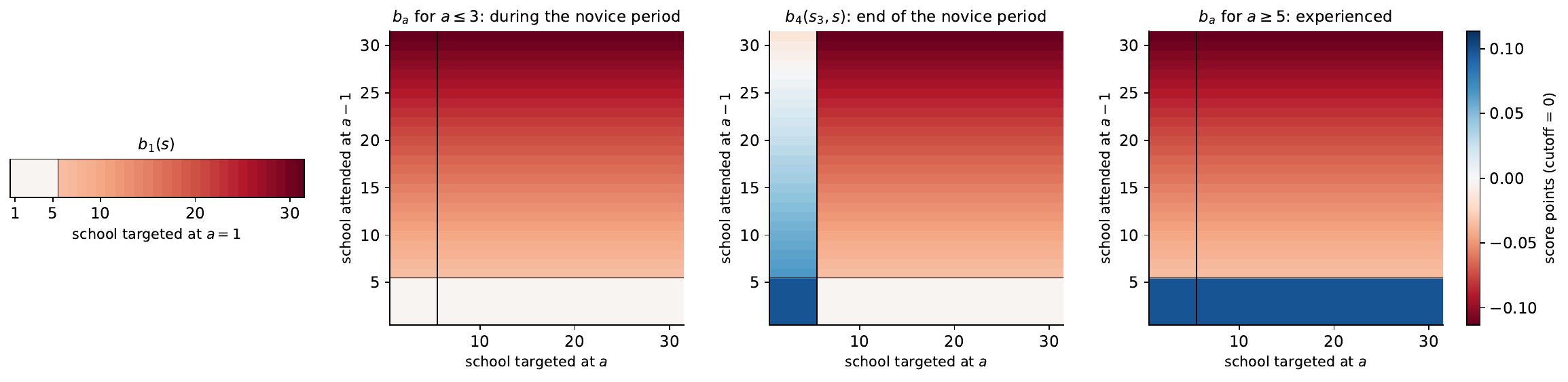}
\caption{Score bonuses without seniority bonus, at the lowest cap ($\kappa=0.15$). Left: initial score term $-P_{1,s}$. Other panels: bonus added to the score for school $s$ (columns) after a matched year in school $y$ (rows), during the novice period ($a\le3$), at its end ($a=4$) and once experienced ($a\ge5$). Schools 1--5 are hard.}
\label{fig:bonus_nogrants}
\end{figure}

For each configuration we consider (i.e., different constraints or different relaxations of the right to stay), our computational method
identifies a score system that implements a constrained-efficient
allocation through repeated DA. \Cref{fig:bonus_nogrants} illustrates
the resulting bonuses in the economy without seniority bonuses. In terms of qualitative properties, we can see that a year in a non-hard school costs points, with more attractive schools
requiring larger deductions. A year in a hard school leaves a novice's point balance almost unchanged but earns an experienced teacher a staffing bonus of
about $0.10$ points. In addition, scores for all hard schools jump when
the novice period ends. These adjustments make service in hard schools
more rewarding once teachers have gained experience. The same pattern holds in every economy, shifted by the seniority bonus, which determines
how attractive staffing hard schools in experienced years is.

Lowering the weight of the seniority bonus in scores changes the shape of careers. Under the right to stay, teachers start in hard schools and progressively move to more and more attractive schools. As the seniority bonus shrinks, a new pattern arises: teachers spend their first years in attractive schools, then staff hard schools for a few years right after their novice period, thus earning points that give them access to attractive schools later in their career. This pattern persists without any seniority bonus, but teachers then also sort by entry score. In particular, teachers who start with low scores have to staff hard schools repeatedly.  \Cref{app: simu - careers} describes these patterns in detail.

\paragraph{Concluding remarks} The main lesson of this exercise is a proof of concept: constrained efficient allocations, and the priority systems that implement them under DA, can be computed at an empirically relevant scale. While the economies we simulate are stylized, these first results suggest that (i) what composition constraints can achieve may depend strongly on the designer's other objectives, such as guaranteeing incumbents the right to stay at their current position, and (ii) desirable allocations can be implemented under DA with additive score bonuses, which are simple to apply yet richer than the point systems typically used in practice.\footnote{In the French inter-academic teacher-transfer system, for
example, bonuses for hard-to-staff schools are provided but do not depend on destination;
see \citet{Combe/Tercieux/Terrier:20}. The score adjustments constructed
here can vary jointly with experience, the current assignment, and
the prospective destination, and the latter is necessary to achieve constrained efficiency under DA.} Whether these patterns carry over depends on the actual economy, which calls for taking the model to data.
\FloatBarrier


\printbibliography

@article{echeniqueConstrainedPseudoMarketEquilibrium2021,
  title = {Constrained {{Pseudo-Market Equilibrium}}},
  author = {Echenique, Federico and Miralles, Antonio and Zhang, Jun},
  year = 2021,
  month = nov,
  journal = {American Economic Review},
  volume = {111},
  number = {11},
  pages = {3699--3732},
  issn = {0002-8282},
  doi = {10.1257/aer.20201769},
  urldate = {2026-02-13},
  langid = {english}
}

@article{keaneSolutionEstimationDiscrete1994,
  title = {The {{Solution}} and {{Estimation}} of {{Discrete Choice Dynamic Programming Models}} by {{Simulation}} and {{Interpolation}}: {{Monte Carlo Evidence}}},
  shorttitle = {The {{Solution}} and {{Estimation}} of {{Discrete Choice Dynamic Programming Models}} by {{Simulation}} and {{Interpolation}}},
  author = {Keane, Michael P. and Wolpin, Kenneth I.},
  year = 1994,
  journal = {The Review of Economics and Statistics},
  volume = {76},
  number = {4},
  eprint = {2109768},
  eprinttype = {jstor},
  pages = {648--672},
  publisher = {The MIT Press},
  issn = {0034-6535},
  doi = {10.2307/2109768},
  urldate = {2026-06-20}
}

@book{stanley:11,
  author    = {Stanley, Richard P.},
  title     = {Enumerative Combinatorics},
  volume    = {1},
  edition   = {2},
  publisher = {Cambridge University Press},
  year      = {2011}
}

@article{Artemov/Che/He:23,
  title={Stable matching with mistaken agents},
  author={Artemov, Georgy and Che, Yeon-Koo and He, YingHua},
  journal={Journal of Political Economy Microeconomics},
  volume={1},
  number={2},
  pages={270--320},
  year={2023},
  publisher={The University of Chicago Press Chicago, IL}
}

@article{carmona2022approximation,
  title={Approximation and characterization of Nash equilibria of large games},
  author={Carmona, Guilherme and Podczeck, Konrad},
  journal={Economic Theory},
  volume={73},
  number={2},
  pages={679--694},
  year={2022},
  publisher={Springer}
}

@article{Elacqua/Rosa:25,
  author  = {Elacqua, Gregory and Rosa, Leonardo},
  title   = {Teacher Transfers and the Disruption of Teacher Staffing in the City of S{\~a}o Paulo},
  journal = {International Journal of Educational Development},
  year    = {2025},
  volume  = {117},
  pages   = {103353},
  doi     = {10.1016/j.ijedudev.2025.103353}
}

@article{Davis/Greenberg/Jones:26,
  author  = {Davis, Jonathan M. V. and Greenberg, Kyle and Jones, Damon},
  title   = {An Experimental Evaluation of Deferred Acceptance: Evidence From Over 100 Army Officer Labor Markets},
  journal = {Econometrica},
  year    = {2026},
  volume  = {94},
  number  = {2},
  pages   = {641--662},
  doi     = {10.3982/ECTA22160}
}

@misc{MEB:26,
  author       = {{Republic of T{\"u}rkiye Ministry of National Education}},
  title        = {Announcement of the 2026 Interprovincial Voluntary Teacher-Transfer Process},
  year         = {2026},
  howpublished = {Ministry announcement, May 11, 2026},
  note         = {Teachers could rank up to 40 schools; assignments were based on preferences, vacancies, and service points}
}

@misc{SpainTeacherTransfers:10,
  author       = {{Government of Spain}},
  title        = {Royal Decree 1364/2010 Regulating Nationwide Transfer Competitions for Public-School Teachers},
  year         = {2010},
  howpublished = {Bolet{\'i}n Oficial del Estado},
}

@misc{NSWTransferSystem:26,
  author       = {{New South Wales Department of Education}},
  title        = {Transfer System: Appendix 2 of the Staffing Procedure for the Teaching Service in NSW Public Schools},
  year         = {2026},
  howpublished = {Departmental policy webpage},
}

@misc{NSWRuralBenefits:26,
  author       = {{New South Wales Department of Education}},
  title        = {Benefits and Incentives for Teaching in Rural and Remote Schools},
  year         = {2026},
  howpublished = {Teach.NSW webpage},
}

@misc{MEBRegulation:26,
  author       = {{Republic of T{\"u}rkiye Ministry of National Education}},
  title        = {Regulation on the Appointment and Transfer of Teachers Affiliated with the Ministry of National Education},
  year         = {2026},
  howpublished = {Official regulation announced January 9, 2026},
}

@article{Combe/Tercieux/Terrier:20,
  title={The design of teacher assignment: Theory and evidence},
  author={Combe, Julien and Tercieux, Olivier and Terrier, Camille},
  journal={The Review of Economic Studies},
  volume={89},
  number={6},
  pages={3154--3222},
  year={2022},
  publisher={Oxford University Press}
}

@unpublished{Sidibe:21,
  author = {Modibo Sidibe and Bocar Ba and Patrick Bayer and Nayoung Rim and Roman Rivera},
  title = {Police Officer Assignment and Neighborhood Crime},
  year = {2021},
  note = {Working Paper}
}

@techreport{thakur:20,
  author      = {Thakur, Ashutosh},
  title       = {Matching in the Civil Service:
                 A Market Design Approach to Public Administration and Development},
  institution = {University of Bonn and University of Cologne},
  type        = {ECONtribute Discussion Paper},
  number      = {087},
  year        = {2021},
  url         = {https://www.econtribute.de/RePEc/ajk/ajkdps/ECONtribute_087_2021.pdf}
}

@unpublished{cox/etal:21,
  author = {Cox, Natalie and Fonseca, Ricardo and Pakzad-Hurson, Bobak and Pecenco, Matthew},
  title  = {Peer Preferences in Centralized School Choice Markets: Theory and Evidence},
  year   = {2025},
  note   = {Working paper}
}

@article{sun2006exact,
  author  = {Sun, Yeneng},
  title   = {The Exact Law of Large Numbers via Fubini Extension
             and Characterization of Insurable Risks},
  journal = {Journal of Economic Theory},
  volume  = {126},
  number  = {1},
  pages   = {31--69},
  month   = jan,
  year    = {2006},
  doi     = {10.1016/j.jet.2004.10.005}
}

@article{abdulkadiroglu/che/yasuda11,
  title     = {Resolving Conflicting Preferences in School Choice: The {Boston Mechanism} Reconsidered},
  author    = {Abdulkadiro{\u{g}}lu, Atila and Che, Yeon-Koo and Yasuda, Yosuke},
  journal   = {American Economic Review},
  volume    = {101},
  number    = {1},
  pages     = {399--410},
  year      = {2011},
  month     = {February},
  doi       = {10.1257/aer.101.1.399}
}

@unpublished{hahm_park_2024,
  author = {Hahm, Dong Woo and Park, Minseon},
  title  = {A Dynamic Framework of School Choice:
            Effects of Middle Schools on High School Choice},
  note   = {Working paper, November 2024; available at SSRN 3996418},
  year   = {2024},
  doi    = {10.2139/ssrn.3996418},
  url    = {https://ssrn.com/abstract=3996418}
}

@article{Hanushek/Kain/Rivkin2004,
	Author = {Eric A. Hanushek and John F. Kain and Steven G. Rivkin},
	Journal = {The Journal of Human Resources},
	Number = {2},
	Pages = {326--354},
	Title = {Why Public Schools Lose Teachers},
	Volume = {39},
	Year = {2004}}

@article{Jackson2009,
	Author = {Kirabo C. Jackson},
	Journal = {Journal of Labor Economics},
	Number = {2},
	Pages = {213--256},
	Title = {Student Demographics, Teacher Sorting, and Teacher Quality: Evidence from the End of School Desegregation},
	Volume = {27},
	Year = {2009}}

@unpublished{Bobba_2021,
	author = {Matteo Bobba and Tim Ederer and Gianmarco Leon-Ciliotta and Christopher Neilson and Marco G. Nieddu},
	title = {Teacher Compensation and Structural Inequality:
	Evidence from Centralized Teacher School Choice in Peru},
	note = {Working Paper},
	year = {2021}
}

@article{azevedo/leshno:16,
	Author = {Azevedo, Eduardo M. and Leshno, Jacob D},
	Journal = {Journal of Political Economy},
	Number = {5},
	Pages = {1235--1268},
	Publisher = {University of Chicago Press Chicago, IL},
	Title = {A supply and demand framework for two-sided matching markets},
	Volume = {124},
	Year = {2016}}

@techreport{Che/Hahm/He23,
  author       = {Yeon-Koo Che and Dong Woo Hahm and YingHua He},
  title        = {Leveraging Uncertainties to Infer Preferences: Robust Analysis of School Choice},
  institution  = {SSRN Electronic Journal},
  year         = {2023},
  month        = {September},
  note         = {Available at SSRN: \url{https://ssrn.com/abstract=4580093}}
}

@article{ashlagi_shi_2016,
  author  = {Ashlagi, Itai and Shi, Peng},
  title   = {Optimal Allocation Without Money: An Engineering Approach},
  journal = {Management Science},
  year    = {2016},
  volume  = {62},
  number  = {4},
  pages   = {1078--1097},
  doi     = {10.1287/mnsc.2015.2162}
}

@article{miralles/pycia:21,
  author  = {Miralles, Antonio and Pycia, Marek},
  title   = {Foundations of Pseudomarkets: {Walrasian} Equilibria for Discrete Resources},
  journal = {Journal of Economic Theory},
  year    = {2021},
  volume  = {196},
  eid     = {105303},
  doi     = {10.1016/j.jet.2021.105303}
}

@article{pereyra:13,
  author  = {Pereyra, Juan Sebasti{\'a}n},
  title   = {A Dynamic School Choice Model},
  journal = {Games and Economic Behavior},
  year    = {2013},
  volume  = {80},
  pages   = {100--114},
  doi     = {10.1016/j.geb.2013.02.011}
}

@techreport{Combe/etal:25,
  author      = {Combe, Julien and Dur, Umut and
                 Tercieux, Olivier and Terrier, Camille and
                 {\"U}nver, M. Utku},
  title       = {Market Design for Distributional Objectives
                 in {(Re)assignment}: An Application to Improve
                 the Distribution of Teachers in Schools},
  year        = {2025},
  institution = {Centre for Economic Policy Research},
  type        = {CEPR Discussion Paper},
  number      = {19893},
  url         = {https://cepr.org/publications/dp19893}
}

@manual{sfusd:19,
  author = {{San Francisco Unified School District}},
  title  = {Enrollment Guide 2019--2020},
  year   = {2019},
  url    = {https://www.sfusd.edu/sites/default/files/2019-01/2019-20_enrollment_guide_ENG_FINAL_web.pdf}
}

@article{hoeffding:63,
  author  = {Hoeffding, Wassily},
  title   = {Probability Inequalities for Sums of Bounded Random Variables},
  journal = {Journal of the American Statistical Association},
  year    = {1963},
  volume  = {58},
  number  = {301},
  pages   = {13--30},
  doi     = {10.1080/01621459.1963.10500830}
}

@incollection{mcdiarmid:89,
  author    = {McDiarmid, Colin},
  title     = {On the Method of Bounded Differences},
  booktitle = {Surveys in Combinatorics, 1989},
  editor    = {Siemons, J.},
  year      = {1989},
  publisher = {Cambridge University Press},
  pages     = {148--188},
  doi       = {10.1017/CBO9781107359949.008}
}

@book{boucheron/lugosi/massart:13,
  author    = {Boucheron, St{\'e}phane and Lugosi, G{\'a}bor and Massart, Pascal},
  title     = {Concentration Inequalities: A Nonasymptotic Theory of Independence},
  publisher = {Oxford University Press},
  year      = {2013},
  doi       = {10.1093/acprof:oso/9780199535255.001.0001}
}

@article{feuillet/prouteau:20,
  author  = {Feuillet, Pascaline and Prouteau, Danielle},
  title   = {De l'entr{\'e}e {\`a} la sortie de l'{\'E}ducation
             nationale : Focus sur les diff{\'e}rentes transitions
             professionnelles v{\'e}cues par les enseignants},
  journal = {{\'E}ducation \& formations},
  number  = {101},
  pages   = {99--124},
  year    = {2020}
}

@article{Combe/Nora/Tercieux:25,
  author  = {Combe, Julien and Nora, Vladyslav and Tercieux, Olivier},
  title   = {Dynamic Assignment Without Money: Optimality of Spot Mechanisms},
  journal = {Theoretical Economics},
  year    = {2025},
  volume  = {20},
  number  = {1},
  pages   = {255--301},
  doi     = {10.3982/TE5419}
}

@unpublished{ederer:26,
  author = {Ederer, Tim},
  title  = {An Empirical Model of Dynamic Two-Sided Matching: Application to the Teacher Labor Market},
  note   = {Working paper},
  year   = {2026}
}

@techreport{corblet/etal:25,
  author      = {Corblet, Pauline and Fox, Jeremy T. and Galichon, Alfred},
  title       = {Repeated Matching Games: An Empirical Framework},
  institution = {National Bureau of Economic Research},
  type        = {NBER Working Paper},
  number      = {34352},
  year        = {2025},
  doi         = {10.3386/w34352}
}

@article{bergemann/valimaki:19,
  author  = {Bergemann, Dirk and V{\"a}lim{\"a}ki, Juuso},
  title   = {Dynamic Mechanism Design: An Introduction},
  journal = {Journal of Economic Literature},
  year    = {2019},
  volume  = {57},
  number  = {2},
  pages   = {235--274},
  doi     = {10.1257/jel.20180892}
}

@unpublished{nicolo/etal:24,
  author = {Nicol{\`o}, Antonio and Salmaso, Pietro and Saulle, Riccardo D.},
  title  = {Dynamic One-Sided Matching},
  note   = {Working paper},
  year   = {2024}
}

@article{doval:22,
  author  = {Doval, Laura},
  title   = {Dynamically Stable Matching},
  journal = {Theoretical Economics},
  year    = {2022},
  volume  = {17},
  pages   = {687--724},
  doi     = {10.3982/TE4187}
}

@incollection{doval:25,
  author    = {Doval, Laura},
  title     = {Dynamic Matching},
  booktitle = {Handbook of the Economics of Matching},
  editor    = {Che, Yeon-Koo and Chiappori, Pierre-Andr{\'e} and Salani{\'e}, Bernard},
  volume    = {2},
  chapter   = {6},
  pages     = {489--577},
  publisher = {Elsevier},
  year      = {2025},
  doi       = {10.1016/bs.hesmat.2025.10.006}
}

@article{Shi22,
  author       = {Shi, Peng},
  title        = {Optimal Priority-Based Allocation Mechanisms},
  journal      = {Management Science},
  volume       = {68},
  number       = {1},
  pages        = {171--188},
  year         = {2022},
  month        = {January},
  doi          = {10.1287/mnsc.2020.3925},
}

@article{kamada/kojima:15,
  author  = {Kamada, Yuichiro and Kojima, Fuhito},
  title   = {Efficient Matching under Distributional Constraints:
             Theory and Applications},
  journal = {American Economic Review},
  volume  = {105},
  number  = {1},
  pages   = {67--99},
  month   = jan,
  year    = {2015},
  doi     = {10.1257/aer.20101552}
}

@article{Suzuki2017,
	Author = {Suzuki, Takamasa and Tamura, Akihisa and Yokoo, Makoto},
	 journal= {Proceedings of the 17th International Conference on Autonomous Agents and Multiagent Systems},
	Volume={July 10-15, Stockholm, Sweden},
	Title = {Efficient allocation mechanism with endowments and distributional constraints},
	Year = {2018}}

@article{hafalir2024efficient,
  author  = {Hafalir, Isa E. and Kojima, Fuhito and Yenmez, M. Bumin},
  title   = {Market Design with Distributional Objectives:
             Efficiency, Incentives, and Property Rights},
  journal = {Journal of Economic Theory},
  volume  = {230},
  pages   = {106099},
  month   = dec,
  year    = {2025},
  doi     = {10.1016/j.jet.2025.106099}
}

@article{guillen/kesten:12,
  title={Matching Markets with Mixed Ownership: The Case for a Real-life Assignment Mechanism},
  author={Guillen, Pablo and Kesten, Onur},
  journal={International Economic Review},
  volume={53},
  number={3},
  pages={1027--1046},
  year={2012},
  publisher={Wiley Online Library}
}

@article{rockoff2004,
  author  = {Rockoff, Jonah E.},
  title   = {The Impact of Individual Teachers on Student Achievement: Evidence from Panel Data},
  journal = {American Economic Review},
  volume  = {94},
  number  = {2},
  pages   = {247--252},
  year    = {2004}
}

@article{papay2015,
  author  = {Papay, John P. and Kraft, Matthew A.},
  title   = {Productivity Returns to Experience in the Teacher Labor Market: Methodological Challenges and New Evidence on Long-Term Career Improvement},
  journal = {Journal of Public Economics},
  volume  = {130},
  pages   = {105--119},
  year    = {2015}
}

@article{bates2025,
  author  = {Bates, Michael and Dinerstein, Michael and Johnston, Andrew C. and Sorkin, Isaac},
  title   = {Teacher Labor Market Policy and the Theory of the Second Best},
  journal = {Quarterly Journal of Economics},
  volume  = {140},
  number  = {2},
  pages   = {1417--1469},
  year    = {2025},
  doi     = {10.1093/qje/qjae042}
}

@book{train2009, author={Train, Kenneth E.}, title={Discrete Choice Methods with Simulation}, edition={2}, publisher={Cambridge University Press}, year={2009}}

@book{judd1998, author={Judd, Kenneth L.}, title={Numerical Methods in Economics}, publisher={MIT Press}, year={1998}}

@article{anderson1965, author={Anderson, Donald G.}, title={Iterative Procedures for Nonlinear Integral Equations}, journal={Journal of the ACM}, volume={12}, number={4}, pages={547--560}, year={1965}}

@article{walker2011, author={Walker, Homer F. and Ni, Peng}, title={Anderson Acceleration for Fixed-Point Iterations}, journal={SIAM Journal on Numerical Analysis}, volume={49}, number={4}, pages={1715--1735}, year={2011}}

@article{broyden1965, author={Broyden, C. G.}, title={A Class of Methods for Solving Nonlinear Simultaneous Equations}, journal={Mathematics of Computation}, volume={19}, number={92}, pages={577--593}, year={1965}}

@techreport{hilary2013,
  author      = {Hilary, Sol{\`e}ne and Louvet, Alexandra},
  title       = {La mobilit{\'e} g{\'e}ographique des enseignants du second degr{\'e} public},
  institution = {Minist{\`e}re de l'{\'E}ducation nationale, DEPP},
  type        = {Note d'Information},
  number      = {13.18},
  month       = sep,
  year        = {2013},
  url         = {https://www.education.gouv.fr/depp/la-mobilite-geographique-des-enseignants-du-second-degre-public-12698}
}

@techreport{courdescomptes2018,
  author      = {{Cour des comptes}},
  title       = {L'{\'e}ducation prioritaire},
  type        = {Rapport public th{\'e}matique, {\'e}valuation d'une politique publique},
  institution = {Cour des comptes},
  address     = {Paris},
  month       = oct,
  year        = {2018},
  url         = {https://www.ccomptes.fr/fr/publications/leducation-prioritaire}
}

@misc{spain2010,
  author       = {{Gobierno de Espa{\~n}a}},
  title        = {Real Decreto 1364/2010, de 29 de octubre, por el que se regula el concurso de traslados de {\'a}mbito estatal entre personal funcionario de los cuerpos docentes},
  howpublished = {Bolet{\'\i}n Oficial del Estado, n.~263, 30 October 2010, BOE-A-2010-16551, arts.~11--12},
  year         = {2010},
  url          = {https://www.boe.es/eli/es/rd/2010/10/29/1364}
}

@misc{italyconst107,
  author       = {{Repubblica Italiana}},
  title        = {Costituzione della Repubblica Italiana, art.~107},
  year         = {1947},
  url          = {https://www.senato.it/istituzione/la-costituzione/parte-ii/titolo-iv/sezione-i/articolo-107}
}

\vspace{.5cm}
\hrule
\vspace{.5cm}

\crefalias{section}{appendix}
\crefalias{subsection}{appendix}
\appendix
\renewcommand{\thesection}{\Alph{section}}
\renewcommand{\thesubsection}{\Alph{section}.\arabic{subsection}}
\renewcommand{\thetable}{\Alph{section}.\arabic{table}}
\renewcommand{\thefigure}{\Alph{section}.\arabic{figure}}
\setcounter{table}{0}
\setcounter{figure}{0}

\titleformat{\section}{\centering\scshape\large}{Appendix \thesection}{0.7em}{}

\section{Distributional Implications of the Maintained Assumptions}\label{app:distributional-implications}

    Let $\lambda_{\Theta}$ denote Lebesgue measure on $\Theta$.
    For any cutoff path $\mathbf{P}$, define the dynamic indifference set
    \begin{equation*}
        \mathcal{I}_{t,a}(\mathbf{P}) := \left\{ \theta=(r,u)\in\Theta: \left| %
        \argmax_{s\in\mathcal{F}_t(r;\mathbf{P})} W_{t,a}^{s}(\theta\mid\mathbf{P})
        \right|>1 \right\},
    \end{equation*}
    and the corresponding exceptional set
    \begin{equation*}
        \mathcal{B}_{t,a}(\mathbf{P}) := \bigcup_{j\in\mathcal{S}}
        \{\theta=(r,u):r^{j}=P_t^{j}\} \ \cup\ \mathcal{I}_{t,a}(\mathbf{P}).
    \end{equation*}
    
    \begin{lemma}[Distributional richness and null boundaries]
        \label{lem:regularity-implications} Suppose that \Cref{ass:regularity-full-support,ass:generic-no-indifference} hold.
        Let $(\eta _{t,a})_{t,a}$ be any family of age-specific distributions
        generated from $p$ and the initial condition by measurable probability kernel%
        \footnote{%
        A pre-matching $\mu =(\mu _{t,a})_{t,a}$---and hence, in particular, any matching---is identified with the degenerate kernels
        \begin{equation*}
            \pi _{t,a}(\cdot \mid \theta )=\delta _{\mu _{t,a}(\theta )}.
        \end{equation*}%
        We state the lemma for general probability kernels because mixed reporting strategies may induce randomized assignments conditional on type.
        The formulation therefore covers both the deterministic assignments generated by cutoff paths and the randomized assignments generated by mixed strategies.}
        \begin{equation*}
            \pi _{t,a}(\cdot \mid \theta )\in \Delta (\mathcal{S}_{0})\text{ for each }%
            t\ \text{and }a.
        \end{equation*}
    
        Then: 
        \begin{enumerate}
            \item[(i)] Every $\eta_{t,a}$ is absolutely continuous with respect to $%
            \lambda_{\Theta}$ and has full support on $\Theta$.
    
            \item[(ii)] For every school $j\in \mathcal{S}$ and $x\in [-1,1]$,
            \begin{equation*}
                \eta _{t,a}\bigl(\{\theta =(r,u):r^{j}=x\}\bigr)=0.
        \end{equation*}%
            Moreover, for every cutoff path $\mathbf{P}$,
            \begin{equation*}
                \eta _{t,a}\bigl(\mathcal{I}_{t,a}(\mathbf{P})\bigr)=0,\qquad \eta _{t,a}%
                \bigl(\mathcal{B}_{t,a}(\mathbf{P})\bigr)=0.
        \end{equation*}
    
            \item[(iii)] For every $a<A$, current type $\theta \in \Theta $, assignment $%
            s\in \mathcal{S}_{0}$, cutoff path $\mathbf{P}$, and date $t$,
            \begin{equation*}
                Q_{a}\bigl(\mathcal{B}_{t+1,a+1}(\mathbf{P})\mid \theta ,s\bigr)=0.
            \end{equation*}
        \end{enumerate}
    \end{lemma}
    
    \begin{proof}
        The age-one distribution is $p$, and the distributions of cohorts already present at date zero satisfy part~(i) by \Cref{ass:regularity-full-support}.
        Suppose that a current distribution $\eta$ is followed by a measurable assignment kernel $\pi(\cdot\mid\theta)\in\Delta(\mathcal S_0)$.
        The next-age distribution is
        \begin{equation*}
            \eta'(X)
            =
            \int_{\Theta}
            \sum_{s\in\mathcal S_0}
            Q_a(X\mid\theta,s)\,\pi(s\mid\theta)\,\eta(d\theta).
        \end{equation*}
        If $N$ is $\lambda_{\Theta}$-null, absolute continuity of every conditional transition law gives $Q_a(N\mid\theta,s)=0$ for every $\theta$ and $s$, and hence $\eta'(N)=0$.
        If $O\subseteq\Theta$ is nonempty and open, full support gives $Q_a(O\mid\theta,s)>0$ for every $\theta$ and $s$.
        The integrand above is therefore strictly positive for every $\theta$, so $\eta'(O)>0$.
        Part~(i) follows recursively.
    
        For part~(ii), every score boundary $\{\theta:r^{j}=x\}$ is a $\lambda_{\Theta}$-null hyperplane, while $\mathcal I_{t,a}(\mathbf P)$ is $\lambda_{\Theta}$-null by \Cref{ass:generic-no-indifference}.
        Part~(i) therefore implies the stated null-set properties, and the same is true of their finite union $\mathcal B_{t,a}(\mathbf P)$.
        Part~(iii) follows because every conditional transition law is absolutely continuous with respect to $\lambda_{\Theta}$.
    \end{proof}
    
    The proofs below use only the null-set conclusions in parts~(ii)--(iii), except for the selector-independent characterization, which additionally uses the full-support conclusion in part~(i).
    Thus, these reduced-form properties may be imposed directly in place of the stronger \Cref{ass:regularity-full-support,ass:generic-no-indifference}; in particular, singular transition laws are admissible for virtually all our results.

\section{Proofs for \Cref{sec:positive-analysis}}\label{app:proofs-positive-analysis}

    \subsection{Stable Cutoff Selectors and the General Reporting Game}\label{app:general-stable-selectors}
    
        The main text focuses on the agent-proposing DA mechanism.
        We now formulate the reporting game for an arbitrary stable mechanism, allowing the static market at a given date to have several market-clearing cutoff vectors.
        Recall that $\mathcal{C}(\widehat D)$ denotes the set of static market-clearing cutoffs associated with a reported-demand function $\widehat D$. A \emph{stable cutoff selector} is a map $\Phi$ defined on the relevant class of reported-demand functions such that
        \begin{equation*}
            \Phi(\widehat D)\in\mathcal{C}(\widehat D) \qquad\text{for every }\widehat D%
            \text{ in its domain}.
        \end{equation*}
        The agent-proposing DA rule used in the main text is the smallest stable selector,
        \begin{equation*}
            \Phi^-(\widehat D):=\min\mathcal{C}(\widehat D) =\mathrm{DA}(\widehat D).
        \end{equation*}
        Other stable mechanisms correspond to other selections from the same complete lattice.
    
        Fix an initial condition and a sequence of stable cutoff selectors $%
        \boldsymbol{\Phi }=(\Phi _{t})_{t\in \mathbb{N}_{0}}$. Given a reporting
        strategy profile $\sigma $, set $\eta _{t,1}^{\sigma }=p$ for every $t$ and define recursively
        \begin{align*}
            \widehat{D}_{t}^{\sigma }(\cdot )& :=\widehat{D}(\cdot \mid \sigma _{t},\eta
            _{t}^{\sigma }), \\
            P_{t}^{\sigma }& :=\Phi _{t}\bigl(\widehat{D}_{t}^{\sigma }\bigr),
        \end{align*}%
        with the remaining age-specific distributions generated by
        \begin{equation*}
            \eta _{t+1,a+1}^{\sigma }(X)=\int_{\Theta }\int_{\mathcal{L}}Q_{a}\!\left(
            X\mid \theta ,\widehat{d}(P_{t}^{\sigma }\mid r,\ell )\right) \sigma
            _{t,a}(d\ell \mid \theta )\,\eta _{t,a}^{\sigma }(d\theta ).
        \end{equation*}
    
        The notions of equilibrium and stationary equilibrium introduced here are
        the natural counterparts of \Cref{def:stable-mechanism-equilibrium,def:stationary-stable-mechanism-equilibrium} in the main text. 
        We restate them here to make the appendix self-contained.
    
        \begin{definition}[Equilibrium under a stable cutoff selector]
            \label{def:appendix-stable-selector-equilibrium} A reporting strategy
            profile $\sigma$ is an equilibrium of the game induced by $\boldsymbol{\Phi}$ if, for every date $t$, age $a$, and type $\theta=(r,u)$,
            \begin{equation*}
                \widehat d(P_t^\sigma\mid r,\ell) \in\argmax_{s\in\mathcal{F}_t(r;\mathbf{P}%
                ^\sigma)} W_{t,a}^s(\theta\mid\mathbf{P}^\sigma) \quad\text{for }%
                \sigma_{t,a}(\cdot\mid\theta)\text{-almost every }\ell.
            \end{equation*}
        \end{definition}
    
        \begin{definition}[Stationary equilibrium under a stable cutoff selector]
            \label{def:appendix-stationary-selector-equilibrium} Fix a time-invariant
            stable cutoff selector $\Phi$. A time-invariant reporting strategy $%
            \sigma=(\sigma_a)_{a\in\mathcal{A}}$ is a stationary equilibrium of the game
            induced by $\Phi$ if there exist initial age-specific type distributions $%
            (\eta_{0,a})_{a=2}^A$ such that:
    
            \begin{enumerate}
                \item when $\sigma_a$ is used at every date, the induced cutoff path and
                age-specific type distributions are time invariant; and
    
                \item the resulting strategy profile is an equilibrium under these initial
                distributions in the sense of \Cref{def:appendix-stable-selector-equilibrium}.
            \end{enumerate}
        \end{definition}
    
    \subsection{Equilibrium Characterization}
    
        For the next proposition and its corollary, and to make clear that we do not need the whole strength of \Cref{ass:regularity-full-support,ass:generic-no-indifference}, we simply assume that part (ii) of \Cref{lem:regularity-implications} holds.
    
        \begin{proposition}[Equilibrium and market-clearing cutoff paths under
            stable selectors]
            \label{prop:appendix-general-equilibrium-characterization} Fix an initial
            condition.
    
            \begin{enumerate}
                \item[(i)] For any sequence of stable cutoff selectors $\boldsymbol{\Phi}$,
                every equilibrium-induced cutoff path is market clearing.
    
                \item[(ii)] Every market-clearing cutoff path can be induced by an
                equilibrium under some sequence of stable cutoff selectors.
            \end{enumerate}
        \end{proposition}
    
        \begin{proof}
    
            For part~(i), let $\sigma$ be an equilibrium under $\boldsymbol\Phi$.
            By \Cref{def:appendix-stable-selector-equilibrium}, every report used by an agent induces a dynamically optimal feasible assignment under the cutoff path $\mathbf P^\sigma$.
            By part~(ii) of \Cref{lem:regularity-implications}, this assignment is unique for $\eta_{t,a}^\sigma$-almost every type.
            Consequently,
            \[
            \widehat d(P_t^\sigma\mid r,\ell)
            = d_{t,a}(\theta\mid\mathbf P^\sigma)
            \]
            for $\eta_{t,a}^\sigma$-almost every $\theta$ and every report $\ell$ used with positive probability.
    
            A simple induction argument on dates shows that
            \begin{equation*}
                \eta_{t,a}^\sigma
                =\eta_{t,a}^{\mathbf P^\sigma}
                \qquad\text{for every }t\text{ and }a.
            \end{equation*}
            Indeed, at date zero, the two systems have the same initial distributions, and the distribution of age-one agents is $p$ at every date.
            Suppose the distributions coincide at date $t$.
            Under this common distribution, the preceding equality shows that the equilibrium assignment coincides almost everywhere with $d_{t,a}(\cdot\mid\mathbf P^\sigma)$.
            Substituting the same assignment rule into the two laws of motion yields
            \begin{equation*}
                \eta_{t+1,a+1}^\sigma
                =\eta_{t+1,a+1}^{\mathbf P^\sigma}
                \qquad\text{for every }a<A,
            \end{equation*}
            which completes the induction.
    
            Reported and dynamic aggregate demand therefore coincide at the selected cutoff:
            \begin{equation*}
                \bigl(\widehat D_t^\sigma\bigr)^s(P_t^\sigma)
                =D_t^s(\mathbf P^\sigma)
                \qquad\text{for every school }s.
            \end{equation*}
            Because $P_t^\sigma=\Phi_t(\widehat D_t^\sigma)$ belongs to $\mathcal C(\widehat D_t^\sigma)$, it clears reported demand.
            Hence
            \begin{equation*}
                D_t^s(\mathbf P^\sigma)\leq q^s,
                \qquad
                D_t^s(\mathbf P^\sigma)=q^s
                \quad\text{whenever }(P_t^\sigma)^s>0.
            \end{equation*}
            Thus $\mathbf P^\sigma$ is a market-clearing cutoff path.
    
            For part~(ii), let $\mathbf P$ be a market-clearing cutoff path.
            For each $t$, $a$, and $\theta$, choose a report $\ell_{t,a}^{\mathbf P}(\theta)$ that ranks assignments according to the choice-specific values $W_{t,a}^s(\theta\mid\mathbf P)$, resolving ties with a fixed ordering of $\mathcal S_0$.
            By part~(ii) of \Cref{lem:regularity-implications},
            \begin{equation*}
                \widehat d\bigl(P_t\mid r,\ell_{t,a}^{\mathbf P}(\theta)\bigr)
                =d_{t,a}(\theta\mid\mathbf P)
            \end{equation*}
            for $\eta_{t,a}^{\mathbf P}$-almost every type.
            Let $\sigma_{t,a}^{\mathbf P}(\cdot\mid\theta)$ be degenerate at $\ell_{t,a}^{\mathbf P}(\theta)$ and define
            \begin{equation*}
                \widehat D_t^{\mathbf P}(\cdot)
                :=\widehat D\bigl(\cdot\mid\sigma_t^{\mathbf P},
                \eta_t^{\mathbf P}\bigr).
            \end{equation*}
            At $P_t$, reported demand coincides with dynamic demand:
            \begin{equation*}
                \bigl(\widehat D_t^{\mathbf P}\bigr)^s(P_t)
                =D_t^s(\mathbf P)
                \qquad\text{for every }s.
            \end{equation*}
            Since $\mathbf P$ is market clearing, $P_t\in\mathcal C(\widehat D_t^{\mathbf P})$.
            For each date $t$, choose a stable cutoff selector $\Phi_t$ satisfying
            \begin{equation*}
                \Phi_t\bigl(\widehat D_t^{\mathbf P}\bigr)=P_t.
            \end{equation*}
            An induction on dates then shows that $\sigma^{\mathbf P}$ generates the distributions $\eta_t^{\mathbf P}$, the cutoff path $\mathbf P$, and the assignments $d_{t,a}(\cdot\mid\mathbf P)$.
            Because its reports rank current assignments by their dynamic choice-specific values, $\sigma^{\mathbf P}$ is an equilibrium under $\boldsymbol\Phi$ and induces $\mathbf P$.
        \end{proof}
    
        \begin{corollary}[Stationary equilibrium characterization under stable
            selectors]
            \label{cor:appendix-general-stationary-characterization} A vector $P$ is a
            stationary market-clearing cutoff vector if and only if it is induced by a stationary equilibrium under some time-invariant stable cutoff selector.
        \end{corollary}
    
        \begin{proof}
            Apply \Cref{prop:appendix-general-equilibrium-characterization} to the constant cutoff path.
            If $P$ is stationary market clearing, the dynamic rankings, reported-demand function, and age-specific distributions are the same at every date, so the same selector can be chosen to select $P$ in every period.
            The reports constructed in part~(ii) rank assignments by their stationary dynamic choice-specific values, so the resulting stationary equilibrium is truthful.
            The converse follows from part~(i) of the proposition.
        \end{proof}
    
    \subsection{Selector-independent Characterization}

    
        The preceding result allows the selector to depend on the market-clearing path to be implemented.
        The next result shows that, under the maintained richness conditions, this dependence disappears.
    
        \begin{proposition}[Selector independence]
            \label{prop:appendix-selector-independent-characterization} Suppose that
            \Cref{ass:regularity-full-support,ass:generic-no-indifference} hold. Fix any sequence of stable cutoff selectors
            \begin{equation*}
                \boldsymbol{\Phi}=(\Phi_t)_{t\in\mathbb{N}_0}.
            \end{equation*}
            The cutoff paths induced by equilibria under $\boldsymbol{\Phi}$ are exactly the market-clearing cutoff paths.
        \end{proposition}
    
        \begin{proof}
            By part~(i) of \Cref%
            {prop:appendix-general-equilibrium-characterization}, every cutoff path
            induced by an equilibrium under $\boldsymbol\Phi$ is market clearing.
    
            Conversely, let $\mathbf P$ be a market-clearing cutoff path and construct the pure reporting strategy $\sigma^{\mathbf P}$ as in the proof of \Cref{prop:appendix-general-equilibrium-characterization}.
            Let
            \begin{equation*}
                \widehat D_t^{\mathbf P}(\cdot)
                :=\widehat D\bigl(\cdot\mid\sigma_t^{\mathbf P},
                \eta_t^{\mathbf P}\bigr)
            \end{equation*}
            be the corresponding reported-demand function.
            We show that $\widehat D_t^{\mathbf P}$ has a unique static market-clearing cutoff.
    
            Part~(i) of \Cref{lem:regularity-implications} implies that $\eta_{t,a}^{\mathbf P}$ has full support on $\Theta$ for every $t$ and $a$.
            In particular,
            \begin{equation*}
                \operatorname{supp}\eta_{t,A}^{\mathbf P}=\Theta.
            \end{equation*}
            At age $A$, choice-specific values coincide with flow payoffs:
            \begin{equation*}
                W_{t,A}^s(\theta\mid\mathbf P)=u^s.
            \end{equation*}
            For every school $s\in\mathcal S$, let
            \begin{equation*}
                \mathcal U_s^{\mathrm{top}}
                :=\left\{u\in[0,1]^S:
                u^s>u^j\ \text{for every }j\neq s,
                \ \text{and }u^s>0\right\}.
            \end{equation*}
            This is a nonempty open subset of $\mathcal U$.
            Hence, for every school $s$ and every nonempty open score set $O\subseteq\mathcal R$,
            \begin{equation*}
                \eta_{t,A}^{\mathbf P}
                \bigl(O\times\mathcal U_s^{\mathrm{top}}\bigr)>0.
            \end{equation*}
            Thus, for each school and each nonempty open score set, a positive mass of age-$A$ agents reports that school as its first choice and has a score vector in that set.
    
            This top-choice richness implies strict gross substitutes for $\widehat D_t^{\mathbf P}$.\footnote{This condition was introduced by \cite{Che/Hahm/He23}  who show that it guarantees uniqueness of the market-clearing cutoff in a static environment.} If $R\leq R'$, $R\neq R'$, and
            \begin{equation*}
                J:=\{s\in\mathcal S:R^s<R'^s\},
            \end{equation*}
            then
            \begin{equation*}
                \sum_{s\in J}\bigl(\widehat D_t^{\mathbf P}\bigr)^s(R)
                >
                \sum_{s\in J}\bigl(\widehat D_t^{\mathbf P}\bigr)^s(R').
            \end{equation*}
            Indeed, choose $s\in J$.
            Full support gives a positive mass of agents who rank $s$ first and whose scores satisfy
            \begin{equation*}
                R^s<r^s<R'^s,
                \qquad
                r^j<R'^j\quad\text{for every }j\in J\setminus\{s\}.
            \end{equation*}
            These agents demand a school in $J$, namely $s$, at $R$, but no school in $J$ at $R'$.
            Moreover, raising only the cutoffs of schools in $J$ cannot cause any other agent to switch into $J$.
    
            Because $\mathcal C(\widehat D_t^{\mathbf P})$ is a complete lattice, strict gross substitutes implies that it is a singleton.
            To see this, suppose its smallest and largest elements $R^-$ and $R^+$ were distinct and let
            \begin{equation*}
                J:=\{s\in\mathcal S:(R^-)^s<(R^+)^s\}.
            \end{equation*}
            For every $s\in J$, $(R^+)^s>0$, and market clearing gives
            \begin{equation*}
                \bigl(\widehat D_t^{\mathbf P}\bigr)^s(R^+)=q^s,
                \qquad
                \bigl(\widehat D_t^{\mathbf P}\bigr)^s(R^-)\leq q^s.
            \end{equation*}
            Summing over $J$ contradicts strict gross substitutes.
    
            At $P_t$, reported and dynamic demand coincide, and $\mathbf P$ is market clearing.
            Therefore
            \begin{equation*}
                P_t\in\mathcal C(\widehat D_t^{\mathbf P}).
            \end{equation*}
            Uniqueness implies
            \begin{equation*}
                \mathcal C(\widehat D_t^{\mathbf P})=\{P_t\},
            \end{equation*}
            so every stable cutoff selector satisfies
            \begin{equation*}
                \Phi_t(\widehat D_t^{\mathbf P})=P_t.
            \end{equation*}
            An induction on dates now shows that $\sigma^{\mathbf P}$ generates $\mathbf P$, the distributions $(\eta_{t,a}^{\mathbf P})_{t,a}$, and the assignments $d_{t,a}(\cdot\mid\mathbf P)$.
            The strategy is therefore an equilibrium under the prescribed sequence $\boldsymbol\Phi$.
        \end{proof}
    
        \begin{corollary}[Selector-independent stationary characterization]
            \label{cor:appendix-selector-independent-stationary} Suppose that
            \Cref{ass:regularity-full-support,ass:generic-no-indifference} hold. Fix any time-invariant stable cutoff
            selector $\Phi$. A vector $P$ is a stationary market-clearing cutoff vector if and only if it is induced by a stationary equilibrium under $\Phi$.
        \end{corollary}
    
        \begin{proof}
            Suppose first that a stationary equilibrium under $\Phi$ induces the
            constant cutoff vector $P$. \Cref{cor:appendix-general-stationary-characterization} implies that $P$ is stationary market clearing.
    
            Conversely, let $P$ be stationary market clearing and initialize the economy at
            \begin{equation*}
                \eta_{0,a}=\eta_a^P,
                \qquad a=2,\ldots,A.
            \end{equation*}
            Part~(i) of \Cref{lem:regularity-implications} implies that every $\eta_a^P$ has full support.
            Apply \Cref{prop:appendix-selector-independent-characterization} to the constant cutoff path $(P,P,\ldots)$.
            The cutoff path, dynamic rankings, and age-specific distributions are time invariant, so the constructed reporting strategy is time invariant.
            Since it ranks assignments by their stationary dynamic choice-specific values, it is truthful.
            It is therefore a truthful stationary equilibrium under $\Phi$ and induces $P$.
        \end{proof}
    
        \medskip
    
        \begin{proof}[Completion of the proof of \Cref{prop:equilibrium-market-clearing-equivalence}]
            The map $\mathrm{DA}=\Phi^-$ is a stable cutoff selector.
            Part~(1) of the proposition follows from \Cref{prop:appendix-selector-independent-characterization} applied to the constant sequence $\Phi_t=\Phi^-$.
            Part~(2) follows from \Cref{cor:appendix-selector-independent-stationary} applied to $\Phi^-$.
        \end{proof}
    
    \subsection{Proof of \Cref{thm:stationary-structural-properties}}\label{app:proof_structural}

        We prove parts~(i) and~(ii) here. The construction in
        \Cref{app:teacher-regular} proves part~(iii).

        \medskip \noindent\emph{Part~(i).} We first verify that stationary aggregate
        demand is continuous. Let $P_n\to P$. For every age $a$, let $\mathcal{B}%
        _a(P)$ be the union of the stationary score-boundary sets $%
        \{\theta:r^s=P^s\} $ and the set of types with more than one stationary
        maximizer. By \Cref{lem:regularity-implications}, $\eta_a^P(\mathcal{B}%
        _a(P))=0$, and every conditional transition law assigns zero mass to $%
        \mathcal{B}_{a+1}(P)$. Backward induction on age, using boundedness of the
        value functions and weak continuity of the transition kernels, therefore implies that whenever $\theta_n\to\theta\notin\mathcal{B}_a(P)$,
        \begin{equation*}
            V_a(\theta_n\mid P_n)\longrightarrow V_a(\theta\mid P), \qquad
            d_a(\theta_n\mid P_n)=d_a(\theta\mid P) \quad\text{eventually}.
        \end{equation*}
        An induction through the stationary law of motion then gives $%
        \eta_a^{P_n}\Rightarrow\eta_a^P$ for every age. Applying the same
        continuous-convergence argument to the demand indicators yields $%
        D_a^s(P_n)\to D_a^s(P)$ for every $a$ and $s$.
        Hence $D:[0,1]^S\to[0,1]^S$ is continuous.

        For each school $s$, let $z^s(P):=D^s(P)-q^s$ and define $F:[0,1]^S\to[0,1]%
        ^S $ by
        \begin{equation*}
            F^s(P):=\min\bigl\{\max\{P^s+z^s(P),0\},1\bigr\}.
        \end{equation*}
        The map $F$ is continuous, so Brouwer's fixed-point theorem gives $P^*\in[0,1%
        ]^S$ such that $F(P^*)=P^*$.

        Fix a school $s$. If $(P^*)^s=0$, the fixed-point condition implies $%
        z^s(P^*)\leq0$, and hence $D^s(P^*)\leq q^s$. If $0<(P^*)^s<1$, then $%
        z^s(P^*)=0$.
        Finally, $(P^*)^s=1$ is impossible: a fixed point at the upper boundary would require $z^s(P^*)\geq0$, whereas $D^s(1,P_{-s}^*)=0<q^s$.
        Indeed, when $(P^*)^s=1$, only agents with $r^s=1$ can be assigned to school $s$, and part~(ii) of \Cref{lem:regularity-implications} assigns zero mass to this boundary.
        Thus,
        \begin{equation*}
            D^s(P^*)\leq q^s, \qquad D^s(P^*)=q^s\quad\text{whenever }(P^*)^s>0.
        \end{equation*}
        Since this holds for every school, $P^*$ is a stationary market-clearing cutoff vector.

        \medskip \noindent\emph{Part~(ii).} Recall that
        \(
            M(P)=\sum_{s\in\mathcal{S}}D^s(P)
        \)
        is the total mass assigned under the stationary cutoff vector $P$.
        Suppose, toward a contradiction, that two distinct stationary market-clearing cutoff vectors $P^-$ and $P^+$ are comparable.
        Without loss of generality,
        \begin{equation*}
            P^-\leq P^+, \qquad P^-\neq P^+.
        \end{equation*}

        Under the nonnegative-score specification of part~(ii), every component of both cutoff vectors is strictly positive.
        Indeed, if $P^s=0$ for some school $s$, every agent meets that school's cutoff.
        Dynamic acceptability and the null-indifference conclusion of \Cref{lem:regularity-implications}
        would then imply that a mass one is assigned to schools, contradicting $%
        \sum_s q^s<1$. Hence every school fills under both vectors. Therefore,
        \begin{equation*}
            M(P^{-})=\sum_{s\in \mathcal{S}}q^{s}=M(P^{+}).
        \end{equation*}%
        But \Cref{ass:no-exact-compensation}, applied to the distinct comparable pair $P^{-}\leq P^{+}$, implies
        \begin{equation*}
            M(P^{-})\neq M(P^{+}),
        \end{equation*}%
        a contradiction.
        Hence no two distinct stationary market-clearing cutoff vectors are coordinatewise comparable, and the solution set is an anti-lattice.


\subsection{A regularized teacher assignment problem}\label{app:teacher-regular}
We prove part~(iii) of \Cref{thm:stationary-structural-properties}
using a variation of the teacher assignment problem in
\Cref{subsec:stationary-structural-properties}. The same economy
illustrates part~(ii). More precisely, for any $\xi\in(0,1/2)$,
we construct an economy satisfying the hypotheses of part~(ii)
with two stationary equilibria in which the novice share at $C$
is below $\xi$ and above $1-\xi$, respectively. Both equilibria
have counterparts with these same bounds under all sufficiently
small admissible perturbations of the primitives. Stationary
demand is continuous and violates both monotonicity and gross
substitutes.

\subsubsection{Why the timing of service matters.}
In both coordination equilibria in the main text, each teacher
spends exactly
one year at $B$ whether she starts at $B$ or at $C$. Thus,
excluding a novice from $B$ merely postpones her demand for
that school by one year. To break this exact offset, suppose
that the priority bonus for service at $C$ can expire.
If a teacher serves at $C$ only as a novice, her bonus expires
with probability $\rho$ just before senior scores are drawn.
Service in middle career always qualifies her for $A$.
A teacher who starts at $C$ and moves to $B$ may therefore
spend a second year at $B$. Excluding more novices from $B$
can now strictly increase stationary demand for $B$.

\paragraph{An auxiliary economy.}
As in \Cref{fig:stationary-demand-B}, let $\delta=0.8$
and choose $u\in(0,1)^3$ so that $g=2.2d$. Take
$0<\rho<0.05$, which ensures $\rho g<d$.
We work on the nonnegative score space
$[0,1]^3$. Write $L=[\rho,2\rho]$ and call a draw from
$U[0,\rho/2]$ a low score. In the comparisons below, a low
score plays the role of the score $-1$ in the main text.

A fraction $m$ of each cohort faces the priority rules of
the main text, with the expiration risk just described.
We call these teachers the main group. Replace each score
of $-1$ by a low score and replace the incumbent's score
of one by a uniform draw on $[0.85,0.90]$ in middle career
and on $[0.95,1]$ in the senior year. A qualified senior
still draws $H\sim U[0.70,0.80]$ at $A$.

For each school $s$, a small fraction $\lambda$ of each
cohort draws a novice score distributed uniformly on $L$
at $s$ and low scores elsewhere. At later ages, teachers
in these three groups draw low scores at all schools
except their current school, where they receive the same
incumbency priority as the main group. Thus, at cutoffs
in $L$, such a teacher either enters $s$ and stays there
or is never assigned. These groups make demand responsive
to small positive cutoffs at schools that everyone in the
main group can enter when qualified. All draws are independent
conditional on the group and the specified history.

Choose the group sizes and capacities so that
\begin{equation}\label{eq:teacher-capacities}
  m+3\lambda=1,\qquad \lambda=m\rho(1-\rho),\qquad
  q^A=q^B=q^C=\frac{m+\lambda}{3}.
\end{equation}
Total capacity is $1-2\lambda<1$ and tends to one as $\rho$
tends to zero.

\paragraph{Choices and demand.}
Let $P=(p,b,c)$, with $p,c\in L$ and
$b\in L\cup[0.20,0.30]$. All experienced teachers in the
main group have access to $B$ and $C$, and all qualified
seniors obtain $A$. A teacher who starts at $B$ serves at
$C$ in middle career since $g>d$. A teacher who starts at
$C$ moves to $B$ because renewing her bonus by serving a
second year at $C$ is worth only $\rho g<d$. Whenever both
schools are available, the payoff advantage of starting at
$B$ is therefore
\[
  (1-\delta)d+\delta\rho g>0.
\]
Postponing service at $C$ both delays its cost and eliminates
the risk that the bonus expires.

Let $F$ be the distribution function of $N\sim U[0.20,0.30]$
and let $T(z)=\Pr(Z\geq z)$ for $Z\sim U(L)$. In the main
group, a fraction $F(b)$ starts at $C$. Everyone serves once
at $C$, and a fraction $\rho F(b)$ spends the senior year
at $B$ instead of $A$.
Adding the three smaller groups gives stationary demand
\begin{equation}\label{eq:teacher-demand}
 \begin{aligned}
  D^A(P)&=\frac m3\bigl(1-\rho F(b)\bigr)+\lambda T(p),\\
  D^B(P)&=\frac m3\bigl(1+\rho F(b)\bigr)+\lambda T(b),\\
  D^C(P)&=\frac m3+\lambda T(c).
 \end{aligned}
\end{equation}

\paragraph{Two market-clearing cutoffs.}
When $b\in L$, all novices in the main group enter $B$.
Each school fills if one third of its corresponding small
group meets its cutoff. When $b\in[0.20,0.30]$, none of the
teachers in the small group at $B$ can enter. Clearing $B$ then requires
$m\rho F(b)=\lambda$, or $F(b)=1-\rho$. The resulting
reduction in demand for $A$ allows two thirds of its small
group to enter. The cutoff at $C$ is unchanged. Since
$T(5\rho/3)=1/3$ and $T(4\rho/3)=2/3$, the two vectors are
\begin{equation}\label{eq:teacher-cutoffs}
 \begin{aligned}
  P^{\mathrm{delayed}}&=(5\rho/3,\ 5\rho/3,\ 5\rho/3),\\
  P^{\mathrm{early}}&=(4\rho/3,\ 0.30-0.10\rho,\ 5\rho/3).
 \end{aligned}
\end{equation}
Under early service, $B$ is more selective and $A$ is less
selective. The vectors converge to their counterparts in
the main text as $\rho$ tends to zero.

At either vector, the mass of novices at $C$ is
$\bigl(mF(b)+\lambda/3\bigr)/3$. Dividing by $q^C$, the
respective novice shares are
\begin{equation}\label{eq:teacher-shares}
 \frac{\lambda/3}{m+\lambda}
 \quad\text{and}\quad
 \frac{m(1-\rho)+\lambda/3}{m+\lambda}.
\end{equation}
They tend to zero and one. For example, with $\rho=0.01$,
the shares are approximately $0.33\%$ and $98.36\%$.

\paragraph{Strict inequalities around each solution.}
Fix $\rho$ small enough for the shares in
\eqref{eq:teacher-shares} to lie strictly below $\xi$ and
strictly above $1-\xi$, respectively. Around each vector
choose a small closed rectangular box with the vector in
its interior. We can choose the boxes disjoint and small
enough that the corresponding strict bounds on the novice
share hold throughout, using actual staffing at $C$ as the
denominator.

For each school, excess demand has strictly opposite signs
on the two faces perpendicular to its cutoff coordinate.
Indeed, near the delayed-service solution, each demand
decreases strictly in its own cutoff and is independent of
the other cutoffs. Near the early-service solution, demand
for $B$ increases strictly in $b$, and demand for $C$
decreases strictly in $c$. Demand for $A$ decreases in
both $p$ and $b$. Choose the interval for $p$ first and
then narrow the interval for $b$ so that excess demand
for $A$ remains positive on the lower $p$ face and negative
on the upper one. These strict inequalities will allow us
to preserve both solutions as we regularize the economy.

\subsubsection{Regularization and the right to stay.}
We now add small payoff shocks and occasional redraws of the
entire type. Between redraws, a teacher who obtains a position
can always retain it at stationary cutoffs. This observation
will give us \Cref{ass:no-exact-compensation}.

\paragraph{Ordinary draws.}
We first specify the preceding score rules as Markov kernels
on the entire type space $\Theta=[0,1]^3\times[0,1]^3$.
For $l<h$, let $J_{l,h}$ be the continuous function equal
to zero below $l$, one above $h$, and affine on $[l,h]$.
Given current scores $r$, use the main group's rules for
the next draw with probability
\[
  J_{0.10,0.20}\bigl(\min\{r^B,r^C\}\bigr)
\]
and the smaller groups' common rules otherwise. This
probability is one for the main group and zero for the
other groups along every history of ordinary draws.
Indeed, a teacher in a small group has a low score at
$B$ or $C$ even when she is an incumbent.

The middle-career score at $C$ records prior service there.
For a teacher in the main group it lies in $[0.85,0.90]$
if she started at $C$ and in $[0.70,0.80]$ otherwise.
Given her middle-career assignment $s$, the probability
of drawing $H$ at $A$ as a nonincumbent senior is
\begin{equation}\label{eq:teacher-credit}
 \pi_A(r^C,s)=
 \begin{cases}
  1, & s=C,\\
  (1-\rho)J_{0.80,0.85}(r^C),& s\neq C.
 \end{cases}
\end{equation}
With the remaining probability she draws a low score there. In every group, an
assignment to a school replaces the next score at that
school by the incumbent draw. Following the outside option,
all scores are nonincumbent scores. These rules reproduce
the auxiliary economy on its support and extend its
transitions continuously to all current scores.

At age $a$, draw the payoff vector independently and uniformly
on the intersection of $[0,1]^3$ with the cube of radius
$\varepsilon$ in the sup norm centered at $\delta^{a-1}u$,
where $u=(u^A,u^B,u^C)$. The age-specific centers incorporate
discounting in the flow payoffs. Denote the resulting ordinary
entry and transition laws by $p^o_\varepsilon$ and
$Q^o_{a,\varepsilon}$.

\paragraph{Redraws.}
Let $\nu$ be the uniform probability measure on $\Theta$.
With probability $\varepsilon>0$ an entrant draws her type
from $\nu$. For transitions, let $z=\max_j r^j$ and set
\[
 w_1(z)=1-J_{0.30,0.85}(z),\qquad
 w_2(z)=1-J_{0.90,0.95}(z).
\]
The entry distribution and transition kernels are
\begin{equation}\label{eq:teacher-mixture}
 \begin{aligned}
 p_\varepsilon&=(1-\varepsilon)p^o_\varepsilon+\varepsilon\nu,\\
 Q_{a,\varepsilon}(\cdot\mid\theta,s)
   &=(1-\varepsilon)w_a(z)Q^o_{a,\varepsilon}(\cdot\mid\theta,s)
     +\bigl[1-(1-\varepsilon)w_a(z)\bigr]\nu .
 \end{aligned}
\end{equation}
After an ordinary draw the probability of a redraw is
exactly $\varepsilon$. The adjustment for exceptionally
high scores ensures that whenever an ordinary transition
can occur, the new incumbent score is at least as high
as the teacher's current score at that school. Indeed,
an ordinary transition requires $z<0.85$ for a novice
and $z<0.95$ for a middle-career teacher. These are the
lower endpoints of the respective incumbent score intervals.

\paragraph{Regularity and dynamic acceptability.}
Every law in \eqref{eq:teacher-mixture} has a density and
full support. The same holds for the induced distributions
of the older cohorts in a stationary population. The mixture
weights are continuous in current scores, so the kernels
are weakly continuous. For fixed scores and any cutoff
path, continuation values are independent of current payoffs.
Thus a tie between two feasible assignments imposes an
affine equality on current payoffs. By integration over
scores, the set of types with a tie has Lebesgue measure
zero. This verifies \Cref{ass:regularity-full-support,ass:generic-no-indifference}.

To verify dynamic acceptability, compare any assignment
with the outside option using the same draws. The probability
and outcome of a redraw are the same after either action.
In middle career an ordinary transition improves the score
at the school attended and can only improve access to $A$
through \eqref{eq:teacher-credit}. For a novice, an ordinary
transition likewise weakly expands the next feasible set. The
middle-career draws under the two actions imply the same
group and the same probability of a subsequent redraw.
For any given middle-career action, prior service at $C$
can only improve the teacher's senior prospects. Hence she
can always follow a continuation plan worth at least as
much as the one available after the outside option. This
argument applies to every cutoff path.

\paragraph{No exact compensation.}
Fix distinct $P^-\leq P^+$ with $P^+\in(0,1]^3$. Consider
the same entrant under both cutoff vectors. We can use
common redraw dates and types. Indeed, at entry and
immediately after a redraw the two types coincide, so the
probabilities of a redraw at the next age coincide. After
any ordinary draw the probability is $\varepsilon$ in
both economies, even if assignments have differed.

Between successive redraws, use the same score and payoff
draws as long as the teacher remains unmatched under both
vectors. She must obtain her first assignment weakly earlier
under $P^-$, since every school available under $P^+$ is
also available under $P^-$. Once assigned, she remains
assigned until the next redraw by the right to stay and
dynamic acceptability. The argument starts afresh at each
redraw. Thus the mass assigned is weakly larger at every
age under $P^-$. Among novices the inequality is strict.
Writing $U(P)=\{r:r^s<P^s\text{ for every }s\}$, we have
\begin{equation}\label{eq:teacher-no-compensation}
 M(P^-)-M(P^+)
 \ \geq\ \frac13\,p_\varepsilon
 \bigl(\{(r,u):r\in U(P^+)\setminus U(P^-)\}\bigr)>0,
\end{equation}
where the last inequality follows from full support.
This establishes \Cref{ass:no-exact-compensation} on the
entire cutoff domain. Together with \eqref{eq:teacher-capacities},
part~(ii) of \Cref{thm:stationary-structural-properties}
therefore implies that the entire set of stationary
market-clearing cutoffs is an anti-lattice. The right to
stay thus plays two roles. It can induce teachers to
secure a position at $B$ earlier when its cutoff rises,
yet it ensures that lowering cutoffs cannot reduce total
employment between redraws.

\subsubsection{Demand and robust multiplicity.}
Consider first the two demand comparisons in the auxiliary
economy. To reproduce the gross-substitutes
comparison with nonnegative scores, use $0.15$ in place
of zero. This excludes low scores and admits every
qualifying draw in the main group. At all four cutoff
vectors below, teachers in the three small groups are
unmatched throughout. In the main group no novice enters
$C$, so expiration of the bonus plays no role. The
calculations in \Cref{subsec:stationary-structural-properties}
therefore give
\begin{equation}\label{eq:teacher-violations}
 \begin{aligned}
 D^C(0.15,0.15,0.50)&=\frac m3>0=D^C(1,0.15,0.50),\\
 D^B(0.75,0.70,0.50)&=\frac m6<\frac{3m}{8}
                         =D^B(0.75,0.75,0.50).
 \end{aligned}
\end{equation}

\paragraph{Preservation of the strict inequalities.}
On the two boxes and at the four vectors in
\eqref{eq:teacher-violations}, stationary demands at
each age converge uniformly to their auxiliary values
as $\varepsilon$ tends to zero. To see this, first
consider a history of ordinary draws. Conditional on the
feasible set, all choices reached in the preceding
calculations are strict, with a common positive payoff
margin. On the boxes the comparisons for the main group
are independent of the precise cutoffs. The small groups
have at most one feasible school. At the four remaining
vectors there are only finitely many relevant comparisons,
all strict. In particular, measured in middle-career
units, the gains from moving to $C$ in the monotonicity
comparison are $0.1d$ and $-0.1d$.

Along ordinary histories each flow payoff changes by at
most $\varepsilon$, and after any contemplated action the
probability of a redraw is $\varepsilon$. Since payoffs
are bounded and there are only three ages, backward
induction bounds the change in each choice-specific value
by a constant times $\varepsilon$, uniformly on these
histories. Thus for small enough $\varepsilon$ the
ordinary choices are unchanged. Only teachers with a
redraw at entry or later can behave differently, and
their fraction is at most $3\varepsilon$.

Fix such an $\varepsilon$ small enough to preserve the
two demand comparisons, the strict signs on the faces of
both boxes and the bounds on the novice shares. This is
possible since staffing at $C$ is bounded away from zero
on the boxes. Demand is continuous by the argument in
\Cref{app:proof_structural}. Applying the Poincar\'e--Miranda
theorem to excess demand on each box yields a zero in
its interior. Equivalently, reverse the sign of any
component that is negative on its lower face, add the
resulting vector to the cutoff vector and project back
onto the box. Brouwer's theorem gives a fixed point,
which the strict face inequalities force to be an
interior zero. Both vectors clear all schools and induce
stationary equilibria under repeated DA by
\Cref{prop:equilibrium-market-clearing-equivalence}.

\paragraph{Perturbations of the primitives.}
Fix the schools, lifespan and type space. Among economies
satisfying the maintained regularity and dynamic acceptability
conditions, measure perturbations by
\begin{equation}\label{eq:appendix-economy-distance}
 \begin{aligned}
 d(\mathcal E,\widetilde{\mathcal E})
  ={}&\|q-\widetilde q\|_2+\|p-\widetilde p\|_{\mathrm{TV}}\\
     &+\max_{a=1,2}\sup_{\theta\in\Theta,\ s\in\mathcal S_0}
       \bigl\|Q_a(\cdot\mid\theta,s)
          -\widetilde Q_a(\cdot\mid\theta,s)\bigr\|_{\mathrm{TV}} .
 \end{aligned}
\end{equation}
We take perturbations around the fixed regularized economy.
At the same cutoffs, bounded payoffs and backward induction
imply that a perturbation of size $t$ changes all
choice-specific values by at most $Kt$, uniformly in
types and cutoffs, for some constant $K$. Indeed, at
each step the difference in continuation values is
bounded by the preceding uniform value bound plus a
constant times the distance between the transition laws.

In the fixed economy, conditional on scores, current
payoffs have a uniformly bounded density at each age.
This follows directly from \eqref{eq:teacher-mixture},
since the payoff law is a mixture of the uniform law on
the fixed payoff cube and the uniform law on $[0,1]^3$.
The probability that two feasible choice-specific values
are within $2Kt$ of one another is therefore $O(t)$,
uniformly in cutoffs, since each pairwise difference is
affine in current payoffs with a coefficient of magnitude
one. Outside these neighborhoods of ties the optimal
choice is unchanged. The entry
laws differ by at most $t$ in total variation. Inductively,
the distance between the next age's type laws is bounded
by the sum of the current distance, the probability of
a changed choice under the fixed law, and the uniform
kernel distance. Hence all age-specific demands
differ by $O(t)$ uniformly in cutoffs.

The strict face inequalities and the bounds on novice
shares thus survive every sufficiently small admissible
perturbation. Applying the same fixed-point argument to
each box proves part~(iii) of
\Cref{thm:stationary-structural-properties}. In particular,
the difference in the experience composition at $C$
persists even when all the primitives are perturbed.
The anti-lattice conclusion for the entire equilibrium
set applies whenever the additional hypotheses of part~(ii)
hold.

\subsection{Reallocating teaching posts and equilibrium selection}
\label{app:teacher-staffing}
Return to the reform in \Cref{subsec:stationary-structural-properties}
and suppose $2d<g<3d$. We first verify that DA selects
the two proposed vectors. Fix the stationary population
and the reports ranking schools by their dynamic values
at each vector. Qualified seniors rank $A$ first, so
their scores pin down its cutoff. Before the reform the
other two cutoffs are zero. After the reform, lowering
the cutoff at $B$ would admit additional novices to a
school that already fills. Thus DA selects the proposed
cutoffs in both cases.

\paragraph{Restrictions common to both economies.}
Consider any stationary equilibrium with cutoffs $P$.
Each teacher takes the cutoffs as given and can obtain
any feasible school by ranking it first. Thus her
assignment must be dynamically optimal, and $P$ must
clear the market.

First, $P^B<0.30$. Otherwise almost no novice could enter
$B$, and filling its capacity of $2/3$ would require every
middle-career teacher and senior. School $A$ would be
empty, implying $P^A=0$. No teacher could then start at
$C$, since she would obtain $A$ as a senior. Thus $C$
would also be empty, implying $P^C=0$ and giving every
novice access to $C$, a contradiction.

All experienced teachers therefore have access to $B$.
No senior chooses $C$, and anyone who served there as a
novice moves to $B$ in middle career, having already
qualified for $A$. Moreover, $P^C\leq 0.70$. Otherwise no
novice and only a fraction of middle-career teachers could
enter $C$, leaving it below capacity despite a positive
cutoff. If $P^A=0$, all teachers who had yet to serve at
$C$ would do so in middle career since $g>d$. All seniors
would then obtain $A$, exceeding its capacity. Thus $A$
has a positive cutoff and fills. Since $q^B+q^C\geq1$,
at least one of $B$ and $C$ has vacancies and a zero
cutoff. Every teacher is therefore assigned.

Let $\pi=\Pr(H\geq P^A)$ be the probability that a senior
with prior service at $C$ obtains $A$. Each teacher serves
at most once at $C$. Independence of the senior score draw
and stationarity therefore give
\begin{equation}\label{eq:teacher-policy}
  q^A=D^A(P)=\pi D^C(P),\qquad
  D^B(P)=1-q^A-D^C(P)\leq\frac23.
\end{equation}

\paragraph{Before the reform.}
Since $D^C(P)\leq1/3$ and $q^A=1/6$,
\eqref{eq:teacher-policy} implies $\pi\geq1/2$.
Hence $\pi g>d$. Every teacher who has yet to serve at
$C$ does so in middle career. Thus $D^C(P)=1/3$ and
$D^B(P)=1/2<q^B$. All novices can enter $B$ and prefer
to do so, since postponing service at $C$ is worth
$(1-\delta)d>0$. All teachers at $C$ are consequently
in middle career.

\paragraph{After the reform.}
Now $q^A=1/12$. The capacity constraint at $B$ in
\eqref{eq:teacher-policy} gives $D^C(P)\geq1/4$, so
$\pi\leq1/3$. Hence $\pi g<d$ and no teacher moves from
$B$ to $C$ in middle career. Only novices serve at $C$.
Whenever both schools are feasible, a novice prefers $B$
by $d-\delta\pi g>0$. Since $C$ attracts positive demand,
$B$ must have a positive cutoff and fill. It follows that
$D^C(P)=1-1/12-2/3=1/4$ in every post-reform equilibrium.

\section{Finite economies: proof of \Cref{thm:finite-main}}\label{app:finite-to-continuum-convergence}

    Throughout this section, consider an economy $\economy$ and its finite counterparts $\economy^n$ as in the statement of \Cref{thm:finite-main}. 
    Parts of the proof apply to a class of profiles that contains all truthful equilibria, which we define first. \Cref{ass:regularity-full-support,ass:generic-no-indifference}, and dynamic acceptability are maintained throughout.
    \begin{definition}[Non-degenerate profile]\label{def:nondegenerate}
        A pure strategy profile $\bfsigma$ is \emph{non-degenerate} if, along the recursion of \Cref{eq:induced-demands-and-cutoffs,eq:reported-law-motion}, $C(\hat D^{\bfsigma}_t)$ is a singleton $\{P^{\bfsigma}_t\}$ at every date $t$.
        Call $\bfP^{\bfsigma}=(P^{\bfsigma}_t)_t$ its \emph{continuum cutoff path}, and $\bfmu^{\bfsigma}$, with $\mu^{\bfsigma}_{t,a}(\theta):=\hat d(P^{\bfsigma}_t\mid r,\sigma_{t,a}(\theta))$, its \emph{assignment rules}.
    \end{definition}
    A useful observation is that truthful equilibria are non-degenerate.
    \begin{lemma}[Truthful equilibria are non-degenerate]\label{lem:truthful-nondeg}
        Let $\bfP$ be a market-clearing cutoff path, and $\bfsigma$ a truthful equilibrium inducing it. Then $\bfsigma$ is non-degenerate, $\bfP^{\bfsigma}=\bfP$, and $\eta^{\bfsigma}_{t,a}=\eta^{\bfP}_{t,a}$ for all $t,a$.
    \end{lemma}
    \begin{proof}
        By induction on $t$. Suppose $\eta^{\bfsigma^{\bfP}}_t=\eta^{\bfP}_t$, which holds at $t=0$. Then $\hat D^{\bfsigma^{\bfP}}_t$ is truthful reported demand at $\eta^{\bfP}_t$, which $P_t$ clears because $\bfP$ is market-clearing. By the uniqueness step in the proof of \Cref{prop:appendix-selector-independent-characterization}, $C(\hat D^{\bfsigma^{\bfP}}_t)=\{P_t\}$. Since every agent then receives her truthful choice at $P_t$, \Cref{eq:reported-law-motion} gives $\eta^{\bfsigma^{\bfP}}_{t+1}=\eta^{\bfP}_{t+1}$.
    \end{proof}
    
    A non-degenerate profile has a unique continuum cutoff path, so \Cref{def:cutoff-convergence} applies verbatim with $\bfP^{\bfsigma}$ in place of $\bfP$; \Cref{def:asy-eq-main} applies verbatim to any pure profile.
    We prove cutoff convergence and \Cref{lem:outcomes-main} for every non-degenerate pure profile, and asymptotic equilibrium for every non-degenerate pure profile that is an equilibrium of $\economy$.
    The uniform statements use, in addition, truthfulness, in a single step: the linear bound on the clearing modulus (\Cref{lem:demand-cutoffs}(iv)).




    \paragraph{Finite cutoff selectors.}
    For capacities $q'$ and a demand function $D$, write $C_{q'}(D)$ for its set of market-clearing cutoffs, so that $C(D)=C_q(D)$, and let $C_n:=C_{q^n}$ the discrete equivalent.
    The arguments below use a finite cutoff selector only through two properties: $P^n_t\in C_n(\hat D^n_t)$ almost surely, and $P^n_t$ is a measurable function of the date-$t$ history (all types and reports at dates $\le t$, and assignments at dates $<t$).
    All constants below depend only on the primitives and on $\bfP$, not on the selector.\footnote{Under \Cref{ass:regularity-full-support}, scores are almost surely distinct across agents. On this event, the cutoffs of any stable matching (the lowest admitted score at a filled school, zero otherwise) lie in $C_n(\hat D^n_t)$ and induce that matching \citep{azevedo/leshno:16}. DA therefore induces a finite cutoff selector.}

    \paragraph{Standing notations.}
    For the rest of the section, fix a non-degenerate pure profile $\bfsigma$ (see \Cref{def:nondegenerate} below) and an arbitrary sequence of finite cutoff selectors $(\bfPhi^n)_n$, and drop both from the notation. 
    Since the sequence is arbitrary, every conclusion below holds for every sequence of finite cutoff selectors.
    Introduce the following notations to lighten dependencies:
    \begin{itemize}
        \item \emph{Continuum (deterministic):} $\bfP:=\bfP^{\bfsigma}$, $\bfeta:=\bfeta^{\bfsigma}$, $\hat D_t:=\hat D^{\bfsigma}_t$ and $\bfmu:=\bfmu^{\bfsigma}$.
        \item \emph{Finite (random):} $\economy^n$ is the size-$n$ economy in which every agent reports $\ell^n_{t,i}=\sigma_{t,a}(\theta^n_{t,i})$ and cutoffs are $P^n_t:=\Phi^n_t(h^n_t)$, with path $\bfP^n$. The empirical type distributions are $\hat\eta^n_{t,a}$; reported demand is $\hat D^n_t=\hat D(\cdot\mid\sigma_t,\hat\eta^n_t)$; assignment rules are $\mu^n_{t,a}(\theta):=\hat d(P^n_t\mid r,\sigma_{t,a}(\theta))$.
        \item \emph{Deviations:} objects of the economy in which one agent follows a deviation $\bfpi$ instead of $\bfsigma$, under the same rule, carry a superscript $\bfpi$, e.g.\ $P^{n,\bfpi}_t$.
    \end{itemize}
    The notation $\hat\eta$ denotes empirical measures, and $\hat D$, $\hat d$ denote reported demand.

    Let $\mathcal F^n_t$ be the $\sigma$-field generated by everything realized up to and including date-$t$ assignments in $\economy^n$.\footnote{ 
        All economies $\economy^n$, $n\ge1$, are defined on a common probability space, which can be made explicit by generating all randomness from countably many iid uniform variables. Almost-sure statements hold for any such construction. We omit this standard formalism.
        } 
    For $t=0$, let $\mathcal F^n_{-1}$ be the trivial $\sigma$-field: date-$0$ types are independent, with laws $p$ for entrants and $\eta_{0,a}$ for initial cohorts.
    Reports, cutoffs and deviations are measurable functions of the current history.
    Conditional on $\mathcal F^n_t$, the date-$(t+1)$ types are independent.
    Consequently, any bound valid for independent, non-identically distributed variables holds conditionally on $\mathcal F^n_t$. This remains true when the bound involves $\mathcal F^n_t$-measurable objects, such as cutoffs, conditional-mean laws or test sets, which are then held fixed. Taking expectations, it also holds unconditionally.

    \subsection{Sampling bounds}

        The essential first step is to obtain a period-by-period control of the sampling errors: how far empirical realizations (of types and demands, before and after type transitions) deviate from their appropriately defined \emph{theoretical distributions}. 
        This separates sampling noise from the induced cumulative bias on the modified (next period) theoretical distributions, which latter parts handle. 
    
        \paragraph{Conditional-mean laws.}
        For $t\ge0$ and $a<A$, set
        \[
          \bar\eta^n_{t+1,a+1}:=\frac1n\sum_{i\in I_a(t)}Q_a\bigl(\; \cdot \, \bigm| \, \theta^n_{t,i},s^n_{t,i}\bigr),
          \qquad \bar\eta^n_{t,1}:=p,\qquad \bar\eta^n_{0,a}:=\eta_{0,a}.
        \]
        Thus $\bar\eta^n_{t+1,a+1}$ is $\mathcal F^n_t$-measurable, and $\E[\hat\eta^n_{t+1,a+1}(X)\mid\mathcal F^n_t]=\bar\eta^n_{t+1,a+1}(X)$ for every Borel $X\subseteq\Theta$. 
        Along the profile, updates are given by
        \[ 
          \bar\eta^n_{t+1,a+1}=\int Q_a\bigl(\cdot\mid\theta,\mu^n_{t,a}(\theta)\bigr)\,\hat\eta^n_{t,a}(d\theta).
        \]
        Given any assignment map  $\mu:\Theta\to\schools_0$, write $K^\mu(\theta,\cdot):=Q_a(\cdot\mid\theta,\mu(\theta))$, and use operator notation to denote induced measures: for any probability measure $\nu$ on $\Theta$, $\nu K^\mu(\cdot):=\int Q_a(\cdot\mid\theta,\mu(\theta))\,\nu(d\theta)$.
        By construction $\bar{\eta}_{t+1,a+1}^n = \hat{\eta}_{t,a}^n K^{\mu_{t,a}^n}$.
        A direct recursion (akin to the arguments of \Cref{lem:regularity-implications}, extended to arbitrary input distributions) establishes that every $\eta_{t,a}$ and every $\bar\eta^n_{t,a}$ has density bounded by $m$; furthermore any $\nu'$ with density bounded by $m$ satisfies $\nu'\{r^s\in I\}\le b\,|I|$, where $b:=2^{S-1}m$.

        \paragraph{Sampling errors.} 
        The estimates we use for sampling errors are fairly standard, but, since textbook statements are typically for i.i.d. samples, we give a self-contained proof in \Cref{app:finite-economies-technical-lemmas-proof} of the following statement for independent, non-identically distributed variables.
        \begin{lemma}[Sampling bounds]\label{lem:sampling}
            Fix $n$, a date $t$ and an age $a$, and write $\hat\eta:=\hat\eta^n_{t,a}$ and $\bar\eta:=\bar\eta^n_{t,a}$. 
            Let $\rho:\Theta\to\rol$ and $\mu:\Theta\to\schools_0$ be measurable maps that are fixed given $\mathcal F^n_{t-1}$. 
            Denote demand indicators under $\rho$ as: $f_{P,s}(\theta):= \mathds{1}_{\{\hat d(P\mid r,\rho(\theta))=s\}}$. 
            Define the following \emph{sampling errors}:
            \begin{align*}
              Z^{\BL}&:=d_{\BL}(\hat\eta,\bar\eta) \qquad && \text{(date $t$ type sampling errors)}
              \\
              Z^{D}&:=\sup_{P\in[0,1]^S}\max_{s\in\schools} \; \Biggl|\int f_{P,s} d(\hat\eta-\bar\eta)\Biggr| \qquad && \text{(demand sampling error)}
              \\ 
              Z^{I}&:=\sup_{s\in\schools,\ x<y}\biggl|(\hat\eta-\bar\eta) \bigl\{\theta:r^s\in[x,y) \bigr\}\biggr| \qquad && \text{(score-interval sampling error)}
              \\
              Z^{K}&:=\bigl\|(\hat\eta-\bar\eta)K^\mu\bigr\|_\TV \qquad && \text{(post-kernel sampling error)}
            \end{align*}
            which are well-defined random variables. Let
            \begin{gather*}
              \varepsilon^{\BL}_n:=\bigl(2^S+2\sqrt{5S}\bigr)\,n^{-1/(2S+2)},\qquad
              \tau_n:=\sqrt{\frac{\log(2N_n)}{2n}},\quad N_n:=S(n+1)^S+S(2n+1),\\
              \varepsilon^{I}_n:=2\Bigl(\tau_n+\frac bn\Bigr),\qquad
              \varepsilon^{D}_n:=(1+2S)\,\tau_n+\frac{4Sb}{n},\qquad
              \varepsilon^{K}_n:=\sqrt{\frac{2^S m}{n}} .
            \end{gather*}
            Then, almost surely, conditionally on $\mathcal F^n_{t-1}$:
            \begin{enumerate}[label=(\roman*)]
              \item $\E Z^{\BL}\le\varepsilon^{\BL}_n$, and $\prob(Z^{\BL}>\varepsilon^{\BL}_n+x)\le e^{-nx^2/2}$ for $x>0$;
              \item under \Cref{ass:D}, $\E Z^{I}\le\varepsilon^{I}_n$ and $\E Z^{D}\le\varepsilon^{D}_n$.
                Moreover, for $x>0$, outside an event of probability at most $2N_n e^{-2nx^2}$, $Z^I\le2(x+b/n)$ and $Z^D\le(1+2S)x+4Sb/n$;
              \item under \Cref{ass:D}, $\E Z^{K}\le\varepsilon^{K}_n$, and $\prob(Z^{K}>\varepsilon^{K}_n+x)\le e^{-nx^2/2}$ for $x>0$.
            \end{enumerate}
            The bounds do not depend on $\rho$, $\mu$, $t$, $a$. All tail bounds are summable in $n$ for each fixed $x>0$.
        \end{lemma}
    
        \paragraph{Consequence for reported demand.}
        Applying (ii) with $\rho=\sigma_{t,a}$ and averaging over ages,
        \[
          \bigl\|\hat D^n_t-\hat D(\cdot\mid\sigma_t,\bar\eta^n_t)\bigr\|\le\frac1A\sum_aZ^D_{t,a}.
        \]
        Its conditional expectation given $\mathcal F^n_{t-1}$ is at most $\varepsilon^D_n$.

    \subsection{Demand and cutoffs}

        This subsection collects deterministic properties of reported demand and of the static market-clearing problem. For a date-$t$ profile $\sigma_t$ and a family $\nu=(\nu_a)_{a\in \ages}$ of probability measures on $\Theta$, $\hat D(\cdot\mid\sigma_t,\nu)$ is reported demand as in \Cref{eq:reported-aggregate-demand}. All norms on demands and cutoffs are sup norms.

        \begin{definition}[Approximate clearing and clearing modulus]\label{def:clearing-modulus}
          Let $\bfsigma$ be non-degenerate, with continuum cutoffs $P_t$ and continuum reported demand $\hat D_t=\hat D(\cdot\mid\sigma_t,\eta_t)$. For $\delta\ge0$, the \emph{$\delta$-clearing set} at date $t$ is the set of cutoff vectors that clear the continuum market up to a tolerance $\delta$ in each school's demand:
          \[
            C^\delta_t:=\Bigl\{P\in[0,1]^S:\ \hat D^s_t(P)\le q^s+\delta\ \text{for all }s,\ \text{and }
            \hat D^s_t(P)\ge q^s-\delta\ \text{whenever }P^s>0\Bigr\}.
          \]
          The \emph{clearing modulus} is the largest cutoff error compatible with a demand error of size $\delta$:
          \[
            \Omega_t(\delta):=\sup\bigl\{\|P-P_t\|:\ P\in C^\delta_t\bigr\}.
          \]
        Since $C^0_t=C(\hat D_t)=\{P_t\}$ by non-degeneracy, $\Omega_t(0)=0$.
        \end{definition}
    
        \begin{lemma}[Demand and cutoffs]\label{lem:demand-cutoffs}
          Fix $t$ and a pure date-$t$ profile $\sigma_t$.
          \begin{enumerate}[label=(\roman*)]
            \item \emph{(Demand is TV-Lipschitz in type distributions.)} For any two collections of distributions $\nu,\nu'$,
              \[
                \bigl\|\hat D(\cdot\mid\sigma_t,\nu)-\hat D(\cdot\mid\sigma_t,\nu')\bigr\|
                \le\frac1{2A}\sum_{a}\|\nu_a-\nu'_a\|_\TV .
              \]
            \item \emph{(Demand is Lipschitz in cutoffs.)} If every $\nu_a$ has density bounded by $m$, then:
              \[
                \forall P,P'\in[0,1]^S, \qquad \bigl\|\hat D(P\mid\sigma_t,\nu)-\hat D(P'\mid\sigma_t,\nu)\bigr\|\le S\,b\,\|P-P'\| .
              \]
        \end{enumerate}
        Suppose moreover that $\bfsigma$ is non-degenerate, and let $C^\delta_t$ and $\Omega_t$ be as in \Cref{def:clearing-modulus}.
        \begin{enumerate}[label=(\roman*),resume]
          \item \emph{(Qualitative stability of clearing.)} Under \Cref{ass:D}, $\Omega_t(\delta)\to0$ as $\delta\downarrow0$. Moreover, for any demand function $D'$, any capacities $q'$ and any $P'\in C_{q'}(D')$,
            \[
              \|P'-P_t\|\le\Omega_t\bigl(\|D'-\hat D_t\|+\|q'-q\|\bigr).
            \]
          \item \emph{(Linear stability for truthful profiles.)} If $\bfsigma=\bfsigma^{\bfP}$ for a market-clearing path $\bfP$, and \Cref{ass:L} holds, then for every $t$ and $\delta\ge0$,
            \[
              \Omega_t(\delta)\le\kappa_P\,\delta,\qquad \kappa_P:=\frac{AS}{\underline m}.
            \]
        \end{enumerate}
        \end{lemma}
    
        Note that parts (i)--(iii) hold for any measurable profile; non-degeneracy enters only through $C^0_t=\{P_t\}$. Part (iv) is the only place where truthfulness is used. It requires that agents eligible at a single school report it as acceptable \emph{at every cutoff vector}, not only at $P_t$. It is also the only place where the entry floor is used, and only on the regions $\{r^k\in[0,1],\ r^j<0\ \forall j\ne k\}$. Part~(iv) implies uniqueness of the static market-clearing cutoff (take $\delta=0$). It is thus a quantitative counterpart of the uniqueness step in the proof of \Cref{prop:appendix-selector-independent-characterization}.

    \subsection{Propagation}

        This subsection turns the sampling bounds and the demand--cutoff bounds into a one-period recursion for the approximation errors. 
        Anticipating the requirements of the approximate equilibrium argument, we work in an \emph{economy with at most one deviator}: either $\economy^n$ itself ($\iota=0$), or the economy in which one agent $i$ follows a deviation $\bfpi$ from some date on, all others follow $\bfsigma$, and cutoffs are set by the same selector ($\iota=1$). 
        Within this subsection, all objects refer to that economy, including the $\sigma$-fields $\mathcal F^n_k$, and the superscript $\bfpi$ is dropped. 
        Assignment rules are \emph{virtual}: $\mu^n_{k,a}(\theta):=\hat d(P^n_k\mid r,\sigma_{k,a}(\theta))$ is the school a type-$\theta$ agent would obtain by reporting according to $\bfsigma$; it coincides with actual assignments for every agent except the deviator. 
        Conditional-mean laws are defined with actual assignments, as above.

        We track three random quantities, for each date $t$ and age $a$:
        \begin{align*}
          e^n_{t,a}&:=\bigl\|\bar\eta^n_{t,a}-\eta_{t,a}\bigr\|_\TV
            &&\text{(bias of the conditional-mean type distribution)},\\
          \Delta^n_t&:=\bigl\|P^n_t-P_t\bigr\|
            &&\text{(cutoff error)},\\
          M^n_{t,a}&:=\hat\eta^n_{t,a}\bigl\{\theta:\mu^n_{t,a}(\theta)\ne\mu_{t,a}(\theta)\bigr\}
            &&\text{(misallocated mass)}.
        \end{align*}
        Each cohort enters with exactly the continuum distribution: $\bar\eta^n_{t,1}=p=\eta_{t,1}$ and $\bar\eta^n_{0,a}=\eta_{0,a}$. Hence
        \[
          e^n_{t,1}=0\ \text{ for all }t,\qquad e^n_{0,a}=0\ \text{ for all }a .
        \]
        We write $Z^D_{t,a}$, $Z^I_{t,a}$, $Z^K_{t,a}$, $Z^{\BL}_{t,a}$ for the sampling errors of \Cref{lem:sampling} (implicitly dependent on $n$) at date $t$ and age $a$, with two specific choices: the report map $\rho=\sigma_{t,a}$, and the \emph{continuum} assignment rule $\mu=\mu_{t,a}$, which is deterministic. The following lemma states the final form of the recursion.

        \begin{lemma}[One-step inequalities]\label{lem:one-step}
            Let $\bfsigma$ be non-degenerate and suppose \Cref{ass:D} holds. In an economy with at most one deviator, almost surely, for every $k$ and every $a<A$:
            \begin{enumerate}[label=(\alph*)]
              \item $e^n_{t+1,a+1}\le e^n_{t,a}+\chi M^n_{t,a}+Z^K_{t,a}+\iota\,\chi/n$;
              \item $M^n_{t,a}\le S\bigl(b\,\Delta^n_t+Z^I_{t,a}\bigr)$;
              \item $\Delta^n_t\le\Omega_t\Bigl(\frac1A\sum_{a'}Z^D_{t,a'}+\frac1{2A}\sum_{a'}e^n_{t,a'}+\frac{1+\iota}{nA}\Bigr)$.
            \end{enumerate}
        \end{lemma}

        \paragraph{Unrolling along a cohort.}
        Substituting gives $e^n_{t+1,a+1}\le e^n_{t,a}+\chi S\bigl(b\,\Delta^n_t+Z^I_{t,a}\bigr)+Z^K_{t,a} + \iota\chi/n$. Follow the cohort of age $a$ at date $t$ backwards. It is of age $a-j$ at date $t-j$. Within at most $\min\{a-1,t\}\le A-1$ steps it reaches either entry ($e^n_{\cdot,1}=0$) or date $0$ ($e^n_{0,\cdot}=0$). Hence, almost surely,
        \begin{equation}\label{eq:cohort}
          e^n_{t,a}\ \le\ \sum_{j=1}^{\min\{a-1,t\}}\Bigl[\chi S\bigl(b\,\Delta^n_{t-j}+Z^I_{t-j,a-j}\bigr)+Z^K_{t-j,a-j} + \frac{\iota \chi}{n} \Bigr].
        \end{equation}
        The bias of a cohort is thus bounded by the cutoff errors and sampling errors it has encountered during its own life, at most $A-1$ periods. Finite lives cap the memory of the recursion.
    
        \paragraph{Sampling errors vanish.}
        For fixed $(t,a)$, \Cref{lem:sampling} gives tail bounds that are summable in $n$ at every fixed threshold. Take expectations to remove the conditioning, then apply the Borel--Cantelli lemma along a sequence of thresholds decreasing to zero. This yields
        \[
          Z^D_{t,a},\ Z^I_{t,a},\ Z^K_{t,a},\ Z^{\BL}_{t,a}\ \longrightarrow\ 0\quad\text{almost surely}.
        \]
        The argument holds on any common probability space. By the law of iterated expectations, in any economy with at most one deviator, each sampling error satisfies $\E[Z_{t,a}\mid\mathcal G]\le\varepsilon_n$ for every $\sigma$-field $\mathcal G\subseteq\mathcal F^n_{t-1}$, with the corresponding rate from \Cref{lem:sampling}, uniformly in $(t,a)$.

        \paragraph{Proof of \Cref{lem:outcomes-main} (Cutoffs suffice).}
        The lemma takes cutoff convergence as given. It therefore uses only (a) and (b) of \Cref{lem:one-step} with $\iota = 0$, through \eqref{eq:cohort}, and not the cutoff inequality (c).
    
        \emph{Pointwise claim.} Suppose $\Delta^n_t\to0$ almost surely for every $t$. Every term on the right-hand side of \eqref{eq:cohort} vanishes almost surely, and there are finitely many of them.
        Hence $e^n_{t,a}\to0$ almost surely for every $(t,a)$, and the three claims follow:
        \begin{enumerate}[label=(\roman*)]
          \item $M^n_{t,a}\le S(b\,\Delta^n_t+Z^I_{t,a})\to0$, by \Cref{lem:one-step}(b);
          \item $d_{\BL}(\hat\eta^n_{t,a},\eta_{t,a})\le Z^{\BL}_{t,a}+e^n_{t,a}\to0$, since $d_{\BL}\le\|\cdot\|_\TV$;
          \item $\|\hat D^n_t-\hat D_t\|\le\frac1A\sum_aZ^D_{t,a}+\frac1{2A}\sum_ae^n_{t,a}\to0$, by the decomposition in the proof of \Cref{lem:one-step}(c), which does not use non-degeneracy.
        \end{enumerate}
            
        \emph{Uniform claim.} Suppose $\bar\Delta_n:=\sup_t\E\Delta^n_t\to0$. Taking expectations in \eqref{eq:cohort}, which has at most $A-1$ terms,
        \[
          \sup_{t,a}\E\,e^n_{t,a}\ \le\ (A-1)\Bigl[\chi S\bigl(b\,\bar\Delta_n+\varepsilon^I_n\bigr)+\varepsilon^K_n\Bigr]\ \longrightarrow\ 0 .
        \]
        Taking expectations then bounds each quantity, uniformly in $(t,a)$, by a combination of $\bar\Delta_n$, $\sup_{t,a}\E\,e^n_{t,a}$ and the rates $\varepsilon^I_n,\varepsilon^{\BL}_n,\varepsilon^D_n$. All of these vanish. No condition on $\chi$ is required: the recursion has depth at most $A-1$. \hfill$\square$
                
    \subsection{Cutoff convergence}\label{subsec:cutoff-convergence}

        This subsection proves cutoff convergence, pointwise and uniformly in time. It combines the cutoff inequality, which runs from biases to cutoffs, with the cohort bound \eqref{eq:cohort}, which runs from cutoffs to biases.
    
        \begin{proposition}[Cutoff convergence]\label{prop:cutoff-conv}
        Suppose \Cref{ass:D} holds.
        \begin{enumerate}[label=(\roman*)]
          \item \emph{(Pointwise.)} For every non-degenerate pure profile $\bfsigma$, $\economy^n$ cutoff-converges to $\economy$ under $\bfsigma$.
          \item \emph{(Uniform.)} Let $\bfsigma=\bfsigma^{\bfP}$ be the truthful profile of a market-clearing path $\bfP$, and suppose \Cref{ass:L} holds. Let
            \[
              \gamma:=\chi\,\kappa_P\,S\,b\,\frac{A-1}{4},
            \]
            with $\kappa_P=AS/\underline m$ and $b=2^{S-1}m$. If $\gamma<1$, then for every $n$
            \[
              \sup_{t\ge0}\E\|P^n_t-P_t\|\ \le\ \frac{\kappa_P}{1-\gamma}\Bigl[\varepsilon^D_n+\frac1{nA}
              +\frac{A-1}{4}\bigl(\chi S\,\varepsilon^I_n+\varepsilon^K_n\bigr)\Bigr]
              \ =\ O\Bigl(\sqrt{\tfrac{\log n}{n}}\Bigr),
            \]
            so $\economy^n$ cutoff-converges uniformly to $\economy$ under $\bfsigma^{\bfP}$. Equivalently, the condition $\gamma<1$ reads
            \[
              \chi<\bar\chi:=\frac{2^{3-S}\,\underline m}{A(A-1)\,S^2\,m},
            \]
            with $\bar\chi=+\infty$ when $A=1$.
        \end{enumerate}
        \end{proposition}

        \begin{remark}[Reading the stability condition]
        The pointwise result needs no condition beyond non-degeneracy. Errors can compound over time, but only finitely many periods enter at any fixed date. The condition $\gamma<1$ ensures that the feedback across overlapping cohorts, which runs through cutoffs, does not amplify errors. The factor $\gamma$ is a product of three terms:
        \begin{itemize}
          \item the \emph{assignment sensitivity} $\chi$: how much an assignment changes next-period types;
          \item the \emph{density-to-leakage ratio} $\kappa_P S b\propto m/\underline m$: how a bias in types becomes a cutoff error, and how a cutoff error becomes misallocation;
          \item the \emph{lifetime} $(A-1)/4$: how long a cohort carries a bias, averaged over ages.
        \end{itemize}
        The condition is sufficient, not necessary. It relies on worst-case constants, and several steps can be sharpened; for instance, $\kappa_P$ can be replaced by $A|U|/\underline m$ in the proof of \Cref{lem:demand-cutoffs}(iv).
        \end{remark}

    \subsection{Asymptotic equilibrium}

        Throughout this subsection, $\bfsigma$ is moreover an equilibrium of $\economy$. Fix a date $t$, an agent $i$ of age $a$ at $t$, and a deviation $\bfpi$ for $i$ from date $t$ on, as in \Cref{def:asy-eq-main}. Let $\mathcal H^n_t$ be the $\sigma$-field generated by all types up to and including date $t$ and all reports and assignments before date $t$, so that $\mathcal F^n_{t-1}\subseteq\mathcal H^n_t\subseteq\mathcal F^n_t$; $G^n_{t,i}$ is conditioned on $\mathcal H^n_t$. Write $g^n_{t,i}:=\sup_{\bfpi}G^n_{t,i}(\bfpi)-G^n_{t,i}(\bfsigma)\ge0$ for $i$'s deviation gain.\footnote{Measurability of $g^n_{t,i}$ follows from backward induction over the finitely many reports at each of finitely many dates. In any case, all conclusions below hold with $g^n_{t,i}$ replaced by the measurable upper bound \eqref{eq:gain-individual}.}
        Objects of the deviating economy ($\iota=1$) carry the superscript $\bfpi$, and dates from $t$ on are indexed by $k$.
        
        Since the supremum over deviations lies inside the conditional expectation given $\mathcal H^n_t$, the cutoff errors faced by the deviator must be controlled conditionally on $\mathcal H^n_t$ and uniformly over deviations. Unconditional bounds for each deviation, as in \Cref{subsec:cutoff-convergence}, would not suffice. They would require exchanging the supremum and the expectation. We obtain the required bounds by running \Cref{lem:one-step} with $\iota=1$ forward over $i$'s remaining lifetime, under conditional expectations (\Cref{lem:envelopes}). The gain is then bounded by telescoping continuum values along $i$'s path (\Cref{prop:asy-eq}).
    
        \begin{lemma}[Deviation envelopes]\label{lem:envelopes}
        Suppose \Cref{ass:D} holds. Fix $t$. There are $\mathcal{H}^n_t$-measurable random variables $d^n_{t,0},\dots,d^n_{t,A-1}\in[0,1]$, which do not depend on the identity of the deviating agent or on the deviation, such that for every agent alive at $t$, every deviation $\bfpi$ and every $j\le A-1$:
        \[
          \Delta^{n,\bfpi}_t\le d^n_{t,0}\quad\text{and}\quad
          \E\bigl[\Delta^{n,\bfpi}_{t+j}\bigm|\mathcal{H}^n_t\bigr]\le d^n_{t,j}.
        \]
        Moreover, the envelopes can be chosen such that
        \begin{enumerate}[label=(\roman*)]
          \item $\E\,d^n_{t,j}\to0$ for every $t$ and $j$;
          \item and under the assumptions of \Cref{prop:cutoff-conv}(ii), $\sup_t\E\,d^n_{t,j}\to0$ for every $j$.
        \end{enumerate}
        \end{lemma}

        We use the continuum values $V_{k,a}(\cdot\mid\bfP)$ and choice-specific values $W^s_{k,a}(\cdot\mid\bfP)$, with $W^s_{k,A}=u^s$ at the terminal age; all of them lie in $[0,A]$. For $h>0$, the set of \emph{near-cutoff types} at date $k$ is
        \[
          \mathcal N_k(h):=\bigl\{\theta=(r,u):\ |r^s-P^s_k|\le h\ \text{for some }s\in\schools\bigr\}.
        \]
        It is deterministic. Any law with density bounded by $m$ gives it mass at most $2Sb\,h$.
    
        \begin{proposition}[Asymptotic equilibrium]\label{prop:asy-eq}
        Suppose \Cref{ass:D} holds, and let $\bfsigma$ be a non-degenerate pure equilibrium. 
        Then, for every $t$ and $h>0$,
        \begin{equation}\label{eq:gain-average}
          \E\Bigl[\frac1{nA}\sum_{i\in I(t)}g^n_{t,i}\Bigr]
          \ \le\ 2A\Bigl[2ASb\,h+\frac1h\sum_{j=0}^{A-1}\E\,d^n_{t,j}\Bigr].
        \end{equation}
        Consequently:
        \begin{enumerate}[label=(\roman*)]
          \item $\bfsigma$ is an asymptotic equilibrium;
          \item if $\bfsigma=\bfsigma^{\bfP}$ and the assumptions of \Cref{prop:cutoff-conv}(ii) hold, then $\sup_t\E\bigl[\frac1{nA}\sum_ig^n_{t,i}\bigr]=O\bigl((\log n/n)^{1/4}\bigr)$, and $\bfsigma^{\bfP}$ is a uniform asymptotic equilibrium.
        \end{enumerate}
        \end{proposition}
    
        \subsection{Final proof of \Cref{thm:finite-main}}

        Let $\bfsigma$ be a truthful equilibrium inducing the equilibrium path $\bfP$. By \Cref{lem:truthful-nondeg}, $\bfsigma$ is non-degenerate with continuum cutoff path $\bfP$, so the results above apply. Part (i) follows from \Cref{prop:cutoff-conv}(i) and \Cref{prop:asy-eq}(i); part (ii) from \Cref{prop:cutoff-conv}(ii) and \Cref{prop:asy-eq}(ii). Since the sequence of finite cutoff selectors was arbitrary, all conclusions hold for every such sequence. \hfill$\square$
        
\section{Proofs for the Implementation Results}\label{app:implementation-principle}

    \subsection{Proof of \Cref{thm:implementation-principle}}

        We first record the regularity implication used in the proof.

        \begin{lemma}[Almost-everywhere uniqueness]
            \label{lem:general-mechanism-unique-choice} Suppose that \Cref%
            {ass:general-mechanism-no-indifference,ass:regular-payoff-dynamics}
            hold.
            Then, at every stationary equilibrium, the dynamically optimal school
            is unique for $\eta_a$-almost every state at every age. Under \Cref%
            {ax:no-message-records}, the equilibrium assignment is consequently
            independent of the message record almost everywhere.
        \end{lemma}

        \begin{proof}
            Let $\bar\eta_a$ denote the marginal of $\eta_a$ on $\mathcal U\times\mathcal H_a\times\mathcal Y$.
            We show by induction that
            \begin{equation}
                \bar\eta_a\ll\Lambda_a
                \qquad\text{for every }a\in\mathcal A.
                \label{eq:general-state-absolute-continuity}
            \end{equation}
            At age one, this follows from the absolute continuity of $p^\star$, the uniform distribution of the current draw, and the fact that $\mathcal H_1=\{\varnothing\}$.

            Suppose that \eqref{eq:general-state-absolute-continuity} holds at age $a$.
            For every assignment $s\in\mathcal S_0$, define a measure on $\mathcal U\times\mathcal H_a\times\mathcal Y$ by
            \begin{equation*}
                \nu_{a,s}(C)
                :=
                \int
                \mathbf 1
                \left\{
                (u,h,y)\in C,\
                \pi_a^\sigma(u,h,\rho,y)=s
                \right\}
                \eta_a(du,dh,d\rho,dy).
            \end{equation*}
            Thus, $\nu_{a,s}$ is the distribution of the current payoff type, physical history, and public draw among agents assigned to $s$, without normalizing its total mass.
            For every measurable set $C$,
            \begin{equation*}
                \nu_{a,s}(C)\leq\bar\eta_a(C).
            \end{equation*}
            Hence $\nu_{a,s}\ll\Lambda_a$.
            Let $g_{a,s}$ denote its Radon--Nikodym density:
            \begin{equation*}
                \nu_{a,s}(du,dh,dy)
                =
                g_{a,s}(u,h,y)\Lambda_a(du,dh,dy).
            \end{equation*}

            By \Cref{ass:regular-payoff-dynamics}, the kernel $Q_a^\star(\cdot\mid u,s)$ is absolutely continuous with respect to Lebesgue measure for every $(u,s)$.
            Since it is a measurable probability kernel, it admits a jointly measurable density $q_{a,s}$ such that
            \begin{equation*}
                Q_a^\star(du'\mid u,s)
                =
                q_{a,s}(u'\mid u)\lambda_{\mathcal U}(du').
            \end{equation*}

            Every history in $\mathcal H_{a+1}$ can be written uniquely as $h\oplus(s,y)$ for some $h\in\mathcal H_a$, $s\in\mathcal S_0$, and $y\in\mathcal Y$.
            Define
            \begin{equation*}
                g_{a+1}\bigl(u',h\oplus(s,y),y'\bigr)
                :=
                \int_{\mathcal U}
                q_{a,s}(u'\mid u)g_{a,s}(u,h,y)
                \,\lambda_{\mathcal U}(du).
            \end{equation*}
            This is a measurable nonnegative function.
            The stationary law of motion then gives, for every measurable $B\subseteq\mathcal U\times\mathcal H_{a+1}\times\mathcal Y$,
            \begin{align*}
                \bar\eta_{a+1}(B)
                ={}&
                \sum_{s\in\mathcal S_0}
                \int
                \int_{\mathcal U}
                \int_{\mathcal Y}
                \mathbf 1
                \left\{
                (u',h\oplus(s,y),y')\in B
                \right\} \\
                &\qquad\qquad\times
                q_{a,s}(u'\mid u)
                \,\lambda_{\mathcal Y}(dy')
                \,\lambda_{\mathcal U}(du')
                \,\nu_{a,s}(du,dh,dy) \\
                ={}&
                \int_B g_{a+1}(u',h',y')
                \,\Lambda_{a+1}(du',dh',dy').
            \end{align*}
            Consequently, $\bar\eta_{a+1}\ll\Lambda_{a+1}$, completing the induction.

            \Cref{ass:general-mechanism-no-indifference} implies that $\mathcal I_a^\varphi(\xi^\sigma)$ is $\Lambda_a$-null.
            By
            \eqref{eq:general-state-absolute-continuity}, it is therefore also
            $\bar\eta_a$-null.
            Equivalently,
            \begin{equation*}
                \eta_a
                \left(
                \left\{
                (u,h,\rho,y):
                (u,h,y)\in\mathcal I_a^\varphi(\xi^\sigma)
                \right\}
                \right)
                =0.
            \end{equation*}
            Thus, the dynamically optimal school is unique for $\eta_a$-almost every state.

            Under \Cref{ax:no-message-records}, the menu and the associated dynamic choice problem depend on $(u,h,y)$ but not on $\rho$.
            Let $\bar\pi_a^\sigma(u,h,y)$ denote the unique dynamically optimal school whenever it is unique, and define it arbitrarily on the remaining null set.
            Since equilibrium assignments are dynamically optimal, we have
            \begin{equation*}
                \pi_a^\sigma(u,h,\rho,y)
                =
                \bar\pi_a^\sigma(u,h,y)
            \end{equation*}
            for $\eta_a$-almost every $(u,h,\rho,y)$.
            Hence, the equilibrium assignment is independent of the message record almost everywhere.
        \end{proof}

        \begin{proof}[Proof of \Cref{thm:implementation-principle}]
            Fix a mechanism $\varphi$ and a stationary equilibrium $\sigma$ satisfying the hypotheses, and write $(\eta,\xi,\pi)$ for the induced stationary objects.
            By \Cref{lem:general-mechanism-unique-choice}, after modifying the allocation on null sets if necessary, we may write $\pi_a(u,h,y)$ without the message-record argument.
            Let
            \begin{equation*}
                \mu^s(\pi):=\frac1A\sum_{a=1}^A
                \int\mathbf 1\{\pi_a(u,h,y)=s\}\,\eta_a(du,dh,d\rho,dy)
            \end{equation*}
            denote the stationary mass assigned to school $s$.

            \paragraph{Menu representation.}
            Because the mechanism has no message records, a current message affects the agent's future only through the school it induces.
            The equilibrium allocation therefore solves
            \begin{equation}
                \pi_a(u,h,y)\in\argmax_{s\in\mathcal M_a(h,y\mid\xi)}
                \left\{u^s+
                \int_{\mathcal U}\int_{\mathcal Y}
                U_{a+1}^\varphi(u',h\oplus(s,y),y'\mid\xi)
                \lambda_{\mathcal Y}(dy')Q_a^\star(du'\mid u,s)
                \right\},
                \label{eq:appendix-signed-menu-optimum}
            \end{equation}
            with the continuation term omitted at age $A$.

            \paragraph{Encoding menus and physical states.}
            For each age, choose a Borel injection
            \begin{equation*}
                \kappa_a:\mathcal H_a\times\mathcal Y\longrightarrow(-1/4,1/4)
            \end{equation*}
            whose inverse on its image is Borel, and define
            \begin{equation}
                g_a^s(h,y)
                :=\kappa_a(h,y)
                +\begin{cases}
                \frac12,&s\in\mathcal M_a(h,y\mid\xi),\\[0.3em]
                -\frac12,&s\notin\mathcal M_a(h,y\mid\xi),
            \end{cases}
                \qquad s\in\mathcal S.
                \label{eq:appendix-signed-score-encoding}
            \end{equation}
            For every school $s$,
            \begin{equation}
                s\in\mathcal M_a(h,y\mid\xi)
                \quad\Longleftrightarrow\quad
                g_a^s(h,y) \geq 0.
                \label{eq:appendix-signed-menu-equivalence}
            \end{equation}
            Moreover, the common residual is recovered from any coordinate by subtracting $1/2$ when that coordinate is positive and adding $1/2$ when it is negative.
            Since $\kappa_a$ is injective, the score vector identifies $(h,y)$ measurably.

            Define the entry-score distribution by
            \begin{equation}
                \widehat p(B)
                :=\lambda_{\mathcal Y}
                \bigl(\{y:g_1(\varnothing,y)\in B\}\bigr).
                \label{eq:appendix-signed-entry}
            \end{equation}
            For a score $r$ in the image of $g_a$, write $(h_a(r),y_a(r)):=g_a^{-1}(r)$ and set, for $a<A$,
            \begin{equation}
                \widehat Q_a(B\mid r,s)
                :=\int_{\mathcal Y}
                \mathbf 1\{g_{a+1}(h_a(r)\oplus(s,y_a(r)),y')\in B\}
                \lambda_{\mathcal Y}(dy').
                \label{eq:appendix-signed-transition}
            \end{equation}
            Define the kernel arbitrarily off the image of $g_a$.
            The Borel properties above imply that this is a measurable probability kernel.

            \paragraph{Equivalence of the dynamic problems.}
            Set $P=(0,\ldots,0)$.
            Equation~\eqref{eq:appendix-signed-menu-equivalence} implies
            \begin{equation}
                \mathcal F(g_a(h,y);P)=\mathcal M_a(h,y\mid\xi)
                \label{eq:appendix-signed-feasible-menu-equality}
            \end{equation}
            for every on-path physical state.
            Let $\widehat V_a(u,r\mid P)$ denote the stationary value in the designed score economy.
            We show by backward induction that
            \begin{equation}
                \widehat V_a(u,g_a(h,y)\mid P)
                =U_a^\varphi(u,h,y\mid\xi).
                \label{eq:appendix-signed-value-equivalence}
            \end{equation}
            At age $A$, the two problems maximize the same flow payoff over the same feasible set.

            Suppose that \eqref{eq:appendix-signed-value-equivalence} holds at age $a+1$.
            Fix an on-path state $(u,h,y)$ and a current assignment $s\in\mathcal S_0$.
            By the definition of the score-transition kernel in
            \eqref{eq:appendix-signed-transition}, for every bounded measurable function
            $\psi:\mathcal R\to\mathbb R$,
            \begin{equation*}
                \int_{\mathcal R}
                \psi(r')
                \,\widehat Q_a(dr'\mid g_a(h,y),s)
                =
                \int_{\mathcal Y}
                \psi\bigl(g_{a+1}(h\oplus(s,y),y')\bigr)
                \,\lambda_{\mathcal Y}(dy').
            \end{equation*}
            Applying this identity to $\psi(r')=\widehat V_{a+1}(u',r'\mid P)$ and then using the induction hypothesis gives
            \begin{align*}
                &\int_{\mathcal U}\int_{\mathcal R}
                \widehat V_{a+1}(u',r'\mid P)
                \,\widehat Q_a(dr'\mid g_a(h,y),s)
                \,Q_a^\star(du'\mid u,s)
                \\
                &\qquad =
                \int_{\mathcal U}\int_{\mathcal Y}
                \widehat V_{a+1}
                \bigl(u',g_{a+1}(h\oplus(s,y),y')\mid P\bigr)
                \,\lambda_{\mathcal Y}(dy')
                \,Q_a^\star(du'\mid u,s)
                \\
                &\qquad =
                \int_{\mathcal U}\int_{\mathcal Y}
                U_{a+1}^\varphi
                \bigl(u',h\oplus(s,y),y'\mid\xi\bigr)
                \,\lambda_{\mathcal Y}(dy')
                \,Q_a^\star(du'\mid u,s).
            \end{align*}
            Thus, for every current assignment $s$, the current flow payoff and the expected continuation payoff are the same in the two problems.
            Since their feasible sets also coincide by
            \eqref{eq:appendix-signed-feasible-menu-equality}, they maximize the same
            choice-specific values over the same set of assignments.
            This proves
            \eqref{eq:appendix-signed-value-equivalence} at age $a$.

            The two problems therefore have the same argmax correspondence at every on-path state.
            By \Cref{lem:general-mechanism-unique-choice}, this correspondence is a singleton almost everywhere.
            Hence,
            \begin{equation}
                d_a((g_a(h,y),u)\mid P)=\pi_a(u,h,y)
                \label{eq:appendix-signed-assignment-equivalence}
            \end{equation}
            for $\eta_a$-almost every state.

            \paragraph{Stationarity, market clearing, and DA.}
            Define the age-specific distribution of designed types by
            \begin{equation}
                \widehat\eta_a(B)
                :=
                \eta_a\bigl(
                \{(u,h,\rho,y):(g_a(h,y),u)\in B\}
                \bigr).
                \label{eq:appendix-signed-designed-distribution}
            \end{equation}
            Thus, $\widehat\eta_a$ is the image of $\eta_a$ under the measurable map
            \begin{equation*}
                (u,h,\rho,y)\longmapsto (g_a(h,y),u).
            \end{equation*}
            At age one, the payoff type has distribution $p^\star$, the public draw is uniform, and the two are independent.
            Hence, by the definition of $\widehat p$,
            \begin{equation*}
                \widehat\eta_1=\widehat p\otimes p^\star.
            \end{equation*}

            We next verify that $(\widehat\eta_a)_{a\in\mathcal A}$ satisfies the stationary law of motion in the designed score economy.
            Given $\widehat\eta_a$, let $\widetilde\eta_{a+1}$ denote the next-age distribution generated by the designed transition kernels and the demand rule at $P$.
            Thus, for every Borel set $C\subseteq\mathcal R\times\mathcal U$,
            \begin{align*}
                \widetilde\eta_{a+1}(C)
                :={}&
                \int_{\mathcal R\times\mathcal U}
                \int_{\mathcal R}\int_{\mathcal U}
                \mathbf 1\{(r',u')\in C\}
                \\
                &\quad\times
                \widehat Q_a
                \bigl(
                dr'\mid r,d_a((r,u)\mid P)
                \bigr)
                Q_a^\star
                \bigl(
                du'\mid u,d_a((r,u)\mid P)
                \bigr)
                \widehat\eta_a(dr,du).
            \end{align*}
            We show that
            \begin{equation*}
                \widehat\eta_{a+1}=\widetilde\eta_{a+1}.
            \end{equation*}
            Both sides are probability measures on $\mathcal R\times\mathcal U$.
            It is enough to establish equality on sets of the form $B_{\mathcal R}\times B_{\mathcal U}$, where $B_{\mathcal R}\subseteq\mathcal R$ and $B_{\mathcal U}\subseteq\mathcal U$ are Borel.

            By the definition of $\widehat\eta_{a+1}$ in
            \eqref{eq:appendix-signed-designed-distribution},
            \begin{align}
                &\widehat\eta_{a+1}
                \bigl(B_{\mathcal R}\times B_{\mathcal U}\bigr)
                \notag\\
                ={}&
                \eta_{a+1}
                \left(
                \left\{
                (u',h',\rho',y'):
                \begin{array}{l}
                    g_{a+1}(h',y')\in B_{\mathcal R},\\
                    u'\in B_{\mathcal U}
                \end{array}
                \right\}
                \right).
                \label{eq:appendix-signed-next-pushforward}
            \end{align}
            Under the stationary law of motion of the original mechanism, a current state $(u,h,\rho,y)$, a next-period payoff $u'$, and a next public draw $y'$ generate the next state
            \begin{equation*}
                \left(
                u',
                h\oplus(\pi_a(u,h,\rho,y),y),
                \rho\oplus\sigma_a(u,h,\rho,y),
                y'
                \right).
            \end{equation*}
            Substituting this expression into
            \eqref{eq:appendix-signed-next-pushforward} gives
            \begin{align}
                &\widehat\eta_{a+1}
                \bigl(B_{\mathcal R}\times B_{\mathcal U}\bigr)
                \notag\\
                ={}&
                \int_{\mathcal U\times\mathcal H_a
                \times\mathcal R_a^m\times\mathcal Y}
                \int_{\mathcal U}\int_{\mathcal Y}
                \mathbf 1
                \left\{
                g_{a+1}
                \bigl(
                h\oplus(\pi_a(u,h,\rho,y),y),y'
                \bigr)
                \in B_{\mathcal R}
                \right\}
                \notag\\
                &\hspace{8em}\times
                \mathbf 1\{u'\in B_{\mathcal U}\}
                \,\lambda_{\mathcal Y}(dy')
                Q_a^\star
                \bigl(
                du'\mid u,\pi_a(u,h,\rho,y)
                \bigr)
                \eta_a(du,dh,d\rho,dy).
                \label{eq:appendix-signed-next-original-law}
            \end{align}
            The updated message record does not appear in the indicator because the designed score $g_{a+1}(h',y')$ depends only on the next physical history and next public draw.

            For notational convenience, define
            \begin{equation*}
                s_a(u,h,y)
                :=
                d_a\bigl((g_a(h,y),u)\mid P\bigr).
            \end{equation*}
            By \eqref{eq:appendix-signed-assignment-equivalence},
            \begin{equation*}
                \pi_a(u,h,\rho,y)=s_a(u,h,y)
            \end{equation*}
            for $\eta_a$-almost every $(u,h,\rho,y)$.
            We may therefore replace $\pi_a(u,h,\rho,y)$ by $s_a(u,h,y)$ in
            \eqref{eq:appendix-signed-next-original-law} without changing the value of
            the integral.
            We obtain
            \begin{align}
                &\widehat\eta_{a+1}
                \bigl(B_{\mathcal R}\times B_{\mathcal U}\bigr)
                \notag\\
                ={}&
                \int
                \Biggl[
                \int_{\mathcal Y}
                \mathbf 1
                \left\{
                g_{a+1}
                \bigl(
                h\oplus(s_a(u,h,y),y),y'
                \bigr)
                \in B_{\mathcal R}
                \right\}
                \lambda_{\mathcal Y}(dy')
                \Biggr]
                \notag\\
                &\qquad\times
                \Biggl[
                \int_{\mathcal U}
                \mathbf 1\{u'\in B_{\mathcal U}\}
                Q_a^\star
                \bigl(
                du'\mid u,s_a(u,h,y)
                \bigr)
                \Biggr]
                \eta_a(du,dh,d\rho,dy).
                \label{eq:appendix-signed-next-factorized}
            \end{align}
            The first term in brackets is, by
            \eqref{eq:appendix-signed-transition},
            \begin{equation*}
                \widehat Q_a
                \bigl(
                B_{\mathcal R}
                \mid
                g_a(h,y),s_a(u,h,y)
                \bigr),
            \end{equation*}
            while the second is
            \begin{equation*}
                Q_a^\star
                \bigl(
                B_{\mathcal U}
                \mid
                u,s_a(u,h,y)
                \bigr).
            \end{equation*}
            Consequently,
            \begin{align}
                &\widehat\eta_{a+1}
                \bigl(B_{\mathcal R}\times B_{\mathcal U}\bigr)
                \notag\\
                ={}&
                \int
                \widehat Q_a
                \left(
                B_{\mathcal R}
                \mid
                g_a(h,y),
                d_a((g_a(h,y),u)\mid P)
                \right)
                \notag\\
                &\qquad\times
                Q_a^\star
                \left(
                B_{\mathcal U}
                \mid
                u,
                d_a((g_a(h,y),u)\mid P)
                \right)
                \eta_a(du,dh,d\rho,dy).
                \label{eq:appendix-signed-next-before-pushforward}
            \end{align}

            To pass from the original state distribution $\eta_a$ to the designed distribution $\widehat\eta_a$, define the measurable function
            \begin{align*}
                \Psi_a(r,u)
                :={}&
                \widehat Q_a
                \left(
                B_{\mathcal R}
                \mid
                r,d_a((r,u)\mid P)
                \right)
                \\
                &\times
                Q_a^\star
                \left(
                B_{\mathcal U}
                \mid
                u,d_a((r,u)\mid P)
                \right).
            \end{align*}
            The integrand in
            \eqref{eq:appendix-signed-next-before-pushforward} is precisely
            $\Psi_a(g_a(h,y),u)$.
            Moreover, by the definition of $\widehat\eta_a$ as the image of $\eta_a$ under
            \begin{equation*}
                (u,h,\rho,y)\longmapsto(g_a(h,y),u),
            \end{equation*}
            we have, for every bounded measurable function $\Psi:\mathcal R\times\mathcal U\to\mathbb R$,
            \begin{equation}
                \int_{\mathcal R\times\mathcal U}
                \Psi(r,u)\,\widehat\eta_a(dr,du)
                =
                \int
                \Psi(g_a(h,y),u)\,
                \eta_a(du,dh,d\rho,dy).
                \label{eq:appendix-signed-pushforward-identity}
            \end{equation}
            Applying \eqref{eq:appendix-signed-pushforward-identity} to $\Psi_a$ yields
            \begin{align}
                &\widehat\eta_{a+1}
                \bigl(B_{\mathcal R}\times B_{\mathcal U}\bigr)
                \notag\\
                ={}&
                \int_{\mathcal R\times\mathcal U}
                \widehat Q_a
                \left(
                B_{\mathcal R}
                \mid
                r,d_a((r,u)\mid P)
                \right)
                Q_a^\star
                \left(
                B_{\mathcal U}
                \mid
                u,d_a((r,u)\mid P)
                \right)
                \widehat\eta_a(dr,du).
                \label{eq:appendix-signed-designed-law}
            \end{align}
            The right-hand side is exactly $\widetilde\eta_{a+1} (B_{\mathcal R}\times B_{\mathcal U})$.
            Hence $\widehat\eta_{a+1}$ and $\widetilde\eta_{a+1}$ agree on every measurable rectangle.
            Thus,
            \begin{equation*}
                \widehat\eta_{a+1}=\widetilde\eta_{a+1}.
            \end{equation*}
            Together with $\widehat\eta_1=\widehat p\otimes p^\star$, this proves inductively that $(\widehat\eta_a)_{a\in\mathcal A}$ is exactly the stationary family generated by $P$ in the designed score economy.

            For every school $s$, aggregate demand at $P$ is consequently
            \begin{align*}
                D^s(P)
                &=
                \frac1A\sum_{a=1}^A
                \widehat\eta_a
                \left(
                \{(r,u):d_a((r,u)\mid P)=s\}
                \right)
                \\
                &=
                \frac1A\sum_{a=1}^A
                \eta_a
                \left(
                \left\{
                (u,h,\rho,y):
                d_a((g_a(h,y),u)\mid P)=s
                \right\}
                \right)
                \\
                &=
                \frac1A\sum_{a=1}^A
                \eta_a
                \left(
                \{(u,h,\rho,y):\pi_a(u,h,\rho,y)=s\}
                \right)
                \\
                &=
                \mu^s(\pi)
                \leq q^s,
            \end{align*}
            where the second equality follows from
            \eqref{eq:appendix-signed-designed-distribution} and the third from
            \eqref{eq:appendix-signed-assignment-equivalence}. Because every component
            of $P$ is zero, these capacity inequalities are sufficient for market clearing.

            For each designed type, choose a report that ranks schools according to their dynamic choice-specific values, resolving ties with a fixed ordering, and let $\widehat D$ be the resulting static reported-demand function at the stationary distribution.
            Reported and dynamic demand agree at $P$, so
            \begin{equation*}
                P\in\mathcal C(\widehat D).
            \end{equation*}
            Since the cutoff domain is $[0,1]^S$, the zero vector is the smallest admissible cutoff vector.
            It follows that
            \begin{equation*}
                \operatorname{DA}(\widehat D)=P.
            \end{equation*}
            The constructed reports and distributions therefore form a stationary truthful equilibrium under repeated agent-proposing DA.

            Let $\widehat\pi_a$ denote the allocation induced by this equilibrium.
            Because the equilibrium cutoff is $P$ and the reports rank schools by their dynamic choice-specific values,
            \begin{equation*}
                \widehat\pi_a(r,u)
                =
                d_a((r,u)\mid P)
            \end{equation*}
            for $\widehat\eta_a$-almost every $(r,u)$.
            Hence, for every age $a$, Borel set $B\subseteq\mathcal U$, and school $s\in\mathcal S_0$,
            \begin{align*}
                &\widehat\eta_a
                \left(
                \{(r,u):u\in B,\ \widehat\pi_a(r,u)=s\}
                \right)
                \\
                ={}&
                \widehat\eta_a
                \left(
                \{(r,u):u\in B,\ d_a((r,u)\mid P)=s\}
                \right)
                \\
                ={}&
                \eta_a
                \left(
                \left\{
                (u,h,\rho,y):
                u\in B,\
                d_a((g_a(h,y),u)\mid P)=s
                \right\}
                \right)
                \\
                ={}&
                \eta_a
                \left(
                \{(u,h,\rho,y):u\in B,\ \pi_a(u,h,\rho,y)=s\}
                \right).
            \end{align*}
            The second equality follows from
            \eqref{eq:appendix-signed-designed-distribution}, and the last one from
            \eqref{eq:appendix-signed-assignment-equivalence}. This is precisely the
            equivalence condition in \eqref{eq:equivalent-allocations}.
        \end{proof}

\section{Additional results and proofs for \Cref{sec: applications}}
\label{app: constrained eff}

\subsection{Framework and method to find a constrained efficient allocation}
\label{app: constrained eff - method}

\subsubsection{Complete information}
\label{app: constrained eff - method - complete info}

We use the normalization of \Cref{sec: applications - constrained efficient}: $M_{a,s}(x)$ is a within-cohort share, and $M_{a,s}(x)/A$ is its population mass. Let $\mathcal A_\Omega\subseteq\mathbb R_+^{A\times S}$ be the nonempty polytope of original feasible aggregate shares, including the cohort inequalities $\sum_{s\in\schools}M_{a,s}\leq1$ and the school capacities. Then $\mathcal C=\{x:M(x)\in\mathcal A_\Omega\}$; the outside-option share is recovered from each row.

The main text defines allocations on the fixed space $(\bar{\utilspace}\times[0,1],p\otimes\lambda)$. With $B=z\sim U[0,1]$, the law of $(\bar u,B)$ is $m=p\otimes\lambda$. Any competing allocation $\pi(\bar u,z)$ therefore corresponds to the career $y_\pi(B,\bar u):=\pi(\bar u,B)$. This identification preserves aggregate assignments and every realized continuation-utility comparison; it does not restrict the comparison to affordable careers or to allocations generated by a pseudo-market. Write $y_x(B,\bar u)\in\schoolsout^A$ for a career and $x_{a,B,\bar u,s}=\mathbf1\{y_{x,a}(B,\bar u)=s\}$ for its indicator representation.

For a career $y\in\schoolsout^A$, write
\[
 U_a(y;\bar u):=\sum_{t=a}^{A}\delta^{t-a}\bar u_t(y_t)
\]
for its continuation utility from age $a$.

\paragraph{The nonnegative-payoff relaxation.}
For nonnegative flow payoffs, define
\[
 \operatorname{lcs}(\mathcal A_\Omega)
 =\{M\geq0:\text{there exists }M'\in\mathcal A_\Omega\text{ with }M\leq M'\}.
\]
The relaxation contains $\mathcal A_\Omega$; it is not in general a subset of $\mathcal A_\Omega$.
\begin{lemma}[Lower-contour-set representation]
\label{lemma: lcs rep}
There is a finite family $\Omega^\star$ with $\alpha^{\star c}_{a,s}\geq0$ and $b^{\star c}\geq0$ such that
\[
 \operatorname{lcs}(\mathcal A_\Omega)
 =\left\{M\geq0:\sum_{a,s}\alpha^{\star c}_{a,s}M_{a,s}
                       \leq b^{\star c}\quad(c\in\Omega^\star)\right\}.
\]
\end{lemma}
\begin{proof}
This is Lemma~1 of \citet{echeniqueConstrainedPseudoMarketEquilibrium2021}, applied to the aggregate polytope. In particular, $\mathcal A_\Omega-\mathbb R_+^{A\times S}$ is a polyhedron. Any nontrivial supporting upper inequality for this downward-closed set has nonnegative coefficients: otherwise decreasing the coordinate with a negative coefficient would violate the inequality. Intersect with the nonnegative orthant to obtain the displayed representation. Since $0\in\operatorname{lcs}(\mathcal A_\Omega)$, the bounds can be chosen nonnegative. Capacities and the cohort inequalities may be included as redundant inequalities without changing the set.
\end{proof}

Set $\alpha^{\star c}_{a,\out}=0$ and put $\mathcal C^\star=\{x:M(x)\in\operatorname{lcs}(\mathcal A_\Omega)\}$. Thus $\mathcal C\subseteq\mathcal C^\star$. At prices on $\Omega^\star$,
\begin{equation}\label{eq:bridge}
 \Phi_c^\star(x)=\sum_{a,s}\alpha^{\star c}_{a,s}M_{a,s}(x)
 =\int\sum_{a=1}^{A}\alpha^{\star c}_{a,y_{x,a}(B,\bar u)}\,m(d\bar u,dB).
\end{equation}
The nonnegative school prices are $P_{a,s}=\sum_{c\in\Omega^\star}\alpha^{\star c}_{a,s}P_c$, and $\Pi_P(y)=\sum_aP_{a,y_a}$. The lifetime constraint $\Pi_P(y)\leq B$ is equivalent to every prefix constraint because expenditures are nonnegative. For this auxiliary market, use \Cref{def:signed-pseudo-equilibrium} with the priced family $\Omega^\star$, the functions $\Phi_c^\star$, and feasibility in $\mathcal C^\star$. Equilibrium optimality will recover membership in the original set $\mathcal C$.

\begin{proposition}[Existence with nonnegative payoffs]\label{prop:pf-existence}
Under \Cref{ass: complete info no indiff} and the uniform budget law, a stationary pseudo-market equilibrium for the nonnegative-payoff relaxation exists, and every such equilibrium allocation belongs to $\mathcal C$.
\end{proposition}

\begin{theorem}[Efficiency with nonnegative payoffs]\label{thm:pf}
Under \Cref{ass: complete info no indiff}, every stationary pseudo-market equilibrium allocation for the nonnegative-payoff relaxation is dynamically $\mathcal C$-constrained efficient. It admits the implementation of \Cref{prop: constrained eff implementation}.
\end{theorem}

The existence proof is in \Cref{app:ci-existence}; the expenditure proof in \Cref{app:pf efficiency} also covers the signed-price and grant extensions.

\paragraph{Directly priced constraints and released credits.}
In the general environment of \Cref{sec: applications - constrained efficient}, utilities lie in $[-1,1]$ and the original coefficients and bounds may be signed. We price $\Omega$ directly and do not use the lower-contour-set relaxation. A common formulation of the individual problem is
\begin{equation}\label{eq:app-general-budget}
 \max_{y\in\schoolsout^A}U_1(y;\bar u)
 \quad\text{subject to}\quad
 \sum_{t=1}^{a}P_{t,y_t}(P)\leq W_a(B)\quad(a=1,\ldots,A).
\end{equation}
The fixed initial-budget model has $g_1(B)=B$, $g_a(B)=0$ for $a\geq2$, and $W_a(B)=B$. Announced grants give the general $W_a$ of \eqref{eq:grant-menu}. At fixed $P$, $W_a(B)$ is the same for every alternative career, even when a past negatively priced assignment has increased the remaining balance. This exogeneity is the property used in the welfare proof. We first describe the grant extension and then turn to learning.

\begin{proposition}[Signed-price equilibria]\label{prop:signed-constrained-implementation}
Maintain \Cref{ass: complete info no indiff} and let $B\sim U[0,1]$ independently of payoffs.
\begin{enumerate}[label=(\roman*),nosep]
\item Every stationary pseudo-market equilibrium in \Cref{def:signed-pseudo-equilibrium} is dynamically $\mathcal C$-constrained efficient and admits a truthful stationary DA implementation.
\item If \Cref{ass:signed-boundary-control} holds for the uniform budget law, such an equilibrium exists.
\end{enumerate}
\end{proposition}

\subsubsection{Announced grants and the right to stay}
\label{app:IR-grant-formulation}

Constrained efficiency does not by itself protect an incumbent's opportunity to retain her school. The designer can provide this opportunity by announcing when credits become available, while continuing to prohibit borrowing against future grants.

An \emph{admissible announced grant schedule} consists of bounded nonnegative measurable functions $g_a:[0,1]\to\mathbb R_+$, with cumulative releases
\begin{equation}\label{eq:grant-menu}
 W_0(B)=0,\qquad W_a(B)=\sum_{t=1}^{a}g_t(B),\qquad
 \mathcal Y^g(B,P)=\left\{y\in\schoolsout^A:
 \sum_{t=1}^{a}P_{t,y_t}(P)\leq W_a(B)\ \ \forall a\right\}.
\end{equation}
We assume that each $W_a$ is continuous and strictly increasing in $B$. The full schedule is announced at entry; grants can be used only at their release age and afterward. The draw $B$ indexes this schedule and need not equal total lifetime credits.

\begin{definition}[Stationary pseudo-market equilibrium with grants]
\label{def:grant-pseudo-equilibrium}
For a fixed admissible schedule $g$, a pair $(x^\star,P^\star)$ is a stationary pseudo-market equilibrium if it satisfies \Cref{def:signed-pseudo-equilibrium}, with $\mathcal Y^g(B,P^\star)$ replacing $\mathcal Y(B,P^\star)$ in the individual problem.
\end{definition}

Let $\mathcal H_a^g(B,P)$ denote the set of assignment histories
$h=(y_1,\ldots,y_{a-1})$ satisfying the cumulative budget constraints
at every age $t<a$. After the age-$a$ grant, the balance and menu are
\begin{equation}\label{eq:grant-current-menu}
 \begin{aligned}
 R_a^g(B,h;P)&=W_a(B)-\sum_{t<a}P_{t,y_t}(P),\\
 \mathcal M_a^g(B,h;P)&=\{\out\}\cup
       \{s\in\schools:P_{a,s}(P)\leq R_a^g(B,h;P)\}.
 \end{aligned}
\end{equation}
An affordable purchase leaves a nonnegative balance, and the next balance is $R_a^g-P_{a,y_a}+g_{a+1}(B)$.

\begin{definition}[The right to stay]\label{def:expost-IR-grants}
The budget menus at $P$ guarantee the right to stay if, for every $B\in[0,1]$, every $a=2,\ldots,A$, and every $h\in\mathcal H_a^g(B,P)$,
\begin{equation}\label{eq:retention-right}
                    y_{a-1}\in\mathcal M_a^g(B,h;P).
\end{equation}
An equilibrium guarantees the right to stay if its supporting menus have this property at $P^\star$.
\end{definition}

The right applies after any individually affordable history, including a deviation from equilibrium choices. Repeated renewal allows an agent to remain at her incumbent school until retirement; she may also leave for the outside option. Thus her optimal continuation value is at least the value of staying.

\begin{assumption}
\label{ass:IR-age-profile}
For every $a<A$, there is a finite $K_a\geq0$ such that
\begin{equation}\label{eq:IR-age-profile}
       \alpha^c_{a+1,s}\leq K_a\alpha^c_{a,s}
       \qquad\text{for every }c\in\Omega,\ s\in\schools.
\end{equation}
\end{assumption}

By definition of school prices, the condition implies $P_{a+1,s}(P)\leq K_aP_{a,s}(P)$ for every $P\geq0$. Ordinary capacities imply $K_a\geq1$.

For a fixed admissible $g$, let $x^{g,P}$ denote optimal demand under $\mathcal Y^g(B,P)$ and put $D_c^g(P)=\Phi_c(x^{g,P})$.
\begin{assumption}[Boundary control with grants]\label{ass:IR-BC}
Given an admissible grant schedule $g$ and a finite price box $\mathcal P_L=\prod_{c\in\Omega}[0,L_c]$, with $L\gg0$, boundary control holds on $\mathcal P_L$ if
\begin{equation}\label{eq:IR-BC}
 P\in\mathcal P_L,\quad P_c=L_c
       \quad\Longrightarrow\quad D_c^g(P)\leq b^c
       \qquad(c\in\Omega).
\end{equation}
\end{assumption}

\begin{proposition}[The right to stay and constrained efficiency]
\label{prop:IR-constrained-implementation}
Maintain \Cref{ass: complete info no indiff}. Under \Cref{ass:IR-age-profile}, for every finite price box $\mathcal P_L$ there exists an admissible announced grant schedule $g^L$ such that:
\begin{enumerate}[label=(\roman*),nosep]
\item Every stationary pseudo-market equilibrium for $g^L$ with prices in $\mathcal P_L$ is dynamically $\mathcal C$-constrained efficient and guarantees the right to stay. Its allocation is implementable in a truthful stationary equilibrium under repeated agent-proposing DA.
\item If \Cref{ass:IR-BC} holds for $g^L$ on the same
box $\mathcal P_L$, then a stationary pseudo-market equilibrium exists.
\end{enumerate}
\end{proposition}

\Cref{app:IR-grant-construction} constructs the schedule, and \Cref{app: constrained eff - implementation proofs} gives an implementation preserving the continuation menus and protecting incumbents.

\paragraph{Capacities, novice ceilings, and an assignment floor.}
A useful combination of directly priced constraints is
\begin{equation}\label{eq:IR-policy-constraints}
 \begin{aligned}
 Q_s(x)&:=\frac1A\sum_{a=1}^{A}M_{a,s}(x)\leq q^s,\\
 N_s(x)&:=\frac1A\sum_{a\leq a_0}M_{a,s}(x)\leq n^s,\\
 \mathsf M(x)&:=\frac1A\sum_{a=1}^{A}\sum_{s\in\schools}M_{a,s}(x)
                      \geq\underline m,
 \qquad 1\leq a_0<A.
 \end{aligned}
\end{equation}
A novice ceiling proportional to capacity is $n^s=\kappa q^s$. The floor prevents the policy from being satisfied merely by leaving too many agents unassigned. With nonnegative multipliers $\mu_s,\nu_s,\lambda$, respectively, the school prices are
\begin{equation}\label{eq:IR-policy-prices}
 P_{a,s}(P)=\frac{\mu_s+\nu_s\mathbf1\{a\leq a_0\}-\lambda}{A}.
\end{equation}
Capacity contributes a constant positive coefficient, the novice surcharge vanishes with seniority, and the floor contributes $-1/A$ at every age. Hence \eqref{eq:IR-age-profile} holds with $K_a=1$, even when prices are negative; no lower-contour-set pre-processing is needed. If $\lambda\leq\overline\lambda$ on the chosen box and $d=\overline\lambda/A$, the construction specializes to
\begin{equation}\label{eq:IR-policy-grants}
 \begin{aligned}
 g_1^L(B)&=B,&
 g_{a+1}^L(B)&=W_a^L(B)+(a-1)d,\\
 W_a^L(B)&=2^{a-1}B+(2^{a-1}-a)d.&
 \end{aligned}
\end{equation}
The first grants are $B,B,2B+d,4B+3d$. Under boundary control for these grants on the same box, \Cref{prop:IR-constrained-implementation} supplies an equilibrium satisfying all three constraints, with the right to stay and dynamic constrained efficiency.

\subsubsection{Incomplete information}
\label{app: constrained eff - method - incomplete info}

We give a common learning extension of the initial-budget construction in \Cref{sec: applications - constrained efficient}, its nonnegative-payoff case, and the announced-grant extension. Flow payoffs belong to a Borel subset $\utilspace_0$ of $[-1,1]^S$, with $u(\out)=0$; the baseline restricts $\utilspace_0$ to $[0,1]^S$. Entrants draw $B\sim U[0,1]$ and $u_1\sim p^\star$ independently. Future payoffs follow measurable, price-independent kernels
\[
 Q_a^\star(du'\mid u),\qquad a=1,\ldots,A-1.
\]
\emph{Payoff transitions are assignment-independent.} The joint law of the budget draw and full payoff path is
\begin{equation}\label{eq:app-learning-law}
 m_B(dB,du_{1:A})=dB\,p^\star(du_1)\prod_{a=1}^{A-1}Q_a^\star(du_{a+1}\mid u_a).
\end{equation}
The agent observes $h_a=(u_1,\ldots,u_a)$ at age $a$, not future realizations. Let $m_{B,a}$ be the marginal law of $(B,h_a)$. A pure allocation is a collection of measurable, nonanticipating rules $x_a(B,h_a)\in\schoolsout$. Its aggregate shares are
\[
 M_{a,s}(x)=m_{B,a}\{(B,h_a):x_a(B,h_a)=s\}.
\]
All welfare comparisons below are between nonanticipating rules for the same realized $(B,u_{1:A})$. The assignment-independent law makes this common-path comparison well defined.

Use $\mathcal I=\Omega^\star$ for the baseline, with its transformed coefficients and bounds, and $\mathcal I=\Omega$ for the signed-price and retention extensions. In this subsection, write $(\alpha^c,b^c)_{c\in\mathcal I}$ for whichever family is priced, and $\Phi_c(x)=\int\sum_a\alpha^c_{a,x_a(B,h_a)}\,dm_B$. Original feasibility always means $x\in\mathcal C$; in the baseline, every original-feasible allocation also satisfies all priced inequalities.

\paragraph{Sequential demand.}
Fix an admissible announced grant schedule $g$, including the initial-budget special case. The state is $(B,R,u)$, where $R\geq0$ is the balance after the current grant. Retaining $B$ matters because future releases depend on it. Let
\[
 \mathcal F_a(R;P)=\{\out\}\cup\{s\in\schools:P_{a,s}(P)\leq R\}.
\]
The Bellman recursion is
\begin{align}
 V_A^{P,g}(B,R,u)&=\max_{s\in\mathcal F_A(R;P)}u(s),\label{eq:learning-terminal}\\
 V_a^{P,g}(B,R,u)&=\max_{s\in\mathcal F_a(R;P)}
 \left\{u(s)+\delta\int V_{a+1}^{P,g}
    \bigl(B,R-P_{a,s}(P)+g_{a+1}(B),u'\bigr)Q_a^\star(du'\mid u)\right\}.
 \label{eq:learning-bellman}
\end{align}
Finite-horizon backward induction gives bounded measurable values and measurable maximizing choices, since the action set is finite. Fix one ordering of $\schoolsout$ and choose the first maximizer throughout. Prices and credits do not enter utility directly. In particular, $V_a^{P,g}(B,R,u)$ is weakly increasing in $R$: any continuation feasible with fewer credits can be followed with more credits.

The selected policy $x^{g,P}$ is obtained by applying this recursion to the induced balances
\begin{equation}\label{eq:learning-residual}
 R_a^x(B,h_a;P)=W_a(B)-\sum_{t<a}P_{t,x_t(B,h_t)}(P).
\end{equation}
The same selected policy for each entering cohort generates stationary age-specific state distributions. In the next definition, the fixed tie-breaking convention is part of the demand rule; competing allocations in the welfare comparison are not restricted by it.

\begin{definition}[Stationary sequential pseudo-market equilibrium]
\label{def: stationary eq constraints - incomplete info}
For a fixed $g$, a pair $(x^\star,P^\star)$ is a stationary sequential pseudo-market equilibrium if $P^\star\in\mathbb R_+^{\mathcal I}$, $x^\star=x^{g,P^\star}$ almost everywhere, $x^\star\in\mathcal C$, and
\[
 P_c^\star[b^c-\Phi_c(x^\star)]=0\qquad(c\in\mathcal I).
\]
Thus the chosen assignment is affordable and sequentially optimal at every age, for $m_{B,a}$-almost every observed history. For the baseline, the same definition can initially be imposed with feasibility in $\mathcal C^\star$; \Cref{prop:mkA-existence} recovers original feasibility.
\end{definition}

We separate the assumptions used for welfare from those used for continuity and existence.
\begin{assumption}[No flow-payoff ties]\label{ass:mkA-generic}
For every age $a$ and distinct $s,t\in\schoolsout$,
\[
 m_{B,a}\{(B,h_a):u_a(s)=u_a(t)\}=0.
\]
\end{assumption}

\begin{assumption}[Small future payoffs]\label{ass:mkA-dispersion}
For every $a<A$, every $\varepsilon>0$, and $m_{B,a}$-almost every $(B,h_a)$,
\begin{equation}\label{eq:learning-small-future}
 \Pr\!\left(\max_{t=a+1,\ldots,A}\max_{s\in\schools}|u_t(s)|<\varepsilon
                         \ \middle|\ h_a\right)>0.
\end{equation}
\end{assumption}

The absolute value is essential for signed payoffs. In the nonnegative baseline, \eqref{eq:learning-small-future} reduces to the one-sided small-payoff condition. It says that no strictly positive current loss can be guaranteed compensation by future assignments in every realization. Absolute continuity of $p^\star$ and all transition laws, together with full support of the kernels on $[-1,1]^S$ (or $[0,1]^S$ in the baseline), is a sufficient package: absolute continuity rules out ties, and full support gives the small-payoff event successively over the finite remaining horizon. Full support alone does not rule out atoms on indifference sets. Neither assumption implies that realized future payoffs are known today.

Let $D_c^g(P)=\Phi_c(x^{g,P})$. In contrast with an additional demand-continuity assumption, \Cref{lem:all-demand-continuity} below proves continuity for this budget architecture: for almost every $B$, a sufficiently small price change leaves the entire finite tree of affordable assignment histories unchanged. The associated stochastic decision problem and the fixed-tie-breaking policy are then unchanged as well. No continuity of the kernels in current payoffs is needed for that argument.

\begin{proposition}[Existence under learning]\label{prop:mkA-existence}
For an admissible announced grant schedule, selected sequential demand is continuous in $P$.
\begin{enumerate}[label=(\roman*),nosep]
\item In the nonnegative-payoff baseline with its pre-processed constraints and $W_a(B)=B$, a stationary sequential pseudo-market equilibrium exists under \Cref{ass:mkA-generic}.
\item With signed payoffs and directly priced constraints, a stationary sequential pseudo-market equilibrium exists whenever boundary control holds for $D^g$ on a finite box.
\end{enumerate}
\end{proposition}

Existence in part (ii) does not require Assumptions~\ref{ass:mkA-generic} or~\ref{ass:mkA-dispersion}. Part (i) uses strictly positive school payoffs almost surely to lift the relaxation to the original set. Boundary control in part (ii) concerns sequential demand for the chosen grants, not the complete-information demand of a different economy.

For a full history $\omega=(B,u_{1:A})$, define
\[
 U_a(x;\omega)=\sum_{t=a}^{A}\delta^{t-a}u_t\bigl(x_t(B,h_t)\bigr).
\]
\begin{definition}[Ex-post dynamic constrained efficiency]\label{def:learning-expost-efficiency}
A nonanticipating allocation $x^\star\in\mathcal C$ is ex-post dynamically $\mathcal C$-constrained efficient if no nonanticipating $x\in\mathcal C$ satisfies
\[
 U_a(x;\omega)\geq U_a(x^\star;\omega)
 \quad\text{for every }a,\quad m_B\text{-almost every }\omega,
\]
with a strict inequality at some age on a positive-measure set. Weak ex-post dominance means only the weak inequalities.
\end{definition}

\begin{theorem}[Efficiency under learning]\label{thm:mkA}
Under Assumptions~\ref{ass:mkA-generic} and~\ref{ass:mkA-dispersion}, every stationary sequential pseudo-market equilibrium, with finite signed school prices and any admissible announced grant schedule, is ex-post dynamically $\mathcal C$-constrained efficient. Its selected allocation is implementable in a truthful stationary equilibrium under repeated agent-proposing DA.
\end{theorem}

The welfare proof, in \Cref{app:mkA efficiency}, first shows that ex-post continuation dominance requires weakly higher current flow payoffs at every observed history. It then uses assignment-independent learning and the monotonicity of continuation value in credits to infer weakly higher current expenditure, with strict inequality wherever flow utility improves. Signed prices and later grants do not affect either comparison. This is an ex-post criterion among nonanticipating policies, not interim Pareto efficiency or efficiency against a planner who observes future payoff realizations.

\begin{corollary}[Learning and the right to stay]\label{cor:learning-IR}
Suppose \Cref{ass:IR-age-profile} holds. For each finite $\mathcal P_L$, the grant schedule $g^L$ constructed for \Cref{prop:IR-constrained-implementation} gives the right to stay after every affordable assignment history at every $P\in\mathcal P_L$, also under learning. If boundary control holds for its sequential demand on that same box, an equilibrium in the box exists. Under Assumptions~\ref{ass:mkA-generic} and~\ref{ass:mkA-dispersion}, it is ex-post dynamically $\mathcal C$-constrained efficient and has a menu-preserving DA implementation with incumbent protection.
\end{corollary}

The opportunity guarantee is unchanged by learning. If $k$ is the current incumbent at age $a$, its value implication is now
\begin{equation}\label{eq:learning-retention-value}
 V_a^{P,g}(B,R,u_a)\geq
 \max\left\{0,\ \mathbb E\!\left[\sum_{t=a}^{A}\delta^{t-a}u_t(k)\mid h_a\right]\right\}
\end{equation}
for every affordable individual history. Staying is feasible after every realization, but sequential optimality compares expected continuations: it does not promise that the chosen realized continuation beats staying on every future sample path. The welfare and retention statements therefore use distinct meanings of ``ex post.'' Assignment-dependent payoff transitions are not covered by \Cref{thm:mkA}; they would invalidate its cheaper-and-better-current-school comparison.

\subsubsection{Absorbing exit}\label{sec:absorbing-exit}

In the quantitative application, a teacher who leaves the profession does not return. Consider the learning environment of \Cref{app: constrained eff - method - incomplete info} with an absorbing outside option: allocations are nonanticipating rules such that $x_a=\out$ implies $x_t=\out$ for all $t>a$, and $\mathcal C$ is the set of such allocations satisfying~\eqref{eq:IR-policy-constraints}. Write $\tau$ for the exit date ($\tau=A+1$ if the agent never exits). Before $\tau$ an agent is matched every year. Sequential demand is given by~\eqref{eq:learning-terminal}--\eqref{eq:learning-bellman}, except that choosing $\out$ yields $0$ from then on; hence $V^{P,g}_a\ge0$, and $V^{P,g}_a$ is still weakly increasing in $R$. In the quantitative exploration, we work with prices~\eqref{eq:IR-policy-prices}. Write
\[
P_{a,s}=\pi_{a,s}-\frac{\lambda}{A},\qquad \pi_{a,s}=\frac{\mu_s+\nu_s\mathbf 1\{a\le a_0\}}{A}\ge0,
\]
so that $\pi$ collects the multipliers of the ceilings (capacities and novice ceilings) and $-\lambda/A$ is the credit of the assignment floor, the same for every school at a given age.

\begin{proposition}\label{prop:exit-efficiency}
With an absorbing outside option and the constraints~\eqref{eq:IR-policy-constraints}, under Assumptions~\ref{ass:mkA-generic} and~\ref{ass:mkA-dispersion}, every stationary sequential pseudo-market equilibrium, for any admissible announced grant schedule, is ex-post dynamically $\mathcal C$-constrained efficient.
\end{proposition}

Existence and implementation are as before: in \Cref{lem:all-demand-continuity} exit is a terminal node of the tree of affordable histories, and in \Cref{app:menu-preserving-implementation} it is the absorbing outside-only state. The right-to-stay construction of \Cref{app:IR-grant-construction} also applies unchanged: it guarantees renewal after every affordable history, and the histories of agents still in the market are among them.

\begin{proof}
Let $x\in\mathcal C$ weakly dominate an equilibrium $x^\star$, with exit dates $\tau$ and $\tau^\star$. By \Cref{lem:mkA-no-sacrifice}, $u_a(x_a)\ge u_a(x^\star_a)$ at every age, almost surely, and by \Cref{ass:mkA-generic} the inequality is strict whenever $x_a\neq x^\star_a$. We show that $x$ and $x^\star$ assign almost every agent the same career, so that no agent is strictly better off.

\emph{No earlier exit.} Let $H_a$ be the set of agents whom $x$ makes exit at age $a<\tau^\star$, a set determined by $(B,h_a)$. For them $u_t(x^\star_t)\le0$ for all $t\ge a$, strictly at $t=a$. Conditional on $(B,h_a)$, the expected value of their equilibrium choice at $a$ is therefore negative, below the value $0$ of exit, which contradicts optimality. Hence $H_a$ is null, and $\tau\ge\tau^\star$ almost surely.

\emph{Seats held after equilibrium exit.} Let $K$ be the set of agents with $\tau>\tau^\star$. At $a=\tau^\star$, $x$ gives them a school $s$ with $u_a(s)>0$. If $s$ were affordable, it would be worth more than exit, since $V^{P,g}_{a+1}\ge0$, which contradicts optimality. Hence it must be that $P_{a,s}>R^\star_a\ge0$, where $R^\star_a$ is her equilibrium balance, and $\pi_{a,s}>0$.

\emph{Aggregation.} Let $\Delta^\pi=\sum_a(\pi_{a,x_a}-\pi_{a,x^\star_a})$, with $\pi_{a,\out}=0$. Before $\min(\tau,\tau^\star)$ both choices are schools, so the argument of \Cref{lem:mkA-prices} gives $P_{a,x_a}\ge P_{a,x^\star_a}$, strictly if the choices differ; the floor credit cancels, so the same holds for $\pi$. Hence $\Delta^\pi\ge0$ for agents with $\tau=\tau^\star$, strictly if their careers differ; and $\Delta^\pi>0$ on $K$, since the term at $\tau^\star$ is positive and later terms are nonnegative. As in~\eqref{eq:aggregate-expenditure-identity}, applied to the ceilings only,
\[
\int\Delta^\pi\,dm_B=\sum_{c\ \text{ceiling}}P^\star_c\big[\Phi_c(x)-\Phi_c(x^\star)\big]\le0 .
\]
Hence $K$ is null and almost every agent has the same career under $x$ and $x^\star$.
\end{proof}

The argument extends to any family of ceilings with nonnegative coefficients together with floors whose coefficients depend on age only.

\subsubsection{Implementation via Deferred Acceptance}
\label{app: constrained eff - method - implementation}

Fix equilibrium prices and abbreviate the induced school prices by $P_{a,s}$. The budget mechanism records the budget draw and past assignments, but no reports. Both information structures use the same financial transition. Define the raw priority balance for school $s$ after $y_{<a}$ by
\begin{equation}\label{eq:raw-score-balance}
 r_s^{(a),B}=W_a(B)-\sum_{t<a}P_{t,y_t}-P_{a,s}.
\end{equation}
It evolves according to
\begin{equation}\label{eq:raw-score-update}
 r_{s'}^{(a+1),B}=r_{s'}^{(a),B}
       +P_{a,s'}-P_{a+1,s'}-P_{a,y_a}+g_{a+1}(B).
\end{equation}
At cutoff zero, $r_s^{(a),B}\geq0$ is exactly the current budget-affordability condition. The outside option is always available.

\begin{proposition}[Budget--score menu equivalence]\label{prop: menu equivalence}
The zero-cutoff menus from \eqref{eq:raw-score-balance} equal the budget menus after every affordable history. The set of accessible careers is exactly $\mathcal Y^g(B,P)$. This conclusion permits signed prices and later grants. In the baseline it reduces to $\{y:\Pi_P(y)\leq B\}$.
\end{proposition}

For $g_1(B)=B$ and no later grants, \eqref{eq:raw-score-update} gives the budget-independent bonuses
\begin{equation}\label{eq:baseline-additive-bonus}
 r_s^{(1),B}=B-P_{1,s},\qquad
 \beta_{s'}(s,a)=P_{a,s'}-P_{a+1,s'}-P_{a,s}.
\end{equation}
This is the additive priority formula used in the quantitative application. At fixed finite prices, a common positive scaling puts all scores along affordable histories in $[-1,1]$ without changing their signs; the same scaling is applied to the bonuses. Since no later grants depend on $B$ in this case, the score vector recovers the relevant residual balance.

With general grants, $B$ must also be retained to determine future releases. \Cref{app: constrained eff - implementation proofs} gives a bounded score encoding of $(B,y_{<a})$ that does so and, in the retention extension, gives incumbents a higher priority tier. Thus \eqref{eq:raw-score-update} is an accounting formula, not a claim that every grant rule can be implemented by budget-independent additive bonuses.

\begin{proposition}[Implementation of selected allocations]\label{prop:outcome}
Every complete-information equilibrium considered above, and every selected sequential equilibrium of \Cref{def: stationary eq constraints - incomplete info}, admits a truthful stationary implementation under repeated agent-proposing DA with zero cutoffs. The construction preserves individual continuation menus after every affordable history. When those menus satisfy \Cref{def:expost-IR-grants}, incumbency priority can also protect retention at other capacity-feasible aggregate histories.
\end{proposition}

In complete information the payoff path remains private information; under learning, the current payoff state evolves through the same $Q_a^\star$ in the budget and score systems. Equality of menus and next financial states makes the two Bellman problems identical. The proof in \Cref{app: constrained eff - implementation proofs} uses this direct correspondence; it does not impose absolute continuity on the deliberately designed, possibly deterministic score transitions. The positive-analysis acceptability restriction is not imposed on these signed-payoff applications.

\subsection{Continuity, existence, and fixed-point certificates}
\label{app: constrained eff - existence}

\subsubsection{Continuity of complete-information and sequential demand}
\label{app:demand-continuity}

\begin{lemma}[Continuity of demand]\label{lem:all-demand-continuity}
Assume $B\sim U[0,1]$ independently of payoffs, and fix finitely many signed constraint coefficients and an admissible grant schedule $g$ that is fixed as prices vary. Aggregate demand is continuous in $P$ both (i) under complete information and \Cref{ass: complete info no indiff}, and (ii) under the sequential demand rule of \Cref{app: constrained eff - method - incomplete info}. Part (ii) uses the fixed school-order tie-breaking rule, but neither \Cref{ass:mkA-generic} nor \Cref{ass:mkA-dispersion}.
\end{lemma}
\begin{proof}
Let $P^n\to P$ and fix the grant rule. For every finite assignment prefix $v=(v_1,\ldots,v_k)$, put
\[
 F_{k,v}(P)=\sum_{t=1}^{k}P_{t,v_t}(P).
\]
Each $F_{k,v}$ is linear and continuous. Since $W_k$ is strictly increasing, the equation $W_k(B)=F_{k,v}(P)$ has at most one solution in $B$. The set
\[
 \mathcal N_P=\bigcup_{k=1}^{A}\ \bigcup_{v\in\schoolsout^k}
             \{B:W_k(B)=F_{k,v}(P)\}
\]
is finite and has Lebesgue measure zero. Fix $B\notin\mathcal N_P$. Every difference $W_k(B)-F_{k,v}(P)$ is nonzero. Continuity and the finite number of prefixes imply that there is $n_0(B)$ such that, simultaneously for every $k,v$ and $n\geq n_0(B)$,
\begin{equation}\label{eq:finite-tree-stability}
 F_{k,v}(P^n)\leq W_k(B)
       \quad\Longleftrightarrow\quad F_{k,v}(P)\leq W_k(B).
\end{equation}
Thus the entire rooted tree of affordable assignment histories, including its menus after every affordable prefix, is identical.

Under complete information, the affordable career set is consequently identical. Outside the $p$-null set of utility ties, its maximizing career is unique and unchanged for $n\geq n_0(B)$.

Under learning, write the decision problem at a node as a function of $(B,v,u)$, where $v$ is the past assignment prefix and $u$ is the current payoff vector. Equation~\eqref{eq:finite-tree-stability} gives identical menus at every such node for $P^n$ and $P$. At terminal nodes, maximized payoffs and the fixed-order selected schools therefore coincide for every $u$. Suppose they coincide at every successor node. The current flow payoffs and the kernels $Q_a^\star$ are identical in both problems, as are the feasible actions and the successor nodes obtained by appending each action. Integrating the identical successor values and applying the same tie-breaking rule gives identical current values and selected schools. Backward induction proves identity at all nodes, for every current payoff vector. Starting from the root, the selected policies therefore coincide for every realized payoff history whenever $n\geq n_0(B)$. This argument compares corresponding history nodes, not equal numerical residual balances, which need not coincide across prices.

In either information structure, for almost every full type or payoff history the chosen assignments are eventually unchanged. Moreover,
\[
 \left|\sum_{a=1}^{A}\alpha^c_{a,x_a^{g,P^n}}\right|
       \leq\sum_{a=1}^{A}\max_{s\in\schoolsout}|\alpha^c_{a,s}|<\infty.
\]
The sampling law is fixed independently of prices. Dominated convergence therefore gives $D_c^g(P^n)\to D_c^g(P)$ for every constraint $c$.
\end{proof}

\subsubsection{Existence in the baseline and the signed-price extensions}
\label{app:ci-existence}\label{app:ii-existence}

For either information structure, let $\mathcal I$ be the priced family, $D_c^g$ its selected demand, and $z_c^g(P)=D_c^g(P)-b^c$. For $L\gg0$, define
\begin{equation}\label{eq:baseline-certification-map}
 T_{L,c}^g(P)=\min\{L_c,\max\{0,P_c+z_c^g(P)\}\}.
\end{equation}
\Cref{lem:all-demand-continuity} makes this a continuous self-map of the nonempty compact convex box $\mathcal P_L$. Brouwer's fixed-point theorem gives an exact fixed point $P^\star$. At any such point,
\begin{equation}\label{eq:fixedpoint-trichotomy}
 \begin{aligned}
 P_c^\star=0&\quad\Longrightarrow\quad z_c^g(P^\star)\leq0,\\
 0<P_c^\star<L_c&\quad\Longrightarrow\quad z_c^g(P^\star)=0,\\
 P_c^\star=L_c&\quad\Longrightarrow\quad z_c^g(P^\star)\geq0.
 \end{aligned}
\end{equation}
Indeed, the outer clipping cannot turn a strictly positive inner value into zero. At a coordinate strictly between the bounds neither clipping operation binds. At the upper bound the unclipped value is at least $L_c$.

If upper-face demand is at most $b^c$, the last inequality is also reversed, hence is an equality. Setting $x^\star=x^{g,P^\star}$ gives feasibility of every priced constraint, complementary slackness, and individual optimality. This proves \Cref{prop:signed-constrained-implementation}(ii), \Cref{prop:IR-constrained-implementation}(ii) for its fixed pair $(L,g^L)$, and \Cref{prop:mkA-existence}(ii). Without boundary control, only upper-bound coordinates remain to be checked; an exact fixed point is an equilibrium precisely when their excesses are all zero. In particular, a point below every upper bound suffices. The following remark records the resulting simulation certificate.

\begin{remark}[Equilibrium certification without boundary control]
\label{rem:baseline-certificate}
Fix the uniform budget law and, when relevant, a grant schedule. For a finite box $\mathcal P_L$, the continuous price map \eqref{eq:baseline-certification-map} has a fixed point. Under the maintained assumptions for the corresponding market, any exact fixed point below every upper face is a stationary pseudo-market equilibrium. More generally, an exact fixed point is an equilibrium if and only if excess demand is zero at every coordinate reaching its upper bound. In the nonnegative-payoff relaxation, the argument below recovers feasibility for the original constraints. Zero multipliers are allowed. The same test applies to complete-information, sequential, and announced-grant demand. This is a useful certificate for simulations, not a convergence claim for iterating the map.
\end{remark}

\paragraph{Automatic boundary control in the baseline.}
Here $\mathcal I=\Omega^\star$, all coefficients are nonnegative, and total credits are $B\leq1$. For a nonzero constraint set
\[
 \underline\alpha_c=\min\{\alpha^{\star c}_{a,s}:\alpha^{\star c}_{a,s}>0\},
 \qquad L_c>1/\underline\alpha_c.
\]
If the coefficient vector is zero, take any $L_c>0$; its bound is nonnegative. At $P_c=L_c$, any age-school cell with positive coefficient has $P_{a,s}\geq L_c\alpha^{\star c}_{a,s}>1$. Nonnegative prices make such a school unaffordable at that age, under both information structures. Hence $D_c(P)=0\leq b^{\star c}$. This remains valid when $b^{\star c}=0$: a fixed point may then touch the upper bound, but has zero excess there. The preceding fixed-point argument yields $M(x^\star)\in\operatorname{lcs}(\mathcal A_\Omega)$ and complementarity.

\paragraph{Recovery of original feasibility.}
Suppose $M^\star=M(x^\star)\notin\mathcal A_\Omega$. By membership in the lower contour set, there is $M'\in\mathcal A_\Omega$ with $M'\geq M^\star$, with a strict inequality in some cell $(a,s)$. Every priced inequality with $\alpha^{\star c}_{a,s}>0$ then satisfies
\[
 \Phi_c^\star(x^\star)
 <\sum_{a',s'}\alpha^{\star c}_{a',s'}M'_{a',s'}
 \leq b^{\star c}.
\]
Complementarity sets all such multipliers to zero, so $P_{a,s}^\star=0$. The row inequality for $M'$ gives
\[
 \sum_{s'}M_{a,s'}^\star<\sum_{s'}M'_{a,s'}\leq1.
\]
A positive mass of age-$a$ agents is consequently unassigned under $x^\star$.

Under complete information, \Cref{ass: complete info no indiff} implies $\bar u_a(s)>0$ almost surely in the nonnegative environment: otherwise two careers differing only between $s$ and $\out$ at age $a$ would tie on a positive-measure set. For an unassigned agent, replacing the age-$a$ outside option by the free school $s$, leaving every other assignment unchanged, preserves every budget inequality and strictly increases lifetime utility. This contradicts individual optimality.

Under learning, \Cref{ass:mkA-generic} similarly gives $u_a(s)>0$ almost surely. A currently unassigned agent can choose the free school at the same residual balance. It yields a strictly greater current payoff, exactly the same next balance, and the same payoff kernel. The Bellman continuation value is unchanged, again contradicting optimality. Thus $M^\star\in\mathcal A_\Omega$ under either information structure. This proves \Cref{prop:pf-existence} and \Cref{prop:mkA-existence}(i), including the original-feasibility assertion needed in \Cref{sec: applications - constrained efficient}.

\subsection{Constrained efficiency proofs}
\label{app: constrained eff - main thm proofs}

\subsubsection{Complete information: continuation expenditures}
\label{app:pf efficiency}

\begin{lemma}[Continuation expenditures]\label{lem:continuation-expenditures}
Fix finite signed school prices $(p_{a,s})$ with $p_{a,\out}=0$, a realized exogenous release schedule $(W_a)_{a=1}^A$, and a payoff path outside the null set of \Cref{ass: complete info no indiff}. Let $y^\star$ maximize $U_1$ subject to $\sum_{t\leq a}p_{t,y_t}\leq W_a$ for all $a$. If a career $y$ satisfies $U_a(y;\bar u)\geq U_a(y^\star;\bar u)$ at every age, then
\begin{equation}\label{eq:continuation-exp-order}
 \Delta_a:=\sum_{t=a}^{A}(p_{t,y_t}-p_{t,y_t^\star})\geq0
                    \qquad(a=1,\ldots,A),
\end{equation}
strictly whenever the two continuations from $a$ differ.
\end{lemma}
\begin{proof}
There are finitely many careers, so there is a single $p$-null set outside which every distinct pair has different lifetime utility. Distinct continuations also have different utility there: attach the same outside-option prefix to both and use $\delta>0$.

Set $\Delta_{A+1}=0$ and proceed backward. Suppose $\Delta_{a+1},\ldots,\Delta_{A+1}\geq0$. Identical continuations give $\Delta_a=0$. Otherwise weak dominance and no indifference imply $U_a(y;\bar u)>U_a(y^\star;\bar u)$. If $\Delta_a\leq0$, form $\widetilde y$ by following $y^\star$ before $a$ and $y$ from $a$ onward. For every $k\geq a$,
\begin{equation}\label{eq:continuation-splice}
 \sum_{t=1}^{k}p_{t,\widetilde y_t}
 =\sum_{t=1}^{k}p_{t,y_t^\star}+\Delta_a-\Delta_{k+1}
 \leq\sum_{t=1}^{k}p_{t,y_t^\star}\leq W_k.
\end{equation}
Earlier expenditures are unchanged. Thus the splice respects every release date without borrowing, but increases lifetime utility by $\delta^{a-1}[U_a(y;\bar u)-U_a(y^\star;\bar u)]>0$. This contradicts optimality and gives $\Delta_a>0$. Backward induction completes the proof.
\end{proof}

\paragraph{Proofs of complete-information efficiency.}
Let $(x^\star,P^\star)$ be a pseudo-market equilibrium, with either the baseline priced family $\Omega^\star$ or the original signed family $\Omega$, and with fixed initial credits or announced grants. Suppose $x\in\mathcal C$ dynamically dominates it. Apply \Cref{lem:continuation-expenditures} at the same $(B,\bar u)$, equilibrium prices, and exogenous release schedule. Its age-one conclusion gives weakly higher total expenditure almost everywhere, strictly higher on a positive-measure set since strict continuation improvement requires a different career. Hence
\begin{equation}\label{eq:strict-aggregate-expenditure}
 E_{P^\star}(x):=\int\sum_{a=1}^{A}P_{a,y_{x,a}(B,\bar u)}(P^\star)\,m(d\bar u,dB)
                    >E_{P^\star}(x^\star).
\end{equation}
All integrals are finite. Writing $\mathcal I$ for the priced family, the within-cohort normalization gives
\begin{equation}\label{eq:aggregate-expenditure-identity}
 E_{P^\star}(x)-E_{P^\star}(x^\star)
 =\sum_{c\in\mathcal I}P_c^\star[\Phi_c(x)-\Phi_c(x^\star)]
 =\sum_{c\in\mathcal I}P_c^\star[\Phi_c(x)-b^c]\leq0.
\end{equation}
Complementarity gives the second equality. In the signed-price cases, the last inequality follows from $x\in\mathcal C$ and $P_c^\star\geq0$. In the baseline, $x\in\mathcal C\subseteq\mathcal C^\star$ satisfies every priced inequality, so it gives the same conclusion. This contradicts \eqref{eq:strict-aggregate-expenditure}.

This proves \Cref{thm:pf}, the welfare conclusion of \Cref{prop:signed-constrained-implementation}, and that of \Cref{prop:IR-constrained-implementation}. Neither boundary control nor the coefficient-growth restriction is used for efficiency conditional on equilibrium. The comparison allocation need not satisfy the budget inequalities or an additional retention constraint. With signed prices, the proof is deliberately based on all continuation inequalities: a career preferred only at entry can have a lower total net price but require borrowing against later credits.

\subsubsection{Learning: proof of \Cref{thm:mkA}}
\label{app:mkA efficiency}

The complete-information splice is not available when future payoff realizations are unknown. The proof instead uses two comparisons based on the information available at each age.

\begin{lemma}[No current sacrifice under ex-post dominance]\label{lem:mkA-no-sacrifice}
Under \Cref{ass:mkA-dispersion}, if nonanticipating $x$ weakly ex-post dominates nonanticipating $x^\star$, then for every age $a$,
\[
 u_a(x_a(B,h_a))\geq u_a(x_a^\star(B,h_a))
                    \quad m_{B,a}\text{-almost surely}.
\]
\end{lemma}
\begin{proof}
The claim at $A$ follows from terminal dominance. Fix $a<A$ and suppose the current loss is positive on a set of positive $m_{B,a}$-measure. Since the set of positive losses is the countable union of the sets of losses at least $1/n$, some $\gamma>0$ gives
\[
 H_\gamma=\{(B,h_a):u_a(x_a^\star)-u_a(x_a)\geq\gamma\},
                    \qquad m_{B,a}(H_\gamma)>0.
\]
Choose $\varepsilon>0$ with $2\varepsilon\sum_{t=a+1}^{A}\delta^{t-a}<\gamma$. Let $E_a$ be the future event in \eqref{eq:learning-small-future}. Conditional on almost every current history, $\Pr(E_a\mid h_a)>0$. Since $B$ is independent of the payoff process,
\[
 m_B\{(B,h_a)\in H_\gamma,\ E_a\}
 =\int_{H_\gamma}\Pr(E_a\mid h_a)\,m_{B,a}(dB,dh_a)>0.
\]
On this event, at each later date the flow-payoff difference between any two schools, including the outside option, is at most $2\varepsilon$. Nonanticipation makes the current loss fixed at the observed history, so
\[
 U_a(x;\omega)-U_a(x^\star;\omega)
 \leq-\gamma+2\varepsilon\sum_{t=a+1}^{A}\delta^{t-a}<0.
\]
This contradicts almost-sure ex-post dominance. No uniform lower bound on the conditional probability of $E_a$ is required.
\end{proof}

\begin{lemma}[Flow improvements cost more]\label{lem:mkA-prices}
Suppose Assumptions~\ref{ass:mkA-generic} and~\ref{ass:mkA-dispersion} hold, and let $(x^\star,P^\star)$ be a sequential pseudo-market equilibrium. If $x$ weakly ex-post dominates $x^\star$, then
\[
 P_{a,x_a(B,h_a)}(P^\star)\geq P_{a,x_a^\star(B,h_a)}(P^\star)
                    \quad m_{B,a}\text{-almost surely}
\]
at every age. The price inequality is strict wherever the current flow-payoff inequality is strict, outside a null set.
\end{lemma}
\begin{proof}
Fix an age and a history in the intersection of the full-measure sets on which equilibrium optimality, the preceding lemma, and no flow ties hold. Write $s=x_a(B,h_a)$, $s^\star=x_a^\star(B,h_a)$, and $R^\star=R_a^{x^\star}(B,h_a;P^\star)$. If $u_a(s)>u_a(s^\star)$ but $P_{a,s}\leq P_{a,s^\star}$, then $s$ is affordable at $R^\star$. At the terminal age, its strictly greater current payoff contradicts optimality directly. For $a<A$, it also leaves weakly more credits:
\[
 R^\star-P_{a,s}+g_{a+1}(B)
 \geq R^\star-P_{a,s^\star}+g_{a+1}(B).
\]
The future grants and the payoff kernel are identical after either assignment. Continuation value is weakly increasing in the balance, so the cheaper school gives weakly higher expected continuation value and strictly higher current utility. This contradicts Bellman optimality. Thus a strict flow improvement has strictly higher price. Equal flow payoffs imply $s=s^\star$ by \Cref{ass:mkA-generic}, giving equal prices. No sign restriction on school prices was used.
\end{proof}

\begin{proof}[Proof of \Cref{thm:mkA}]
Suppose a nonanticipating $x\in\mathcal C$ strictly ex-post dominates $x^\star$. \Cref{lem:mkA-no-sacrifice} gives nonnegative flow gains at every age almost surely. A strict continuation gain on a positive-measure set therefore implies a strict flow gain at some age on a positive-measure set; otherwise all realized continuation payoffs would agree. \Cref{lem:mkA-prices} now gives nonnegative price differences at all ages with strict inequality on a positive-measure set. Integration yields
\[
 \int\sum_{a=1}^{A}P_{a,x_a(B,h_a)}(P^\star)\,dm_B
 >\int\sum_{a=1}^{A}P_{a,x_a^\star(B,h_a)}(P^\star)\,dm_B.
\]
Expanding school prices gives exactly \eqref{eq:aggregate-expenditure-identity}, contradicting aggregate feasibility and complementarity. This proves efficiency. The menu-preserving implementation is proved in \Cref{app: constrained eff - implementation proofs} and uses neither the small-future-payoff assumption nor the welfare comparison itself.
\end{proof}

\subsection{Renewal financing and implementation proofs}
\label{app: constrained eff - implementation proofs}

\subsubsection{Construction of grants and the right to stay}
\label{app:IR-grant-construction}

Fix a finite box $\mathcal P_L=\prod_c[0,L_c]$ and constants $K_a$ satisfying \Cref{ass:IR-age-profile}. From the coefficients and these price bounds define
\begin{equation}\label{eq:app-credit-bound}
 d_a(L)=\max_{s\in\schoolsout}\sum_cL_c[-\alpha^c_{a,s}]_+,
 \qquad C_{a-1}(L)=\sum_{t<a}d_t(L),\qquad C_0(L)=0.
\end{equation}
For every $P\in\mathcal P_L$, $P_{a,s}(P)\geq-d_a(L)$. Hence earlier assignments can have generated at most $C_{a-1}(L)$ credits before age $a$, irrespective of the history. A sufficient financing condition is
\begin{equation}\label{eq:app-renewal-financing}
 g_{a+1}(B)\geq K_a[W_a(B)+C_{a-1}(L)]
                         \qquad(a<A,\ B\in[0,1]).
\end{equation}
For every finite $L$, construct an admissible schedule by
\begin{equation}\label{eq:app-grant-recurrence}
 \begin{aligned}
 g_1^L(B)&=B,\\
 g_{a+1}^L(B)&=K_a[W_a^L(B)+C_{a-1}(L)],\\
 W_{a+1}^L(B)&=(1+K_a)W_a^L(B)+K_aC_{a-1}(L).
 \end{aligned}
\end{equation}
Each cumulative release is $W_a^L(B)=\beta_aB+\zeta_a$, with
\[
 \beta_1=1,\quad\zeta_1=0,\qquad
 \beta_{a+1}=(1+K_a)\beta_a,\quad
 \zeta_{a+1}=(1+K_a)\zeta_a+K_aC_{a-1}(L).
\]
All coefficients are finite, $\beta_a>0$, and $\zeta_a\geq0$. Thus grants are bounded and nonnegative, while cumulative releases are continuous and strictly increasing in $B$. Capacities force $K_a\geq1$, so $g_{a+1}^L\geq W_a^L\geq g_a^L$: the grants themselves are nondecreasing. The residual balance after purchases need not be. Once $(L,g^L)$ is selected, grants remain fixed throughout the price search. Enlarging the box changes the construction and requires a new demand and boundary-control check.

Fix $P\in\mathcal P_L$ and any affordable assignment history $(y_1,\ldots,y_a)$. Its prefix constraint gives
\begin{equation}\label{eq:app-renewal-proof}
 \begin{aligned}
 P_{a,y_a}(P)&\leq W_a^L(B)-\sum_{t<a}P_{t,y_t}(P)
                  \leq W_a^L(B)+C_{a-1}(L),\\
 P_{a+1,y_a}(P)&\leq K_aP_{a,y_a}(P)
                  \leq K_a[W_a^L(B)+C_{a-1}(L)]
                  =g_{a+1}^L(B).
 \end{aligned}
\end{equation}
The balance after the age-$a$ purchase is nonnegative. The next grant therefore finances renewal regardless of any remaining savings. The prolonged history stays affordable; induction shows that the actual incumbent can be retained until retirement. This argument uses no information about future payoffs and no optimality of the history. It proves the retention assertion of \Cref{prop:IR-constrained-implementation} and \Cref{cor:learning-IR} after every affordable history, including unilateral deviations.

With complete information, optimal continuation utility is consequently at least
\[
 \max\left\{0,\sum_{t=a}^{A}\delta^{t-a}\bar u_t(y_{a-1})\right\}.
\]
With learning, the always-stay and always-outside policies are both nonanticipating and feasible, giving \eqref{eq:learning-retention-value}. The remaining parts of \Cref{prop:IR-constrained-implementation} follow from the efficiency proof, boundary-controlled existence, and implementation below. In the policy example, \eqref{eq:IR-policy-prices} gives $K_a=1$, $d_a(L)=d=\overline\lambda/A$, and $C_{a-1}=(a-1)d$. Solving $W_{a+1}=2W_a+(a-1)d$, $W_1=B$, gives \eqref{eq:IR-policy-grants}.

\subsubsection{Menu-preserving implementation and incumbent protection}
\label{app:menu-preserving-implementation}

\paragraph{Budget menus and additive balances.}
Fix any pseudo-market equilibrium and its finite school prices. Equation~\eqref{eq:raw-score-balance} proves \Cref{prop: menu equivalence} directly: after every affordable prefix, $r_s^{(a),B}\geq0$ if and only if the school is affordable, and its update is \eqref{eq:raw-score-update}. Following these zero-cutoff menus at all dates is equivalent to all prefix-budget constraints. When $g_1=B$ and there are no later grants, all raw scores on affordable histories are uniformly bounded, because $B\leq1$, prices are finite, and the number of ages is finite. Divide them and their additive bonuses by a common bound exceeding one to fit the prescribed compact score space. At age $a$, the scaled vector recovers $R_a$ through any coordinate and the known $P_{a,s}$. This gives the additive implementation used in the baseline and in the fixed-budget signed model.

\paragraph{Encoding general grants.}
For general $g$, the observable state must retain $B$ as well as the assignment history. Let $h=(y_1,\ldots,y_{a-1})$, enumerate its $N_a=(S+1)^{a-1}$ possible values by $j_a(h)\in\{0,\ldots,N_a-1\}$, and put
\begin{equation}\label{eq:app-history-code}
 \gamma_a(B,h)=\frac{3j_a(h)+1+B}{24N_a}\in(0,1/8).
\end{equation}
The disjoint history intervals identify $h$ and then $B$ through an affine inverse. Write $\mathcal M_a(B,h)$ for the target budget menu and $k(h)=y_{a-1}$ for the incumbent, with $k=\out$ at entry. In the retention regime define
\begin{equation}\label{eq:app-encoded-scores}
 r_a^s(B,h)=\gamma_a(B,h)+
 \begin{cases}
 3/4,&s=k(h)\in\schools,\\
 1/2,&s\in\mathcal M_a(B,h),\ s\ne k(h),\\
 -1/2,&s\notin\mathcal M_a(B,h).
 \end{cases}
\end{equation}
The incumbent belongs to the menu by \eqref{eq:app-renewal-proof}, so the cases are consistent. Outside the retention regime use offset $1/2$ for every eligible school, without the first case. All scores lie in $[-1,1]$. Each coordinate identifies its offset, then $\gamma_a$, and finally $(B,h)$. After an assignment $s$, the score transition decodes $(B,h)$, appends $s$, and applies the same rule at age $a+1$. These measurable deterministic transitions depend on the budget and assignment history encoded in scores, not on private payoffs or past reports. On unreachable or unaffordable states, define an absorbing outside-only extension. Admissible play never enters it.

The entry law is generated by $B\sim U[0,1]$, independently of payoffs. At the cutoff vector $\kappa=0$,
\begin{equation}\label{eq:app-menu-identity}
 \{\out\}\cup\{s:r_a^s(B,h)\geq0\}=\mathcal M_a(B,h)
\end{equation}
at every affordable history, and each feasible current action has the same successor financial state in both systems. In complete information the known payoff path is retained as the private state, so backward induction gives identical continuation values and choices. Under learning the private state is the current payoff vector; the kernels $Q_a^\star$ are identical in both systems. Substituting the equality of successor values into \eqref{eq:learning-bellman} gives equality at the current age. Terminal values coincide, so induction proves the equality of Bellman problems and of the selected choices at every history. A fixed common tie-breaking order handles any dynamic ties. This proves the outcome equivalence in \Cref{prop:outcome} under both information structures.

\paragraph{Stationarity and equilibrium.}
Initialize each cohort at the state distribution induced by the optimal budget policy at its age. Agents rank schools according to their dynamic choice-specific values, resolving ties in the fixed order. At zero cutoffs, \eqref{eq:app-menu-identity} makes the resulting demands equal to the target assignments. Aggregate feasibility implies school demand is at most capacity, and the matching complementary-slackness requirement is automatic because cutoffs are zero. Zero is the smallest admissible cutoff vector and is therefore selected by agent-proposing DA. Scores have atomless marginals on the relevant distributions: any fixed score pins down at most finitely many values of the atomless $B$, over the finite histories and offsets. The usual continuum null-set conventions therefore apply even though these score laws need not have joint densities or full support.

Repeating the same policy and transitions for every entrant reproduces the age-specific distributions, giving stationarity. A single continuum agent does not affect the cutoffs and can obtain any eligible school by placing it first. The identical continuation problems and finite-horizon backward induction rule out profitable unilateral, possibly multi-period deviations. At states of zero probability, complete the strategy by an optimal continuation. This is the menu-encoding argument of \Cref{sec: normative} specialized to the budget menus, rather than an invocation of the positive-analysis regularity assumptions for this deliberately constructed score process.

\paragraph{The actual right to retain a seat.}
In the retention regime, the $3/4$ tier places every incumbent strictly above every nonincumbent at her school. At any reachable aggregate history with capacity-feasible past assignments, the surviving incumbents at $s$ have total mass at most $q^s$. An incumbent ranking $s$ first cannot be displaced by outsiders: all incumbents fit, and every outsider has lower priority. DA therefore protects her seat, up to null-set conventions. Assignments made at nonnegative matching cutoffs remain budget-eligible by \eqref{eq:app-encoded-scores}, and the outside option remains affordable, so histories stay admissible. This extends retention beyond the target aggregate state without changing any target menu or equilibrium allocation. Distributional ceilings and floors are required at the equilibrium allocation only.

This completes the implementation assertions of Propositions~\ref{prop: constrained eff implementation}, \ref{prop:signed-constrained-implementation}, and~\ref{prop:IR-constrained-implementation}, \Cref{thm:mkA}, and \Cref{cor:learning-IR}.
\begin{proof}[Proof of \Cref{prop: constrained eff implementation}]
Suppose first that all school flow payoffs are nonnegative almost surely. Draw $B\sim U[0,1]$ independently of payoffs and price the constraints defining $\operatorname{lcs}(\mathcal A_\Omega)$. \Cref{prop:pf-existence} gives an equilibrium, and its original-feasibility argument places the allocation in $\mathcal C$. The continuation-expenditure proof establishes dynamic $\mathcal C$-constrained efficiency, and the score construction above implements the allocation in a truthful stationary DA equilibrium.

If school payoffs may be negative, assume that the uniform budget law satisfies \Cref{ass:signed-boundary-control} and price the original constraints directly. \Cref{prop:signed-constrained-implementation} gives existence and constrained efficiency; the same signed-score construction supplies implementation. The identification $B=z$ at the beginning of this appendix makes both efficiency statements apply to all general allocations in the main-text definition, and the implementation preserves each agent's career, hence in particular the equivalence required by \Cref{def:da-implementation}.
\end{proof}

\paragraph{Normalization in the preprocessing example.}
The next subsection retains the population-mass notation of the quantitative application: its $M_{a,s}$ equals the within-cohort share used above divided by $A$. In that subsection only, the row bound is therefore $1/A$ and school capacity is $\sum_a M_{a,s}\leq q^s$.


    \subsection{Pre-processing of lower bounds on average age} \label{app: example preprocessing}
        
        A policymaker seeking to reduce inequalities in the distribution of experience across schools may want to impose a lower bound on the average age at the worst-off school i.e. the school with the youngest population.

        Define age weights
        \begin{equation*}
            w_a=\frac{a}{A}, \quad \forall a \in \{1, \cdots, A\},
        \end{equation*}
        and the convention $w_0=0$.
        Given an allocation $x$ and induced aggregate assignment $M$, define the average age at school $s$
        \begin{equation*}
            z^s (M)= \frac{1}{q^s}\sum_a w_a M_{a,s}.
        \end{equation*}
        The designer is interested in ensuring
        \begin{equation*}
            z^s \geq Z, \forall s \in S
        \end{equation*}
        for some exogenous $Z$, which is equivalent to imposing the bound at the worst-off school, since $\min_s z^s \geq Z$ if and only if $z^s \geq Z$ for every $s$.

        This definition treats every school as if it were staffed to capacity: it normalizes age content by capacity rather than by enrollment.
        We adopt this definition rather than the enrollment-weighted average for the following reason. A school that leaves seats vacant must cover them with substitute teachers, who are typically less experienced than newly hired teachers; we adopt the convention that a substitute contributes zero age content, so that a vacant seat is filled by a teacher of age $a =0$, carrying weight $w_0 = 0$.
        Because the denominator $q^s$ is then fixed, a school cannot meet the floor by shrinking its workforce and retaining only its most senior teachers: every vacancy pulls its measured experience down.

        The set of feasible aggregate assignments for this problem is
        \begin{align*}
            \mathcal{A}=\left\{ \right.
            M\in \mathbb{R}_+^{A\times S}: & \sum_{s\in S} M_{a,s} \leq \frac{1}{A}, \forall a, & \text{(generation feasibility)}\\
            & \sum_{a=1}^{A} M_{a,s} \leq q^s, \forall s, & \text{(capacity)}\\
            &\left. z^s(M) \geq Z, \forall s \in S^f  \right\} & \text{(age floor)}
        \end{align*}
        where $S^f \subseteq S$, in particular, in the application discussed above $S^f=S$.

        Since $\mathcal{A}$ contains floor constraints, we need to derive its lower contour set before computing the equilibrium.

        \begin{proposition} Let $S^f \subseteq S$ be the set of schools subject to an average age requirement. For a nonempty $T \subseteq S^f$ and a pivot $\rho \in [0,1]$, define the ceiling inequality
            \begin{equation*}
                C(T, \rho): \sum_{a=1}^A \sum_{s\in T} (\rho-w_a)_{+} M_{a,s} + \sum_{a=1}^A \sum_{s \in S \setminus T}(w_a-\rho)_{+} M_{a,s} \leq (\rho - Z)\sum_{s \in T} q^s + \sum_{a=1}^A\frac{1}{A}(w_a-\rho)_{+}
            \end{equation*}
            where $(k)_{+}:=\max\{k, 0\}$.
            Then
            \begin{align} \label{eq: id lcsA K}
                \begin{split}
                    \mathrm{lcs}(\mathcal{A}) = \left\{ M \in \mathbb{R}_{+}^{A\times S} \right.:  & \sum_{s\in S} M_{a,s} \leq \frac{1}{A}, \forall a, \\
                    & \sum_{a=1}^{A} M_{a,s} \leq q^s, \forall s, \\
                    &\left. C(T,\rho), \forall T\subseteq S^f, T \neq \{\emptyset\}, \forall \rho \in \{w_0, w_1, \cdots, w_A\}  \right\}
                \end{split}
            \end{align}
        \end{proposition}

        Note that given a generation $\bar{a}$ and associated pivot $\rho = w_{\bar{a}}$, the family of constraints $(C(T,\rho))_{T, \rho}$ assigns a positive coefficient (and thus a positive price when the constraint is binding) to: (i) agents younger than $\bar{a}$ enrolling inside the floor set $T$, at rate $(\rho - w_a)_{+}$, the age deficit of generation $a$ relative to generation $\bar{a}$, and (ii) agents older than $\bar{a}$ enrolling outside of the floor set $T$, at a rate $(w_a-\rho)_{+}$ corresponding to the age premium drained from $T$.
        In equilibrium, the personalised price of age $a$  at school $s$, $\sum_c \alpha^c_{a,s} P_c$, is such that a young teacher pays extra at floor schools while an old teacher pays extra at schools outside the floor set $T$ and faces low prices at deficient floor schools.

        \begin{proof}
            Let $\mathcal{K}$ be the right-hand side of \Cref{eq: id lcsA K}.
            We will show that $\mathrm{lcs}(\mathcal{A})=\mathcal{K}$.
            Given an aggregate assignment $M \in \mathbb{R}_{+}^{A\times S}$, write
            \begin{align*}
                g_a(M):=\frac{1}{A} - \sum_{s\in S} M_{a,s} & \text{generation slack}\\
                \kappa^s(M):= q^s - \sum_{a=1}^{A} M_{a,s} & \text{capacity slack}\\
                \sigma^s(M) := \sum_{a=1}^{A} w_a M_{a,s} - Z q^s & \text{floor surplus}
            \end{align*}
            so that $M\in \mathcal{A}$ if and only if $M\geq 0$, $g_a \geq 0$ for all $a$, $\kappa^s\geq 0$ for all $s \in S$ and $\sigma^s\geq 0$ for all $s \in S^f$.
            We call $s$ in deficit if $\sigma^s <0$ and write $d^s=-\sigma^s >0$ and $D:\{s \in S^f : \sigma_s <0\}$

            \medskip

            \textbf{Step 1. $\mathrm{lcs}(\mathcal{A}) \subseteq \mathcal{K}$}
            Given an aggregate assignment $M$, define
            \begin{equation*}
                \textrm{slack}_{C(T,\rho)}(M) =  (\rho - Z)\sum_{s \in T} q^s + \sum_{a=1}^A\frac{1}{A}(w_a-\rho)_{+} - \left( \sum_{a=1}^A \sum_{s\in T} (\rho-w_a)_{+} M_{a,s} + \sum_{a=1}^A \sum_{s \in S \setminus T}(w_a-\rho)_{+} M_{a,s}\right)
            \end{equation*}
            Notice that $(k)_{+}=(k + (-k)_{+})$ and rearrange
            \begin{align}\label{eq: slack}
                \textrm{slack}_{C(T,\rho)}(M) =& \sum_{s\in T} \left[ \rho \left(q^s - \sum_{a=1}^A M_{a,s} \right) + \sum_{a=1}^A w_a M_{a,s} - Zq^s \right] + \sum_{a=1}^A(w_a - \rho)_{+}(\frac{1}{A}- \sum_{s \in S} M_{a,s}) \nonumber\\
                =& \sum_{s\in T} \left[ \rho \kappa^s(M) + \sigma^s(M) \right] + \sum_{a=1}^A(w_a - \rho)_{+} g_a(M)
            \end{align}
            with the convention that $\textrm{slack}_{C(T,\rho)}(M)=\sum_{a=1}^A(w_a - \rho)_{+} g_a(M)$ if $T$ is empty.
            Let $M \in \mathcal{A}$.
            By definition of $\mathcal{A}$, $\kappa^s(M)\geq 0$, $\sigma^s(M)\geq 0$, $g_a(M) \geq 0$ and $\rho \geq 0$.
            Hence, $\textrm{slack}_{C(T,\rho)}(M)\geq 0$ and $M \in \mathcal{K}$ which implies $\mathcal{A} \subseteq \mathcal{K}$.
            Moreover, let $\tilde{M} \in \mathrm{lcs}(\mathcal{A})$.
            By definition, there exists $M' \in \mathcal{A}$ such that $\tilde{M} \leq M'$.
            By $\mathcal{A} \subseteq \mathcal{K}$, $M' \in \mathcal{K}$ and since $\mathcal{K}$ is defined by ceiling inequalities with nonnegative coefficients, any $M''$ with $0 \leq M'' \leq M'$ satisfies them as well and hence lies in $\mathcal{K}$.
            Hence $\tilde{M} \in \mathcal{K}$ yielding $\mathrm{lcs}(\mathcal{A}) \subseteq \mathcal{K}$.

            \medskip

            \textbf{Step 2. $\mathcal{K} \subseteq \mathrm{lcs}(\mathcal{A})$}
            We start by deriving the following useful identity.
            Fix $T \in S^f$.
            If every $s \in T$ is in deficit, \Cref{eq: slack} rearranges to
            \begin{equation}\label{eq: deficit id}
                C(T,\rho) \text{ holds at M} \quad \Leftrightarrow \quad \sum_{s \in T} d^s \leq \rho \sum_{s \in T} \kappa^s + \sum_{a=1}^A g_a (w_a-\rho)_{+}.
            \end{equation}

            $\mathcal{K}$ is a compact convex subset of the orthant (note that by nonnegativity and capacity constraints, we have $0\leq M_{a,s} \leq q^s$, for all $M \in \mathcal{K}$ and all $a, s$).
            We will show that every maximal point of $\mathcal{K}$ lies in $\mathcal{A}$, where $M^*\in\mathcal{K}$ is maximal if no $M''\in\mathcal{K}$ satisfies $M''\ge M^*$, $M''\neq M^*$.
            Fix $M\in\mathcal{K}$.
            The set $\{M'\in\mathcal{K}:M'\ge M\}$ is nonempty and compact, so the continuous map $M'\mapsto\sum_{a,s}M'_{a,s}$ attains its maximum on it at some $M^*\ge M$.
            Showing $M^*\in\mathcal{A}$ is sufficient to prove the claim:  $M^*\in\mathcal{A}$  and $M\le M^*$ give $M\in \mathrm{lcs}(\mathcal{A})$ by definition of the lower contour set; as $M\in\mathcal{K}$ was arbitrary, $\mathcal{K} \subseteq \mathrm{lcs}(\mathcal{A})$.

            Let $M$ be maximal and suppose, toward a contradiction that $M \notin \mathcal{A}$.
            Since $M \in \mathcal{K}$, $M$ satisfies generation feasibility and capacity constraints.
            Then, $M \notin \mathcal{A}$ if and only if the set of schools in deficit, $D$, is not empty.
            We exhibit a coordinate $(\hat{a}, t)$, with $t\in D$ such that every inequality defining $\mathcal{K}$ whose coefficient at $(\hat{a}, t)$ is non zero, is strictly slack at $M$.
            Then, $M+ \varepsilon e_{(\hat{a},t)} \in \mathcal{K}$ for $\varepsilon$ small, where $e_{(\hat{a},t)}$ is the matrix with coordinate $1$ at $(\hat{a},t)$ and $0$ elsewhere.
            We thus contradict the maximality of $M$.

            \textit{Choice of $\hat{a}$.} Some generation must have generation slack. Otherwise $g=0$ and \Cref{eq: deficit id} applied to $T=D$ at pivot $\rho=w_0=0$ gives $\sum_{s \in D} d_s g\leq 0$, a contradiction with $D$ being non empty. Let $\hat{a}:=\max \{a : g_a >0\}$ and remark that $g_a=0$ for all $a>\hat{a}$.

            The inequalities involving coordinate $(\hat{a},t)$ are the generation feasibility constraint at $\hat{a}$, capacity constraint at $t$, and the elements of the family $(C(T,\rho))_{T, \rho}$ with either $t \in T$ and $\rho > w_{\hat{a}}$ or $t \notin T$ and $\rho<w_{\hat{a}}$.
            Note that members with $t \in T$ and $\rho \leq w_{\hat{a}}$ or $t \notin T$ and $\rho\geq w_{\hat{a}}$ have zero coefficient at $(\hat{a},t)$ in $C(T,\rho)$.

            \textit{Population feasibility at $\hat{a}$} is directly implied by the choice of $\hat{a}$.

            \textit{Capacity slack at $t$.} Since $M \in \mathcal{K}$, $C(\{t\}, w_{\hat{a}})$ must hold at $M$ and by \Cref{eq: deficit id} it implies $d_t \leq w_{\hat{a}} \kappa^t + \sum_{a=1}^A g_a (w_a - w_{\hat{a}})_{+} = w_{\hat{a}} \kappa^t$. As $t\in D$, $d_t >0$ and $w_{\hat{a}}>0$ since $\hat{a} \geq 1$ and so $\kappa^t>0$.

            \textit{C slack when $t \in T$ and  $\rho > w_{\hat{a}}$}. Let $T_D:=T \cap D$. $t \in T_D$ since $t \in D$ and $t \in T$. Split \Cref{eq: slack}
            \begin{equation*}
                \textrm{slack}_{C(T,\rho)}= \sum_{s \in T\setminus T_D} (\rho \kappa^s + \sigma^s) + \sum_{s\in T_D} (\rho \kappa^s - d^s) + \sum_{a=1}^A (w_a - \rho)_{+} g_a.
            \end{equation*}
            The first sum is nonnegative because $\rho \geq 0$, $\kappa^s \geq 0$, and schools outside $D$ have $\sigma^s \geq 0$.
            The last sum only involves weakly positive terms and is weakly positive.  By \Cref{eq: deficit id}, at $(T_D, w_{\hat{a}})$, $\sum_{s \in T_D} d^s \leq w_{\hat{a}} \sum_{s \in T_D} \kappa^s$ and hence  $\sum_{s\in T_D} (\rho \kappa^s - d^s) \geq \sum_{s\in T_D}(\rho - w_{\hat{a}}) \kappa^s \geq 0$.
            If $\sum_{s\in T_D}(\rho - w_{\hat{a}}) \kappa^s = 0$, then $\sum_{s\in T_D} \kappa^s = 0$ and we have $\sum_{s \in T_D} d^s \leq 0$, a contradiction.
            Hence $\sum_{s\in T_D} (\rho \kappa^s - d^s)>0$ and so is $\textrm{slack}_{C(T,\rho)}$.

            \textit{C slack when $t\notin T$ and $\rho < w_{\hat{a}}$.} The above decomposition of slack applies and the first sum is nonnegative. Moreover, $\rho < w_{\hat{a}}$  implies $\sum_{a=1}^{A}  (w_a - \rho)_{+} g_{a} >0$ since $(w_{\hat{a}} - \rho)_{+} g_{\hat{a}}>0$. However this slack could be compensated by a deficit at schools in $T_D$, i.e. by a negative second sum.

            Call $(\tilde{T}, \tilde{\rho})$ a tight member of the family $(C(T,\rho))_{T,\rho}$ at $M$ if $\tilde{\rho}<w_{\hat{a}}$ and $\mathrm{slack}_{C(\tilde{T}, \tilde{\rho})}(M)=0$.
            If the set of tight members is empty, the slack of every member with $t \notin T$ and $\rho < w_{\hat{a}}$ is strictly positive for any choice of $t \in D$, and we are done.
            Otherwise, we can choose $t$ so that the slack is positive at $(\hat{a},t)$\footnote{Note that all other slacks hold for any $t \in D$, and since we only need to exhibit a coordinate $(\hat{a},t)$ we can freely choose the most adequate $t$.}.

            The set of tight members is closed under intersections.
            Indeed, for any two tight members $(T_1, \rho_1)$ and $(T_2,\rho_2)$ with $\rho_2 \leq \rho_1$, remark that
            \begin{align*}
                \mathrm{slack}_{C(T_1 \cup T_2, \rho_2)} +\mathrm{slack}_{C(T_1 \cap T_2, \rho_1)} &= \sum_{s \in T_1 \cup T_2} [\rho_2 \kappa ^s + \sigma^s]  + \sum_{a=1}^{A}(w_a-\rho_2)_{+} g_a \\ &
                + \sum_{s \in T_1 \cap T_2} [\rho_1 \kappa ^s + \sigma^s] + \sum_{a=1}^{A}(w_a-\rho_1)_{+} g_a \\
                & = \mathrm{slack}_{C(T_1 ,\rho_1)} +\mathrm{slack}_{C( T_2, \rho_2)} + (\rho_2 - \rho_1) \sum_{s\in T_1 \setminus T_2} \kappa^s\\
                &=  (\rho_2 - \rho_1) \sum_{s\in T_1 \setminus T_2} \kappa^s \leq 0
            \end{align*}
            where the first equality is the definition, the second comes from remarking that $T_1 \cup T_2$ is equal to the disjoint union of $T_2$ and $T_1 \setminus T_2$ and $T_1$ is equal to the disjoint union of $T_1 \setminus T_2$ and $T_1 \cap T_2$  (the $\sigma$- and $g$-sums recombine directly; the $\kappa$-sums recombine after adding and subtracting $\rho_1 \sum_{s \in T_1 \setminus T_2} \kappa ^s$, which produces the correction term); the third equality comes from $\mathrm{slack}_{C(T_1 ,\rho_1)}$ and $\mathrm{slack}_{C( T_2, \rho_2)}$ being $0$ since $(T_1, \rho_1)$ and $(T_2,\rho_2)$ are tight members and the last inequality comes from $\rho_2 \leq \rho_1$ and $\kappa^s \geq 0$.

            Since at $M$, $M  \in \mathcal{K}$ implies $\mathrm{slack}_{C(T, \rho)} \geq 0$ for any $T$ and admissible $\rho$, $\mathrm{slack}_{C(T_1 \cup T_2, \rho_2)}$ and $\mathrm{slack}_{C(T_1 \cap T_2, \rho_1)}$ are both weakly positive.
            Hence, it must be that both terms are null.  In particular $T_1 \cap T_2 \neq \emptyset$: otherwise $ 0 = \mathrm{slack}_{C(\emptyset, \rho_1)} \geq (w_{\hat{a} - \rho_1})_{+} g_{\hat{a}}>0$, a contradiction.
            Hence $C(T_1 \cap T_2, \rho_1)$ is a tight member.

            Hence, if the set of tight members is nonempty, denote by $\bar{T}$ the intersection of all tight members.
            Since there are finitely many tight members, $\bar{T}$ is a nonempty tight member.
            Let $t \in \bar{T} \cap D$.  $t$ then belongs to every tight member and when evaluating $slack_{C(T,\rho)}$ with $t\notin T$ and $\rho < w_{\hat{a}}$, we are guaranteed that $(T,\rho)$ is not a tight member and so $slack_{C(T,\rho)} >0$.

            \medskip

            Hence, all constraints involving coordinate $(\hat{a}, t)$ are strictly slack which yields the desired contradiction.
            It follows that $\mathcal{K} \subseteq \mathrm{lcs}(\mathcal{A})$, and thus $\mathcal{K}=\mathrm{lcs}(\mathcal{A})$ which proves the claim.

        \end{proof}


\newpage

\begin{center}
    \LARGE \scshape \bfseries Online Appendix
\end{center}

\section{Proof of technical lemmas}

    \subsection{Proof of \Cref{lemma:continuum-convergence-to-stationary}}\label{app:proof-convergence-to-stationarity}
    
        We separate the argument into three steps. Since $\utilspace=[0,1]^S$ and $u^{\out}=0$, every flow payoff is bounded in absolute value by $\bar{u}%
        :=1$.
        Since an age-$a$ agent receives at most $A-a+1$ additional flow payoffs, backward induction gives
        \begin{equation}
            \sup_{t\in\mathbb{N}_0}\sup_{\mathbf{P}}\sup_{\theta\in\Theta}
            |V_{t,a}(\theta\mid\mathbf{P})| \leq (A-a+1)\bar u, \qquad \sup_{P\in[0,1]%
            ^S}\sup_{\theta\in\Theta}|V_a(\theta\mid P)| \leq (A-a+1)\bar u.
            \label{eq:uniform-value-bound}
        \end{equation}
        Thus, the value functions are bounded uniformly over calendar dates, types, and cutoff paths and, in the stationary problem, uniformly over types and stationary cutoff vectors.
        
        We first establish convergence of individual values and demand. For each age $a$%
        , let $\mathcal{I}_{a}(P)$ be the set of types with more than one maximizer in the stationary problem \eqref{eq:stationary-value}, and define
        \begin{equation*}
            \mathcal{B}_{a}(P):=\bigcup_{s\in \mathcal{S}}\{\theta =(r,u):r^{s}=P^{s}\}\
            \cup \ \mathcal{I}_{a}(P).
        \end{equation*}%
        Consider the constant cutoff path whose value is $P$ at every date.
        For any cohort that enters after date zero, its age-$a$ distribution under this path is $\eta _{a}^{P}$.
        Part~(ii) of \Cref{lem:regularity-implications}, applied to this constant path, implies
        \begin{equation}
            \eta _{a}^{P}\bigl(\mathcal{B}_{a}(P)\bigr)=0\qquad \text{for every }a.
            \label{eq:exceptional-set-null}
        \end{equation}%
        Note that, by definition of $\mathcal{B}_{a}(P)$: if $\theta \notin \mathcal{%
        B}_{a}(P)$, then no score of $\theta $ is equal to the cutoff and the stationary maximizer is unique.
        
        We prove by backward induction on age the following statement. If $%
        t_{n}\rightarrow \infty $ and $\theta _{n}\rightarrow \theta \notin \mathcal{%
        B}_{a}(P)$, then
        \begin{equation}
            V_{t_{n},a}(\theta _{n}\mid \mathbf{P})\longrightarrow V_{a}(\theta \mid
            P),\qquad d_{t_{n},a}(\theta _{n}\mid \mathbf{P})=d_{a}(\theta \mid P)\quad
            \text{for all sufficiently large }n.
            \label{eq:continuous-policy-value-convergence}
        \end{equation}
        
        At age $A$, the definition of $\mathcal{B}_{A}(P)$ implies that every score
        is strictly on one side of the corresponding cutoff. Since $%
        P_{t_{n}}\rightarrow P$ and $\theta _{n}\rightarrow \theta $, the feasible
        set $\mathcal{F}_{t_{n}}(r_{n};\mathbf{P})$ is eventually equal to $\mathcal{%
        F}(r;P)$\ where $r_{n}\ $ ($r$) is the score vector associated with $\theta _{n}$ ($\theta$).
        Further, the maximizer over this finite set is unique.
        Hence the payoff gap between the best and the second-best feasible assignments is strictly
        positive. Because the flow payoffs in $\theta _{n}$ converge to those in $%
        \theta $, the maximizing assignment is unchanged for all sufficiently large $%
        n$, and its value converges. This proves %
        \eqref{eq:continuous-policy-value-convergence} at age $A$.
        
        Suppose the statement holds at age $a+1$. We first hold the current type $%
        \theta $ and assignment $s$ fixed. Part~(iii) of \Cref%
        {lem:regularity-implications}, applied to the constant cutoff path $P$,
        gives
        \begin{equation}
            Q_{a}\bigl(\mathcal{B}_{a+1}(P)\mid \theta ,s\bigr)=0.
            \label{eq:conditional-boundary-null}
        \end{equation}%
        For every $\theta ^{\prime }\notin \mathcal{B}_{a+1}(P)$, the induction hypothesis, applied to the constant sequence $\theta _{n}^{\prime }=\theta ^{\prime }$, yields
        \begin{equation*}
            V_{t+1,a+1}(\theta ^{\prime }\mid \mathbf{P})\longrightarrow V_{a+1}(\theta
            ^{\prime }\mid P).
        \end{equation*}%
        Equation \eqref{eq:conditional-boundary-null} gives pointwise convergence $%
        Q_{a}(\cdot \mid \theta ,s)$-almost everywhere, and the dominated convergence theorem yields
        \begin{equation}
            \int_{\Theta }V_{t_{n}+1,a+1}(\theta ^{\prime }\mid \mathbf{P})Q_{a}(d\theta
            ^{\prime }\mid \theta ,s)\longrightarrow \int_{\Theta }V_{a+1}(\theta
            ^{\prime }\mid P)Q_{a}(d\theta ^{\prime }\mid \theta ,s)
            \label{eq:continuation-value-convergence-fixed-type}
        \end{equation}%
        given that the functions inside the integrals are bounded in absolute value by the common constant $(A-a)\bar{u}$ in \eqref{eq:uniform-value-bound}.
        
        We also need convergence when the current type varies.
        Let $\theta _{n}\rightarrow \theta $.
        By the continuity of the transition kernel in the weak topology,
        \begin{equation*}
            Q_{a}(\cdot \mid \theta _{n},s)\Rightarrow Q_{a}(\cdot \mid \theta ,s)
        \end{equation*}%
        where we write $\Rightarrow $ for weak convergence.
        We use the following
        standard extension of the Portmanteau theorem: if $\nu _{n}\Rightarrow \nu $%
        , the functions $g_{n}$ are uniformly bounded, and $g_{n}(x_{n})\rightarrow g(x)$ whenever $x_{n}\rightarrow x$ outside a $\nu $-null set, then $\int g_{n}\,d\nu _{n}\rightarrow \int g\,d\nu $.
        Here, the induction hypothesis supplies this continuous convergence outside $\mathcal{B}_{a+1}(P)$, the
        uniform bound comes from \eqref{eq:uniform-value-bound}, and %
        \eqref{eq:conditional-boundary-null} makes the exceptional set null under
        the limiting transition law.
        Consequently,
        \begin{equation}
            \int_{\Theta }V_{t_{n}+1,a+1}(\theta ^{\prime }\mid \mathbf{P})Q_{a}(d\theta
            ^{\prime }\mid \theta _{n},s)\longrightarrow \int_{\Theta }V_{a+1}(\theta
            ^{\prime }\mid P)Q_{a}(d\theta ^{\prime }\mid \theta ,s).
            \label{eq:continuation-value-convergence-varying-type}
        \end{equation}
        
        Adding the convergent current flow payoff shows that the objective associated with every assignment $s$ converges to its stationary counterpart.
        If $\theta\notin\mathcal{B}_a(P)$, its feasible set is
        eventually unchanged and its stationary maximizer is unique. Since $\mathcal{%
        S}_0$ is finite, the strict gap between the best and second-best stationary
        objectives is preserved for all sufficiently large $n$. This proves %
        \eqref{eq:continuous-policy-value-convergence} at age $a$ and completes the
        backward induction.
        
        Next, we establish convergence of age-specific type distributions and aggregate
        demand. For any fixed age $a$ and all sufficiently large dates $t$, the age-%
        $a$ cohort entered after date zero. Its age-one distribution is therefore $p$%
        ; the arbitrary initial distributions of cohorts already present at date zero no longer matter.
        We show by induction on age that
        \begin{equation}
            \eta _{t,a}^{\mathbf{P}}\Rightarrow \eta _{a}^{P}.
            \label{eq:distribution-convergence}
        \end{equation}%
        The claim is immediate at age one because $\eta _{t,1}^{\mathbf{P}}=p=\eta _{1}^{P}$ for every $t$.
        
        Suppose \eqref{eq:distribution-convergence} holds at age $a$, and let $%
        f:\Theta \rightarrow \mathbb{R}$ be bounded and continuous.
        For each assignment $s$, define
        \begin{equation*}
            K_{a}^{s}f(\theta ):=\int_{\Theta }f(\theta ^{\prime })Q_{a}(d\theta
            ^{\prime }\mid \theta ,s).
        \end{equation*}%
        The weak continuity of $\theta \mapsto Q_{a}(\cdot \mid \theta ,s)$ implies that $K_{a}^{s}f$ is continuous.
        In addition, by definition of the law of
        motion, we must have%
        \begin{align*}
            \int_{\Theta }f(\theta ^{\prime })\eta _{t+1,a+1}^{\mathbf{P}}(d\theta
            ^{\prime })& =\sum_{s\in \mathcal{S}_{0}}\int_{\Theta }\mathbf{1}%
            \{d_{t,a}(\theta \mid \mathbf{P})=s\}K_{a}^{s}f(\theta )\eta _{t,a}^{\mathbf{%
            P}}(d\theta ), \\
            \int_{\Theta }f(\theta ^{\prime })\eta _{a+1}^{P}(d\theta ^{\prime })&
            =\sum_{s\in \mathcal{S}_{0}}\int_{\Theta }\mathbf{1}\{d_{a}(\theta \mid
            P)=s\}K_{a}^{s}f(\theta )\eta _{a}^{P}(d\theta ).
        \end{align*}%
        By \eqref{eq:continuous-policy-value-convergence}, for every sequence $%
        t_{n}\rightarrow \infty $ and $\theta _{n}\rightarrow \theta \notin \mathcal{%
        B}_{a}(P)$, the first integrand evaluated at $\theta _{n}$ converges to the second integrand evaluated at $\theta $.
        The functions are uniformly bounded, and \eqref{eq:exceptional-set-null} makes the exceptional set null under the limiting measure $\eta _{a}^{P}$.
        Applying the same extension of the Portmanteau theorem, together with the induction hypothesis $\eta _{t,a}^{\mathbf{P}}\Rightarrow \eta _{a}^{P}$, gives convergence of the two
        integrals. Since this holds for every bounded continuous $f$, %
        \eqref{eq:distribution-convergence} follows at age $a+1$.
        
        The same argument, now applied to the demand indicators, yields
        \begin{equation}
            D_{t,a}^{s}(\mathbf{P})=\frac{1}{A}\int_{\Theta }\mathbf{1}\{d_{t,a}(\theta
            \mid \mathbf{P})=s\}\eta _{t,a}^{\mathbf{P}}(d\theta )\longrightarrow \frac{1%
            }{A}\int_{\Theta }\mathbf{1}\{d_{a}(\theta \mid P)=s\}\eta _{a}^{P}(d\theta
            )=D_{a}^{s}(P).  \label{eq:age-demand-convergence}
        \end{equation}%
        Summing \eqref{eq:age-demand-convergence} over the finite set of ages gives
        \begin{equation}
            D_{t}^{s}(\mathbf{P})\longrightarrow D^{s}(P)\qquad \text{for every school }%
            s.  \label{eq:total-demand-convergence}
        \end{equation}
        
        Lastly, we pass to the market-clearing conditions. Since $\mathbf{P}$ is market clearing, $D_t^s(\mathbf{P})\leq q^s$ for every $t$ and $s$.
        Taking limits in \eqref{eq:total-demand-convergence} gives $D^s(P)\leq q^s$.
        If $P^s>0$, then $P_t^s>0$ for all sufficiently large $t$.
        Market clearing along the path then gives $D_t^s(\mathbf{P})=q^s$ eventually, and  \eqref{eq:total-demand-convergence} implies $D^s(P)=q^s$. Hence $P$ satisfies the stationary market-clearing conditions.

    \subsection{Finite economies: proof of technical lemmas}\label{app:finite-economies-technical-lemmas-proof}

        \paragraph{Proof of \Cref{lem:sampling}}
        The fact that the errors are random variables is direct since each supremum may be restricted to a countable set.
        Note that conditional on $\mathcal F^n_{t-1}$, $\hat\eta$ is the empirical measure of $n$ independent types $\theta_1,\dots,\theta_n$ whose laws average to $\bar\eta$. 
        The proof relies on the following two standard statements:
        \begin{itemize}
            \item[(H)] \emph{Hoeffding's lemma}
\citep[eq.~(4.16)]{hoeffding:63}: for any random variable $X\in[0,1]$ almost surely and any $\lambda\in\reals$, $\E e^{\lambda(X-\E X)}\le e^{\lambda^2/8}$.
          \item[(M)] \emph{McDiarmid's bounded-differences inequality}
\citep[see also][for a textbook treatment]{mcdiarmid:89,boucheron/lugosi/massart:13}: if $Z=F(\theta_1,\dots,\theta_n)$ with independent $\theta_i$, and changing the $i$-th argument changes $F$ by at most $c_i$, then $\prob(Z>\E Z+x)\le\exp\bigl(-2x^2/\sum_ic_i^2\bigr)$.
          \end{itemize}
          Formally:
          \begin{enumerate}[label=(\roman*)]
            \item For an integer $c\ge1$, partition $\Theta=[-1,1]^S\times[0,1]^S$ into $c^{2S}$ half-open boxes $B$ with side $2/c$ in the score coordinates and $1/c$ in the utility coordinates. Each box has diameter at most $\sqrt{5S}/c$. Pick $x_B\in B$. For any test function $f$,
          \[
            \biggl|\int f d(\hat\eta-\bar\eta)\biggr|
            \le\sum_B|f(x_B)|\,|(\hat\eta-\bar\eta)(B)|+\sum_B\int_B|f-f(x_B)|\,d(\hat\eta+\bar\eta)
            \le\sum_B|(\hat\eta-\bar\eta)(B)|+\frac{2\sqrt{5S}}{c}.
          \]
          The variable $\hat\eta(B)$ is an average of $n$ independent indicators with mean $\bar\eta(B)$, so its variance is at most $\bar\eta(B)/n$. By Jensen and Cauchy--Schwarz,
          \[
            \E\sum_B|(\hat\eta-\bar\eta)(B)|\le\sum_B\sqrt{\bar\eta(B)/n}\le\sqrt{c^{2S}/n}.
          \]
          Taking $c=\lceil n^{1/(2S+2)}\rceil$ gives $\E Z^{\BL}\le\varepsilon^{\BL}_n$. Changing one type changes $Z^{\BL}$ by at most $2/n$, so McDiarmid's inequality gives the tail.
    
          \item Consider any arbitrary measurable function $f:\Theta\to[0,1]$. Let $Y:=\int f\,d(\hat\eta-\bar\eta)=\frac1n\sum_i\bigl(f(\theta_i)-\E f(\theta_i)\bigr)$. Apply (H) to each $f(\theta_i)$ with parameter $\lambda/n$ and use independence: $\E e^{\lambda Y}\le e^{\lambda^2/(8n)}$ for every $\lambda\in\reals$, hence also for $-Y$.
          For a collection of such measurable functions $f_1,\dots,f_N$ with values in $[0,1]$, write $Y_j:=\int f_j\,d(\hat\eta-\bar\eta)$ as before, and let $T:=\max_j|Y_j|$. Since $e^{\lambda T}\le\sum_j\bigl(e^{\lambda Y_j}+e^{-\lambda Y_j}\bigr)$, the previous argument gives $\E e^{\lambda T}\le2N\,e^{\lambda^2/(8n)}$ for $\lambda>0$. 
          By Jensen's inequality, $\E T\le\lambda^{-1}\log\E e^{\lambda T}\le\lambda^{-1}\log(2N)+\lambda/(8n)$. Choosing $\lambda=\sqrt{8n\log(2N)}$ gives $\E T\le\sqrt{\log(2N)/(2n)}$. By Markov's inequality with $\lambda=4nx$, $\prob(T>x)\le e^{-\lambda x}\E e^{\lambda T}\le2N\,e^{-2nx^2}$.
    
          Apply the previous argument to the following collection of $N=N_n$ fixed functions:
          \begin{itemize}
            \item the demand indicators $f_{P,s}$, for grid cutoffs $P\in\{0,\tfrac1n,\dots,1\}^S$ and $s\in\schools$;
            \item the score indicators $\mathds{1}_{\{r^s<x\}}$, for grid points $x\in\{-1,-1+\tfrac1n,\dots,1\}$ and $s\in\schools$.
          \end{itemize}
          Denote the resulting maximum by $T_n$. Then $\E T_n\le\tau_n$ and $\prob(T_n>x)\le2N_n e^{-2nx^2}$.
    
          Fix $s$ and write $\hat F(x):=\hat\eta\{r^s<x\}$ and $\bar F(x):=\bar\eta\{r^s<x\}$. Both are non-decreasing. For $x$ between consecutive grid points $x_j\le x\le x_{j+1}$,
          \[
            \hat F(x)-\bar F(x)\le\hat F(x_{j+1})-\bar F(x_j)
            =\bigl[\hat F(x_{j+1})-\bar F(x_{j+1})\bigr]+\bigl[\bar F(x_{j+1})-\bar F(x_j)\bigr]
            \le T_n+\frac bn,
          \]
          where the last step uses $\bar\eta\{r^s\in[x_j,x_{j+1})\}\le b/n$. The symmetric argument gives $\hat F(x)-\bar F(x)\ge-(T_n+b/n)$. Since the discrepancy on $[x,y)$ is the difference of the discrepancies at $y$ and at $x$, we obtain $Z^I\le2(T_n+b/n)$.
    
          Fix $P\in[0,1]^S$ and $s$, and let $P_-$ round each coordinate of $P$ down to the grid. Since $P_-\le P$, an agent can meet the cutoff of school $k$ at $P_-$ but not at $P$ only if $r^k\in[P^k_-,P^k)$, a strip of width at most $1/n$. If her score lies in none of these $S$ strips, she has the same accessible set at $P$ and at $P_-$, hence the same reported choice. Therefore
          \[
            \bigl|f_{P,s}-f_{P_-,s}\bigr|\le g_P:=\sum_{k\in\schools}\mathds{1}_{\{r^k\in[P^k_-,P^k)\}}.
          \]
          Lastly we bound the three resulting terms in turn and combine: (a) the grid term has $\bigl|\int f_{P_-,s}\,d(\hat\eta-\bar\eta)\bigr|\le T_n$; (b) the mean strip mass has $\int g_P\,d\bar\eta\le Sb/n$; (c) the empirical strip mass has $\int g_P\,d\hat\eta\le\int g_P\,d\bar\eta+S\,Z^I\le Sb/n+2S(T_n+b/n)$, by the previous argument on the score grid.
          This gives:
          \[
            \Bigl|\int f_{P,s}\,d(\hat\eta-\bar\eta)\Bigr|
            \le\Bigl|\int f_{P_-,s}\,d(\hat\eta-\bar\eta)\Bigr|+\int g_P\,d\hat\eta+\int g_P\,d\bar\eta
            \le(1+2S)\,T_n+\frac{4Sb}{n}.
          \]
          Taking the supremum over $P$ and $s$ gives $Z^D\le(1+2S)T_n+4Sb/n$. Since $Z^I$ and $Z^D$ are bounded pathwise by affine functions of $T_n$, so the expectation and tail bounds in (ii) follow.
          
          \item Under \Cref{ass:D}, set $q^\mu(\theta,\theta'):=q_a\bigl(\theta'\mid\theta,\mu(\theta)\bigr)$. Since $\mu$ takes finitely many values and is measurable, $q^\mu$ is measurable in $(\theta,\theta')$. Moreover $q^\mu\le m$, and for each $\theta$, $q^\mu(\theta,\cdot)$ is a density of $K^\mu(\theta,\cdot)$.
          The signed measure $(\hat\eta-\bar\eta)K^\mu$ has density
          \[
            g(\theta')=\frac1n\sum_i\bigl(q^\mu(\theta_i,\theta')-\E\,q^\mu(\theta_i,\theta')\bigr).
          \]
          By independence and $(q^\mu)^2\le m\,q^\mu$,
          \[
            \E\,g(\theta')^2\le\frac1{n^2}\sum_i\E\,q^\mu(\theta_i,\theta')^2\le\frac mn\,\bar q^\mu(\theta'),
          \]
           where $\bar q^\mu(\theta'):=\int q^\mu(\theta,\theta')\,\bar\eta(d\theta)$ is the density of $\bar\eta K^\mu$, so that $\int \bar q^\mu=1$, and where we used $\sum_i\E\,q^\mu(\theta_i,\theta')=n\,\bar q^\mu(\theta')$ because the laws of the $\theta_i$ average to $\bar\eta$. By Fubini, Jensen and Cauchy--Schwarz,
          \[
            \E Z^K=\int\E|g|\le\sqrt{\frac mn}\int_\Theta\sqrt{\bar q^\mu}
            \le\sqrt{\frac mn}\,\lambda(\Theta)^{1/2}=\varepsilon^K_n,
          \]
          since $\lambda(\Theta)=2^S$. Changing one type changes $Z^K$ by at most $2/n$, so (M) gives the tail. \hfill $\square$

          \paragraph{Proof of \Cref{lem:demand-cutoffs}}
        \emph{(i)} For each $s$ and $P$, $\hat D^s(P\mid\sigma_t,\nu)$ is $\frac1A\sum_a\nu_a(B_{a})$, where $B_a:=\{\theta:\hat d(P\mid r,\sigma_{t,a}(\theta))=s\}$ is a fixed measurable set. For probability measures, $|\nu_a(B)-\nu'_a(B)|\le\frac12\|\nu_a-\nu'_a\|_\TV$ for any measurable $B$. Indeed, take $f:=\mathds 1_B-\frac12$, so that $\|f\|_\infty\le\frac12$, and use that both measures have total mass one. Average over $a$ and take the supremum over $P$ and $s$. 
    
        \emph{(ii)} An agent's reported choice at $P$ and at $P'$ can differ only if her accessible set differs, i.e.\ only if, for some $k$, her score $r^k$ lies between $P^k$ and $P'^k$. Under the density bound assumption, the $\nu_a$-mass of such agents is at most $\sum_k b\,|P^k-P'^k|\le S\,b\,\|P-P'\|$. Averaging over ages gives the claim. In particular, under \Cref{ass:D}, $\hat D_t$ is continuous, since every $\eta_{t,a}$ has density bounded by $m$.
    
        \emph{(iii)} By continuity of $\hat D_t$ (part (ii)), each $C^\delta_t$ is a closed, hence compact, subset of $[0,1]^S$. The sets decrease as $\delta\downarrow0$, and $\bigcap_{\delta>0}C^\delta_t=C^0_t=C(\hat D_t)=\{P_t\}$ by non-degeneracy. Nested compact sets shrinking to a point have vanishing distance to that point, so $\Omega_t(\delta)\to0$. If not, points $P_j\in C^{\delta_j}_t$ at distance at least $\varepsilon$ from $P_t$ would have a limit point lying in every $C^\delta_t$, hence equal to $P_t$, a contradiction.
         Let $P'\in C_{q'}(D')$, and set $\delta:=\|D'-\hat D_t\|+\|q'-q\|$. For every $s$,
        \[
          \hat D^s_t(P')\le D'^s(P')+\|D'-\hat D_t\|\le q'^s+\|D'-\hat D_t\|\le q^s+\delta .
        \]
        If $P'^s>0$, then $D'^s(P')=q'^s$, and the same computation gives $\hat D^s_t(P')\ge q^s-\delta$.
        Hence $P'\in C^\delta_t$, and $\|P'-P_t\|\le\Omega_t(\delta)$.
    
        \emph{(iv)} Fix $t$ and $P\in C^\delta_t$, and write $P^*:=P_t$ and $D:=\hat D_t$. Split the schools into $U:=\{s:P^s>P^{*s}\}$, where the cutoff is too high, and $L:=\{s:P^s<P^{*s}\}$, where it is too low. We show that $P^k-P^{*k}\le\kappa_P\delta$ for $k\in U$. The bound for $k\in L$ is symmetric.
        We first show demand for $U$ cannot increase when going from $P^*$ to $P$. Consider an agent whose reported choice at $P$ is some $s\in U$. Going from $P$ to $P^*$: schools in $U$ become weakly more accessible; schools in $L$ become weakly less accessible; the remaining schools and $\out$ are unaffected.
        Hence every option outside $U$ that is accessible at $P^*$ was already accessible at $P$, and was ranked below $s$. Since $s$ is still accessible at $P^*$, the agent's choice at $P^*$ is again in $U$. Thus the set of agents choosing within $U$ at $P$ is contained in the set choosing within $U$ at $P^*$.
    
        We then establish a positive mass leaves $U$. Fix $k\in U$, and consider entrants (age $1$) with $r^k\in[P^{*k},P^k)$ and $r^j<0$ for all $j\ne k$. They are ineligible everywhere except possibly at $k$.
        \begin{itemize}
          \item At $P^*$, school $k$ is accessible to them. Under $\bfsigma^{\bfP}$ they rank $k$ above $\out$, for almost every such type, by dynamic acceptability and \Cref{ass:generic-no-indifference}. So they choose $k$.
          \item At $P$, $r^k<P^k$, so only $\out$ is accessible.
        \end{itemize}
        These agents therefore choose within $U$ at $P^*$ but not at $P$. Under \Cref{ass:L}, their mass under $\eta_{t,1}=p$ is at least $\underline m\,(P^k-P^{*k})$. They carry weight $1/A$ in reported demand. The regions for distinct $k$ are disjoint. Combining with the previous step,
        \[
          \sum_{s\in U}\bigl(D^s(P^*)-D^s(P)\bigr)\ \ge\ \frac{\underline m}{A}\sum_{k\in U}\bigl(P^k-P^{*k}\bigr).
        \]
    
        Last, turn to clearing conditions. For $s\in U$, $P^s>P^{*s}\ge0$. So $D^s(P)\ge q^s-\delta$, since $P\in C^\delta_t$, while $D^s(P^*)\le q^s$, since $P^*\in C(D)$. Each term on the left is therefore at most $\delta$, and
        \[
          \max_{k\in U}\bigl(P^k-P^{*k}\bigr)\le\sum_{k\in U}\bigl(P^k-P^{*k}\bigr)\le\frac{A\,|U|\,\delta}{\underline m}\le\kappa_P\,\delta .
        \]
        For $L$, exchange the roles of $P$ and $P^*$. Agents choosing within $L$ at $P^*$ still choose within $L$ at $P$. Entrants with $r^k\in[P^k,P^{*k})$, $k\in L$, exclusive to $k$, choose $k$ at $P$ but $\out$ at $P^*$. For $k\in L$, $P^{*k}>0$ gives $D^k(P^*)=q^k$, while $D^k(P)\le q^k+\delta$. The same computation yields $P^{*k}-P^k\le\kappa_P\delta$.\hfill $\square$
        \end{enumerate}

        \paragraph{Proof of \Cref{lem:one-step}}
        \emph{(a)} Write $\hat\eta:=\hat\eta^n_{t,a}$, $\bar\eta:=\bar\eta^n_{t,a}$, $\eta:=\eta_{t,a}$, and abbreviate $K^n:=K^{\mu^n_{t,a}}$ and $K:=K^{\mu_{t,a}}$. Along the profile, the finite and continuum updates are $\bar\eta^n_{t+1,a+1}=\hat\eta K^n$ and $\eta_{t+1,a+1}=\eta K$. Adding and subtracting,
        \[
          \hat\eta K^n-\eta K
          =\underbrace{\hat\eta\,(K^n-K)}_{\text{misallocation}}
          +\underbrace{(\hat\eta-\bar\eta)\,K}_{\text{sampling}}
          +\underbrace{(\bar\eta-\eta)\,K}_{\text{inherited bias}} .
        \]
        If $\iota=1$, in the deviator's cohort $\bar\eta^n_{t+1,a+1}$ differs from $\hat\eta^n_{t,a}K^{\mu^n_{t,a}}$ only through the deviator's own term. That term is the TV distance between her actual and virtual transition laws, at most $\chi$, weighted by $1/n$. This adds $\iota\chi/n$, but the recursion is unchanged otherwise. We bound each term in TV.
        \begin{itemize}
          \item \emph{Misallocation.} For any $f$ with $\|f\|_\infty\le1$, the integral of $f$ against $\hat\eta(K^n-K)$ is $\int\bigl[\int f\,dQ_a(\cdot\mid\theta,\mu^n_{t,a}(\theta))-\int f\,dQ_a(\cdot\mid\theta,\mu_{t,a}(\theta))\bigr]\,\hat\eta(d\theta)$.
            The integrand vanishes unless $\mu^n_{t,a}(\theta)\ne\mu_{t,a}(\theta)$, and is then at most $\chi$ by definition of $\chi$. The term is therefore at most $\chi M^n_{t,a}$.
          \item \emph{Sampling.} This term is exactly $Z^K_{t,a}$. It is evaluated with the deterministic rule $\mu_{t,a}$, which is why the decomposition is organized this way.
          \item \emph{Inherited bias.} A Markov kernel does not increase TV distance: if $\|f\|_\infty\le1$, then $\theta\mapsto\int f\,dK(\theta,\cdot)$ is also bounded by $1$. The term is therefore at most $e^n_{t,a}$.
        \end{itemize}
    
        \emph{(b)} An agent of type $\theta$ reports $\sigma_{t,a}(\theta)$ in both economies. Her assignments $\mu^n_{t,a}(\theta)$ and $\mu_{t,a}(\theta)$ can therefore differ only if her accessible sets at $P^n_t$ and at $P_t$ differ. That is, for some $k$, $r^k$ must lie in the interval $I_k$ between $P^{n,k}_t$ and $P^k_t$ (closed at the lower end, open at the upper end), whose length is at most $\Delta^n_t$. Hence
        \[
          M^n_{t,a}\le\sum_{k}\hat\eta\{r^k\in I_k\}
          \le\sum_k\Bigl(\bar\eta\{r^k\in I_k\}+Z^I_{t,a}\Bigr)
          \le S\bigl(b\,\Delta^n_t+Z^I_{t,a}\bigr).
        \]
        The middle step uses the definition of $Z^I_{t,a}$, a supremum over \emph{all} intervals. This matters because $I_k$ depends on the realized cutoff $P^n_t$. The last step uses the density bound on $\bar\eta$.
    
        \emph{(c)} The finite cutoff clears the finite market: $P^n_t\in C_{q_n}(\hat D^n_t)$. By \Cref{lem:demand-cutoffs}(iii), $\Delta^n_t\le\Omega_t\bigl(\|\hat D^n_t-\hat D_t\|+\|q_n-q\|\bigr)$. Here $\|q_n-q\|\le1/(nA)$, and $\Omega_t$ is non-decreasing, since $C^\delta_t$ grows with $\delta$.
        Insert the conditional-mean demand $\hat D(\cdot\mid\sigma_t,\bar\eta^n_t)$:
        \[
          \|\hat D^n_t-\hat D_t\|
          \le\underbrace{\bigl\|\hat D^n_t-\hat D(\cdot\mid\sigma_t,\bar\eta^n_t)\bigr\|}_{\le\frac1A\sum_{a'}Z^D_{t,a'}\ \text{(sampling)}}
          +\underbrace{\bigl\|\hat D(\cdot\mid\sigma_t,\bar\eta^n_t)-\hat D(\cdot\mid\sigma_t,\eta_t)\bigr\|}_{\le\frac1{2A}\sum_{a'}e^n_{t,a'}\ \text{(\Cref{lem:demand-cutoffs}(i))}} .
        \]
        If $\iota=1$, actual reported demand differs from the virtual demand $\hat D(\cdot\mid\sigma_t,\hat\eta^n_t)$ only through the deviator's report, hence by at most $1/(nA)$. The decomposition then applies to the virtual demand. \hfill $\square$

        \paragraph{Proof of \Cref{prop:cutoff-conv}}
        \emph{(i)} By induction on $t$, we show that almost surely $\Delta^n_k\to0$ for every $k\le t$.
        Recall two facts: first, $\Omega_t$ is non-decreasing with $\Omega_t(\delta)\to0$ as $\delta\downarrow0$ (\Cref{lem:demand-cutoffs}(iii)), so $\Omega_t(\delta_n)\to0$ whenever $\delta_n\to0$; second, all sampling errors vanish almost surely.
    
        At $t=0$: All biases vanish at date $0$, so the cutoff error recursion reads $\Delta^n_0\le\Omega_0\bigl(\frac1A\sum_aZ^D_{0,a}+\frac1{nA}\bigr)$. The argument of $\Omega_0$ tends to zero almost surely, hence so does $\Delta^n_0$.
        Fix $t\geq 0$. Suppose $\Delta^n_k\to0$ almost surely for all $k\le t$. For each age $a$, the right-hand side of the cohort bound \eqref{eq:cohort} for $e^n_{t+1,a}$ involves only cutoff errors at dates $t+1-j\le t$ and finitely many sampling errors.
        Hence $e^n_{t+1,a}\to0$ almost surely for every $a$. The argument of $\Omega_{t+1}$ in the recursion at date $t+1$ therefore tends to zero almost surely, and so does $\Delta^n_{t+1}$.
    
        \emph{(ii)} Let $\bar\Delta_n:=\sup_t\E\Delta^n_t$. It is finite, at most $1$, since all cutoff vectors lie in $[0,1]^S$. 
        By \Cref{lem:demand-cutoffs}(iv), $\Omega_t(\delta)\le\kappa_P\delta$ for every $t$. Insert this into the cutoff error recursion and take expectations. By the law of iterated expectations, $\E Z^D_{t,a}\le\varepsilon^D_n$. Hence, for every $t$,
        \[
          \E\Delta^n_t\le\kappa_P\Bigl(\varepsilon^D_n+\frac1{nA}+\frac1{2A}\sum_{a=1}^A\E\,e^n_{t,a}\Bigr).
        \]
        Take expectations in \eqref{eq:cohort}, which has at most $a-1$ terms, and bound each $\E\Delta^n_{t-j}$ by $\bar\Delta_n$:
        \[
          \E\,e^n_{t,a}\le(a-1)\Bigl[\chi S\bigl(b\,\bar\Delta_n+\varepsilon^I_n\bigr)+\varepsilon^K_n\Bigr].
        \]
        Since $\sum_{a=1}^A(a-1)=A(A-1)/2$,
        \[
          \frac1{2A}\sum_{a=1}^A\E\,e^n_{t,a}\le\frac{A-1}{4}\Bigl[\chi Sb\,\bar\Delta_n+\chi S\varepsilon^I_n+\varepsilon^K_n\Bigr].
        \]
        Combine and take the supremum over $t$:
        \[
          \bar\Delta_n\le\kappa_P\Bigl[\varepsilon^D_n+\frac1{nA}+\frac{A-1}{4}\bigl(\chi S\varepsilon^I_n+\varepsilon^K_n\bigr)\Bigr]
          +\gamma\,\bar\Delta_n .
        \]
        Since $\bar\Delta_n$ is finite and $\gamma<1$, rearranging gives the displayed bound. The rates $\varepsilon^D_n$ and $\varepsilon^I_n$ are $O(\sqrt{\log n/n})$ and $\varepsilon^K_n$ is $O(n^{-1/2})$ (\Cref{lem:sampling}). The constants depend only on $(S,A,m,\underline m,\chi)$.
        Finally, $\gamma<1$ is equivalent to $\chi<\bar\chi$, by substituting $\kappa_P$ and $b$.\hfill $\square$

        \paragraph{Proof of \Cref{lem:envelopes}}
        \emph{A conditional version of the clearing modulus.} For $k\ge0$ and $x\ge0$, let $\omega_k(x):=\inf_{r>0}\bigl\{\Omega_k(r)+x/r\bigr\}$. Since $\Omega_k\le1$, we have $\omega_k\le1$. Since $\Omega_k(r)\to0$ as $r\downarrow0$, choosing $r=\sqrt x$ shows that $\omega_k(x)\to0$ as $x\downarrow0$. The function $\omega_k$ is non-decreasing. Its use is the following. If $Y\ge0$ satisfies $\E[Y\mid\mathcal{H}^n_t]\le x$, then for every $r>0$,
        \[
          \E\bigl[\Omega_k(Y)\bigm|\mathcal{H}^n_t\bigr]\le\Omega_k(r)+\prob(Y>r\mid\mathcal{H}^n_t)\le\Omega_k(r)+\frac xr .
        \]
        The first inequality splits on $\{Y\le r\}$, where $\Omega_k(Y)\le\Omega_k(r)$, and $\{Y>r\}$, where $\Omega_k(Y)\le1$. The second is Markov's inequality. Taking the infimum over rational $r$ gives $\E[\Omega_k(Y)\mid\mathcal{H}^n_t]\le\omega_k(x)$.
    
        \emph{Construction of the envelopes.} Define recursively, with all quantities $\mathcal{H}^n_t$-measurable:
        \begin{align*}
          y_0&:=\max_a e^n_{t,a}, &
          d^n_{t,0}&:=\Omega_t\Bigl(\frac1A\sum_aZ^D_{t,a}+\frac{y_0}2+\frac2{nA}\Bigr),\\
          y_1&:=y_0+\max_a\Bigl[\chi S\bigl(b\,d^n_{t,0}+Z^I_{t,a}\bigr)+Z^K_{t,a}\Bigr]+\frac\chi n,
        \end{align*}
        and, for $1\le j\le A-1$,
        \begin{align*}
          d^n_{t,j}&:=\omega_{t+j}\Bigl(\varepsilon^D_n+\frac{y_j}2+\frac2{nA}\Bigr),&
          y_{j+1}&:=y_j+\chi S\bigl(b\,d^n_{t,j}+\varepsilon^I_n\bigr)+\varepsilon^K_n+\frac\chi n .
        \end{align*}
        None of these depends on $i$ or $\bfpi$.
    
        \emph{The envelopes bound the deviating economy.} We show by induction on $j$ that, for every deviation and every age $a$,
        \[
          \E\bigl[e^{n,\bfpi}_{t+j,a}\bigm|\mathcal{H}^n_t\bigr]\le y_j
          \qquad\text{and}\qquad
          \E\bigl[\Delta^{n,\bfpi}_{t+j}\bigm|\mathcal{H}^n_t\bigr]\le d^n_{t,j}.
        \]
        Entering cohorts have zero bias, so the first bound is trivial for $a=1$.
        \begin{itemize}
          \item \emph{$j=0$.} The bias bound holds by definition of $y_0$. The arguments of \Cref{lem:one-step}(c) at date $t$ are $\mathcal{H}^n_t$-measurable and bounded by those of $d^n_{t,0}$. Hence $\Delta^{n,\bfpi}_t\le d^n_{t,0}$ pathwise.
          \item \emph{$j=0\to1$.} Insert \Cref{lem:one-step}(b) into \Cref{lem:one-step}(a) at $k=t$, and use $\Delta^{n,\bfpi}_t\le d^n_{t,0}$. This gives $e^{n,\bfpi}_{t+1,a+1}\le y_1$ pathwise.
          \item \emph{$j\ge1$.} By the previous point on sampling errors and the induction hypothesis, the argument $Y$ of $\Omega_{t+j}$ in \Cref{lem:one-step}(c) satisfies $\E[Y\mid\mathcal{H}^n_t]\le\varepsilon^D_n+y_j/2+2/(nA)$.
            The conditional version of the clearing modulus gives $\E[\Delta^{n,\bfpi}_{t+j}\mid\mathcal{H}^n_t]\le d^n_{t,j}$. Next, take conditional expectations in \Cref{lem:one-step}(a), with \Cref{lem:one-step}(b) inserted. Using that sampling errors vanish and the bound just obtained, this gives $\E[e^{n,\bfpi}_{t+j+1,a+1}\mid\mathcal{H}^n_t]\le y_{j+1}$.
        \end{itemize}
        Finally, $d^n_{t,j}\le1$, since $\Omega_t,\omega_k\le1$.
    
        \emph{(i) The envelopes vanish.} Fix $t$. By \Cref{prop:cutoff-conv}(i) and the cohort bound \eqref{eq:cohort}, $y_0\to0$ almost surely. The date-$t$ sampling errors also vanish almost surely. Hence $d^n_{t,0}\to0$, since $\Omega_t(\delta)\to0$ as $\delta\to0$, and then $y_1\to0$, almost surely. Inductively, since $\omega_{t+j}(x)\to0$ as $x\to0$ and the deterministic rates vanish, $d^n_{t,j}\to0$ and $y_{j+1}\to0$ almost surely. Since $d^n_{t,j}\in[0,1]$, dominated convergence gives $\E\,d^n_{t,j}\to0$.
    
        \emph{(ii) Uniformly in time.} Under the assumptions of \Cref{prop:cutoff-conv}(ii), $\Omega_k(\delta)\le\kappa_P\delta$ for all $k$. 
        The conditional version of the modulus can then be replaced by linearity, and one may define $d^n_{t,j}:=\min\{1,\kappa_P(\varepsilon^D_n+y_j/2+2/(nA))\}$ for $j\ge1$. The recursion is then linear, with finitely many ($A-1$) steps. 
        Taking expectations, $\sup_t\E\,d^n_{t,j}$ is bounded by a constant, depending only on $(S,A,m,\underline m,\chi)$, times
        \[
          \varepsilon^D_n+\varepsilon^I_n+\varepsilon^K_n+\frac1n+\sup_{t,a}\E\,e^n_{t,a}.
        \]
        We used $\E\max_ae^n_{t,a}\le\sum_a\E\,e^n_{t,a}$ for $y_0$. By the proof of \Cref{prop:cutoff-conv}(ii), $\sup_{t,a}\E\,e^n_{t,a}=O\bigl(\sqrt{\log n/n}\bigr)$. No condition on $\chi$ beyond that of \Cref{prop:cutoff-conv}(ii) is needed here, because the recursion only runs over one lifetime.\hfill $\square$

        \paragraph{Proof of \Cref{prop:asy-eq}}
        Fix $t$, an agent $i$ of age $a$ at $t$, and a deviation $\bfpi$. 
        Let $T:=t+A-a$ be her last date, and write $a_k:=a+k-t$ for her age at date $k$. 
        Write $\theta_k$ and $s_k$ for her realized type and actual assignment in the deviating economy. 
        The case $\bfpi=\bfsigma$ is the non-deviating economy.
    
        Recall that $W^s_{k,a_k}(\theta)=u^s+\int V_{k+1,a_k+1}\,dQ_{a_k}(\cdot\mid\theta,s)$ for $k<T$, and $W^s_{T,A}(\theta)=u^s$ at the terminal age. Hence
        \[
          \sum_{k=t}^{T}u^{s_k}_k
          =V_{t,a}(\theta_t)
          +\sum_{k=t}^{T}\underbrace{\bigl[W^{s_k}_{k,a_k}(\theta_k)-V_{k,a_k}(\theta_k)\bigr]}_{=:R_k\ \text{(residual)}}
          +\sum_{k=t}^{T-1}\underbrace{\Bigl[V_{k+1,a_k+1}(\theta_{k+1})-\int V_{k+1,a_k+1}\,dQ_{a_k}(\cdot\mid\theta_k,s_k)\Bigr]}_{\text{martingale difference}},
        \]
        where all values are evaluated at the continuum path $\bfP$. 
        Conditional on everything realized up to the date-$k$ assignments, the deviator's next type has law $Q_{a_k}(\cdot\mid\theta_k,s_k)$.
        Each martingale difference therefore has conditional expectation zero, and, by the law of iterated expectations, so does its expectation given $\mathcal{H}^n_t$. 
        Hence $G^n_{t,i}(\bfpi)=V_{t,a}(\theta_t)+\sum_k\E[R_k\mid\mathcal{H}^n_t]$.
    
        Let $E_k:=\{\Delta^{n,\bfpi}_k>h\}\cup\{\theta_k\in\mathcal N_k(h)\}$. 
        Outside $E_k$, every score $r^s_k$ lies at distance more than $h$ from $P^s_k$, while $P^{n,\bfpi,s}_k$ lies within $h$ of $P^s_k$. 
        Hence $r^s_k\ge P^{n,\bfpi,s}_k$ iff $r^s_k\ge P^s_k$. 
        The feasible sets at the finite and continuum cutoffs coincide. Two consequences:
        \begin{itemize}
          \item \emph{Under any deviation}, $s_k$ is feasible at $\bfP$, so $R_k\le0$, since $V_{k,a_k}$ is the maximum of $W_{k,a_k}$ over that set.
          \item \emph{Under $\bfsigma$}, $s_k=\hat d(P_k\mid r_k,\sigma_{k,a_k}(\theta_k))$, which is optimal by the equilibrium condition~(17). Hence $R_k=0$.
        \end{itemize}
        On $E_k$, $|R_k|\le A$, since all values lie in $[0,A]$. Therefore
        \[
          G^n_{t,i}(\bfpi)\le V_{t,a}(\theta_t)+A\sum_k\prob(E_k\mid\mathcal{H}^n_t),\qquad
          G^n_{t,i}(\bfsigma)\ge V_{t,a}(\theta_t)-A\sum_k\prob(E^{\bfsigma}_k\mid\mathcal{H}^n_t),
        \]
        where $E^{\bfsigma}_k$ is the same event in the non-deviating economy.
    
        Next, we bound the bad events uniformly over deviations.
        \begin{itemize}
          \item \emph{Cutoff errors.} By \Cref{lem:envelopes} and Markov's inequality, $\prob(\Delta^{n,\bfpi}_{t+j}>h\mid\mathcal{H}^n_t)\le d^n_{t,j}/h$ for every deviation. For $j=0$, this also follows pathwise from $\Delta^{n,\bfpi}_t\le d^n_{t,0}$.
          \item \emph{Near-cutoff types.} At $k=t$, the event $\{\theta_t\in\mathcal N_t(h)\}$ is known at $\mathcal{H}^n_t$. At $k>t$, conditional on everything realized up to the date-$(k-1)$ assignments, $\theta_k$ has law $Q_{a_k-1}(\cdot\mid\theta_{k-1},s_{k-1})$, with density bounded by $m$. Its conditional probability of lying in $\mathcal N_k(h)$ is therefore at most $2Sb\,h$, whatever the deviation.
        \end{itemize}
        Combining previous steps, and summing over at most $A$ dates, of which at most $A-1$ are after $t$:
        \begin{equation}\label{eq:gain-individual}
          g^n_{t,i}\ \le\ 2A\Bigl[\mathds 1_{\{\theta^n_{t,i}\in\mathcal N_t(h)\}}+2(A-1)Sb\,h
            +\frac1h\sum_{j=0}^{A-1}d^n_{t,j}\Bigr].
        \end{equation}
        The right-hand side is $\mathcal{H}^n_t$-measurable and does not depend on the deviation, so the supremum over deviations is harmless.\footnote{Measurability of $g^n_{t,i}$ follows from backward induction over the finitely many reports at each of finitely many dates. 
        In any case, all conclusions below hold with $g^n_{t,i}$ replaced by the measurable upper bound~\eqref{eq:gain-individual}.}
    
        The average of the indicators in \eqref{eq:gain-individual} over $i\in I(t)$ is $\frac1A\sum_a\hat\eta^n_{t,a}(\mathcal N_t(h))$. 
        Its expectation equals $\frac1A\sum_a\E\,\bar\eta^n_{t,a}(\mathcal N_t(h))\le2Sb\,h$, by the law of iterated expectations and the density bound on $\bar\eta^n_{t,a}$. 
        Averaging \eqref{eq:gain-individual} and taking expectations gives \eqref{eq:gain-average}.
        To conclude on (i): by \Cref{lem:envelopes}(i), the second term of \eqref{eq:gain-average} vanishes as $n\to\infty$ for each fixed $h$. 
        Hence $\limsup_n\E[\frac1{nA}\sum_ig^n_{t,i}]\le4A^2Sb\,h$ for every $h>0$, and the limit is zero. By Markov's inequality, $\E\bigl[\frac1{nA}\#\{i:g^n_{t,i}>\varepsilon\}\bigr]\le\varepsilon^{-1}\E\bigl[\frac1{nA}\sum_ig^n_{t,i}\bigr]\to0$.
        Concluding on (ii): by \Cref{lem:envelopes}(ii), $\sup_t\sum_j\E\,d^n_{t,j}\le C r_n$ with $r_n=O(\sqrt{\log n/n})$. Choosing $h=\sqrt{r_n}$ in \eqref{eq:gain-average} gives the rate $O(r_n^{1/2})$, uniformly in $t$. Markov's inequality concludes as before.\hfill $\square$

\section{Additional Results and Examples for \Cref{sec: normative}}

    \subsection{Deferred Acceptance as a Particular Case of our General Mechanisms}\label{sec:DA particular case}
        Repeated agent-proposing Deferred Acceptance is a particular case of the mechanisms in \eqref{eq:general-mechanism}.
        To see this, fix an entry-score distribution $\widehat p$ and score-transition kernels $(\widehat Q_a)_{a<A}$.
        By the universal-randomization property of $\mathcal Y$, the resulting score process can be represented by measurable maps
        \[
        R_a:\mathcal H_a\times\mathcal Y\longrightarrow\mathcal R,
        \qquad a\in\mathcal A,
        \]
        where $R_a(h,y)$ is the current score vector generated by the physical history $h$ and current draw $y$.

        Take the message space to be the finite set $\mathcal L$ of strict rank-order lists over $\mathcal S_0$.
        For every aggregate state $\xi=(\xi_a)_{a\in\mathcal A}$, define
        \[
        \widehat D_\xi^s(P)
        :=
        \frac1A\sum_{a=1}^A
        \int
        \mathbf 1
        \left\{
        \widehat d(P\mid R_a(h,y),\ell)=s
        \right\}
        \,\xi_a(d\ell,dh,d\rho,dy),
        \]
        and let
        \[
        P^{DA}(\xi):=\min\mathcal C(\widehat D_\xi)
        \]
        be the cutoff vector selected by agent-proposing DA.
        The associated allocation rule is
        \[
        \varphi_a^{DA}(\ell,h,\rho,y\mid\xi)
        :=
        \widehat d\bigl(P^{DA}(\xi)\mid R_a(h,y),\ell\bigr).
        \]
        This rule is feasible because $P^{DA}(\xi)$ clears the reported demand generated by $\xi$.
        Obviously, it is anonymous, time invariant, and aggregative.
        Thus repeated agent-proposing DA belongs to the class of mechanisms considered in \Cref{sec: normative}.

    \subsection{The Value of Message Records}

        \label{app:value-of-message-records}

        The following example shows that the no-message-records axiom is not without loss.
        Retaining an agent's past message may allow the mechanism to elicit cardinal preference intensity and thereby improve welfare.

        \paragraph{Example (Message records can improve welfare).}

        \label{ex:value-of-message-records}

        Let $A=2$ and $\mathcal{S}=\{1,2\}$.
        The capacities are
        \begin{equation*}
            q^1=\frac18, \qquad q^2=\frac34.
        \end{equation*}
        There are two equally likely payoff types, denoted by $H$ and $L$.
        Their age-one payoff vectors are
        \begin{equation*}
            u_Y^H=\left(\frac14,\frac15\right), \qquad
            u_Y^L=\left(\frac3{10},\frac15\right),
        \end{equation*}
        and their age-two payoff vectors are
        \begin{equation*}
            u_O^H=\left(1,\frac1{10}\right), \qquad u_O^L=\left(\frac12,\frac25\right).
        \end{equation*}
        Payoff transitions are deterministic and independent of the age-one assignment:
        \begin{equation*}
            u_Y^H\longmapsto u_O^H, \qquad u_Y^L\longmapsto u_O^L.
        \end{equation*}
        The particular age-one payoffs are inessential.
        They are chosen only so that the two entry types are distinct and all school payoffs are positive.

        Because each age group has mass $1/2$, at every stationary date there is a mass $1/4$ of each of the four groups: young $H$, young $L$, old $H$, and old $L$.

        \paragraph{A mechanism that records messages.}

        Let the message space be $\mathcal{X}=\{H,L\}$.
        At age one, every agent is assigned to school $2$, irrespective of their message, but the message is recorded.
        At age two, the current message is ignored.
        An agent whose age-one message was $H$ receives school $1$ with probability $1/2$ and the outside option otherwise, whereas an agent whose age-one message was $L$ receives school $2$ with probability one.
        The age-two draw $y$ implements the first lottery:
        \begin{equation*}
            \varphi_2(H\text{-record},y) =
            \begin{cases}
                1, & y\leq 1/2, \\
                \emptyset, & y>1/2,%
            \end{cases}
            \qquad \varphi_2(L\text{-record},y)=2.
        \end{equation*}

        The mechanism can be completed away from the equilibrium aggregate state so as to remain feasible.
        In particular, if $\gamma_H(\xi)$ and $\gamma_L(\xi)$ denote the masses of old agents with records $H$ and $L$, respectively, replace the preceding assignment probabilities by
        \begin{equation*}
            \alpha_H(\xi) := \min\left\{1,\frac{q^1}{\gamma_H(\xi)}\right\}, \qquad
            \alpha_L(\xi) := \min\left\{1,\frac{q^2-1/2}{\gamma_L(\xi)}\right\},
        \end{equation*}
        with an arbitrary convention when a denominator is zero. Agents with an $H$%
        -record receive school $1$ when $y\leq\alpha_H(\xi)$, and agents with an $L$%
        -record receive school $2$ when $y\leq\alpha_L(\xi)$; otherwise they receive the outside option.
        Since young agents use a mass $1/2$ of school $2$, this rule respects both capacities at every aggregate state.

        Consider the stationary strategy under which type $H$ reports $H$ when young and type $L$ reports $L$ when young.
        At the resulting aggregate state,
        \begin{equation*}
            \gamma_H(\xi)=\gamma_L(\xi)=\frac14,
        \end{equation*}
        and hence
        \begin{equation*}
            \alpha_H(\xi)=\frac12, \qquad \alpha_L(\xi)=1.
        \end{equation*}
        The age-one assignment is independent of the report, so only continuation payoffs matter.
        For type $H$, the continuation payoff from reporting $H$ is
        \begin{equation*}
            \frac12\cdot 1+\frac12\cdot 0=\frac12 > \frac1{10},
        \end{equation*}
        which is the continuation payoff from reporting $L$.
        For type $L$, the corresponding comparison is
        \begin{equation*}
            \frac12\cdot\frac12+\frac12\cdot 0=\frac14 < \frac25.
        \end{equation*}
        Thus, the proposed reports are strictly optimal at age one.
        The mechanism ignores current messages at age two, so the strategy constitutes a stationary equilibrium.

        The stationary allocation is therefore
        \begin{equation*}
            \begin{array}{c|c}
                \text{Group} & \text{Assignment} \\ \hline
                \text{all young agents} & 2, \\
                \text{one half of old type }H & 1, \\
                \text{the other half of old type }H & \emptyset, \\
                \text{all old type }L & 2.%
            \end{array}%
        \end{equation*}
        It uses masses $1/8$ and $3/4$ at schools $1$ and $2$, respectively.

        \paragraph{Efficiency.}

        This allocation is the utilitarian first best. A direct comparison of the four groups shows that school $1$ should be assigned to old type-$H$ agents.
        Once its capacity is filled, the values of school $2$ satisfy
        \begin{equation*}
            \frac25 > \frac15 > \frac1{10},
        \end{equation*}
        for old type $L$, young agents, and the remaining old type-$H$ agents, respectively.
        Hence school $2$ should be assigned to all old type-$L$ agents and all young agents, leaving the remaining old type-$H$ agents unassigned.
        These comparisons are strict, so the first-best masses assigned to each type-age group are unique.

        The resulting stationary welfare is
        \begin{equation*}
            \frac12\cdot\frac15 + \frac18\cdot 1 + \frac14\cdot\frac25 = \frac{13}{40}.
        \end{equation*}

        \paragraph{Why \Cref{ax:no-message-records} prevents the first
        best.}

        Suppose, toward a contradiction, that a stationary equilibrium of a mechanism satisfying \Cref{ax:no-message-records} attained the same allocation.
        In the first best, every young agent is assigned to school $2$.
        Consequently, an old agent's physical history consists of the same past assignment, together with a past draw whose distribution is independent of their payoff type.

        Fix an old agent's physical history, current draw, and the stationary
        aggregate state. Under \Cref{ax:no-message-records}, old types $H$ and $%
        L$ face the same set of schools obtainable through their current messages.
        Moreover, both types have the same strict ordinal ranking,
        \begin{equation*}
            1\succ 2\succ\emptyset.
        \end{equation*}
        Because age two is terminal and assignments are deterministic conditional on the current draw and message, both types must therefore choose the same school from this common menu.
        Since their physical histories and draws also have the same distribution, their age-two assignment distributions must coincide.

        This contradicts the first best, which assigns school $1$ only to old type-$%
        H $ agents and school $2$ only to old type-$L$ agents. A mechanism satisfying \Cref{ax:no-message-records} could distinguish the two types by assigning them differently when young and thereby encoding information in their physical histories, but that would depart from the unique first-best allocation.
        It would consequently yield strictly lower welfare.

        Thus, a mechanism that records individual messages can achieve strictly higher stationary welfare than any stationary equilibrium of any mechanism satisfying \Cref{ax:no-message-records}.

    \subsection{Nonnegative Scores}
\label{app:nonnegative-scores}

        For an aggregate state $\xi=(\xi_a)_{a\in\mathcal{A}}$, define
        \begin{equation}
            \mu_\varphi^s(\xi) :=\frac1A\sum_{a=1}^A \int_{\mathcal{X}\times\mathcal{H}%
            _a\times\mathcal{R}_a^m\times\mathcal{Y}} \mathbf{1}\{\varphi_a(x,h,y\mid%
            \xi)=s\} \,\xi_a(dx,dh,d\rho,dy).
            \label{eq:appendix-school-mass-general-mechanism}
        \end{equation}

        \begin{axiom}[Non-exclusion]
            \label{ax:non-exclusion} For every aggregate state $\xi\in\Xi$ and every
            school $s\in\mathcal{S}$,
            \begin{equation*}
                \mu_\varphi^s(\xi)<q^s \quad\Longrightarrow\quad s\in\mathcal{M}%
                _a(h,y\mid\xi)
            \end{equation*}
            for every age $a\in\mathcal{A}$, physical history $h\in\mathcal{H}_a$, and current draw $y\in\mathcal{Y}$.
        \end{axiom}

        Thus, an undersubscribed school must be obtainable by every agent.

        \begin{proposition}[Nonnegative-score implementation by a stable selector]
            \label{prop:nonnegative-stable-selector} Suppose that \Cref%
            {ass:general-mechanism-no-indifference,ass:regular-payoff-dynamics}
            hold. Let $\varphi$ be a feasible mechanism satisfying \Cref{ax:no-message-records,ax:non-exclusion}, and let $\sigma$ be a
            stationary equilibrium.
            Then there exist an entry-score distribution and score-transition kernels supported on $[0,1]^S$, together with a time-invariant stable cutoff selector, under which a stationary truthful equilibrium induces an allocation equivalent to $\pi^\sigma$.
        \end{proposition}

        \begin{proof}
            Fix a mechanism $\varphi$ and a stationary equilibrium $\sigma$ satisfying the hypotheses, and write $(\eta,\xi,\pi)$ for the induced stationary objects.
            By \Cref{lem:general-mechanism-unique-choice}, after modifying the allocation on null sets if necessary, we may write $\pi_a(u,h,y)$ without the message-record argument.
            Let
            \begin{equation*}
                \mu^s(\pi):=\frac1A\sum_{a=1}^A
                \int\mathbf 1\{\pi_a(u,h,y)=s\}\,\eta_a(du,dh,d\rho,dy)
            \end{equation*}
            denote the stationary mass assigned to school $s$.

            \paragraph{Menu representation.}
            Because the mechanism has no message records, a current message affects the agent's future only through the school it induces.
            The equilibrium allocation therefore solves the dynamic menu problem
            \begin{equation}
                \pi_a(u,h,y)\in\argmax_{s\in\mathcal M_a(h,y\mid\xi)}
                \left\{u^s+
                \int_{\mathcal U}\int_{\mathcal Y}
                U_{a+1}^\varphi(u',h\oplus(s,y),y'\mid\xi)
                \lambda_{\mathcal Y}(dy')Q_a^\star(du'\mid u,s)
                \right\},
                \label{eq:appendix-menu-optimum}
            \end{equation}
            with the continuation term omitted at age $A$.

            \paragraph{Encoding menus and physical states.}
            For each age, choose a Borel injection
            \begin{equation*}
                \kappa_a:\mathcal H_a\times\mathcal Y\longrightarrow(0,1/2)
            \end{equation*}
            whose inverse on its image is Borel, and define
            \begin{equation}
                f_a^s(h,y)
                :=\kappa_a(h,y)
                +\frac12\mathbf 1\{s\in\mathcal M_a(h,y\mid\xi)\},
                \qquad s\in\mathcal S.
                \label{eq:score-encoding-nonnegative}
            \end{equation}
            For every school $s$,
            \begin{equation}
                s\in\mathcal M_a(h,y\mid\xi)
                \quad\Longleftrightarrow\quad
                f_a^s(h,y)\ge\frac12.
                \label{eq:appendix-menu-score-equivalence}
            \end{equation}
            Moreover,
            \begin{equation*}
                \kappa_a(h,y)
                =f_a^s(h,y)-\frac12\mathbf 1\{f_a^s(h,y) \geq 1/2\},
            \end{equation*}
            so the score vector identifies $(h,y)$.

            Define the entry-score distribution by
            \begin{equation}
                \widehat p(B)
                :=\lambda_{\mathcal Y}
                \bigl(\{y:f_1(\varnothing,y)\in B\}\bigr).
                \label{eq:appendix-nonnegative-entry}
            \end{equation}
            For a score $r$ in the image of $f_a$, write $(h_a(r),y_a(r)):=f_a^{-1}(r)$ and set, for $a<A$,
            \begin{equation}
                \widehat Q_a(B\mid r,s)
                :=\int_{\mathcal Y}
                \mathbf 1\{f_{a+1}(h_a(r)\oplus(s,y_a(r)),y')\in B\}
                \lambda_{\mathcal Y}(dy').
                \label{eq:appendix-nonnegative-transition}
            \end{equation}
            Define the kernel arbitrarily off the image of $f_a$.
            The Borel properties above imply that this is a measurable probability kernel.

            \paragraph{Equivalence of the dynamic problems.}
            Define
            \begin{equation}
                P^s:=
                \begin{cases}
                    \frac12, & \mu^s(\pi)=q^s,\\[0.3em]
                    0, & \mu^s(\pi)<q^s.
                \end{cases}
                \label{eq:implementation-cutoffs-nonnegative}
            \end{equation}
            If $P^s=1/2$,
            \eqref{eq:appendix-menu-score-equivalence} makes $s$ feasible exactly when
            it belongs to the menu.
            If $P^s=0$, the school is undersubscribed under $\pi$, so \Cref{ax:non-exclusion} places it in every menu; its score is then strictly positive and it is feasible at the zero cutoff.
            Hence
            \begin{equation}
                \mathcal F(f_a(h,y);P)=\mathcal M_a(h,y\mid\xi)
                \label{eq:appendix-feasible-menu-equality}
            \end{equation}
            for every on-path physical state.

            The remainder of the proof follows along the same lines as the proof of \Cref{thm:implementation-principle} and is therefore relatively brief.
            Let $\widehat V_a(u,r\mid P)$ be the stationary value in the designed score economy.
            Backward induction, using
            \eqref{eq:appendix-nonnegative-transition} and
            \eqref{eq:appendix-feasible-menu-equality}, gives
            \begin{equation}
                \widehat V_a(u,f_a(h,y)\mid P)
                =U_a^\varphi(u,h,y\mid\xi).
                \label{eq:appendix-value-equivalence}
            \end{equation}
            The two problems therefore have the same argmax correspondence.
            By \Cref{lem:general-mechanism-unique-choice}, their selected assignments coincide almost everywhere:
            \begin{equation}
                d_a((f_a(h,y),u)\mid P)=\pi_a(u,h,y).
                \label{eq:appendix-assignment-equivalence}
            \end{equation}

            Define the age-specific distribution of designed types by
            \begin{equation}
                \widehat\eta_a(B)
                :=\eta_a\bigl(\{(u,h,\rho,y):(f_a(h,y),u)\in B\}\bigr).
                \label{eq:appendix-designed-distribution}
            \end{equation}
            Equations~\eqref{eq:appendix-nonnegative-entry},
            \eqref{eq:appendix-nonnegative-transition}, and
            \eqref{eq:appendix-assignment-equivalence} imply inductively that
            $(\widehat\eta_a)_a$ is exactly the stationary family generated by $P$ in the designed economy.
            Consequently,
            \begin{equation*}
                D^s(P)=\mu^s(\pi)\le q^s.
            \end{equation*}
            Whenever $P^s>0$, definition
            \eqref{eq:implementation-cutoffs-nonnegative} gives
            $\mu^s(\pi)=q^s$.
            Thus $P$ is stationary market clearing, and
            \eqref{eq:appendix-assignment-equivalence} gives equivalence of the induced
            allocations.

            \paragraph{Supporting the target cutoff.}

            For every age $a$ and designed type $(r,u)$, let $\ell_a^P(r,u)\in\mathcal L$ be the strict rank-order list obtained by ranking all assignments in $\mathcal S_0$ according to their stationary dynamic choice-specific values in the designed economy at $P$, using the same fixed tie-breaking rule as in the definition of $d_a((r,u)\mid P)$.
            Let $\widehat\sigma_a^P(\cdot\mid r,u)$ be degenerate at $\ell_a^P(r,u)$, and let $\widehat D$ denote the static reported-demand function induced by the reporting strategy $\widehat\sigma^P$ and the stationary age-specific distributions $(\widehat\eta_a)_a$.

            By construction, at the target cutoff $P$,
            \begin{equation*}
                \widehat d\bigl(P\mid r,\ell_a^P(r,u)\bigr)
                =
                d_a((r,u)\mid P)
            \end{equation*}
            for $\widehat\eta_a$-almost every $(r,u)$.
            Therefore, for every school $s\in\mathcal S$,
            \begin{align*}
                \widehat D^s(P)
                &=
                \frac1A\sum_{a=1}^A
                \int_{\mathcal R\times\mathcal U}
                \mathbf 1
                \left\{
                \widehat d\bigl(P\mid r,\ell_a^P(r,u)\bigr)=s
                \right\}
                \widehat\eta_a(dr,du)
                \\
                &=
                \frac1A\sum_{a=1}^A
                \widehat\eta_a
                \left(
                \{(r,u):d_a((r,u)\mid P)=s\}
                \right)
                \\
                &=
                D^s(P).
            \end{align*}
            Hence reported demand and dynamic demand coincide at $P$.
            Since $P$ is stationary market clearing for dynamic demand, it follows that
            \begin{equation*}
                P\in\mathcal C(\widehat D).
            \end{equation*}

            We may therefore choose a time-invariant stable cutoff selector $\Phi$ satisfying
            \begin{equation*}
                \Phi(\widehat D)=P;
            \end{equation*}
            at every other reported-demand function, $\Phi$ may select any element of the corresponding set of static market-clearing cutoffs.
            Initialize the cohorts already present at date zero at the stationary distributions $(\widehat\eta_a)_{a=2}^A$ and use the time-invariant reporting strategy $\widehat\sigma^P$ at every date.
            At the resulting population distribution, the reported-demand function is $\widehat D$, so $\Phi$ selects $P$.
            The induced assignments are $d_a((r,u)\mid P)$, and the law-of-motion argument above implies that they reproduce the stationary distributions $(\widehat\eta_a)_a$.
            Thus, the cutoff vector, assignments, and age-specific distributions are all time invariant.

            Finally, because each report ranks assignments according to their dynamic choice-specific values at $P$, it induces a dynamically optimal assignment among the schools feasible at that cutoff.
            The strategy $\widehat\sigma^P$ is therefore a truthful stationary equilibrium under $\Phi$.
            By the assignment equivalence established above, the allocation induced by this equilibrium is equivalent to $\pi^\sigma$.
        \end{proof}

\section{Simulations}\label{app: simu}
\subsection{Computation and certification}\label{app: simu - computation}
This section explains how the equilibria reported in the main text are computed and checked. Computing an equilibrium involves two nested problems. At given constraint prices, a demand map solves every teacher’s dynamic problem and computes the resulting stationary allocation (\Cref{app: simu - economy,app: simu - demand}). A price solver then finds the prices that clear every constraint by calling the demand map repeatedly (\Cref{app: simu - solver}). Each computed equilibrium is then checked independently (\Cref{app: simu - certif}).
\subsubsection{The economy}\label{app: simu - economy}
\paragraph{State and prices.} We compute the economy of \Cref{sec: applications - simulations}, with the parameters of \Cref{tab:simu-grids}. A teacher's state at age $a$ is $(a,B,R)$: her entry draw $B$ and her balance $R$, with $R=B$ at entry. She can choose school $s$ only if $P_{a,s}\le R$, and her state then becomes
\begin{equation}\label{eq:simu-transition}
  (a,B,R)\ \longrightarrow\ \bigl(a+1,\ B,\ R-P_{a,s}+g_{a+1}(B)\bigr),
\end{equation}
where $g_{a+1}(B)$ is the grant received after a matched year; a teacher who takes the outside option leaves the market for good and is removed. With capacity prices $\mu_s$, the staffing credit $x$ and novice-cap prices $\nu_s$, the net price of a seat is, as in \eqref{eq:IR-policy-prices},
\begin{equation}\label{eq:simu-prices}
  P_{a,s}=\mu_s+\nu_s\mathbf 1\{s\le N_h,\ a\le a_0\}-x .
\end{equation}
We write each constraint $c$ as $\frac1A\sum_{a,s}\alpha^c_{a,s}M_{a,s}\le b^c$, where $M_{a,s}$ is the mass of teachers of age $a$ at school $s$, and the staffing floor is written as $-\frac1A\sum_{a,s}M_{a,s}\le-\rho$; $P_c$ denotes the price of constraint $c$.
\paragraph{Grants.} Every teacher receives her entry draw as her first grant, $g_1(B)=B$. Under the right to stay, grants follow \eqref{eq:IR-policy-grants}: $g_{a+1}(B)=W_a(B)+(a-1)d$, where $W_a(B)=\sum_{t\le a}g_t(B)$ is the sum of the grants received up to age $a$. Grants are thus $B,B,2B+d,4B+3d,\ldots$, where $d=0.1$ is the upper bound on the staffing credit $x$. With flat grants, $g_{a+1}=\gamma$; without grants, $g_{a+1}=0$. In every economy, a teacher of type $B$ holds at most $\overline W_a(B)=W_a(B)+(a-1)d$ points at age $a$: her grants plus a credit of at most $d$ for each matched year.
\paragraph{Bounds on prices.} We look for prices in a bounded set, $0\le P_c\le L_c$. For the capacity and novice-cap constraints, we choose the upper bound $L_c$ high enough that, at $P_c=L_c$, no teacher can afford any seat the constraint applies to, since no balance exceeds $\overline W_a(1)$. Demand for these seats is then zero, so the boundary-control condition of \Cref{ass:signed-boundary-control} holds for these constraints by construction. The staffing credit is bounded by $d$. As nothing guarantees ex ante that the staffing floor is met when $x=d$  (boundary control may fail for this constraint) we check, for every reported equilibrium, that $x<d$ (\Cref{app: simu - certif}). Under the right to stay, $d=0.1$ is part of the grant schedule. With flat grants or no grants, $d$ does not enter the grants, and we treat it as a numerical bound, chosen large enough that $x<d$.
\subsubsection{Demands at given prices}\label{app: simu - demand}
\paragraph{The teacher’s problem.} Fix prices. A teacher in state $(a,B,R)$ chooses her preferred school from the menu of affordable ones and the outside option. Let $V_a(B,R)$ be her expected discounted payoff from state $(a,B,R)$ onwards, before she observes this year’s taste shocks, with $V_{A+1}\equiv0$. Her payoff from choosing school $s$, net of its taste shock, and her payoff from the outside option are
\begin{equation}\label{eq:simu-choice-values}
  v_s=\bar u^s+\delta V_{a+1}\bigl(B,R-P_{a,s}+g_{a+1}(B)\bigr),\qquad
  c=0.
\end{equation}
Write $m=\log\sum_{s\in\mathcal S}e^{v_s}$ and $t=e^{m-c}=\sum_{s\in\mathcal S}e^{v_s-c}$, which measures how attractive the affordable schools are relative to the outside option. Because taste shocks are Gumbel, the value and the choice probabilities have closed forms.
\begin{lemma}[Values and choice probabilities]\label{lem:simu-closed-forms} If $\mathcal S\neq\emptyset$,
\begin{equation}\label{eq:simu-closed-forms}
  V_a(B,R)=m+\gamma_E+E_1(t),\qquad
  \Pr(\varnothing)=e^{-t},\qquad
  \Pr(s)=\bigl(1-e^{-t}\bigr)e^{v_s-m}\quad(s\in\mathcal S),
\end{equation}
where $\gamma_E$ is Euler’s constant and $E_1(t)=\int_t^\infty e^{-u}u^{-1}\,du$ is the exponential integral. If $\mathcal S=\emptyset$, $V_a=c$ and $\Pr(\varnothing)=1$. \end{lemma}
\begin{proof} Let $G=\max_{s\in\mathcal S}(v_s+\varepsilon_{a,s})$. By standard properties of the Gumbel distribution \citep[ch.~3]{train2009}, $G$ is Gumbel with location $m$ and scale one, $\Pr(G\le z)=\exp(-e^{-(z-m)})$, and the maximising school is independent of $G$ and equals $s$ with probability $e^{v_s-m}$. The outside option is chosen if $G\le c$, which has probability $\exp(-e^{-(c-m)})=e^{-t}$; school $s$ is chosen if it is the maximiser and $G>c$, which by independence has probability $e^{v_s-m}(1-e^{-t})$. For the value, $V_a=\mathbb E\max\{c,G\}=c+\int_c^\infty\Pr(G>z)\,dz$. The change of variable $u=e^{-(z-m)}$ turns this into $c+\int_0^t(1-e^{-u})u^{-1}\,du=c+E_1(t)+\log t+\gamma_E$, and $\log t=m-c$. \end{proof}
Starting from entrants, whose balance equals their draw, we  can then compute the distribution of teachers over states age by age: the mass in each state is split across options with the probabilities of \Cref{lem:simu-closed-forms} and moved to the state each school leads to, while teachers who take the outside option are removed. This gives the masses $M_{a,s}$. Because the closed forms integrate out taste shocks, no random draws are involved: demands are a deterministic function of prices.
\paragraph{Discretisation.} The state contains two continuous variables: the balance $R$ and, under the right to stay, the entry draw $B$. To compute values and distributions, we discretise each. For balances, we store values and masses at a finite set of balances, the nodes of a grid, with one grid per age, and use linear interpolation between nodes. Under the right to stay, the largest possible balance $\overline W_a(B)$ roughly doubles every year, so the nodes are placed on the share of that maximum, $r=R/\overline W_a(B)\in[0,1]$, rather than on $R$ itself. Equilibria are computed on one grid and checked on a second one with half the spacing (\Cref{tab:simu-grids}). Entry draws are handled differently across economies:
\begin{itemize}
\item \emph{Right to stay.} Grants depend on $B$, which must stay in the state. We replace its distribution by $32$ representative values $B_k$ with probabilities $\omega_k$ (Gauss--Legendre quadrature after the change of variable $B=u^2$, which places more points near $B=0$, where behaviour changes fastest). We call each value a \emph{budget slice}. Given $B_k$, the grant schedule is known, and each slice is a one-dimensional problem in $R$, solved with \Cref{lem:simu-closed-forms}.
\item \emph{Flat grants and no grants.} Grants do not depend on $B$, which drops from the state: there are no slices, and entrants are spread uniformly over the nodes of $[0,1]$.
\end{itemize}
\paragraph{Making demand continuous in prices.} The price solver uses derivatives of demands with respect to prices, so demand must be continuous in prices. It is not if all teachers at a node, or in a slice, hold the same balance: when a price crosses that balance, they all gain or lose access at once. We therefore treat each node or slice as representing teachers with slightly different balances, and compute affordability for each:
\begin{itemize}
\item \emph{Flat grants and no grants.} The mass at a node represents teachers whose balances are spread uniformly between the midpoints with its two neighbouring nodes. The share of them who can afford a seat then rises linearly from $0$ to $1$ as the price falls across this interval, instead of jumping from $0$ to $1$ at the node.
\item \emph{Right to stay.} Slice $k$ represents the teachers whose draws lie in an interval $[\underline B_k,\overline B_k]$ of probability $\omega_k=\overline B_k-\underline B_k$ around $B_k$. Their balances are assumed to differ from the representative teacher's only through grants: a teacher with draw $B'$ holds $R+\beta_a(B'-B_k)$, with $\beta_a=\partial W_a/\partial B=2^{a-1}$. The share of the slice that can afford school $s$ is
\[
  w_s(R)=\min\Bigl\{1,\max\Bigl\{0,\ \frac{R-P_{a,s}+\beta_a(\overline B_k-B_k)}{\beta_a(\overline B_k-\underline B_k)}\Bigr\}\Bigr\}.
\]
Menus within a slice are nested: ranking schools by $w_s$, a share $w_{(j)}-w_{(j+1)}$ of the slice can afford exactly the $j$ schools with the largest shares, and a share $1-w_{(1)}$ none. Each group chooses from its own menu by \Cref{lem:simu-closed-forms}, and the slice's value and choice probabilities are share-weighted averages. A group that can afford no school takes the outside option and leaves the market: its value is zero. Teachers who buy a seat at $s$ all belong to the share $w_s$ that can afford it. After the purchase, we place them at that share's mean balance, which exceeds the slice's mean by $h(1-w_s)/2$, where $h=\beta_a(\overline B_k-\underline B_k)$.
\end{itemize}
Without these devices, Newton’s method stalls at residuals of order $10^{-3}$. They involve an approximation that vanishes as the grid is refined: recomputing excess demands at every reported equilibrium on the grid with half the spacing leaves every constraint within $0.06\%$ of its bound ($0.01\%$ under the right to stay), and re-solving the right-to-stay equilibrium with $16$ or $64$ slices instead of $32$ changes the novice share by $0.0003$ (\Cref{app: simu - certif}).
\paragraph{Computing values and distributions.} Values are computed by backward induction from age $A$, where $V_{A+1}=0$, to age $1$, for every slice and node. After a school, the value at the new balance $R-P_{a,s}+g_{a+1}(B)$ is obtained by linear interpolation on the grid for age $a+1$. The outside option is worth zero. Distributions are then computed forward from age $1$, moving the mass choosing each school to its new balance, split linearly between the two neighboring nodes, and removing the mass choosing the outside option. Demands are $D_c=\frac1A\sum_{a,s}\alpha^c_{a,s}M_{a,s}$.
\subsubsection{Equilibrium prices}\label{app: simu - solver}
\paragraph{Equilibrium conditions.} An equilibrium is a price vector $P=(P_c)_c$, with $0\le P_c\le L_c$, at which every constraint holds and every constraint with a positive price binds. Writing $z_c(P)=D_c(P)-b^c$ for the excess demand of constraint $c$, these conditions are equivalent to $r_c(P)=0$ for every $c$, where
\begin{equation}\label{eq:simu-residual}
  r_c(P)=\frac{1}{|b^c|}\times
  \begin{cases}
    z_c, & 0<P_c<L_c,\\
    \max\{z_c,0\}, & P_c=0,\\
    \min\{z_c,0\}, & P_c=L_c.
  \end{cases}
\end{equation}
Dividing by $|b^c|$ expresses each residual as a share of the constraint’s bound, so that a single tolerance applies to all constraints: we stop when $\max_c|r_c(P)|\le3\cdot10^{-4}$, that is, when every constraint holds within $0.03\%$ of its bound.
\paragraph{Price solver.} We combine two standard methods: a t\^atonnement, robust far from the solution, and Newton’s method, fast near it \citep[see, e.g.,][ch.~5]{judd1998}. As prices span several orders of magnitude, both work with log prices.
The t\^atonnement updates $\log P_c\leftarrow\log P_c+\xi_cr_c$, raising the prices of over-demanded constraints and lowering the others; the step $\xi_c$ is the inverse of the sensitivity of $r_c$ to $\log P_c$, so that a full step would roughly clear constraint $c$ alone. Each update combines the last six iterations \citep[Anderson acceleration;][]{anderson1965,walker2011} and moves each price by at most a factor of two; when the residual stops improving, the method restarts from the best prices found with smaller steps. A zero price with excess demand, which cannot move in logs, is first set to a small positive value.
Once the largest residual is below $0.02$, Newton’s method takes over on the active constraints (those with a positive price or excess demand), with a finite-difference Jacobian updated between full computations by Broyden’s rule \citep{broyden1965}. A step may at most quadruple or halve each price. If a step does not reduce the residual, its length is halved until it does. If Newton’s method stalls, the t\^atonnement resumes. Whenever possible, computations start from an equilibrium of a nearby economy. From there, recomputing an equilibrium for the checks of \Cref{app: simu - certif} typically takes one or two Newton steps.
\paragraph{The staffing floor.} The staffing floor counts every seat, so its coefficients are minus the sum of those of the capacity constraints. Raising the credit $x$ and every capacity price $\mu_s$ by the same amount therefore leaves net prices, and hence demands, unchanged, except at schools whose capacity price is zero. As a result, the Jacobian of the system including $x$ would be nearly singular, and we solve for $x$ in an outer loop. Starting from $x=0$, or from the credit of a given starting point, we solve for the capacity and cap prices with $x$ fixed and compute matched mass. If it is below $\rho$, we raise $x$ by $d/512$ and solve again, starting from the previous prices, until the floor is reached; we then refine $x$ within the last step, so that matched mass ends in $[\rho,\rho+10^{-4}]$. If the floor is not reached at $x=d$, we multiply $d$ by $1.5$ and start again; under the right to stay this changes the grants, and hence the economy.
\subsubsection{Certification}\label{app: simu - certif}
Every reported equilibrium passes the following four checks.
\paragraph{Finer grid.} Holding prices and the staffing credit fixed, we recompute demands on the second grid of \Cref{tab:simu-grids}, whose spacing is half that used to compute the equilibrium. 
\paragraph{Prices inside their bounds.} No price is at its upper bound, and $x<d$. This check ensures the equilibrium does not rely on the boundary control assumption \Cref{ass:signed-boundary-control}. 
\paragraph{Simulated careers.} To check the computed distribution of teachers across states, we compute it a second time by simulating individual careers: each simulated teacher keeps her exact balance instead of being spread over nodes and slices. Each simulated teacher draws $B$ and her taste shocks every year, and at her exact balance chooses the option that maximises her flow payoff plus the continuation value computed above (interpolated between nodes). We simulate $50{,}000$ careers with flat grants or without grants, and $5{,}000$ for each of the $32$ slices ($160{,}000$ careers) under the right to stay and compare the simulated and computed masses of teachers by age and school. 

\paragraph{Right to stay.} Under the right to stay, we check at the computed prices that, for every age and slice, the next grant covers next year’s price of any seat the teacher can afford this year, so that every incumbent can renew her seat.
\subsubsection{Parameters}\label{app: simu - parameters}
\Cref{tab:simu-grids} lists the parameters and numerical settings.
\begin{table}[H]\centering\small
\begin{tabular}{ll}
\hline
schools, hard schools, capacities & $S=31$, $N_h=5$, $q^s=1/31$\\
career length, discount factor & $A=10$, $\delta=0.95$\\
intrinsic values & $\eta=4.12$, $\lambda=3.09$\\
novices, staffing floor & $a_0=3$, $\rho=0.99$\\
right to stay & $d=0.1$, $32$ budget slices\\
flat grants, no grants & no slices; $d$: numerical bound,\\
 & chosen large enough that $x<d$\\
solver tolerance & $\max_c|r_c|\le3\cdot10^{-4}$\\
\hline
\multicolumn{2}{l}{grids of balances (computation / check)}\\
right to stay: geometric nodes on $[10^{-7},0.3]$ & $64$ / $96$\\
right to stay: spacing above $0.3$ & $8\cdot10^{-4}$ / $4\cdot10^{-4}$\\
flat grants, no grants: spacing & $10^{-4}$ / $5\cdot10^{-5}$\\
\hline
\end{tabular}
\caption{Parameters and numerical settings. }
\label{tab:simu-grids}
\end{table}
\subsection{Economies without the right to stay}\label{app: simu - relax}
\paragraph{Grant schedules.} All economies use announced grant schedules in the sense of \Cref{app:IR-grant-formulation}, with $g_1(B)=B$. Under the right to stay, grants follow \eqref{eq:IR-policy-grants}, $g_{a+1}(B)=2^{a-1}B+(2^{a-1}-1)d$ with $d=0.1$, so that $W_a(B)=2^{a-1}B+(2^{a-1}-a)d$. In the economies without the right to stay, grants are flat, $g_{a+1}=\gamma\ge0$, so that $W_a(B)=B+(a-1)\gamma$. Equilibria are defined as in \Cref{def:grant-pseudo-equilibrium}, and scores are then constructed as in \Cref{app: constrained eff - method - implementation}.
\paragraph{Prices.} With capacities, the staffing floor and the novice cap, prices take the form \eqref{eq:IR-policy-prices}: the capacity price of each school, minus a credit $x$ common to all seats that prices the floor, plus a surcharge $\nu$ on hard seats for novices. At the lowest cap, hard schools are not full in any economy, so the credit is not capitalized into their price: a year in a hard school earns an experienced teacher $x$ points, while it costs a novice $\nu-x$, about $0.01$ points ($0.002$ without grants).
\paragraph{Procedure.} We consider $\gamma\in\{1,0.75,0.5,0.3,0.2,0.1,0\}$. For each $\gamma$, we start from the economy without a cap, impose the staffing floor and a surcharge $\nu$ on novices’ hard seats, and raise $\nu$ step by step (steps of $0.025$ up to $\nu=0.5$, then $0.05$, then smaller where needed). At each step we compute the equilibrium by adjusting all other prices, and record the share of hard capacity held by novices, $\kappa(\nu)$. We stop when $\kappa(\nu)$ falls by less than $0.001$ over an increase of $0.05$ in $\nu$, or rises. By construction, the allocation and prices computed at each step form an equilibrium of the economy whose cap is $\kappa(\nu)$, in which the cap binds with price $\nu$. The lowest value reached is then imposed as a cap, and the equilibrium is recomputed with $\nu$ and other prices being endogenous and certified as in \Cref{app: simu - certif}. We report this value as the lowest cap attainable. The reported caps are the lowest along this search path; we do not prove that no lower cap is attainable. 
\paragraph{Measuring violations of the right to stay.} An incumbent cannot renew her seat when its price in the next year exceeds her balance. Among those, measure (a) counts the teachers who would choose their current school if staying cost their whole balance, so that next year’s balance is the grant alone; measure (b) counts those who would choose it if staying were free. Both use the teacher’s taste shock that year and the equilibrium continuation values, and they bracket the share who cannot renew but would like to stay. All shares are computed over $50{,}000$ simulated careers ($160{,}000$ under the right to stay) and expressed as shares of the whole cohort in a given year, entrants and leavers included, which is between $0.891$ and $0.894$ times the corresponding share of incumbent-years.  Over their whole career, $56$ to $76\%$ of teachers fail to renew at least once. Teachers who cannot renew almost all move to another school; the share who leave the market is zero for $\gamma\ge0.5$, $0.03\%$ for $\gamma=0.3$, $0.3\%$ for $\gamma=0.2$, $1.1\%$ for $\gamma=0.1$ and $4.1\%$ without grants. Overall, about 1\% of teachers cannot afford any seat at entry ($0.9\%$ for $\gamma$ = 0.1) and stay unmatched throughout their careers. Without grants, $0.6\% $of teachers never match: $0.2\% $cannot afford any seat, and $0.4\%$ could pay for one or two years in a hard school but not for the three years needed to become experienced, and choose to leave at entry. The others who leave do so almost only in the last year ($1.2\%$ of teachers for $\gamma=0.1$ and $3.9\%$ without grants).
\subsection{Additional results}\label{app: simu - results}
\begin{figure}[H]\centering
\includegraphics[width=0.8\textwidth]{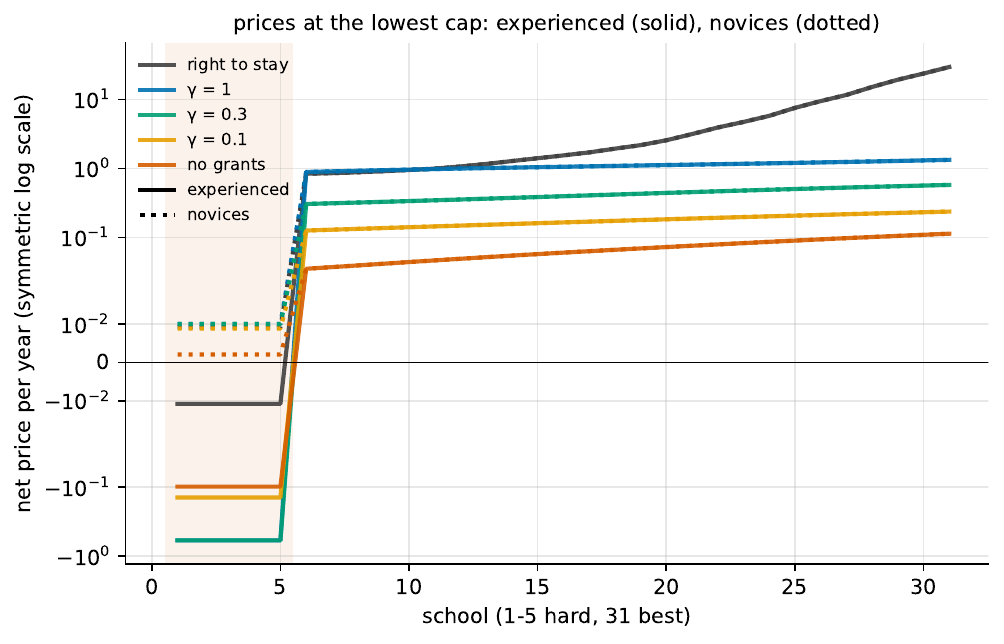}
\caption{Net prices per year at the lowest cap, in points, by school (1--5 hard, 31 most attractive), for experienced teachers (solid) and novices (dotted); symmetric log scale. The two differ only in hard schools.}
\label{fig:prices}
\end{figure}

\Cref{tab:regimes} reports, for every economy, the lowest cap attained and the violations of the right to stay. \Cref{fig:prices} reports net prices per year at the lowest cap. In every economy, a year in a hard school earns experienced teachers points, far fewer under the right to stay than with flat grants. In the economies without the right to stay, the cap also raises the prices of the most attractive schools relative to the economy without a cap, by $2\%$ ($\gamma=1$) to $69\%$ ($\gamma=0.5$) for school 31, while the price of the cheapest non-hard school, school 6, changes by at most $7\%$, in either direction; under the right to stay, prices fall slightly (by $0.5\%$ for school 31 and $5\%$ for school 6). 
\begin{table}[H]\centering\small
\begin{tabular}{lcccc}
\hline
 & & \multicolumn{3}{c}{share of the cohort in a given year (\%)} \\
economy & lowest $\kappa$ & cannot renew & would stay: free & would stay: all points \\
\hline
right to stay          & 0.905 & 0    & 0   & 0   \\
$\gamma=1$             & 0.759 & 7.4  & 5.3 & 0.8 \\
$\gamma=0.75$          & 0.541 & 7.9  & 5.9 & 0.7 \\
$\gamma=0.5$           & 0.339 & 9.6  & 4.1 & 1.0 \\
$\gamma=0.3$           & 0.321 & 11.9 & 5.5 & 1.5 \\
$\gamma=0.2$           & 0.313 & 11.6 & 6.1 & 1.7 \\
$\gamma=0.1$           & 0.221 & 10.8 & 7.4 & 1.8 \\
no grants ($\gamma=0$) & 0.147 & 10.0 & 4.3 & 2.6 \\
\hline
\end{tabular}
\caption{Lowest cap attained and violations of the right to stay ($A=10$, $\rho=0.99$). Lowest $\kappa$: lowest cap for which we find a certified equilibrium. Last three columns, at that equilibrium: share of the whole cohort (leavers included) in a given year who cannot renew their seat, and who cannot renew but would stay if staying were free (upper bound) or cost all their points (lower bound). $50{,}000$ simulated careers ($160{,}000$ under the right to stay).}
\label{tab:regimes}
\end{table}
\subsection{Careers}\label{app: simu - careers}
\begin{figure}[htbp]\centering
\includegraphics[width=\textwidth]{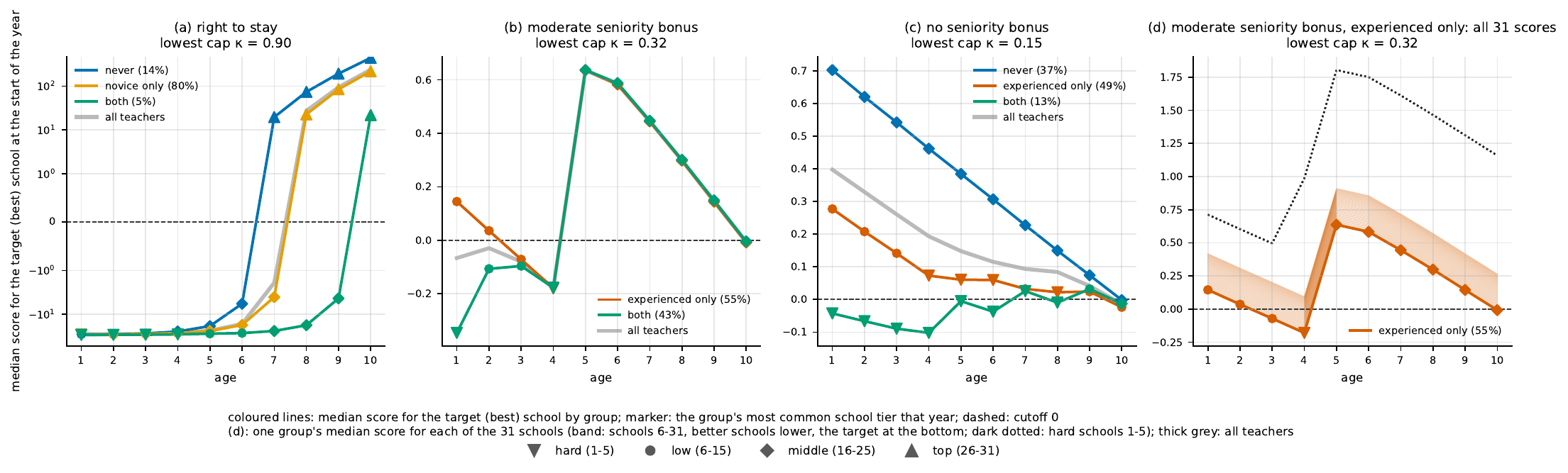}
\caption{Median score for the best school (school 31) along the career, at the lowest cap: (a) right to stay ($\kappa=0.90$) on a symmetric log scale, (b) flat seniority bonus of $0.3$ ($\kappa=0.32$), (c) no seniority bonus ($\kappa=0.15$). Colours: groups by when teachers work in a hard school (schools 1--5): never, as novices only ($a\le3$), once experienced only, both; groups below 2\% omitted. Grey: median score. Medians exclude teachers who have left the market. Markers: the group's most common school tier. Dashed: zero cutoff. (d): the experienced-only group's median score for each school in economy (b) (band: schools 6--31; dotted: hard schools). 20{,}000 careers per economy.}
\label{fig:scores}
\end{figure}

\begin{figure}[htbp]\centering
\includegraphics[width=\textwidth]{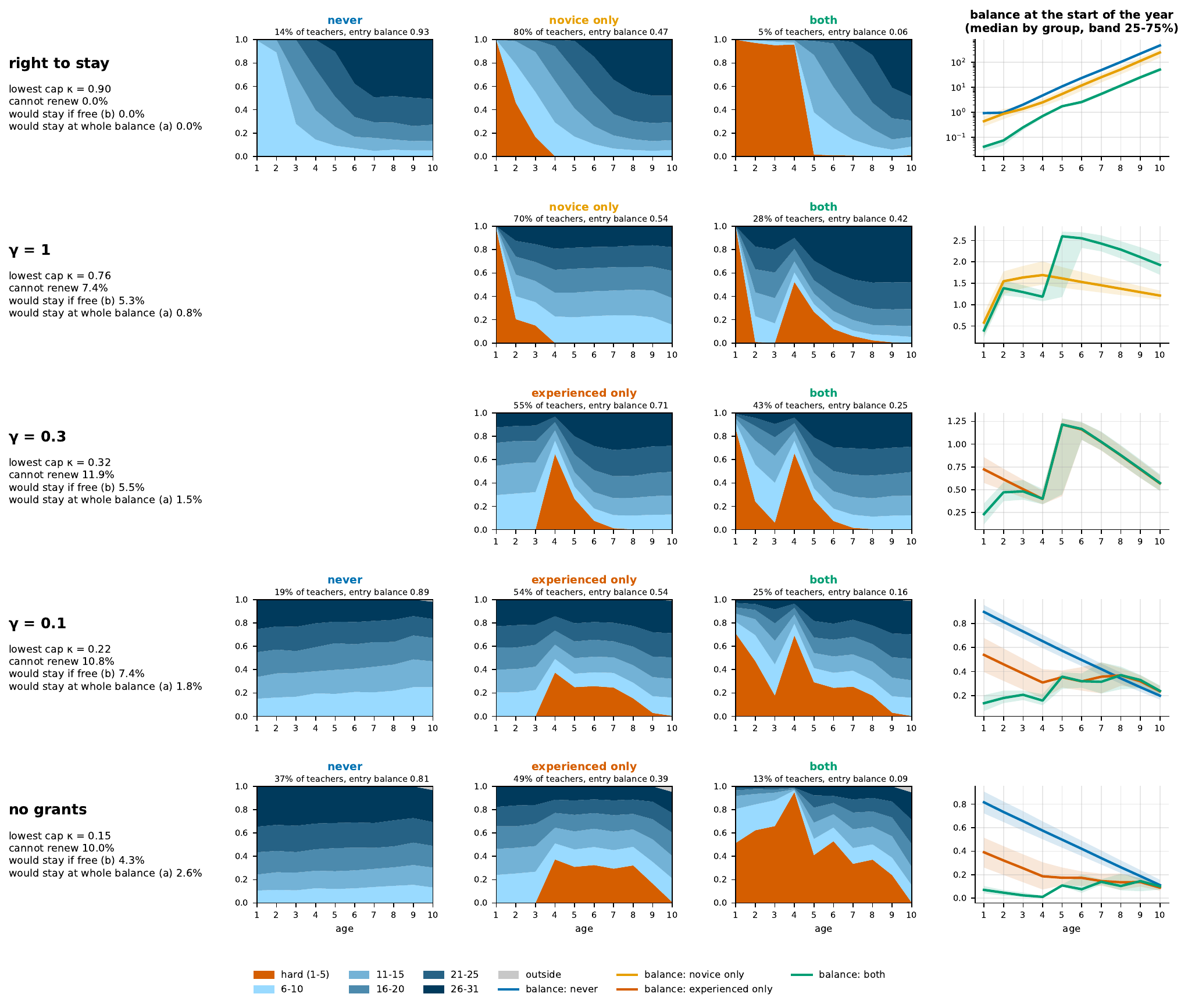}
\caption{Careers by group at the lowest cap, one row per economy. Teachers are grouped by when they work in a hard school: never, as novices only, once experienced only, both. Each panel gives, at each age, the share of the group in hard schools, in blocks of non-hard schools of increasing quality and outside, with the group's share of teachers and mean entry budget. Right: median balance by group, excluding teachers who have left the market (band: 25th--75th percentiles). Groups below 2\% of teachers are omitted.}
\label{fig:overview}
\end{figure}

This section describes in more details the career patterns described in \Cref{sec: applications - simulations}. We group teachers by when they work in a hard school: never; as novices only ($a\le a_0=3$); once experienced only; or both. \Cref{fig:overview} has one row per economy. In each row, the first panels show, for each group, the share of its members in different types of schools (hard schools, and groups of schools of increasing quality). The last panel shows each group’s median balance at the start of each year. \Cref{fig:scores} shows the same careers in terms of scores. Since a teacher’s score for school $s$ is her balance minus the price $P_{a,s}$, it plots the median score for the best school, school 31, which a teacher can enter only when that score is nonnegative. Markers give the group’s most common school tier that year.
\emph{Right to stay} Most teachers (80\%) work in a hard school only as novices: all of them start in one, and they leave over the novice period as the seniority bonus raises their scores, so that none remains after the third year. The richest entrants (14\% of teachers, mean entry budget $0.93$) never work in a hard school and start directly in the least attractive non-hard schools, while the poorest (5\%, mean entry budget $0.06$) stay in hard schools for their first four years. The best school remains out of reach for the first six years (\Cref{fig:scores}(a)).
\emph{Large flat seniority bonus} With a flat bonus of one point per year, almost every teacher works in a hard school at some point, mostly at the start of the career. Seventy percent do so only as novices, most of them in their first year. The other 28\%, who enter with lower budgets (mean $0.42$, against $0.54$), return to hard schools once experienced, at age 4, after which their median balance jumps from about $1.2$ to $2.6$ points (\Cref{fig:overview}).
\emph{Moderate flat seniority bonus} With a flat bonus of $0.3$ points per year, almost every teacher works in a hard school once experienced: 54\% only then, and 44\%, the poorer ones, also as novices, mostly in their first year. Teachers front-load attractive schools: their balances do not grow during the novice period, and their median score for the best school is negative from age 3. At age 4, the first experienced year, teachers from these two groups work in a hard school. The payment for this year raises the median score for the best school to $0.64$ at age 5. Teachers then spend these points in attractive schools, and the score falls back to zero by age 10 (\Cref{fig:scores}(b)). Panel (d) shows that the scores for all non-hard schools move in parallel, lower for more attractive schools, while the scores for hard schools stay well above zero.
\emph{Small or no seniority bonus} With a flat bonus of $0.1$ points per year and without seniority bonus, scores no longer grow, and teachers sort by entry budget. The richest (19\% under small bonus and 36\% under no bonus) never work in a hard school: they stay mostly in attractive schools and run their balance down roughly linearly, to about $0.2$ and $0.1$ points at age 10. About half of teachers (54\% and 50\% respectively) work in a hard school only once experienced, roughly a quarter to a third of them at most ages from 4 to 8. The poorest (26\% and 13\% respectively) work in hard schools both as novices and once experienced, and their median score for the best school stays close to zero throughout (\Cref{fig:scores}(c)).
Overall, relaxing the right to stay moves service in hard schools from the start of the career to the first experienced years. The share of teachers who work in a hard school once experienced is 5\% under the right to stay, 29\% with a flat seniority bonus of $1$ and 99\% with $0.3$; it falls to 80\% and 63\% with a bonus of $0.1$ and without bonus, where the richest teachers no longer work in hard schools at all.
        
\end{document}